\documentclass[10pt,aps,prd,floatfix,twocolumn,superscriptaddress,nofootinbib,tightenlines,
longbibliography]{revtex4-2}
\usepackage{hyperref}
\usepackage{multirow}
\usepackage{comment}
\usepackage{enumitem}
\usepackage{graphicx}
\usepackage{ragged2e}
\usepackage{subcaption} 
\usepackage{dcolumn}
\usepackage{bm}
\usepackage{xcolor}
\usepackage{cancel}

\usepackage[utf8]{inputenc}
\usepackage[T1]{fontenc}
\usepackage[english,serbian]{babel}
\usepackage[OT1]{fontenc}
\usepackage{mathrsfs}
\usepackage{graphicx}
\usepackage{amssymb}
\usepackage{amsbsy}
\usepackage{latexsym}
\usepackage{mathtools}
\usepackage{titlesec}
\usepackage{amsmath}
\usepackage{amsthm}
\usepackage{color}
\usepackage[utf8]{inputenc}
\usepackage{lipsum}
\usepackage{fontenc}

\usepackage{scalerel}
\newcommand*{\paral}{\stretchrel*{\parallel}{\perp}}
\DeclareCaptionJustification{justified}{\justifying}

\usepackage{chngcntr}

\def\de{\textrm{d}}

\def\diff{\textrm{d}}
\def\Diff{\textrm{D}}

\def\dj{d\kern-0.4em\char"16\kern-0.1em}
\def \Dj {\mbox{\raise0.3ex\hbox{-}\kern-0.4em D}}

\begin{document}

\preprint{APS/123-QED}

\title{Spherical reduction of five-dimensional Chern–Simons gravity with torsion: black holes, cosmology, and semiclassical backreaction}

\author{Stefan \Dj or\dj evi\'{c}}
\author{Du\v{s}an \Dj or\dj evi\'{c}}
\affiliation{Faculty of Physics, University of Belgrade, Studentski Trg 12-16, 11000 Belgrade, Serbia}

\selectlanguage{english}

\date{\today}

\begin{abstract}

{
We perform a spherical reduction of five-dimensional $SO(4,2)$ Chern–Simons gravity on the three-sphere, treating the vielbein and spin connection as independent fields. In the resulting two-dimensional dilaton theory, axial torsion on the symmetry spheres can remain nonzero when the two-dimensional contorsion vanishes. We classify vacuum solutions admitting a Killing vector and identify the branch containing BTZ-type black holes. We derive the null-shell junction conditions and apply them to BTZ collapse. An ordinary ingoing shell changes the mass parameter while preserving the squared axial torsion $\theta^2$. A $\delta'$ contribution to the stress tensor permits the infalling contorsion current to change $\theta^2$. We classify the solutions with matter according to the components of the contorsion current and examine scalar, spinor, electromagnetic, and ideal-fluid sources. In the sourced branch with nonzero axial torsion and vanishing contorsion current, the trace of the matter stress tensor diverges at a Killing horizon. The BTZ solutions exhibit this stress singularity even though the two-dimensional metric extends smoothly across the horizon. A massive real scalar yields an expanding two-dimensional de Sitter metric, while the internal sphere undergoes successive collapses. Finally, we include Polyakov–Liouville backreaction from a conformal scalar in the Hartle–Hawking state. We solve the reduced semiclassical equations without expanding in Planck’s constant and obtain two Killing horizons where the Riemannian scalar curvature and the quantum stress trace diverge. For suitable parameters, the metric, dilaton, and $\theta^2$ can be matched continuously across both horizons. The torsion invariant has no common finite limit across either horizon.\par}

\end{abstract}

\maketitle

\selectlanguage{english}

\section{Introduction}

{
The search for a quantum theory of gravity motivates studying gravitational dynamics beyond the Einstein--Hilbert (EH) action. In the low-energy effective theory of gravity, quantum fluctuations generate terms involving higher powers of the curvature \cite{Donoghue1994EFT}. Lovelock gravities select combinations of curvature invariants for which the torsionless metric equations remain second order \cite{Lovelock:1971yv}. In five dimensions, the first such term beyond the cosmological and EH terms is the Gauss--Bonnet term
{\color{black}
\begin{equation}
    S_{\mathrm{GB}}^{(5)}=\int\diff^{5}x\sqrt{-g}\left(R^{2}-4R^{\mu\nu}R_{\nu\mu}+R^{\mu\nu\rho\sigma}R_{\rho\sigma\mu\nu}\right).
\end{equation}
}
The corresponding integral in four dimensions has no bulk metric variation. In five dimensions, it enters the bulk field equations, and the requirement of a Chern--Simons formulation determines its coefficient relative to those of the other terms \cite{Zanelli2012}.

Chern and Simons introduced the differential forms that bear their names in the study of characteristic classes \cite{chern-simons-1974}. Locally, characteristic forms such as Pontryagin forms are exterior derivatives of Chern--Simons forms. Deser, Jackiw, and Templeton showed that appropriate Chern--Simons terms in three-dimensional electrodynamics and gravity give rise to massive spin-one and spin-two excitations \cite{deser1982topologically}. Witten later related Wilson-loop observables in three-dimensional Chern--Simons gauge theory to knot invariants \cite{witten1989quantum}.

Ach\'ucarro and Townsend formulated three-dimensional AdS supergravity as a Chern--Simons theory, and Witten developed the corresponding gauge formulation of three-dimensional Einstein gravity \cite{achucarro1986chern,witten19882}. Although the vacuum Einstein theory in three dimensions has no local propagating gravitons, Brown and Henneaux found a central extension of its AdS$_3$ asymptotic symmetry algebra \cite{BrownHenneaux1986}, and Ba\~nados, Teitelboim, and Zanelli (BTZ) constructed its black hole solution \cite{BTZ}. A separate development in three-dimensional first-order gravity showed that torsion can change black hole thermodynamics. In the Mielke--Baekler model, the entropy of a black hole with torsion differs from the usual Bekenstein--Hawking value and satisfies the first law \cite{BlagojevicCvetkovic2006}.

Chamseddine extended the gravitational Chern--Simons construction to five and higher odd dimensions \cite{chamseddine1989topological}. In the first-order formalism, the fundamental fields are the vielbein $E^A$ and the independent spin connection $\Omega^{AB}$. Both are one-forms, and their local Lorentz indices are raised and lowered with the flat metric $\eta=\mathrm{diag}(-,+,+,+,+)$. In five dimensions the two fields combine into a local $SO(4,2)$ gauge connection, and the Chern--Simons action fixes the relative coefficients of the cosmological, EH, and Gauss--Bonnet terms \cite{Zanelli2012}. At this tuning the torsionless AdS$_5$ vacuum is degenerate and the vielbein equation vanishes at linear order about it \cite{FanChenLu2016}. The theory also admits the dimensionally continued BTZ black hole \cite{Banados:1993ur}.

The independent connection allows the geometry to carry torsion as well as curvature. In Einstein--Cartan theory, the connection equation relates torsion algebraically to the spin density of matter \cite{HehlEtAl1976}. In five-dimensional Chern--Simons gravity, the connection equation also permits nonvanishing torsion in vacuum. Canfora, Giacomini, and Troncoso constructed exact black hole solutions with antisymmetric torsion on the horizon manifold \cite{Canfora:2007xs}. Subsequent work has examined holographic spin transport and the entropy of torsionful black holes in bosonic Lovelock--Chern--Simons gravity \cite{GallegosGursoy2020}. Axial torsion also contributes to the thermodynamic entropy of AdS$_5$ black holes coupled to $SU(2)$ solitons in Chern--Simons supergravity \cite{andrianopoli2026}.

Spherical reduction provides a two-dimensional description of the radial dynamics. The dilaton determines the radius of the symmetry spheres, and reducing the independent connection retains fields that carry information about five-dimensional torsion. Spherical reduction has been used to study scalar-field collapse in Einstein--Gauss--Bonnet gravity \cite{TavesEtAl2012}. Two-dimensional gravity with torsion has a precedent in the Katanaev--Volovich model, and its local relation to generalized dilaton gravity has been established \cite{KatanaevVolovich1986,KatanaevKummerLiebl1996}. The Jackiw--Teitelboim and Callan--Giddings--Harvey--Strominger models provide classic examples of tractable two-dimensional black hole dynamics \cite{JT1,JT2,CGHS}. The Polyakov--Liouville action accounts for the one-loop backreaction of two-dimensional conformal matter \cite{Polyakov}. The Russo--Susskind--Thorlacius and Bose--Parker--Peleg models use additional local terms to obtain exactly solvable semiclassical equations \cite{RST1,BPPcolaps}. Perturbative collapse and evaporation have also been studied in dimensionally reduced Einstein--Hilbert gravity \cite{DREH2} and in the torsionless reduction of five-dimensional Chern--Simons gravity \cite{DjordjevicRiemannianDR5DCS}.

The Page curve describes the expected rise and fall of the fine-grained radiation entropy during complete, unitary evaporation from a pure state \cite{Page_1993,Page_2013}. In models coupled to a bath, replica-wormhole saddles lead to the island prescription, in which a region of the gravitating geometry can contribute to the entropy of the collected radiation \cite{MaldecenaJT,penington2020replica}. Island calculations have reproduced the Page curve in Jackiw--Teitelboim gravity coupled to a bath and in asymptotically flat dilaton models, including the Russo--Susskind--Thorlacius, Bose--Parker--Peleg, and dimensionally reduced Einstein--Hilbert models \cite{AlmheiriEtAl2020PageCurve,RSTislands,BPPislands,DREH3}. A proposal for holographic entanglement entropy in AdS$_5$ with axial torsion identifies a torsion-dependent contribution to the spatial entanglement entropy of the boundary theory \cite{DjordjevicGocanin2026TorsionHEE}. A general island rule for gravity with independent nonvanishing torsion remains to be established. For the theory considered here, the open question is how the independent spin connection enters the replica saddle and the gravitational contribution to the generalized entropy.

In this work we reduce five-dimensional Chern–Simons gravity on the three-sphere, treating the vielbein and spin connection as independent fields. The resulting two-dimensional dilaton gravity theory retains fields inherited from the five-dimensional connection. In particular, axial torsion can survive on the symmetry spheres even when the two-dimensional contorsion vanishes. We classify the vacuum solutions admitting a Killing vector and recover the Riemannian branches as special cases \cite{DjordjevicRiemannianDR5DCS}. We then derive the null-shell junction conditions. In the BTZ collapse, an ordinary ingoing shell changes the mass parameter while preserving the squared axial torsion $\theta^2$. Allowing a $\delta'$ contribution in the stress tensor permits the infalling contorsion current to change $\theta^2$.

We next analyze the reduced matter-field equations sourced by the EMT and contorsion current, focusing on minimally coupled theories, where the contorsion current vanishes. The cases considered include scalar, spinor, electromagnetic, and ideal-fluid theories. In the sourced branch with nonzero axial torsion and vanishing contorsion current, the trace of the matter stress tensor diverges at a Killing horizon even when the two-dimensional metric extends smoothly across it. The BTZ example also shows that a single metric can admit different configurations of the additional gravitational fields, with distinct limits of the internal radius at the horizon. In addition, we obtain an expanding two-dimensional de Sitter solution sourced by a massive real scalar field, in which the internal three-sphere undergoes successive collapses.

Finally, we include Polyakov–Liouville backreaction from a conformal scalar in the Hartle–Hawking state. In the Riemannian sector studied in Ref.~\cite{DjordjevicRiemannianDR5DCS}, the Hartle–Hawking solution was obtained to first order in Planck’s constant and has a regular horizon at that order. Here, we solve the reduced semiclassical equations with nonvanishing torsion without expanding in Planck’s constant and obtain a black hole with two singular Killing horizons. For suitable parameters, the dilaton and $\theta^2$ can be matched continuously across both horizons, where the quantum stress still diverges.\par}

\subsection{Organization}

The paper proceeds as follows. In the following Sec.~\ref{Sec:5DCS} we briefly review five-dimensional Chern--Simons (5DCS) gravity in the first-order formalism and present the five-dimensional BTZ-type black hole with axial torsion. In Sec.~\ref{sec:dim_red_Full_5DCS} we perform the spherical reduction, identify the fields inherited from the independent spin connection, and obtain the action of the dimensionally reduced theory (DR5DCS). Section~\ref{Sec:Full_DR5DCS:gen_sym_vac} classifies the vacuum solutions admitting a Killing vector. We identify the branch containing the reduced BTZ black hole and examine the degeneracy of the second branch. In Sec.~\ref{Sec:Full_5DCS:class_collapse} we derive the junction conditions for ordinary null shells and for shells with a $\delta'$ contribution to the stress tensor. We then apply both sets of conditions to BTZ collapse and determine the corresponding changes in the mass and axial torsion.

Section~\ref{Sec:Full_DR5DCS_Gen_sol_non_vanish_mat} examines the general symmetric solutions in the presence of matter. We classify them according to the components of the contorsion current and present the four types of solutions with nonvanishing axial torsion and zero contorsion current. We use the BTZ background to compare the behavior of the additional fields and their limits on both sides of the horizon. In Sec.~\ref{Sec:Full_DR5DCS:adding_matter} we apply the source constraints to real scalar fields, spinor fields, pure electrodynamics, scalar electrodynamics, and ideal fluids. In Sec.~\ref{Sec:Q_CORRS} we include Polyakov--Liouville backreaction and construct the semiclassical eternal black hole in the Hartle--Hawking state. We examine the causal structure in the non-extremal and extremal cases and determine when the dilaton and $\theta^2$ can be matched across the two singular horizons of the non-extremal solution. Finally, Sec.~IX presents our conclusions and discusses directions for future work.

The paper is supplemented by seven appendices. The first App.~\ref{App:Spinor} reviews the conventions for Riemann--Cartan geometry and spinor fields, and App.~\ref{App:Sim_ansatz} introduces the Killing-symmetric ansatz and the coordinates used in the main text. Appendix~\ref{App:PL} presents the Polyakov--Liouville stress tensor and its dependence on the quantum state. In App.~\ref{App:EoM} we derive the reduced field equations and specialize them to the symmetric ansatz. Appendix~\ref{App:solutions} gives the derivation and classification of the general symmetric solutions summarized in Sec.~\ref{Sec:Full_DR5DCS_Gen_sol_non_vanish_mat} of the main text. Appendix~\ref{App:Dodatak_VI} extends the BTZ background analysis of Sec.~\ref{Sec:BTZ_background} to Anti de Sitter, de Sitter, Minkowski, and Schwarzschild metrics, including the matching across the Schwarzschild horizon. The final App.~\ref{App:For_Sec_VIII} derives the parameter bounds for each patch of the semiclassical solution and examines how the possible matchings across both horizons further restrict those bounds. It supplements the semiclassical Sec.~\ref{Sec:Q_CORRS}.

\section{Five-dimensional Chern-Simons theory of gravity}\label{Sec:5DCS}

Let us first introduce the five-dimensional theory of Chern-Simons gravity, following the introduction in \cite{Zbire_5DCS}. As a first step, we introduce the $SO(4,2)$ gauge connection:
\begin{equation}
    \mathcal{A}=\frac{1}{2}\Omega^{AB}J_{AB}+\frac{1}{l}E^{A}P_A, 
\end{equation}
where $J_{AB}$ and $P_A$ are generators of the $\mathfrak{so}(4,2)$ Lie algebra, satisfying:
\begin{equation}
    \begin{aligned}
        &[J_{AB},J_{CD}]=\eta_{AD}J_{BC}+\eta_{BC}J_{AD}-(C\leftrightarrow D), \\
        &[J_{AB},P_C]=\eta_{BC}P_A-\eta_{AC}P_B, \\
        &[P_A,P_B]=J_{AB}.
    \end{aligned}
\end{equation}
The parameter $l$ denotes the AdS radius. The field strength is $\mathcal F=\mathrm d\mathcal A+\mathcal A\wedge\mathcal A$. Using this gauge connection, we can then build the Chern–Simons Lagrangian, which in five dimensions takes the form:
\begin{equation}
    \begin{aligned}
        S_{\textrm{CS}}^{(5)}=-\frac{ik}{3} \int \mathrm{Tr}\Big( \mathcal{F}\wedge \mathcal{F}\wedge &\mathcal{A}-\frac{1}{2}\mathcal{F}\wedge \mathcal{A}\wedge \mathcal{A}\wedge \mathcal{A}\\
        &\hspace{-0.6cm}+\frac{1}{10}\mathcal{A}\wedge \mathcal{A}\wedge \mathcal{A}\wedge \mathcal{A}\wedge \mathcal{A}\Big),
   \end{aligned}
\end{equation}
where the trace is taken in the four-component spinor representation with $\mathrm{Tr}_{\mathrm{sym}}(J_{AB}J_{CD}P_E)=\frac{i}{2}\varepsilon_{ABCDE}$ and $\varepsilon_{01234}=+1$. After evaluating this trace, the resulting action can be written, up to a boundary term, in the following form:

\begin{equation}
    \begin{aligned}
        S_{\textrm{CS}}^{(5)}=\frac{k}{8}\int\varepsilon_{ABCDE}&\Big(\frac{1}{l}\mathcal{R}^{AB}\wedge \mathcal{R}^{CD}\wedge E^{E}\\
        &\hspace{-1cm}+\frac{2}{3l^{3}}\mathcal{R}^{AB}\wedge E^{C}\wedge E^{D}\wedge E^{E}\\
        &\hspace{-1cm}+\frac{1}{5l^{5}}E^{A}\wedge E^{B}\wedge E^{C}\wedge E^{D}\wedge E^{E}\Big).\label{CSaction}
    \end{aligned}
\end{equation}
By varying the action (\ref{CSaction}) independently with respect to $E^A$ and $\Omega^{AB}$, we arrive at the following set of equations of motion:
\begin{align}
    &\varepsilon_{ABCDE}\left(l^{2}\mathcal{R}^{AB}+E^A\wedge E^B \right)\left(l^{2}\mathcal{R}^{CD} +E^C \wedge E^D  \right)=0,\nonumber\\
    &\varepsilon_{ABCDE}\mathcal{T}^A\left( l^{2}\mathcal{R}^{BC}+E^B\wedge  E^C\right)=0, \label{5Dequations}
\end{align}
These equations do not require the torsion $\mathcal{T}^A=\mathrm{d} E^A+\Omega^A_{\;\;B}\wedge E^B$ to vanish. On the other hand, the connection equation is automatically satisfied when the torsion is set to zero. Consequently, it is consistent to focus on the torsionless sector of the theory. This is the most common approach in studies of this class of Lovelock gravity, where Riemannian geometry is assumed from the outset. 

The equations of motion in five-dimensional CS gravity differ drastically from those of general relativity, although a few parallels remain. To begin with, AdS$_5$ spacetime obeys $\mathcal{R}^{AB}=-\frac{1}{l^2}E^A\wedge E^B$ (with vanishing torsion) and thus is a solution of Eqs.~\eqref{5Dequations}. Note that both equations in \eqref{5Dequations} vanish at linear order for perturbations about AdS$_5$. In addition, the torsionless sector of CS gravity does not admit the Schwarzschild--Tangherlini solution. A notable feature of 5D CS gravity, however, is that it allows the dimensionally continued BTZ black hole \cite{BTZ,Banados:1993ur}, described by the following metric 
\begin{equation}\label{5D_BTZ}
    \mathrm{d} s^2=-\left(\frac{r^2}{l^2}-\mu \right)\mathrm{d} t^2+\frac{\mathrm{d} r^2}{\frac{r^2}{l^2}-\mu }+r^2\mathrm{d} \Omega_3^2,
\end{equation}
where $\mathrm{d} \Omega^2_3$ denotes the metric on the 3-sphere. It is straightforward to see that the choice $\mu=-1$ yields the AdS$_5$ metric. The field Eqs.~(\ref{5Dequations}) admit solutions not only with spherical symmetry, but also with more general geometries in which $\mathrm{d} \Omega^2_3$ is replaced by an arbitrary $\mathrm{d} \Sigma_3^{2}$, where $\Sigma_3$ is any fixed manifold describing the horizon geometry \cite{Canfora:2007xs}. A notable characteristic of this BH solution is that it allows for nontrivial axial torsion. Adopting conventions where the indices $\{ i,j,k \}\in \{2,3,4  \}$ label directions along $\Sigma_3$, the nonvanishing torsion components are given by:
\begin{equation}\label{torsija-bh}
    \mathcal{T}^i=-\frac{\delta}{r}\varepsilon^{ijk}E^j\wedge E^k,
\end{equation}
with $\delta$ an arbitrary constant, while all remaining torsion components vanish.

\section{Dimensional reduction}\label{sec:dim_red_Full_5DCS}

In this section we preform the dimensional reduction of the five-dimensional Chern-Simons action to two-dimensional dilaton gravity theory by using the spherically symmetric ansatz and integrating out the angles of the 3-sphere. It is important to, once again, emphasize that torsion is an integral part of 5DCS theory. For this particular reason, we now perform dimensional reduction, which encompasses not only Riemannian geometry but Riemann-Cartan geometry as well. In addition, we note that we can generalize the standard dimensional reduction over $\mathbb{S}^3$ such that the internal manifold has torsion, but still possesses the rotational symmetry of a sphere.  This can be motivated by looking at the black hole solution \eqref{5D_BTZ} and torsion \eqref{torsija-bh}, as constant $\delta$ in that case is precisely the additional component of the $S^3$ spin-connection, responsible for modifying the affine structure of the internal space in the dimensional reduction. In the following, we introduce a dilaton-like field $\theta$, modeling the effects of this torsion component. 

The first step in this procedure is to find ansatz for the spin-connection and the vielbein which exhibits a spherical symmetry of a 3-sphere. We decompose indices as $(A)=(a,i)$, where lower Latin indices from the beginning of the alphabet indicate two-dimensional Lorentz indices, while indices $i,j,k\dots\in \{2,3,4 \}$. The five-dimensional vielbein is given by:
\begin{equation}
    E^a=e^a_0\mathrm{d} t+e^a_1\mathrm{d} r\equiv e^a,\hspace{5mm}E^i=\frac{e^{-\phi}}{\lambda}e^i,\label{ansatz_veilbien}
\end{equation}
where $e^2=\mathrm{d} \psi$, $e^3=\sin\psi\, \mathrm{d} \vartheta$, and $e^4=\sin\psi\,\sin\vartheta\,\mathrm{d} \varphi$; while $\phi=\phi(x^{0},x^{1})$ is the dilaton field. We use the spherically symmetric spin-connection ansatz of \cite{Cvetkovic:2017nkg,Cvetkovic:2026uzi}, allowing its coefficients to depend on both $x^0$ and $x^1$:
\begin{equation}
    \begin{aligned}
        &\Omega^{01}=A(x^{0},x^{1})\mathrm{d}x^{1}+ B(x^{0},x^{1})\mathrm{d}x^{0}\equiv \omega^{01}, \hspace{2mm} \Omega^{0i}= \phi^0 e^i,\\
        &\Omega^{1i}=\phi^{1}(x^{0},x^{1})e^i,\hspace{2mm}\Omega^{23}=-\cos \psi \mathrm{d} \vartheta+\theta(x^{0},x^{1}) e^4, \\
        &\Omega^{24}=-\cos\psi\sin\vartheta\mathrm{d} \varphi-\theta(x^{0},x^{1}) e^3,\\
        &\Omega^{34}=-\cos\vartheta\mathrm{d} \varphi+\theta(x^{0},x^{1}) e^2,
    \end{aligned}\label{scs3}
\end{equation}
where $A$, $B$, $\phi^{0}$, $\phi^{1}$ and $\theta$ are arbitrary functions defined on the final manifold. Then the components of Riemann-Cartan curvature tensor $\mathcal{R}^{AB}=\mathrm{d}\Omega^{AB}+\Omega^{A}_{\;\;C}\wedge\Omega^{CB}$ can be directly computed. To illustrate how one computes components of the form $\mathcal{R}^{ai}$, we evaluate component $\mathcal{R}^{02}$:
\begin{equation*}
    \begin{aligned}
        \mathcal{R}^{02}&=\mathrm{d} \Omega^{02}+\Omega^{0}_{\;\;1}\wedge\Omega^{12}+\Omega^0_{\;\;3}\wedge\Omega^{32}+\Omega^0_{\;\;4}\wedge\Omega^{42}\\
        &=\mathrm{d} \phi^0 \wedge\mathrm{d} \psi +\omega^0_{\;\;1}\phi^1\wedge\mathrm{d} \psi-\phi^0\theta\left(e^3\wedge e^4-e^4\wedge e^3  \right).
    \end{aligned}
\end{equation*}
Furthermore, we demonstrate the procedure for calculating the components $\mathcal R^{ij}$ by explicitly working out $\mathcal{R}^{23}$:
\begin{equation*}
    \begin{aligned}
        \mathcal{R}^{23}&=\mathrm{d} \Omega^{23}+\Omega^2_{\;\;4}\Omega^{43}+\Omega^2_{\;\;0}\Omega^{03}+\Omega^2_{\;\;1}\Omega^{13}\\&=\sin\psi\,\mathrm{d} \psi\wedge\mathrm{d} \vartheta+ \mathrm{d} \theta\wedge e^4-\theta^2\sin\psi \,\mathrm{d}\psi\wedge\mathrm{d}\vartheta\\
        &\hspace{15mm}-(\phi_0\phi^0+\phi_1\phi^1)\sin\psi\,\mathrm{d}\psi\wedge\mathrm{d}\vartheta.
    \end{aligned}
\end{equation*}
Generalizing this procedure to other components of the Riemann--Cartan curvature tensor, we conclude that: 
\begin{align}
      \mathcal{R}^{ai}&=(\Diff \phi^a)e^i-\theta \phi^a \varepsilon^{ijk}e^je^k,\\
      \mathcal{R}^{ij}&=(1-\phi^a\phi_a-\theta^2)e^ie^j+\mathrm{d}\theta\, \varepsilon^{ijk}e^k.
\end{align}

One must show that $\phi^a$ indeed forms a two-dimensional Lorentz vector multiplet. Under infinitesimal $SO(4,2)$ gauge transformations, $\mathcal{A}$ transforms according to $\mathcal{A}\mapsto\mathcal{A}_{\epsilon}=\mathcal{A}-\mathrm{d}\epsilon-[\mathcal{A},\epsilon]$, with $\epsilon=\frac{1}{2}\epsilon^{AB}J_{AB}+\epsilon^A P_A$. Two-dimensional Lorentz transformations are produced by choosing $\epsilon=\varepsilon J_{01}$. A straightforward calculation yields: 
\begin{equation}
    \begin{aligned}
        \delta \mathcal{A}=&-\mathrm{d} \varepsilon J_{01}\\
        &-\varepsilon\left( \Omega^{0i}J_{i1}+\Omega^{1i}J_{i0}-\frac{1}{l}E^0P_1-\frac{1}{l}E^1P_0 \right),
    \end{aligned}
\end{equation}
from which we conclude:
\begin{equation}
    \begin{aligned}
        \mathcal{A}_\varepsilon =& \left( \omega^{01} -\mathrm{d} \varepsilon\right)J_{01}+\frac{1}{2}\Omega^{ij}J_{ij}\\
        &+\left( \Omega^{0i}+\varepsilon{\Omega^{1i}} \right)J_{0i}+\left( \Omega^{1i}+\varepsilon \Omega^{0i} \right)J_{1i}\\
        &+\frac{1}{l}\left( e^0+\varepsilon e^1 \right)P_0+\frac{1}{l}\left(  e^1+\varepsilon e^0\right)P_1
        \textcolor{black}{+\frac{1}{l}E^iP_i}.
\end{aligned}\label{transformacija}
\end{equation}
Substituting Eq.~(\ref{scs3}), we obtain the following transformation law for $\phi^{a}$:
\begin{equation}
    \phi^a\mapsto \phi^a+\varepsilon \varepsilon^a_{\;\;b}\phi^b.\label{trans_polja_phi_a}
\end{equation} 
\noindent Since this quantity indeed transforms as Lorentz vector, we can utilize a vielbein $e^{\hspace{1.5mm}\mu}_{a}$ to define a two-dimensional vector $\phi^\mu$ as $\phi^\mu=e^{\hspace{1.5mm}\mu}_a\phi^a$. Additionally, Eq.~(\ref{transformacija}) shows that $\phi$ is a scalar field, since $E^i$ is invariant under the two-dimensional Lorentz transformation. 

Substituting the spin-connection ansatz (\ref{scs3}) and the vielbein ansatz (\ref{ansatz_veilbien}) into the full action (\ref{CSaction}) yields:
\begin{widetext}
    \begin{align}
            S_{red}&=-\frac{k\pi^2}{(\lambda l)^{3}}\int_{\mathcal{N}} \varepsilon_{ab}\;{\Bigg\{}e^{-3\phi}\Big[\big(1+3(\lambda l)^{2} e^{2\phi}(1-\phi_c\phi^c)\big)\tilde{R}^{ab}+\frac{3}{l^{2}}\big(1+(\lambda l)^{2}e^{2\phi}(1-\phi_c\phi^c)\big)e^a\wedge e^b\label{action_torsion}\\
            &+6\lambda e^{\phi}\big(1+(\lambda l)^{2}e^{2\phi}(1-\phi_c\phi^c)\big)e^a\wedge{\Diff}\phi^b+6(\lambda l)^{2}e^{2\phi}{\Diff}\phi^a\wedge{\Diff}\phi^b\Big]-3(\lambda l)^{2}\theta^{2}e^{-\phi}\left[\tilde{R}^{ab}+\frac{e^{a}\wedge e^{b}}{l^{2}}-2\lambda e^{\phi}\phi^{a}T^{b}\right]{\Bigg\}}.\nonumber
    \end{align}
\end{widetext}
Note that after performing integration by parts in the last term, it becomes clear that $\theta^2$ plays the role of a Lagrange multiplier on the $\theta\neq0$ branch: varying the fundamental field $\theta$ gives $\theta$ times the constraint, which is therefore not imposed by this variation at $\theta=0$. When the two-dimensional torsion vanishes, the precise structure of the term containing $\theta^2$ coincides with that of JT gravity \cite{Jackiw, Teitelboim}. Consequently, assigning a non-zero value to this field greatly simplifies the resulting equations. The action \eqref{action_torsion} reduces to the Riemannian sector \cite{DjordjevicRiemannianDR5DCS} upon setting $\theta=0$ and imposing $\phi_\mu=\frac{e^{-\phi}}{\lambda}\nabla_\mu\phi$, with $\phi_\mu=e_\mu^{\hspace{1.5mm}a} \phi_a$. These relations, together with $\mathrm{K}_{\mu}=0$, are implied by the five-dimensional torsion-free condition $\mathcal{T}^A=0$.

Next, we rewrite the Riemann-Cartan action \eqref{action_torsion} into a more suitable second-order-formalism form. Using the notation defined in App.~\ref{App:Spinor}, different terms appearing in Eq.~\eqref{action_torsion} can be expressed in terms of the metric $g_{\mu\nu}$ and the contorsion 1-form $\mathrm{K}_{\mu}$ as follows
\begin{align}
    \varepsilon_{ab}\tilde{R}^{ab}&=-\tilde{R}=-\left(\mathrm{R}+2\varepsilon^{\alpha\beta}\partial_{\alpha}\mathrm{K}_{\beta}\right),\label{reduced_curvature_identity}\\
    \varepsilon_{ab}e^{a}\wedge e^{b}&=-2,\label{t1}
\end{align}
together with
\begin{align}
    \varepsilon_{ab}\phi^{a}T^{b}&=-\phi^{\mu}T^{\nu}_{\hspace{1.5mm}\mu\nu}=-\varepsilon^{\mu\nu}\phi_{\mu}\mathrm{K}_{\nu},\\
    \varepsilon_{ab}e^{a}\wedge{\Diff}\phi^{b}&=-\tilde{\nabla}_{\mu}\phi^{\mu}=-\left(\nabla_{\mu}\phi^{\mu}-\varepsilon^{\mu\nu}\phi_{\mu}\mathrm{K}_{\nu}\right),\\
    \varepsilon_{ab}{\Diff}\phi^{a}\wedge{\Diff}\phi^{b}&=-\left(\tilde{\nabla}_{\mu}\phi^{\mu}\tilde{\nabla}_{\nu}\phi^{\nu}-\tilde{\nabla}_{\mu}\phi^{\nu}\tilde{\nabla}_{\nu}\phi^{\mu}\right),\label{t5}
\end{align}
where $\mathrm{R}$ and $\tilde{R}$ are the Riemannian and Riemann-Cartan scalar curvatures, respectively. In addition, Eqs.~(\ref{reduced_curvature_identity}--\ref{t5}) should be multiplied by $\mathrm{d}^{2}x\sqrt{-g}$. To further simplify equations, we define a reduced dilaton filed $\mathrm{x}$ by:
\begin{equation}
    \mathrm{x}=\frac{1}{\lambda l}e^{-\phi}.\label{x_deff}
\end{equation}
Substituting all terms (\ref{reduced_curvature_identity}--\ref{t5}) into action \eqref{action_torsion} and using the reduced field (\ref{x_deff}), the action takes the following explicit form:
\begin{widetext}
    \begin{align}
        S_{\mathrm{DRCS_{5}}}&=\frac{k\pi^{2}}{(\lambda l)^{3}}\int\mathrm{d}^{2}x\sqrt{-g}e^{-3\phi}\bigg{\{}\left(1+\frac{3}{\mathrm{x}^{2}}\left(1-\Phi^{2}-\theta^{2}\right)\right)\left[\mathrm{R}+2\varepsilon^{\alpha\beta}\partial_{\alpha}\mathrm{K}_{\beta}+\frac{2}{l^{2}}\right]+\frac{4}{l^{2}}+\frac{6}{l\mathrm{x}^{3}}\theta^{2}\nabla_{\alpha}\phi^{\alpha}\label{dim_red:DRCS_5}\\
        &\hspace{-1mm}+\frac{6}{l\mathrm{x}}\left(1+\frac{1}{\mathrm{x}^{2}}\left(1-\Phi^{2}-\theta^{2}\right)\right)\bigg{[}\nabla_{\alpha}\phi^{\alpha}-\varepsilon^{\alpha\beta}\phi_{\alpha}\mathrm{K}_{\beta}\bigg{]}-\frac{6}{\mathrm{x}^{2}}\bigg{[}\nabla_{\alpha}\phi^{\beta}\nabla_{\beta}\phi^{\alpha}-\nabla_{\alpha}\phi^{\alpha}\nabla_{\beta}\phi^{\beta}-\varepsilon^{\alpha\beta}\mathrm{K}_{\alpha}\nabla_{\beta}\Phi^{2}\bigg{]}\bigg{\}}+S_{\mathrm{mat}},\nonumber
    \end{align}
\end{widetext}
where $\Phi^{2}\equiv\phi^{\alpha}\phi_{\alpha}$ and $S_{\mathrm{mat}}$ denote the action of the matter fields. The remaining part of the action is attributed to gravity. This action is a functional of the metric $g_{\mu\nu}$, the contorsion $\mathrm{K}_{\mu}$, the vector field $\phi_{\mu}$ arising from the five-dimensional spin connection, the scalar field $\theta$ linked to the five-dimensional torsion, and the dilaton field $\phi$, which plays the role of the radial coordinate in five dimensions.

In what follows we study various solutions of the theory specified by the action \eqref{dim_red:DRCS_5}. Varying this action with respect to the fields $g_{\mu\nu}$, $\mathrm{K}_{\mu}$, $\phi_{\mu}$, $\theta$, and $\phi$ yields a system of differential equations sourced by $T_{\mu\nu}$, $T^{\mu}_{\mathrm{K}}$, $T^{\mu}_{(\phi)}$, $T^{(\theta)}$, and $T^{(\phi)}$, respectively. As these EoMs are very complicated to analyze in general, we immediately apply the symmetric ansatz introduced in App.~\ref{App:Sim_ansatz}. We further restrict to theories containing strictly two-dimensional matter, whose action is independent of $\phi$, $\phi_\mu$, and $\theta$. This entails
\begin{equation}
    T^{(\phi)}=T_{\mu}^{(\phi)}=T^{(\theta)}=0.
\end{equation}
For a detailed derivation of the equations of motion (EoM), see App.~\ref{App:EoM}.

\section{General symmetric vacuum solutions}\label{Sec:Full_DR5DCS:gen_sym_vac}

In this section we derive the most general local solution to the vacuum equations of motion (\ref{pmpm_j_na_torsion}--\ref{phi_j_na_torsion}) on patches where the Killing vector is non-null and the fields inherit its symmetry. In the vacuum case, all source terms vanish, i.e. $T_{\mu\nu}=T^{\mu}_{\mathrm{K}}=T^{\mu}_{(\phi)}=T^{(\theta)}=T^{(\phi)}=0$. From this point onward, the theory splits into two distinct branches of solutions. We first analyze the branch characterized by $\mathcal{Z}\equiv\mathrm{x}^{2}+1-\theta^{2}-\Phi^{2}\neq0$. 

From Eq.~(\ref{K_paralel_j_na_torsion}), we infer $\phi^{\paral}=0$. Then, using Eq.~(\ref{phi_normal_j_na_torsion}) we obtain $\mathrm{K}^{\perp}=0$. Next, combining Eq.~(\ref{pmpm_j_na_torsion}) with Eq.~(\ref{trag_j_na_torsion}) and inserting the resulting expression into Eq.~(\ref{phi_paralel_j_na_torsion}) leads to $\mathrm{K}^{\paral}=0$. Thus, the remaining nontrivial equations reduce to
\begin{align}
    \mathcal{D}\frac{\diff\phi^{\perp}}{\mathrm{dx}}&=\frac{1}{\mathrm{x}}\phi^{\perp}\left(\phi^{\perp}+\mathcal{D}\right),\label{ww1}\\
    \mathcal{D}\phi^{\perp}\frac{\diff\Lambda}{\mathrm{dx}}&=2\mathrm{x},\label{ww2}\\
    \mathrm{x}\mathcal{D}\frac{\diff\theta^{2}}{\mathrm{dx}}&=\bigg{(}\mathrm{x}^{2}+1-\theta^{2}+\Lambda\phi^{\perp2}\bigg{)}\left(\phi^{\perp}+\mathcal{D}\right),\label{ww3}\\
    &\hspace{-1cm}\theta\left[\mathcal{D}\frac{\diff}{\mathrm{dx}}\left(\mathcal{D}\frac{\diff\Lambda}{\mathrm{dx}}\right)+2\right]=0.\label{ww4}
\end{align}
We now change to the coordinate $\bar{\mathrm{x}}$ as introduced in Eq.~(\ref{metrika_standard}). Eq.~(\ref{ww1}) can be integrated directly, yielding $\bar{\mathrm{x}}=-\frac{\mathrm{x}}{\phi^{\perp}}$. Substituting this relation into Eq.~(\ref{ww2}) and integrating gives the metric function $\Lambda=-(\bar{\mathrm{x}}^{2}-\mu)$, where $\mu$ is an integration constant. With this form of $\Lambda$, Eq.~(\ref{ww4}) is automatically fulfilled. The remaining Eq.~(\ref{ww3}) can then be integrated to obtain the $\theta$ field:
\begin{equation}
    \theta^{2}=1+\frac{1}{3}\mu\phi^{\perp2}+\frac{\eta}{\phi^{\perp}},
\end{equation}
where $\eta$ is another integration constant. A straightforward check confirms that Eq.~(\ref{EoM_phi_mi}) is satisfied as well. 

Hence, the solution is specified by two arbitrary coordinate transformations $\mathrm{F}^{\pm}$, an arbitrary function $\phi^{\perp}(\bar{\mathrm{x}})$, and the constants $\mu$ and $\eta$, which we collectively denote by $\mathrm{RCI}(\mathrm{F}^{+},\mathrm{F}^{-},\phi^{\perp}(\bar{\mathrm{x}}),\mu,\eta)$:
\begin{equation}
    \begin{aligned}
        \diff s^{2}&=-(\mathrm{\bar{x}}^{2}-\mu)\diff t^{2}+\frac{l^{2}\mathrm{d\bar{x}}^{2}}{\bar{\mathrm{x}}^{2}-\mu},\\
        \frac{\bar{\mathrm{x}}}{\sqrt{\mu}}&=\begin{dcases}\tanh{\left[\frac{\sqrt{\mu}}{2l}\left(\int\frac{\diff x^{+}}{\mathrm{F}^{+}}+\int\frac{\diff x^{-}}{\mathrm{F}^{-}}\right)\right]},&\lvert\bar{\mathrm{x}}\rvert<\sqrt{\mu},\\
        \coth{\left[\frac{\sqrt{\mu}}{2l}\left(\int\frac{\diff x^{+}}{\mathrm{F}^{+}}+\int\frac{\diff x^{-}}{\mathrm{F}^{-}}\right)\right]},&\lvert\bar{\mathrm{x}}\rvert>\sqrt{\mu},
        \end{dcases}\\
        \phi^{\paral}&=0,\;\mathrm{K}^{\paral}=0,\;\mathrm{K}^{\perp}=0,\;\mathrm{x=-\bar{\mathrm{x}}}\phi^{\perp}(\bar{\mathrm{x}}),\\
        \theta^{2}&=1+\frac{1}{3}\mu\phi^{\perp2}(\bar{\mathrm{x}})+\frac{\eta}{\phi^{\perp}(\bar{\mathrm{x}})}.
    \end{aligned}\label{RCI}
\end{equation}
The hyperbolic transformations above apply for $\mu>0$. For $\mu\leq0$, the coordinate transformations are instead
\begin{equation*}
    \begin{aligned}
        \bar{\mathrm{x}}&=\frac{2l}{\displaystyle\int\frac{\diff x^{+}}{\mathrm{F}^{+}}+\int\frac{\diff x^{-}}{\mathrm{F}^{-}}},\qquad \mu=0,\\
        \frac{\bar{\mathrm{x}}}{\sqrt{-\mu}}&=-\tan\!\left[\frac{\sqrt{-\mu}}{2l}\left(\int\frac{\diff x^{+}}{\mathrm{F}^{+}}+\int\frac{\diff x^{-}}{\mathrm{F}^{-}}\right)\right],\quad \mu<0.
    \end{aligned}
\end{equation*}
The fields must be real, and this branch requires $\phi^{\perp}\neq0$ and $\mathcal{Z}=\frac{2\mu}{3}\phi^{\perp2}-\frac{\eta}{\phi^{\perp}}\neq0$. Choosing $\phi^{\perp}=-1$ and $\theta=0$, which corresponds to fixing $\eta=1+\mu/3$, brings this solution back to the generic branch-one solution in the Riemannian sector of the theory \cite{DjordjevicRiemannianDR5DCS} for $\mu\neq-1$.

The other branch is defined by $\mathrm{x}^{2}+1-\theta^{2}-\Phi^{2}=0$. Consequently, Eqs.~(\ref{pmpm_j_na_torsion}-\ref{K_paralel_j_na_torsion}) are satisfied identically. From Eq.~(\ref{K_normal_j_na_torsion}) it follows that $\theta^{2}=\theta_{0}^{2}=\text{const}$. After some straightforward algebra, one finds that Eqs.~(\ref{phi_normal_j_na_torsion}-\ref{phi_paralel_j_na_torsion}) reduce to the dilaton Eq.~(\ref{phi_j_na_torsion}). Therefore, the system effectively boils down to the following two equations:
\begin{align}
    &\theta_{0}\bigg[\mathcal{D}\frac{\diff}{\mathrm{dx}}\left(\mathcal{D}\frac{\diff\Lambda}{\mathrm{dx}}-2l\Lambda\mathrm{K}^{\paral}\right)+2\nonumber\\
    &\hspace{2cm}+\frac{2}{\mathrm{x}}l\Lambda\left(\phi^{\perp}\mathrm{K}^{\paral}-\phi^{\paral}\mathrm{K}^{\perp}\right)\bigg]=0,\label{s1}\\
    &\mathcal{D}\left[2\Lambda\frac{\diff\phi^{\perp}}{\mathrm{dx}}+\left(2\phi^{\perp}+\mathcal{D}\right)\frac{\diff\Lambda}{\mathrm{dx}}\right]-2\mathrm{x}\nonumber\\
    &\hspace{2cm}+2l\Lambda\left(\phi^{\paral}\mathrm{K}^{\perp}-\left(\phi^{\perp}+\mathcal{D}\right)\mathrm{K}^{\paral}\right)=0.\label{s2}
\end{align}
Inspection of Eqs.~(\ref{s1}-\ref{s2}) shows that the case $\theta_{0}=0$ is somewhat special, because only a single differential equation, namely Eq.~(\ref{s2}), remains. For $\phi^{\paral}\neq0$, the solution is specified by two coordinate transformations $\mathrm{F}^{\pm}$ and four arbitrary functions of the coordinate $\bar{\mathrm{x}}$. The field $\mathrm{K}^{\perp}$ is then determined from Eq.~(\ref{s2}), whereas $\phi^{\paral}$ is obtained from the constraint $\mathrm{x}^{2}+1=\Lambda\left(\phi^{\paral2}-\phi^{\perp2}\right)$, with real fields required. The coordinate $\bar{\mathrm{x}}$ is fixed by evaluating the integral (\ref{tortuozna_koord}). We denote this family of solutions by $\mathrm{RCIIB}(\mathrm{F}^{+},\mathrm{F}^{-},\Lambda(\bar{\mathrm{x}}),\phi^{\perp}(\bar{\mathrm{x}}),\mathrm{K}^{\paral}(\bar{\mathrm{x}}),\mathrm{x}(\bar{\mathrm{x}}))$.

By imposing $\phi^{\parallel}=\mathrm{K}^{\perp}=\mathrm{K}^{\parallel}=0$ and $\phi^{\perp}=-\mathcal{D}$, the single Eq.~(\ref{s2}) is automatically fulfilled, provided that the condition $\mathrm{x}^{2}+1+\Lambda\mathcal{D}^{2}=0$ holds. Consequently, only one arbitrary function, $\Lambda(\mathrm{x})$, remains undetermined. Hence, this solution effectively coincides with the general branch-two solution of the Riemannian sector equations of motion \cite{DjordjevicRiemannianDR5DCS}.

The case with $\theta_{0}\neq0$ has nonzero five-dimensional torsion, although the two-dimensional contorsion may vanish. Both differential equations are still present, so for $\phi^{\paral}\neq0$ the solution now depends on one fewer arbitrary function and on two additional constants, $\theta_{0}$ and $C$. We denote this solution by $\mathrm{RCIIA}(\mathrm{F}^{+},\mathrm{F}^{-},\Lambda(\bar{\mathrm{x}}),\phi^{\perp}(\bar{\mathrm{x}}),\mathrm{x}(\bar{\mathrm{x}}),\theta_{0},C)$. It is explicitly given by
\begin{equation}
    \begin{aligned}
        \mathrm{x}^{2}+1-\theta_{0}^{2}&=\Lambda\left(\phi^{\paral2}-\phi^{\perp2}\right),\;\theta=\theta_{0},\\
        l\Lambda\mathrm{K}^{\paral}&=\frac{1}{2}\frac{\diff\Lambda}{\mathrm{d\bar{x}}}-\frac{C-\Lambda\phi^{\perp}}{\mathrm{x}},\\
        l\Lambda\phi^{\paral}\mathrm{K}^{\perp}&=\mathrm{x}+\phi^{\perp}\left[\frac{1}{2}\frac{\diff\Lambda}{\mathrm{d\bar{x}}}-\frac{C-\Lambda\phi^{\perp}}{\mathrm{x}}\right]\\
        &\hspace{2cm}+\mathrm{x}\frac{\diff}{\mathrm{d\bar{x}}}\left(\frac{C-\Lambda\phi^{\perp}}{\mathrm{x}}\right).
    \end{aligned}\label{RCIIA}
\end{equation}
In this regime, the contorsion is completely determined by the metric, the dilaton field, and the vector field $\phi^{\mu}$. These fields themselves, however, remain arbitrary, subject only to the branch condition and reality of the fields.

For $\phi^{\paral}=0$ in either $\mathcal{Z}=0$ family, $\mathrm{K}^{\perp}$ remains arbitrary, and Eq.~(\ref{s2}) requires
\begin{equation}
        (\phi^{\perp}+\mathcal{D})(\phi^{\perp}\mathcal{S}-2\mathrm{x})=0,\hspace{2mm}
        \Lambda\phi^{\perp2}=\theta_{0}^{2}-1-\mathrm{x}^{2},
\end{equation}
where $\mathcal{S}$ is defined in Eq.~(\ref{S_deff}). At a zero of $\phi^\perp$, one must use Eq.~\eqref{s2} directly. For $\theta_{0}\neq0$, Eq.~(\ref{s1}), equivalently the undivided relations \eqref{RCIIA}, must also hold; the right-hand side of the last relation in \eqref{RCIIA} must then vanish.

A straightforward substitution confirms that all three solution families, $\mathrm{RCI}$ (\ref{RCI}), $\mathrm{RCIIA}$ \eqref{RCIIA}, and $\mathrm{RCIIB}$, also satisfy the five-dimensional equations of motion (\ref{5Dequations}). In addition, the five-dimensional BTZ black hole with torsion (\ref{5D_BTZ}--\ref{torsija-bh}) remains a valid solution of this dimensionally-reduced 5DCS theory. For BTZ, $\mathcal Z=\mu+1-\theta^2$, so the solution belongs to the first branch for $\theta^2\neq\mu+1$ and to the degenerate branch for $\theta^2=\mu+1$. Some arbitrary functions in the branch-two solutions may reflect unfixed five-dimensional gauge symmetries; identifying them requires the corresponding gauge transformations and boundary conditions. We do not check this explicitly here. To verify if these solutions are stable, one should observe how they change when small perturbations of the sources are introduced, with the perturbations and boundary conditions specified. A further comment on this issue is given in Sec.~\ref{Sec:Full_5DCS:Z=0_sol}.

\section{Classical gravitational collapse}\label{Sec:Full_5DCS:class_collapse}

In this section, we investigate the classical collapse scenario. We consider two types of source ansatz for an ingoing shockwave at $x^{+}=x^{+}_{0}$ separating two vacuum regions. In the first case, we model the shockwave as an ordinary null shell and take the sources to have the form
\begin{equation}
    \begin{aligned}
        &T_{++},\ T_{+}^{\mathrm{K}},\ T_{+}^{(\phi)},\
        T^{(\phi)},\ T^{(\theta)}\propto\delta(x^{+}-x^{+}_{0}),\\
        &T_{+-}=T_{--}=T_{-}^{\mathrm{K}}=T_{-}^{(\phi)}=0 .
    \end{aligned}\label{Sources_ansatz_collapse}
\end{equation}
In the second case, we allow a $\delta'$ contribution in $T_{++}$ and a $\delta$ contribution in $T_{+-}$. We retain the other source conditions in Eq.~\eqref{Sources_ansatz_collapse} and take
\begin{equation}
    T_{++}-\partial_+T^{\mathrm{K}}_{+},\quad T_{+-}
    \propto\delta(x^{+}-x^{+}_{0}).\label{Sources_ansatz_collapse_delta_prime}
\end{equation}

The mass carried by the shockwave EMT can be expressed in the following form \cite{Kerol}:
\begin{equation}
    M=\int_{\Sigma}\mathrm{d}\sigma\sqrt{\gamma}n^{\mu}\xi^{\nu}T_{\mu\nu},\label{2D_dil_grav:mass}
\end{equation}
We take $\Sigma$ to be a constant-time slice of the initial static chart, with induced metric determinant $\gamma$ and future-directed unit normal $n^{\mu}=\xi^{\mu}/\sqrt{-\xi\cdot\xi}$. Here $\xi$ is the initial normalized Killing vector. On $\Sigma$, $\mathrm{d}\sigma=-\mathrm{d}x^{+}/\mathrm{F}^{+}$, therefore, the mass reads:
\begin{equation}
    M=-\int\frac{\mathrm{d}x^{+}}{\mathrm{F}^{+}}\bigg(\mathrm{F}^{+2}T_{++}-2\mathrm{F}^{+}\mathrm{F}^{-}_{<}T_{+-}\bigg).\label{Eq:General_mass}
\end{equation}
For both source ansatzes, we use the components of the initial Killing vector throughout the layer. In particular, $\mathrm{F}^{-}_{<}$ is used in the mixed-stress term of Eq.~\eqref{Eq:General_mass}.

The fields are smooth on each side of the shockwave. We require the metric function $\rho$, the dilaton $\mathrm{x}>0$, and their tangential derivatives $\partial_-\rho$ and $\partial_-\mathrm{x}$ to be continuous across the shockwave. The normal derivatives $\partial_+\rho$ and $\partial_+\mathrm{x}$ may have finite jumps, as may the other fields. We evaluate singular terms by grouping normal derivatives before taking the thin limit. We assume that the resolving field profiles and the profiles of $\partial_\pm\rho$, $\partial_\pm\mathrm{x}$, and $\partial_-\phi_\pm$ are uniformly bounded. For each such profile $f$, we require
\begin{equation*}
    \limsup_{\epsilon\to0^+}
    \int_{x^{+}_{0}-\epsilon}^{x^{+}_{0}+\epsilon}
    \left|\partial_+ f\right|\,\diff x^{+}<\infty
\end{equation*}
at fixed $x^-$. When a field has equal one-sided limits at the shockwave, we assume that its profile and that of its tangential derivative approach their respective common limiting values uniformly through the layer. We denote the one-sided limits of $f$ before and after the shockwave by $f^{<}$ and $f^{>}$, respectively, and write their jump as $\left.f\right|_{<}^{>}=f^{>}-f^{<}$.

\subsection{\texorpdfstring{Junction conditions for an ordinary null shell}{Junction conditions for an ordinary null shell}}

Let us begin by deriving the general junction condition within the DR5DCS theory. Integrating the normal component of the contorsion equation \eqref{EoM_contorzija} yields
\begin{equation}
    \left.\mathrm{x}\theta^{2}\right|_{<}^{>}
    =\frac{1}{6k\pi^{2}}\lim_{\epsilon\to0}
    \int_{x^{+}_{0}-\epsilon}^{x^{+}_{0}+\epsilon}
    T^{\mathrm{K}}_{+}\,\diff x^{+}.\label{Colaps_1}
\end{equation}
The original $++$ metric equation \eqref{EoM_metrika_1} contains the normal-derivative term $-\partial_{+}^{2}(\mathrm{x}\theta^{2})$. By Eq.~\eqref{Colaps_1}, this term contributes a derivative of the delta function, or $\delta'$-contribution, to Eq.~\eqref{EoM_metrika_1}. The other second normal derivative, $\partial_{+}^{2}\mathrm{x}$, produces at most a $\delta$-contribution because $\mathrm{x}$ is continuous. Since the only distributional contribution to $T_{++}$ is a $\delta$ term, the coefficient of $\delta'$ must be zero. It follows that the shockwave carries no contorsion current and, by Eq.~\eqref{Colaps_1}, that the $\theta^{2}$ field remains continuous across the shockwave hypersurface. We take the same sign of $\theta$ on both sides, so $\theta$ is continuous across the shockwave.

The singular contributions to the "$-$" vector equation \eqref{EoM_phi_mi} and the "$--$" metric equation \eqref{EoM_metrika_1} are proportional to $(\partial_-\mathrm{x}+\phi_-/l)\partial_+\phi_-$ and $\phi_-(\partial_-\mathrm{x}+\phi_-/l)\partial_+\phi_-$, respectively. Under the layer integral, $\partial_-\mathrm{x}$ can be replaced by its common limiting value. Integrating the resulting total derivatives yields
\begin{equation}
        \left.\left(\partial_-\mathrm{x}\,\phi_-+\frac{\phi_-^{2}}{2l}\right)\right|_{<}^{>}=0,\hspace{1mm}
        \left.\left(\frac{\partial_-\mathrm{x}}{2}\phi_-^{2}
                    +\frac{\phi_-^{3}}{3l}\right)\right|_{<}^{>}=0.\label{Colaps_2}
\end{equation}
If $\phi_-$ has a nonzero jump, the first equation implies $\phi_-^{>}+\phi_-^{<}=-2l\partial_-\mathrm{x}$. Substituting this relation into the second equation reduces its left-hand side to $(\phi_-^{>}-\phi_-^{<})^{3}/(12l)$, which vanishes only if $\phi_-$ is continuous. With continuity established, the singular terms in the "$+-$" metric equation, proportional to $\partial_+\phi_-$ and $\partial_+\partial_-(\mathrm{x}\theta^2)$, give no jump. Taking the difference of the two one-sided "$-$" contorsion equations yields
\begin{equation}
    \phi_-\left(\partial_{-}\mathrm{x}+\frac{1}{l}\phi_{-}\right)\phi_+\bigg|_{<}^{>}=0.\label{Colaps_2.5}
\end{equation}

Next, we consider the normal component of the vector equation \eqref{EoM_phi_mi}. This component contains a single singular term, whose integration yields
\begin{align}
    &\left(\partial_-\mathrm{x}+\frac{1}{l}\phi_-\right)
    \left.e^{-2\rho}\phi_+\right|_{<}^{>}\nonumber\\
    &\qquad=-\frac{1}{24k\pi^{2}}\lim_{\epsilon\to0}
    \int_{x^{+}_{0}-\epsilon}^{x^{+}_{0}+\epsilon}T_{+}^{(\phi)}\,\diff x^{+}.\label{Colaps_3}
\end{align}
Combining this result with Eq.~\eqref{Colaps_2.5} and using the continuity of $\phi_{-}$, we find that the source for the vector field $\phi_{\mu}$ also vanishes if $\phi_{-}\neq0$.

The mass of the spacetime is typically associated with the "$++$" metric equation. The singular terms that remain in this equation combine to form a single normal derivative, which upon integration yields
\begin{align}
    &\bigg(\mathrm{x}^{2}+1-\theta^{2}-2l\,e^{-2\rho}\phi_{+}\partial_{-}\mathrm{x}\bigg)e^{-2\rho}\phi_{+}\bigg|_{<}^{>}\label{Colaps_4}\\
    &\hspace{2cm}=\frac{l}{6k\pi^{2}}\lim_{\epsilon\to0}\int_{x^{+}_{0}-\epsilon}^{x^{+}_{0}+\epsilon}T_{++}e^{-2\rho}\,\mathrm{d}x^{+}.\nonumber
\end{align}

In the $\theta$ equation \eqref{EoM_teheta}, the singular term arises solely from the contorsion contribution to the curvature. The Riemannian curvature involves a mixed derivative of $\rho$, but the tangential derivative of $\rho$ is continuous. After integration, we arrive at
\begin{equation}
    \mathrm{x}\theta e^{-2\rho}\left.\mathrm{K}_{-}\right|_{<}^{>}
    =\frac{1}{24k\pi^{2}}\lim_{\epsilon\to0}
    \int_{x^{+}_{0}-\epsilon}^{x^{+}_{0}+\epsilon}T^{(\theta)}\,\diff x^{+}.\label{Colaps_5}
\end{equation}
Finally, the remaining dilaton equation \eqref{EoM_dilaton}, reduces to the following condition along the ingoing shockwave
\begin{align}
    &\left.\mathcal Z\mathrm{K}_{-}\right|_{<}^{>}
    +4e^{-2\rho}(\partial_{-}\phi_{-}-2\partial_{-}\rho\,\phi_{-})
    \left.\phi_{+}\right|_{<}^{>}\nonumber\\
    &\hspace{2cm}\qquad=\frac{e^{2\rho}}{12k\pi^{2}\mathrm{x}}\lim_{\epsilon\to0}
    \int_{x^{+}_{0}-\epsilon}^{x^{+}_{0}+\epsilon}T^{(\phi)}\,\diff x^{+},\label{Colaps_6}
\end{align}
where $\mathcal{Z}$ function is given in Eq.~\eqref{Z_deff}. 

The ansatz (\ref{Sources_ansatz_collapse}) therefore allows only $T_{++}$, $T_{+}^{(\phi)}$, $T^{(\phi)}$ and $T^{(\theta)}$ to be nonzero. We specialize to strictly two-dimensional matter, setting $T_{+}^{(\phi)}=T^{(\phi)}=T^{(\theta)}=0$. A nonzero shockwave energy in Eq.~\eqref{Colaps_4} requires $\left.\phi_+\right|_{<}^{>}\neq0$. Together with Eqs.~\eqref{Colaps_2.5} and \eqref{Colaps_3}, this gives
\begin{equation}
    \phi_-=-l\partial_-\mathrm{x},\qquad
    \left.\phi_+\right|_{<}^{>}\ne0.\label{Junctions:general}
\end{equation}
With the scalar sources set to zero, Eqs.~\eqref{Colaps_4}--\eqref{Colaps_6} provide the remaining junction conditions for the metric and scalar fields. We leave Eq.~\eqref{Colaps_5} undivided so that it also applies when $\theta=0$. For $\theta\neq0$, this equation requires continuity of $\mathrm{K}_{-}$. Then, when $\partial_-\mathrm{x}\neq0$, Eq.~\eqref{Colaps_6} with Eq.~\eqref{Junctions:general} fixes $\mathrm{K}_{-}$ to
\begin{equation}
    \mathrm{K}_{-}=-\partial_{-}\ln\left|e^{-2\rho}\partial_{-}\mathrm{x}\right|.
\end{equation}
Since the RCI-type solution (\ref{RCI}) imposes $\mathrm{K}_{-}=0$, this relation directly requires $\mathcal{D}=\text{const}$. By contrast, for $\theta=0$, Eq.~\eqref{Colaps_5} holds automatically, while Eq.~\eqref{Colaps_6} governs the jump in $\mathrm{K}_{-}$ and must therefore be retained in its present form. In both cases, the only non-zero source is $T_{++}$, which provides mass to the shockwave. Using the mass definition (\ref{Eq:General_mass}) it takes the form
\begin{equation}
    T_{++}=-\frac{M}{\mathrm{F}^{+}}\delta\left(x^{+}-x^{+}_{0}\right).\label{Eq:EMT_standard_norm}
\end{equation}

\subsection{\texorpdfstring{Junction conditions with a $\delta'$ source}{Junction conditions with a delta-prime source}}

Let us now consider the source ansatz \eqref{Sources_ansatz_collapse_delta_prime}. Equation~\eqref{Colaps_1} still determines the coefficient of the delta function in $T^{\mathrm{K}}_{+}$. In the "$++$" metric equation, the resulting $\delta'$ contribution is matched by $\partial_+T^{\mathrm{K}}_{+}$ in $T_{++}$, so $\theta^2$ may jump. Since $T^{(\phi)}_-=T_{--}=0$, Eq.~\eqref{Colaps_2} still makes $\phi_-$ continuous, and the $+$ vector junction condition \eqref{Colaps_3} is unchanged. The "$+-$" metric equation now receives a contribution from $\partial_+\partial_-(\mathrm{x}\theta^2)$. Integrating this equation and subtracting the two one-sided $-$ contorsion equations gives
\begin{align}
        &\lim_{\epsilon\to0}
        \int_{x^+_0-\epsilon}^{x^+_0+\epsilon}\bigg( T_{+-}+\partial_{-}T_{+}^{\mathrm{K}}\bigg)\,\diff x^+
        =0,\label{Colaps_delta_prime_T_+-}\\
        &\left(\partial_-\mathrm{x}+\frac{\phi_-}{l}\right)\left(\theta^{2}+\Phi^{2}\right)\bigg|_{<}^{>}
        +\mathrm{x}\partial_-\theta^2\bigg|_{<}^{>}=0.\label{Colaps_delta_prime_T_-}
\end{align}
Thus, a contorsion current whose delta coefficient varies along the shockwave requires a nonvanishing mixed EMT component $T_{+-}$.

After matching the $\delta'$ terms, we integrate the remaining "$++$" metric equation. Using the "$+$" component of the vector equation together with the contorsion equations on the smooth profiles gives
\begin{align}
    &\bigg(\mathrm{x}^{2}+1-\theta^{2}-2l\,e^{-2\rho}\phi_{+}\partial_{-}\mathrm{x}\bigg)e^{-2\rho}\phi_{+}\bigg|_{<}^{>}\label{Colaps_metric_delta_prime}\\
    &\hspace{0.4cm}=\frac{l}{6k\pi^{2}}\lim_{\epsilon\to0}\int_{x^{+}_{0}-\epsilon}^{x^{+}_{0}+\epsilon}\bigg(T_{++}e^{-2\rho}-\partial_{+}\left(e^{-2\rho}T_{+}^{\mathrm{K}}\right)\bigg)\,\mathrm{d}x^{+}.\nonumber
\end{align}
The products involving $\theta$ in Eq.~\eqref{EoM_teheta} and $\theta^2$ in Eq.~\eqref{EoM_dilaton} must now be integrated through the layer. The two scalar junction conditions take the form
\begin{equation}
    \begin{aligned}
        &\mathrm{x}\lim_{\epsilon\to0}
        \int_{x^+_0-\epsilon}^{x^+_0+\epsilon}
        \theta\,\partial_+\mathrm K_-\,\diff x^+=\frac{e^{2\rho}}{24k\pi^2}\lim_{\epsilon\to0}
        \int_{x^+_0-\epsilon}^{x^+_0+\epsilon}T^{(\theta)}\,\diff x^+,\\[2pt]
        &\left.\mathcal Z\mathrm K_-\right|_{<}^{>}\quad+4e^{-2\rho}(\partial_-\phi_--2\partial_-\rho\,\phi_-)
        \left.\phi_+\right|_{<}^{>}\\
        &=\lim_{\epsilon\to0}\bigg[\frac{e^{2\rho}}{12k\pi^2\mathrm{x}}
        \int_{x^+_0-\epsilon}^{x^+_0+\epsilon}T^{(\phi)}\,\diff x^+ -\int_{x^+_0-\epsilon}^{x^+_0+\epsilon}
        \mathrm K_-\partial_+\theta^2\,\diff x^+\bigg].
    \end{aligned}\label{Colaps_scalars_delta_prime}
\end{equation}
In general, the integrals involving $\theta\,\partial_+\mathrm K_-$ and $\mathrm K_-\partial_+\theta^2$ depend on the field profiles across the layer. The integral of $\partial_+(\mathrm{x}\theta^2)$ in Eq.~\eqref{Colaps_1} is fixed by the jump alone.

Consider now the collapse of purely two-dimensional matter, for which $T_{+}^{(\phi)}=T^{(\phi)}=T^{(\theta)}=0$. We consider a nonzero jump in $\phi_+$, so Eq.~\eqref{Colaps_3} again gives $\phi_-=-l\partial_-\mathrm{x}$. The one-sided "$-$" contorsion equations then give $\partial_-\theta^2=0$ at the shockwave on each side, with possibly different limiting values of $\theta^2$. It follows from Eqs.~\eqref{Colaps_1} and \eqref{Colaps_delta_prime_T_+-} that the contorsion source and the mixed component of the EMT take the form
\begin{equation}
    T_{+}^{\mathrm{K}}=\zeta\,\mathrm{x}\,\delta\left(x^{+}-x^{+}_{0}\right),\hspace{1mm}T_{+-}=-\zeta\,\partial_{-}\mathrm{x}\,\delta\left(x^{+}-x^{+}_{0}\right).\label{Eq:ansatz:T_+^K,T_+-}
\end{equation}
Here $\zeta\neq0$ is a constant, and the discontinuity in $\theta^{2}$ is
\begin{equation}
    \theta^{2}_{>}-\theta^{2}_{<}=\frac{1}{6k\pi^{2}}\zeta.\label{Eq:theta_jump}
\end{equation}
When $\mathrm{K}_{-}=0$ throughout the layer, the first condition in Eq.~\eqref{Colaps_scalars_delta_prime} is satisfied and the second gives $\partial_-(e^{-2\rho}\phi_-)=0$ on the branch with a nonzero jump in $\phi_+$. This case is of particular interest for the RCI-type solution \eqref{RCI}. Using $\phi_-=-l\partial_-\mathrm{x}$ and $\partial_-\mathrm{x}=\mathcal D\mathrm F^+e^{2\rho}/(2l)$, we find $\mathcal D=\text{const}$.

Finally, we fix the remaining source $T_{++}$ by evaluating the mass carried by the shockwave with Eq.~\eqref{Eq:General_mass}. Transforming the paired source from the normalized ingoing coordinate using Eq.~\eqref{2D_dil_grav:coord_trans} gives
\begin{equation}
    T_{++}=-\frac{\mathcal{E}(\mathrm{x})}{\mathrm{F}^{+}}\,\delta\left(x^{+}-x^{+}_{0}\right)+\frac{1}{\mathrm{F}^{+}}\partial_{+}\!\left(\mathrm{F}^{+}T_{+}^{\mathrm{K}}\right),\label{Eq:ansatz:T_++}
\end{equation}
On the constant-time slice, $\mathrm{d}x^{-}/\mathrm{d}x^{+}=\mathrm{F}^{-}_{<}/\mathrm{F}^{+}$. The term $-\partial_+(\mathrm{F}^{+}T_+^{\mathrm{K}})$ in the integrand of Eq.~\eqref{Eq:General_mass} gives a total derivative along the slice and a term $\mathrm{F}^{-}_{<}\partial_-T_+^{\mathrm{K}}$. The total derivative integrates to zero, and Eq.~\eqref{Colaps_delta_prime_T_+-} cancels one of the two mixed-stress contributions in Eq.~\eqref{Eq:General_mass}. Substituting Eq.~\eqref{Eq:ansatz:T_+^K,T_+-} gives
\begin{equation}
    \mathcal{E}(\mathrm{x})=M+\zeta\,\mathrm{F}^{-}_{<}\partial_{-}\mathrm{x},\label{Eq:ansatz:epsilon}
\end{equation}
Thus, the shockwave is specified by two constants, $M$ and $\zeta$, and the full source ansatz is given by Eqs.~\eqref{Eq:ansatz:T_+^K,T_+-}, \eqref{Eq:ansatz:T_++}, and \eqref{Eq:ansatz:epsilon}. It remains to be verified whether $\zeta$ is a genuine asymptotic charge.

\subsection{Gravitational collapse into a BTZ black hole with torsion}

Let us now examine collapse to a BTZ black hole with torsion, following the approach of \cite{DjordjevicRiemannianDR5DCS}. We choose the Eddington--Finkelstein gauge in the initial region, with $\mathrm{F}^{+}=-1$ in the common ingoing chart and $\mathrm{F}^{-}_{<}=1$. The black hole belongs to the RCI family \eqref{RCI}, for which $\mathrm{K}_{\mu}=\phi^{\paral}=0$. We set $T_{+}^{(\phi)}=T^{(\phi)}=T^{(\theta)}=0$ in both cases. For a nonzero jump in $\phi_+$, Eq.~\eqref{Colaps_3} gives $\phi_-=-l\partial_-\mathrm{x}$. For $\partial_-\mathrm{x}\ne0$, this yields $\phi^{\perp}=-\mathcal{D}$, and Eq.~\eqref{ww1} requires $\phi^\perp$ to be constant. Since $\partial_-\mathrm{x}$ and $\rho$ are continuous, $\mathcal{D}$ takes the same value on both sides. We choose a common orientation and normalization such that
\begin{equation}
    \phi^{\perp}=-\mathcal{D}=-1,\qquad
    \bar{\mathrm{x}}=\mathrm{x},\qquad
    \phi_\mu=-l\,\partial_\mu\mathrm{x}.\label{BTZ_collapse_normalization}
\end{equation}
We consider two types of collapse. In the first, axial torsion is held fixed, with $\theta^{2}$ taken to be a fundamental constant of the spacetime. For the second, we construct a source ansatz that includes mass and allows the $\theta$ field to evolve dynamically across the shockwave.

\subsubsection{\texorpdfstring{Collapse at fixed axial torsion}{Collapse at fixed axial torsion}}

On either side of the shockwave, $\theta^{2}=1+\mu/3-\eta$ is constant. The $\delta'$ condition in the $++$ equation requires these constants to agree, giving $\eta_{>}-\eta_{<}=(\mu_{>}-\mu_{<})/3$. In this gauge, $\partial_-\mathrm{x}=-e^{2\rho}/(2l)$ and $\phi_+=(\mu-\mathrm{x}^{2})/2$ on both sides. It follows that $\phi_-=e^{2\rho}/2$, so the final term on the left-hand side of Eq.~\eqref{Colaps_6} vanishes and both scalar junction conditions are satisfied.

Using the standard EMT normalization (\ref{Eq:EMT_standard_norm}), we can express Eq.~\eqref{Colaps_4} as
\begin{equation}
    \frac{2Ml}{3k\pi^{2}}=(\mu_{>}-\mu_{<})(\mu_{>}+\mu_{<}+2-2\theta^{2}).\label{mass_1}
\end{equation}
We set $\mu_{<}=0$ to take Poincar\'e $\mathrm{AdS}_{2}$ as the reference for the reduced metric and denote the final black-hole parameter by $\mu=\mu_{>}$. The initial dilaton satisfies $1/\mathrm{x}=(\sigma^{-}-\sigma^{+})/(2l)$. Thus, the mass relation (\ref{mass_1}) reduces to
\begin{equation}
    \frac{2Ml}{3k\pi^{2}}=\left(\mu+1-\theta^{2}\right)^{2}-\left(1-\theta^{2}\right)^{2}.\label{Ful_DR5DCS:mass_relation}
\end{equation}
On the RCI branch, the initial and final vacua must satisfy $1-\theta^2\ne0$ and $\mu+1-\theta^2\ne0$, respectively. A nonnegative pulse that takes $\mu_{<}=0$ to $\mu>0$ requires $\theta^2<1$.
The solution of Eq.~\eqref{Ful_DR5DCS:mass_relation} that vanishes when $M=0$ is
\begin{equation}
    \mu=\sqrt{(1-\theta^2)^2+\frac{2Ml}{3k\pi^2}}-(1-\theta^2).\label{Eq:mu_fixed_theta}
\end{equation}

Matching the metric across the shockwave at a fixed value of the dilaton gives
\begin{equation}
    \frac{\mathrm{F}^{+}\mathrm{F}^{-}_{\mathrm{>}}e^{2\rho}}{\mathrm{F}^{+}\mathrm{F}^{-}_{\mathrm{<}}e^{2\rho}}=\frac{\mathrm{F}^{-}_{\mathrm{>}}}{\mathrm{F}^{-}_{\mathrm{<}}}=\frac{\mathrm{x}^{2}-\mu_{\mathrm{>}}}{\mathrm{x}^{2}-\mu_{\mathrm{<}}}\bigg{|}_{x^{+}=x^{+}_{0}},\label{Jnt_5_F^-_skok}
\end{equation}
Evaluating this relation on the shockwave using the initial value $\mathrm{x}=2l/(\sigma^--\sigma_0^+)$ yields
\begin{equation}
    \mathrm{F}^{-}_{>}(\sigma^-)=1-\mu\left(\frac{\sigma_0^+-\sigma^-}{2l}\right)^2.\label{BTZ_collapse_F_minus}
\end{equation}

To determine the outgoing coordinate map, continuity of the dilaton requires the final BTZ tortoise coordinate, evaluated at the same $\mathrm{x}$, to equal $(\sigma_0^+-\hat{\sigma}^-)/2$. The resulting Eddington--Finkelstein coordinates $\hat{\sigma}^{\pm}$ after collapse are
\begin{align}
    \hat{\sigma}^{+}&=\sigma^{+},\label{class_colaps_hat_sigma^+}\\
    \hat{\sigma}^{-}&=\sigma^{+}_{0}-\frac{l}{\sqrt{\mu}}\ln{\left|\frac{1+\frac{\sqrt{\mu}}{2l}\left(\sigma^{+}_{0}-\sigma^{-}\right)}{1-\frac{\sqrt{\mu}}{2l}\left(\sigma^{+}_{0}-\sigma^{-}\right)}\right|}.\label{class_colaps_hat_sigma^-}
\end{align}
The associated tortoise coordinate $\hat{\sigma}=(\hat{\sigma}^{+}-\hat{\sigma}^{-})/2$ and metric function are therefore given by
\begin{equation}
    \begin{aligned}
        \frac{\hat{\sigma}}{l}&=\frac{1}{2\sqrt{\mu}}\ln\left|\frac{\mathrm{x}-\sqrt{\mu}}{\mathrm{x}+\sqrt{\mu}}\right|,\\
        \Lambda(\mathrm{x})&=\mathrm{F}^{+}\mathrm{F}^{-}e^{2\rho}=-\mathrm{x}^{2}+\mu,
    \end{aligned}\label{DR5DCS:class_grav_collapse_sol}
\end{equation}

\begin{figure}[hptb]
    \centering
    \includegraphics[width=\linewidth,height=0.75\textheight,keepaspectratio]{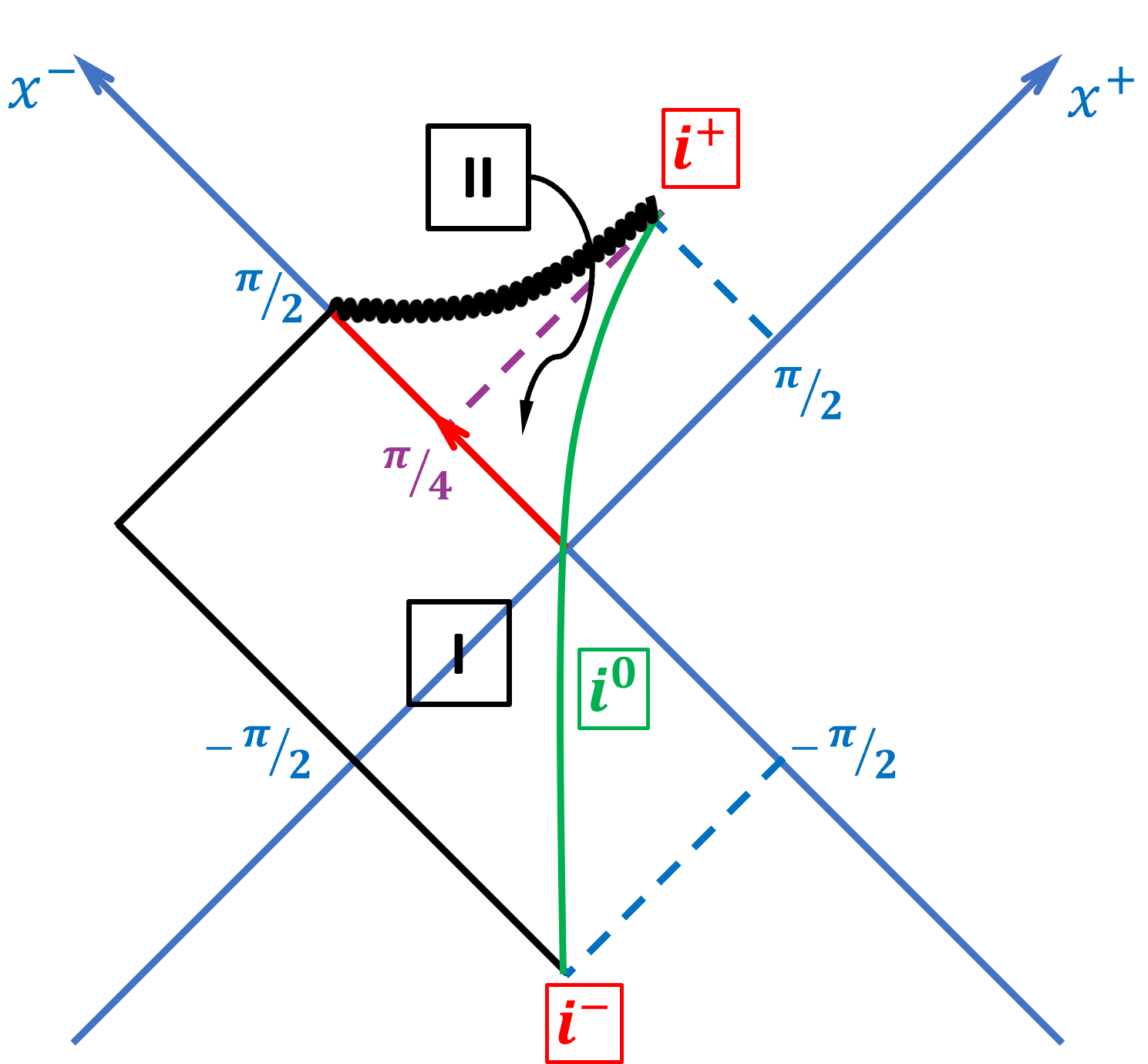}
    \caption{Penrose diagram depicting classical collapse into a BTZ black hole with torsion. The two-dimensional causal structure coincides with that of the torsionless case \cite{DjordjevicRiemannianDR5DCS}. An ingoing shockwave, shown in red, divides the initial Poincar\'e AdS$_2$ region I from the black-hole region II. The black null boundary at $\mathrm{x}=0$ in region I joins the wavy black curve representing the singularity of the five-dimensional uplift in region II. Within region II, the event horizon is indicated by the dashed purple line. The horizon extends back along the same outgoing null ray into region I. The timelike AdS conformal boundary is the green line $i^{0}$, which extends from the past endpoint $i^{-}$ to the future endpoint $i^{+}$.}
    \label{fig:BTZ_class_collapse_torsion}
\end{figure}

The final metric admits a Killing horizon at $\mathrm{x}_{\mathrm{H}}=\sqrt{\mu}$. During the collapse, the shockwave modifies the BTZ mass parameter but leaves $\theta^{2}$ unchanged, as required by the ordinary null-shell source ansatz. The surface gravity is determined by
\begin{equation}
    \kappa l=\sqrt{\mu}=\sqrt{\sqrt{(1-\theta^2)^2+\frac{2Ml}{3k\pi^2}}-(1-\theta^2)},
\end{equation}
so both the surface gravity and the associated temperature depend on the 5D torsion hair parameter $\theta^{2}$ at fixed $M$. For the final static black hole, the mass relation at fixed torsion and the Hawking temperature agree with the results of~\cite{andrianopoli2026}. The causal structure of the collapse is depicted in Fig.~\ref{fig:BTZ_class_collapse_torsion}.

\subsubsection{\texorpdfstring{Collapse with dynamical axial torsion}{Collapse with a jump in axial torsion}}

We now examine how the $\delta'$ term permits a discontinuity in the axial torsion across the shockwave. We match two vacua using the normalization \eqref{BTZ_collapse_normalization}, with $\phi_\mu=-l\partial_\mu\mathrm{x}$ and $\mathrm{K}_\mu=0$ throughout the layer. As in the previous case, we set $\mu_{<}=0$ and $\mu_{>}=\mu>0$. Here, however, we also require the shockwave to carry a positive contorsion charge $\zeta$, as specified in Eq.~\eqref{Eq:ansatz:T_+^K,T_+-}. To see how this charge dynamically generates a $\theta$ field, we set $\theta_{<}=0$. Equation~\eqref{Eq:theta_jump} then gives $\theta^{2}_{>}=\frac{1}{6k\pi^{2}}\zeta$. 

In the smooth BTZ interpolation, $\mu$ and $\theta$ depend on $x^+$, with $\partial_+\mathrm{x}=(\mathrm{x}^2-\mu(x^+))/(2l)$ and $\partial_-\mathrm{x}=-e^{2\rho}/(2l)$. Equality of mixed derivatives gives $\partial_+\rho=\mathrm{x}/(2l)$ throughout the layer. Substituting the initial metric function $\Lambda_{<}=-\mathrm{x}^{2}$ into the source ansatz of Eqs.~\eqref{Eq:ansatz:T_+^K,T_+-}, \eqref{Eq:ansatz:T_++} and \eqref{Eq:ansatz:epsilon} yields
\begin{equation}
    \begin{aligned}
        T_{+}^{\mathrm{K}}&=\zeta\,\mathrm{x}\,\delta\left(x^{+}-x^{+}_{0}\right),\\
        T_{+-}&=\frac{\zeta\,\mathrm{x}^{2}}{2l}\delta\left(x^{+}-x^{+}_{0}\right),\\
        T_{++}&=\left(M-\frac{\zeta\,\mathrm{x}^{2}}{2l}\right)\delta\left(x^{+}-x^{+}_{0}\right)+\partial_{+}T^{\mathrm{K}}_{+}.
    \end{aligned}
\end{equation}
The jump in $\theta^2$ thus comes with both a contorsion current and a mixed stress component, in agreement with the derivation in the previous section.

Setting $\mathrm{K}_\mu=0$ and $\phi_-=e^{2\rho}/2$ satisfies both scalar conditions in Eq.~\eqref{Colaps_scalars_delta_prime}. After multiplying each side of Eq.~\eqref{Colaps_metric_delta_prime} by the common value of $e^{2\rho}$ on the shockwave, the left-hand side becomes
\begin{equation}
    \mathrm{LHS}=\frac{1}{4}\mu(\mu+2)+\frac{\zeta}{12k\pi^{2}}\left(\mathrm{x}^{2}-\mu\right).
\end{equation}
Expanding the total derivative in the integrand gives a term $2e^{-2\rho}\partial_+\rho\,T_+^{\mathrm{K}}$. Using the smooth value $\partial_+\rho=\mathrm{x}/(2l)$, the right-hand side becomes
\begin{equation}
    \mathrm{RHS}=\frac{Ml}{6k\pi^{2}}+\frac{\zeta}{12k\pi^{2}}\mathrm{x}^{2}.
\end{equation}
Equating the two sides cancels the $\mathrm{x}$-dependent terms exactly. For $M>0$, solving the remaining equation for $\mu=\mu(M,\zeta)$ then gives the unique positive root
\begin{equation}
    \mu=\sqrt{\left(1-\frac{\zeta}{6k\pi^{2}}\right)^2+\frac{2Ml}{3k\pi^2}}-\left(1-\frac{\zeta}{6k\pi^{2}}\right).\label{Eq:mu_theta_collapse}
\end{equation}
With the final value of $\mu$ given by Eq.~\eqref{Eq:mu_theta_collapse}, Eq.~\eqref{BTZ_collapse_F_minus} gives $\mathrm{F}^{-}_{>}$, and matching the metric and dilaton yields the same outgoing coordinate map given in Eqs.~\eqref{class_colaps_hat_sigma^+} and \eqref{class_colaps_hat_sigma^-}. Consequently, Fig.~\ref{fig:BTZ_class_collapse_torsion} also depicts the two-dimensional causal structure of this collapse.

Although the two $\mu$ parameters in Eqs.~\eqref{Eq:mu_fixed_theta} and \eqref{Eq:mu_theta_collapse} have the same mathematical form, they arise in distinct settings. The key distinction is that the $\mu$ in Eq.~\eqref{Eq:mu_theta_collapse} arises from both the usual mass collapse and the dynamical collapse of the $\theta$ field. The constant $\eta$ appearing in the RCI-type solution (\ref{RCI}) is given by
\begin{equation}
    \eta=\frac{1}{3}\sqrt{\left(1-\frac{\zeta}{6k\pi^{2}}\right)^2+\frac{2Ml}{3k\pi^2}}+\frac{2}{3}\left(1-\frac{\zeta}{6k\pi^{2}}\right).
\end{equation}
For a massless spacetime with a vanishing $\theta$ field, this constant takes the value $\eta=1$. For general $\mu$, the torsionless BTZ solution has $\eta=1+\mu/3$ by Eq.~\eqref{RCI}. Finally, although we have computed a dynamical scenario in which the collapse generates $\theta^{2}$, this result does not establish that $\zeta$ is a genuine asymptotic charge.

\section{General solutions with non-vanishing matter fields}\label{Sec:Full_DR5DCS_Gen_sol_non_vanish_mat}

In this section, we analyze the gravity equations of motion in the presence of matter. As our focus excludes the vacuum solutions, at least one component of the EMT and/or the contorsion current must be non-vanishing. The main aim is to find solutions for the additional field content, i.e. the contorsion $\mathrm{K}^{\mu}$, vector field $\phi^{\mu}$ and $\theta$ in terms of the dilaton field $\mathrm{x}$ and the metric function $\Lambda$, and subsequently express the remaining equations in terms of the sources and $\Lambda$ without specifying the matter fields. 

One of the EoM (\ref{theta_j_na_torsion}) is inherently satisfied when $\theta=0$, significantly altering both the form of the equations of motion and their corresponding solutions. Moreover, since the function $\mathcal{Z}$ (\ref{Z_deff}) appears as a prefactor in most equations, whether it vanishes or not gives rise to additional distinct cases. Further special instances require individual consideration. Therefore, we provide Tab.~\ref{tab:placeholder}, which summarizes all these cases. The initial column of the table indicates the non-zero source, whereas the subsequent four columns outline the conditions that specify the solution. The axillary function $\mathcal{J}$ appearing in Tab.~\ref{tab:placeholder} varies from case to case, and for that reason it is defined for each particular case, while $P$ is an integration constant relevant to some cases. 

It turns out that the standard minimally-coupled scalar, electromagnetic, spinor, and ideal-fluid matter theories considered here possess an identically vanishing contorsion current. For scalar and vector fields this is straightforward. The subtlety arises for spinor fields, where the contorsion appears explicitly in the action. Even so, when one varies the action with respect to the contorsion, the ensuing contorsion current manifestly vanishes. A non-zero value for this current occurs only once non-minimal couplings are introduced. Consequently, we focus in particular on setups where the energy-momentum tensor is the only non-vanishing source. In such a situation we automatically obtain $\phi^{\paral}=\mathrm{K}^{\perp}=0$, as well as $T^{\paral\perp}=0$. The four configurations with non-vanishing $\theta$ are Type-I, Type-II, Type-III, and Type-$\mathrm{IV}_{\pm}$. In all these configurations the solution is determined by three integration constants ($\eta$, $P$, and $D$ for the first three types and $\eta$, $P$, and $\tilde{D}$ for Type-$\mathrm{IV}_{\pm}$), and is most conveniently expressed in terms of the $\mathrm{z}$ coordinate (\ref{z-koordinata}). On the other hand, if one allows the $\theta$ field to vanish, the theory collapses to the purely Riemannian sector analyzed in \cite{DjordjevicRiemannianDR5DCS}.

The case when the parallel component of the contorsion current together with the EMT does not vanish is of great importance when there is non-minimal coupling of the matter fields only to the curvature of the spacetime. In the two-dimensional case, terms linear in curvature have the following form:
\begin{equation}
    S_{int}\propto\int\varepsilon_{ab}\tilde{R}^{ab}F=-\int\diff^{2}x\sqrt{-g}\left(\mathrm{R}+2\varepsilon^{\alpha\beta}\nabla_{\alpha}\mathrm{K}_{\beta}\right)F,\label{oblik_non_minimal_coupling}
\end{equation}
where $F$ denotes a scalar function related to the field content within the theory. The second equality comes from Eqs.~\eqref{Krivina_def} and \eqref{symmetric_conditions}. The second term in expression (\ref{oblik_non_minimal_coupling}) is significant for the purpose of our argument. Varying with respect to $\mathrm{K}_{\mu}$ leads to the following expression for the source of contorsion:
\begin{equation}
    T^{\mu}_{\mathrm{K}}\propto\varepsilon^{\mu\nu}\nabla_{\nu}F=\frac{1}{l}\frac{\diff F}{\diff\bar{\mathrm{x}}}\xi^{\mu},
\end{equation}
implying that only a parallel component of the contorsion current exists. Even adding a quadratic term in the Riemann-Cartan curvature, or any function of the Riemann--Cartan scalar $\tilde R$, leads to an identical outcome. Since $T_{\mathrm{K}}^{\perp}=0$, once again $\phi^{\paral}=0$ and $\mathrm{K}^{\perp}=0$, as well as $T^{\paral\perp}=0$. 

In this situation, the solutions reduce to those of the previous case when one takes the limit in which the contorsion current vanishes. However, for $\theta\ne0$ there are five distinct solutions, in contrast to the earlier case. The presence of a non-zero parallel component of the contorsion current yields a BTZ-like solution with non-vanishing EMT, together with an arbitrary $\phi^{\perp}$ function and constants $\mu$ (with $\mu=P^{2}/4$ for $\mu\geq0$) and $\eta$. In contrast with the preceding case, when $\theta=0$ the non-vanishing $T_{\mathrm{K}}^{\paral}$ leads to a much richer spectrum of solutions, which can display a non-zero two-dimensional torsion, as shown in Tab.~\ref{tab:placeholder}. Only in this scenario can a vanishing $\mathcal{Z}$ function be imposed. This provides an additional perspective on the stability of the vacuum solutions RCIIA (\ref{RCIIA}) and RCIIB.

Finally, the most general case arises when the normal component of the contorsion current does not vanish. This situation occurs only in the presence of a non-minimal coupling of the matter action to the two-dimensional torsion. The solutions in the $\theta\neq0$ sector are then characterized by two constants, $\eta$ and $P$, whereas the $\theta=0$ sector resembles the previous case and reduces to it in the limit where the normal component of the contorsion current goes to zero.

In what follows, we present only the key solutions relevant to minimally coupled matter theories, as these form the focus of the subsequent sections. For the full list of solutions, see App.~\ref{App:solutions}. 

\begin{table*}
    \centering
    \begin{tabular}{|c|c|c|c|c|}
        \hline
        Source & Condition 1 & Condition 2 & Condition 3 & Condition 4 \\
        \hline
        \multirow{10}{*}{$T^{\mathrm{K}}_{\mu}=0$}  & \multirow{4}{*}{$\theta\neq0\hspace{1mm}\land\hspace{1mm}\mathcal{Z}\neq0$} & $\Lambda>0$ & $\mathrm{x}^{2}+\Lambda\phi^{\perp2}>0$ &/\\\cline{3-5}
        & & \multirow{3}{*}{$\Lambda<0$} & $\mathrm{x}^{2}+\Lambda\phi^{\perp2}>0$ &/\\\cline{4-5}
        & & & $\mathrm{x}^{2}+\Lambda\phi^{\perp2}<0$ &/\\\cline{4-5}
        & & & $\mathrm{x}^{2}+\Lambda\phi^{\perp2}=0$ &/\\\cline{2-5}
        & \multirow{6}{*}{$\theta=0\hspace{1mm}\land\hspace{1mm}\mathcal{Z}\neq0$} & \multirow{5}{*}{$\phi^{\perp}\neq0$} & \multirow{2}{*}{$\mathcal{S}^{2}+4\Lambda\neq0\hspace{1mm}\land\hspace{1mm}\mathcal{J}>0$} & $\mathcal{S}'+2=0$ \\\cline{5-5}
        & & & & $\mathcal{S}'+2\neq0$ \\\cline{4-5}
        & & & $\mathcal{S}^{2}+4\Lambda\neq0\hspace{1mm}\land\hspace{1mm}\mathcal{J}=0\hspace{1mm}\land\hspace{1mm}\mathcal{S}\neq0$ &/\\\cline{4-5}
        & & & $\mathcal{S}^{2}+4\Lambda=0$ &/\\\cline{4-5}
        & & & $\mathcal{S}=0$ &/\\\cline{3-5}
        & & $\phi^{\perp}=0$ &/&/\\\hline
        
        \multirow{14}{*}{$T^{\perp}_{\mathrm{K}}=0\hspace{1mm}\land\hspace{1mm}{T^{\paral}_{\mathrm{K}}\neq0}$} & \multirow{5}{*}{$\theta\neq0\hspace{1mm}\land\hspace{1mm}\mathcal{Z}\neq0$} & \multirow{4}{*}{$\mathcal{S}\phi^{\perp}\neq2\mathrm{x}$} & $\Lambda>0$ & $\mathrm{x}^{2}+\Lambda\phi^{\perp2}>0$\\\cline{4-5}
        & & & \multirow{3}{*}{$\Lambda<0$} & $\mathrm{x}^{2}+\Lambda\phi^{\perp2}>0$ \\\cline{5-5}
        & & & & $\mathrm{x}^{2}+\Lambda\phi^{\perp2}<0$ \\\cline{5-5}
        & & & & $\mathrm{x}^{2}+\Lambda\phi^{\perp2}=0$ \\\cline{3-5}
        & & $\mathcal{S}\phi^{\perp}=2\mathrm{x}$ &/&/\\\cline{2-5}
        & \multirow{8}{*}{$\theta=0\hspace{1mm}\land\hspace{1mm}\mathcal{Z}\neq0$} & \multirow{7}{*}{$\phi^{\perp}\neq0$} & \multirow{2}{*}{$\mathcal{S}^{2}+4\Lambda\neq0\hspace{1mm}\land\hspace{1mm}\mathcal{J}>0$} & $\tilde{T}^{\perp\perp}\neq0$\\\cline{5-5}
        & & & & $\tilde{T}^{\perp\perp}=0$\\\cline{4-5}
        & & & \multirow{2}{*}{$\substack{\mathcal{S}^{2}+4\Lambda\neq0\hspace{1mm}\land\hspace{1mm}\mathcal{J}=0\hspace{1mm}\land\hspace{1mm}\mathcal{S}\neq0}$} & $\mathcal{Z}\neq2/3$\\\cline{5-5}
        & & & & $\mathcal{Z}=2/3$\\\cline{4-5}
        & & & \multirow{2}{*}{$\mathcal{S}^{2}+4\Lambda=0$} & $\tilde{T}^{\perp\perp}\neq0$\\\cline{5-5}
        & & & & $\tilde{T}^{\perp\perp}=0$\\\cline{4-5}
        & & & $\mathcal{S}=0$ &/\\\cline{3-5}
        & & $\phi^{\perp}=0$ &/&/\\\cline{2-5}
        & $\mathcal{Z}=0$ &/&/&/\\\hline
        
        \multirow{17}{*}{$T^{\perp}_{\mathrm{K}}\neq0$} & \multirow{9}{*}{$\theta\neq0\hspace{1mm}\land\hspace{1mm}\mathcal{Z}\neq0$} & \multirow{5}{*}{$\Phi^{2}\neq\mathrm{x}^{2}\hspace{1mm}\land\hspace{1mm}\phi^{\perp}\neq0$} & \multirow{3}{*}{$P\neq0$} & $\mathcal{S}^{2}+4\Lambda\notin\{0,\pm P^{2}\}$\\\cline{5-5}
        & & & & $\mathcal{S}^{2}+4\Lambda=P^{2}$\\\cline{5-5}
        & & & & $\mathcal{S}^{2}+4\Lambda=0$\\\cline{4-5}
        & & & \multirow{2}{*}{$P=0$} & $\mathcal{S}^{2}+4\Lambda\neq0$\\\cline{5-5}
        & & & & $\mathcal{S}^{2}+4\Lambda=0$\\\cline{3-5}
        & & \multirow{3}{*}{$\Phi^{2}=\mathrm{x}^{2}\hspace{1mm}\land\hspace{1mm}\phi^{\perp}\neq0$} & $\tilde{T}^{\paral\paral}+\mathcal{S}\tilde{T}^{\paral}_{\mathrm{K}}=0$ & $\eta+I=0$\\\cline{4-5}
        & & & $\mathcal{S}^{2}+4\Lambda\neq0$ & $\eta+I\neq0$\\\cline{4-5}
        & & & $\mathcal{S}^{2}+4\Lambda=0$ &/\\\cline{3-5}
        & & $\phi^{\perp}=0$ &/&/\\\cline{2-5}
        & \multirow{8}{*}{$\theta=0\hspace{1mm}\land\hspace{1mm}\mathcal{Z}\neq0$} & \multirow{7}{*}{$\phi^{\perp}\neq0$} & \multirow{2}{*}{$\mathcal{S}^{2}+4\Lambda\neq0\hspace{1mm}\land\hspace{1mm}\mathcal{J}>0$} & $\tilde{T}^{\perp\perp}\neq0$\\\cline{5-5}
        & & & & $\tilde{T}^{\perp\perp}=0$\\\cline{4-5}
        & & & \multirow{2}{*}{$\substack{\mathcal{S}^{2}+4\Lambda\neq0\hspace{1mm}\land\hspace{1mm}\mathcal{J}=0\hspace{1mm}\land\hspace{1mm}\mathcal{S}\neq0}$} & $\mathcal{Z}\neq2/3$\\\cline{5-5}
        & & & & $\mathcal{Z}=2/3$\\\cline{4-5}
        & & & \multirow{2}{*}{$\mathcal{S}^{2}+4\Lambda=0$} & $\tilde{T}^{\perp\perp}\neq0$\\\cline{5-5}
        & & & & $\tilde{T}^{\perp\perp}=0$\\\cline{4-5}
        & & & $\mathcal{S}=0$ &/\\\cline{3-5}
        & & $\phi^{\perp}=0$ &/&/\\\hline
    \end{tabular}
    \caption{Classification of the solutions to the equations of motion. A slash indicates that the corresponding column adds no further condition for that branch. The correlated signs follow Eq.~\eqref{Konvencija}. The derivations and the case-specific definitions of $\mathcal{J}$ are given in App.~\ref{App:solutions}.}
    \label{tab:placeholder}
\end{table*}

\subsection{Solutions corresponding to completely vanishing contorsion current}

Throughout this manuscript, all the free theories discussed have a vanishing contorsion current. This quantity only becomes non-zero upon introducing non-minimal coupling. Therefore, particular attention is given to cases where the energy-momentum tensor is the sole non-zero source. First, we provide a list of solutions with non-vanishing $\theta$ and $\mathcal{Z}$ fields. In these scenarios, the solution depends on three integration constants, with $D=\mp\eta P$ for Type-$\mathrm{IV}_{\pm}$, and is presented in terms of the $\mathrm{z}$ coordinate (\ref{z-koordinata}). The remaining equations reduce to a set of constraints placed upon the sources, i.e.:
\begin{equation}
    \begin{aligned}
        T^{\paral\paral}&=T^{\paral\perp}=T_{\mathrm{K}}^{\paral}=T^{\perp}_{\mathrm{K}}=0,\\
        T^{\perp\perp}&=\begin{dcases}
            \frac{6k\pi^{2}D}{l^{2}}\frac{1}{\Lambda^{3/2}}, & \Lambda>0\\
            -\frac{6k\pi^{2}D}{l^{2}}\frac{1}{\left(-\Lambda\right)^{3/2}}, & \Lambda<0.
        \end{dcases}
    \end{aligned}\label{EMT_theta_neq0_sources}
\end{equation}
The coupling between the metric and the torsional fields in the gravitational equations constrains the matter EMT through Eq.~\eqref{EMT_theta_neq0_sources}. For $D\neq0$, its trace
\begin{equation}
    T^\mu{}_\mu=-\Lambda T^{\perp\perp}
    =-\frac{6k\pi^2D}{l^2\sqrt{|\Lambda|}},
\end{equation}
diverges as $\Lambda\to0$. We interpret this invariant divergence as a condensation of matter stress at the horizon induced by the coupling to the non-vanishing torsion. Any black-hole solution in this sourced sector has this stress singularity, including solutions whose metric extends smoothly across the horizon. The backreaction of the divergent stress can also generate a curvature singularity.

Looking at Tab.~\ref{tab:placeholder}, we can see that there are four distinct cases depending on the signs of $\Lambda$ and $\mathrm{x}^{2}+\Lambda\phi^{\perp2}$. We provide the solutions for the field content in these four cases in order.
\begin{itemize}[leftmargin=*]
    \item \underline{\textbf{Type-I}: $\Lambda>0$}:
    \begin{equation}
    \begin{aligned}
        \phi^{\paral}&=\mathrm{K}^{\perp}=0,\hspace{2mm}\phi^{\perp}=\frac{\mathrm{x}}{\sqrt{\Lambda}}\tan{\mathrm{z}}\\
        \mathrm{x}&=\cos{\mathrm{z}}\left[\frac{3}{2}\left(\frac{D\cos{\mathrm{z}}}{\sqrt{\Lambda}-\frac{P}{2}\sin{\mathrm{z}}}+\eta\right)\right]^{\frac{1}{3}},\\
        l\Lambda\mathrm{K}^{\paral}&=\frac{\diff\sqrt{\Lambda}}{\diff\mathrm{z}}+\sqrt{\Lambda}\tan{\mathrm{z}}-\frac{P}{2\cos{\mathrm{z}}},\\
        \theta^{2}&=1+\frac{1}{3}\left(\frac{\mathrm{x}}{\cos{\mathrm{z}}}\right)^{2}+\eta\frac{\cos{\mathrm{z}}}{\mathrm{x}}.\\
    \end{aligned}\label{EMT_theta_neq0_1_fields}
    \end{equation}
    \item \underline{\textbf{Type-II}: $\Lambda<0\hspace{1mm}\land\hspace{1mm}\mathrm{x}^{2}+\Lambda\phi^{\perp2}>0$}: 
    \begin{equation}
    \begin{aligned}
        \phi^{\paral}&=\mathrm{K}^{\perp}=0,\hspace{2mm}\phi^{\perp}=\frac{\mathrm{x}}{\sqrt{-\Lambda}}\tanh{\mathrm{z}},\\
        \mathrm{x}&=\cosh{\mathrm{z}}\left[\frac{3}{2}\left(\frac{D\cosh{\mathrm{z}}}{\sqrt{-\Lambda}-\frac{P}{2}\sinh{\mathrm{z}}}+\eta\right)\right]^{\frac{1}{3}},\\
        l\Lambda\mathrm{K}^{\paral}&=\frac{\diff\sqrt{-\Lambda}}{\diff\mathrm{z}}-\sqrt{-\Lambda}\tanh{\mathrm{z}}-\frac{P}{2\cosh{\mathrm{z}}},\\
        \theta^{2}&=1+\frac{1}{3}\left(\frac{\mathrm{x}}{\cosh{\mathrm{z}}}\right)^{2}+\eta\frac{\cosh{\mathrm{z}}}{\mathrm{x}}.
    \end{aligned}\label{EMT_theta_neq0_2_fields}
    \end{equation}
    \item \underline{\textbf{Type-III}: $\Lambda<0\hspace{1mm}\land\hspace{1mm}\mathrm{x}^{2}+\Lambda\phi^{\perp2}<0$}:
    \begin{equation}
    \begin{aligned}
        \phi^{\paral}&=\mathrm{K}^{\perp}=0,\hspace{2mm}\phi^{\perp}=\frac{\mathrm{x}}{\sqrt{-\Lambda}}\coth{\mathrm{z}},\\
        \mathrm{x}&=\sinh{\mathrm{z}}\left[\frac{3}{2}\left(\frac{D\sinh{\mathrm{z}}}{\sqrt{-\Lambda}+\frac{P}{2}\cosh{\mathrm{z}}}-\eta\right)\right]^{\frac{1}{3}},\\
        l\Lambda\mathrm{K}^{\paral}&=\frac{\diff\sqrt{-\Lambda}}{\diff\mathrm{z}}-\sqrt{-\Lambda}\coth{\mathrm{z}}-\frac{P}{2\sinh{\mathrm{z}}},\\
        \theta^{2}&=1-\frac{1}{3}\left(\frac{\mathrm{x}}{\sinh{\mathrm{z}}}\right)^{2}+\eta\frac{\sinh{\mathrm{z}}}{\mathrm{x}}.
    \end{aligned}\label{EMT_theta_neq0_3_fields}
    \end{equation}
    \item \underline{\textbf{Type-$\mathrm{IV}_{\pm}$}:  $\Lambda<0\hspace{1mm}\land\hspace{1mm}\mathrm{x}^{2}+\Lambda\phi^{\perp2}=0$}:
    \begin{equation}
    \begin{aligned}
        \phi^{\paral}&=\mathrm{K}^{\perp}=0,\hspace{2mm}\phi^{\perp}=\pm\frac{\mathrm{x}}{\sqrt{-\Lambda}},\\
        \mathrm{x}&=e^{\pm\mathrm{z}}\left[\frac{3\eta}{2P}\left(\left(\pm\sqrt{-\Lambda}-\frac{P}{2}e^{\mp\mathrm{z}}\right)e^{\mp\mathrm{z}}+\tilde{D}\right)\right]^{\frac{1}{3}},\\
        l\Lambda\mathrm{K}^{\paral}&=\frac{\diff\sqrt{-\Lambda}}{\diff\mathrm{z}}\mp\sqrt{-\Lambda}+Pe^{\mp\mathrm{z}},\\
        \theta^{2}&=1+\frac{\eta}{\mathrm{x}}e^{\pm\mathrm{z}},\hspace{2mm}D=\mp\eta P.
    \end{aligned}\label{EMT_theta_neq0_4_fields}
    \end{equation}
\end{itemize}

We now consider the cases where $\theta=0$. These can be treated in two different ways, depending on which coordinate system is employed in the computation. In App.~\ref{App:solutions}, the analysis is carried out in the $\bar{\mathrm{x}}$ coordinate. This choice is necessary when the contorsion current is nonzero, and it leads to several distinct cases, summarized in Tab.~\ref{tab:placeholder}. In what follows, we instead present the solutions in the $\mathrm{x}$ coordinate. This solution splits into two cases, depending on whether $\mathrm{x}$ is constant or not.
\begin{itemize}[leftmargin=*]
    \item \underline{$\mathrm{x\neq const.}$}: The solution for the fields is given by:
    \begin{equation}
        \begin{aligned}
            &\mathrm{K}^{\paral}=\mathrm{K}^{\perp}=\phi^{\paral}=\theta=0,\hspace{2mm}\phi^{\perp}=-\mathcal{D},\\
            &\bigg{(}\mathrm{x}^{2}+1+\Lambda\mathcal{D}^{2}\bigg{)}^{2}=D-\frac{2l^{2}}{3k\pi^{2}}\int\diff\mathrm{x}\Lambda T^{\paral\paral},
        \end{aligned}\label{EMT_theta_0_fields}
    \end{equation}
    where the second equation represents the solution for the $\mathcal{D}$ coordinate transformation, while $D$ is an integration constant. The requirements that the sources must meet are as follows:
    \begin{equation}
        \begin{aligned}
            &T^{\paral\perp}=T^{\paral}_{\mathrm{K}}=T^{\perp}_{\mathrm{K}}=0,\\
            &\bigg{(}\mathrm{x}^{2}+1+\Lambda\mathcal{D}^{2}\bigg{)}\left(\mathcal{D}^{2}\frac{\diff\Lambda}{\mathrm{dx}}+2\mathrm{x}\right)=\frac{l^{2}}{3k\pi^{2}}\Lambda T^{\perp\perp},\\
            &\left(T^{\paral\paral}+3T^{\perp\perp}\right)\frac{\de\Lambda}{\mathrm{dx}}+2\Lambda\frac{\diff T^{\perp\perp}}{\mathrm{dx}}=0.
        \end{aligned}\label{EMT_theta_0_sources}
    \end{equation}
    Note that the last equation corresponds to the conservation law of the EMT.
    \item \underline{$\mathrm{x=\mathrm{const}.}$}: In this case a constant dilaton leads to $\mathcal{D}=0$ . The solution for the fields is now given by:
    \begin{equation}
        \begin{aligned}
            &\mathrm{K}^{\paral}=\mathrm{K}^{\perp}=\phi^{\perp}=\phi^{\paral}=\theta=0,\\
            &\mathrm{x}=\text{const}.\hspace{5mm}\Lambda=-\left(\frac{3\mathrm{x}^{2}+1}{\mathrm{x}^{2}+1}\bar{\mathrm{x}}^{2}-\mu\right),
        \end{aligned}\label{BTZ}
    \end{equation}
    while the sources must satisfy:
    \begin{equation}
        \begin{aligned}
            &T^{\paral\perp}=T^{\paral}_{\mathrm{K}}=T^{\perp}_{\mathrm{K}}=0,\\
            &\tilde{T}^{\perp\perp}=-\tilde{T}^{\paral\paral}=2\mathrm{x}\left(\mathrm{x}^{2}+1\right).
        \end{aligned}
    \end{equation}
    This solution depends on two constants $\mathrm{x}$ and $\mu$.
\end{itemize}

We conclude that for $\theta=0$ the theory reduces to the Riemannian framework of \cite{DjordjevicRiemannianDR5DCS}. Note that, in this limit, both the parallel and the normal components of the EMT may be non-zero, which cannot occur when $\theta\neq 0$. In either case, the sole unknown function is the metric $\Lambda$.

{

\subsection{Additional fields on BTZ background}\label{Sec:BTZ_background}

In this subsection, we examine how the additional gravitational fields behave on a BTZ black hole background, for which
\begin{equation}
    \Lambda=-(\bar{\mathrm{x}}^{2}-\mu),\hspace{4mm}\mu>0.
\end{equation}
We consider the sourced sector with $D\neq0$, $T_{\mathrm K}^{\mu}=0$, $\theta\neq0$, and $\mathcal{Z}\neq0$. We require $\mathrm{x}>0$ and $\theta^2>0$ on the open patches. The patch $0<\bar{\mathrm{x}}<\sqrt{\mu}$ covers the black hole interior. In this region, the temporal and spatial coordinates exchange roles, so $\Lambda>0$ and the solution must lie on the Type-I branch given in Eq.~\eqref{EMT_theta_neq0_1_fields}. By contrast, the patch $\bar{\mathrm{x}}>\sqrt{\mu}$ covers the exterior, where $\Lambda<0$. In this patch, the sign of $\mathrm{x}^{2}+\Lambda\phi^{\perp2}$ determines which of the Type-II, Type-III, and Type-$\mathrm{IV}_{\pm}$ branches in Eqs.~\eqref{EMT_theta_neq0_2_fields}, \eqref{EMT_theta_neq0_3_fields}, and \eqref{EMT_theta_neq0_4_fields} applies.

We next compare the one-sided field limits at the event horizon. Specifically, can the additional fields be written in a common form in terms of $\bar{\mathrm{x}}$ on the two open patches? Since the metric takes the standard black hole form in the $\bar{\mathrm{x}}$ coordinate, one might expect such a representation to exist. Below, we construct it explicitly for the Type-II and Type-III solutions in Eqs.~\eqref{EMT_theta_neq0_2_fields} and \eqref{EMT_theta_neq0_3_fields}. For Type-$\mathrm{IV}_{\pm}$, however, we cannot find a single expression in terms of $\bar{\mathrm{x}}$ that holds for arbitrary choices of the constants.

We begin by examining the fields for the Type-II exterior (\ref{EMT_theta_neq0_2_fields}). The coordinates are then related by
\begin{equation}\label{eq:12-z}
\mathrm{z}=\begin{dcases}
-\arccos(\bar{\mathrm{x}}/\sqrt\mu),&0<\bar{\mathrm{x}}<\sqrt{\mu},\\[2pt]
-\operatorname{arcosh}(\bar{\mathrm{x}}/\sqrt\mu),&\bar{\mathrm{x}}>\sqrt{\mu}.
\end{dcases}
\end{equation}
After applying these transformations, the fields take the same form in the interior and exterior regions:
\begin{equation}\label{eq:12-all}
    \begin{aligned}
        \phi^{\paral}&=\mathrm{K}^{\perp}=0,\hspace{2mm}\phi^\perp=-\frac{\mathrm{x}}{\bar{\mathrm{x}}},\\
        \frac23\left(\frac{\sqrt\mu\,\mathrm{x}}{\bar{\mathrm{x}}}\right)^3
        &=\eta+\frac{2D\bar{\mathrm{x}}}{(2\sqrt\mu+P)\sqrt{|\Lambda|}},\\
        2l\Lambda \mathrm{K}^{\paral}&=-\frac{\sqrt\mu(2\sqrt\mu+P)}{\bar{\mathrm{x}}},\\
        \theta^2&=1+\frac{\mu \mathrm{x}^2}{3\bar{\mathrm{x}}^2}
        +\frac{\eta\bar{\mathrm{x}}}{\sqrt\mu\,\mathrm{x}}.
    \end{aligned}
\end{equation}
Nondegeneracy of the dilaton solution requires \(2\sqrt\mu+P\ne0\). At $2\sqrt\mu+P=0$, Eq.~\eqref{3a1} forces the source to vanish for this pairing. On the positive-dilaton branch, as $\Lambda\to0$,
\[
\mathrm{x}\propto|\Lambda|^{-1/6},\qquad
\theta^2\propto|\Lambda|^{-1/3},\qquad
\Phi^2=O(|\Lambda|^{2/3}).
\]
Thus $\Phi^2$ has a common zero limit at the horizon, where its radial derivative diverges. The torsion invariant $\mathrm{T}_{\mu}\mathrm{T}^{\mu}=\Lambda\mathrm{K}^{\paral2}$ diverges both at the horizon and at the singularity \(\bar{\mathrm{x}}=0\) (see Fig.~\ref{fig:BTZ_matchings}). Positivity of the dilaton on both full open patches is equivalent to the conditions
\begin{equation}
    \eta\geqslant0,\hspace{2mm}\frac{2D}{2\sqrt{\mu}+P}>0.\label{Conds_12}
\end{equation}
These conditions also ensure that \(\theta^{2}>0\).

\begin{figure*}[t]
    \centering
    \color{black}
    \includegraphics[width=0.99\linewidth]{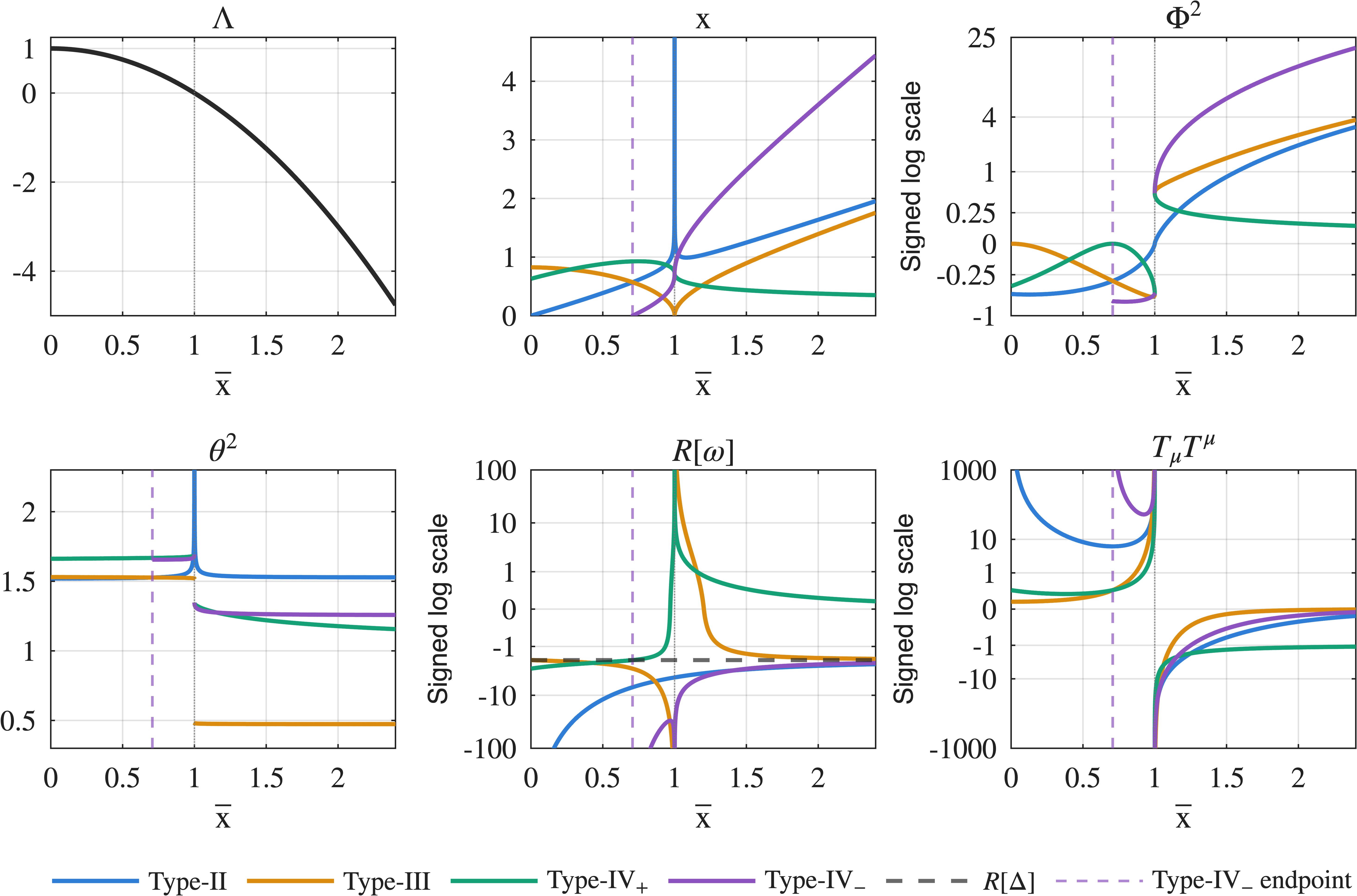}
    \caption{BTZ field profiles from Eqs.~\eqref{eq:12-all}, \eqref{eq:13-all}, \eqref{eq:14-fields}, and \eqref{eq:14-dilaton} with $l=\mu=1$, exterior $\eta=1/4$, and $|D|=1/8$. The exterior value is $P=1/2$ for Type-II, Type-III, and Type-$\mathrm{IV}_{+}$ and $P=-1/2$ for Type-$\mathrm{IV}_{-}$. The Type-$\mathrm{IV}_{\pm}$ matchings use $\tilde D=3P/2$ and $D<0$ in the exterior. All remaining patches use $D>0$. The curvature $R[\omega]$ follows from the last relation in Eq.~\eqref{eq:schwarzschild_invariants}.
    At the dotted horizon $\bar{\mathrm{x}}=1$, the dilaton diverges for Type-II, vanishes for Type-III, and has the same finite nonzero limit for both Type-$\mathrm{IV}_{\pm}$ matchings. Type-II has $\Phi^2\to0$ and finite $R[\omega]$, while $\theta^2$ and $T_\mu T^\mu$ diverge. The other matchings have curvature poles there.
    The violet dashed line marks the Type-$\mathrm{IV}_{-}$ interior endpoint at $\bar{\mathrm{x}}=1/\sqrt{2}$, where $\mathrm{x}\to0$. The dashed gray curvature curve denotes $R[\Delta]$.}
    \label{fig:BTZ_matchings}
\end{figure*}

We now move to the Type-III exterior of Eq.~\eqref{EMT_theta_neq0_3_fields}. The coordinates $\mathrm{z}$ and $\bar{\mathrm{x}}$ are related by
\begin{equation}\label{eq:13-z}
\mathrm{z}=\begin{dcases}
\arcsin(\bar{\mathrm{x}}/\sqrt\mu),&0<\bar{\mathrm{x}}<\sqrt{\mu},\\[2pt]
-\operatorname{arcosh}(\bar{\mathrm{x}}/\sqrt\mu),&\bar{\mathrm{x}}>\sqrt{\mu}.
\end{dcases}
\end{equation}
Unlike in the preceding case, the invariant $\mathrm{x}^{2}+\Lambda\phi^{\perp2}$ changes sign across the horizon. The fields on both sides can be written in the common form
\begin{equation}\label{eq:13-all}
    \begin{aligned}
        \phi^{\paral}&=\mathrm{K}^{\perp}=0,\hspace{2mm}\phi^\perp=\frac{\bar{\mathrm{x}}\mathrm{x}}{\Lambda},\\
        \frac23\left(\frac{\sqrt\mu\,\mathrm{x}}{\sqrt{|\Lambda|}}\right)^3&=\eta+\frac{D\sqrt{|\Lambda|}}{\sqrt\mu\sqrt{|\Lambda|}+\tfrac P2\bar{\mathrm{x}}},\\
        2l\Lambda \mathrm{K}^{\paral}&=\frac{\sqrt\mu P}{\sqrt{|\Lambda|}},\\
        \theta^2&=1+\frac{\mu \mathrm{x}^2}{3\Lambda}+\mathrm{sgn}(\Lambda)\frac{\eta\sqrt{|\Lambda|}}{\sqrt\mu\,\mathrm{x}}.
    \end{aligned}
\end{equation}
The parameter \(P\) appearing on the right-hand side of \eqref{eq:13-all} is the exterior value associated with the Type-III solution (\ref{EMT_theta_neq0_3_fields}). The corresponding Type-I interior solution (\ref{EMT_theta_neq0_1_fields}) instead uses \(-P\). Thus, an exterior parametrized by $(\eta,D,P)$ matches an interior parametrized by $(\eta,D,-P)$.

In the present case, the dilaton may diverge on the hypersurface defined by
\begin{equation}
    \sqrt{|\Lambda|}+\frac{P}{2\sqrt{\mu}}\bar{\mathrm{x}}=0.
\end{equation}
This equation admits one interior root when $P<0$ and one finite exterior root when $-2\sqrt{\mu}<P<0$. For $P\neq0$, positivity of $\mathrm{x}$ throughout both open patches requires
\begin{equation}
    P>0,\qquad\eta\geq0,\qquad\eta+\frac{D}{\sqrt{\mu}}\geq0.
\end{equation}
These conditions also guarantee that $\theta^2>0$ in the interior. Over the entire exterior patch, one must additionally impose
\begin{equation}
    \lim_{\bar{\mathrm{x}}\to\infty}\left(\frac{\mu\mathrm{x}^2}{3|\Lambda|}+\frac{\eta\sqrt{|\Lambda|}}{\sqrt{\mu}\,\mathrm{x}}\right)\leq1.
\end{equation}
In this limit, the right-hand side of the dilaton relation in Eq.~\eqref{eq:13-all} approaches $\eta+D/(\sqrt{\mu}+P/2)$. The bound is sufficient because $\theta^2$ decreases in the exterior as the ratio $\sqrt{\mu}\,\mathrm{x}/\sqrt{|\Lambda|}$ moves monotonically away from its horizon value. When $P=0$, this ratio is constant instead, and the conditions become $\eta+D/\sqrt{\mu}>0$ and
\begin{equation}
    \left|\frac{\mu\mathrm{x}^2}{3|\Lambda|}+\frac{\eta\sqrt{|\Lambda|}}{\sqrt{\mu}\,\mathrm{x}}\right|<1.
\end{equation}
In this case, $\mathrm{K}^{\paral}=0$. For $\eta=-D/(3\sqrt{\mu})$ and $D>0$, Eq.~\eqref{eq:13-all} gives $\theta^2=1$ on both patches, while $\Phi^2$ still jumps at the horizon.

When $P>0$, the dilaton goes to zero at the horizon. If $\eta>0$, it behaves as $\mathrm{x}\propto\sqrt{|\Lambda|}$, with one-sided limits
\begin{equation}
    \lim_{\Lambda\to0^\pm}\Phi^2=\mp\left(\frac{3\eta}{2}\right)^{2/3},\hspace{1mm}\lim_{\Lambda\to0^\pm}\theta^2=1\pm\left(\frac{3\eta}{2}\right)^{2/3}.
\end{equation}
If $\eta=0$, the scaling is instead $\mathrm{x}\propto|\Lambda|^{2/3}$, and $\Phi^2\to0$ and $\theta^2\to1$ from either side. The two Type-III profiles at $\eta=0$ in Fig.~\ref{fig:BTZ_horizon_limits} show these common limits for $P>0$ and the finite jumps for $P=0$. For $P\neq0$, the absolute value of the contorsion norm diverges as $|\Lambda|^{-2}$ (see Fig.~\ref{fig:BTZ_matchings}).

\begin{figure}[tb]
    \centering
    \color{black}
    \includegraphics[width=\linewidth]{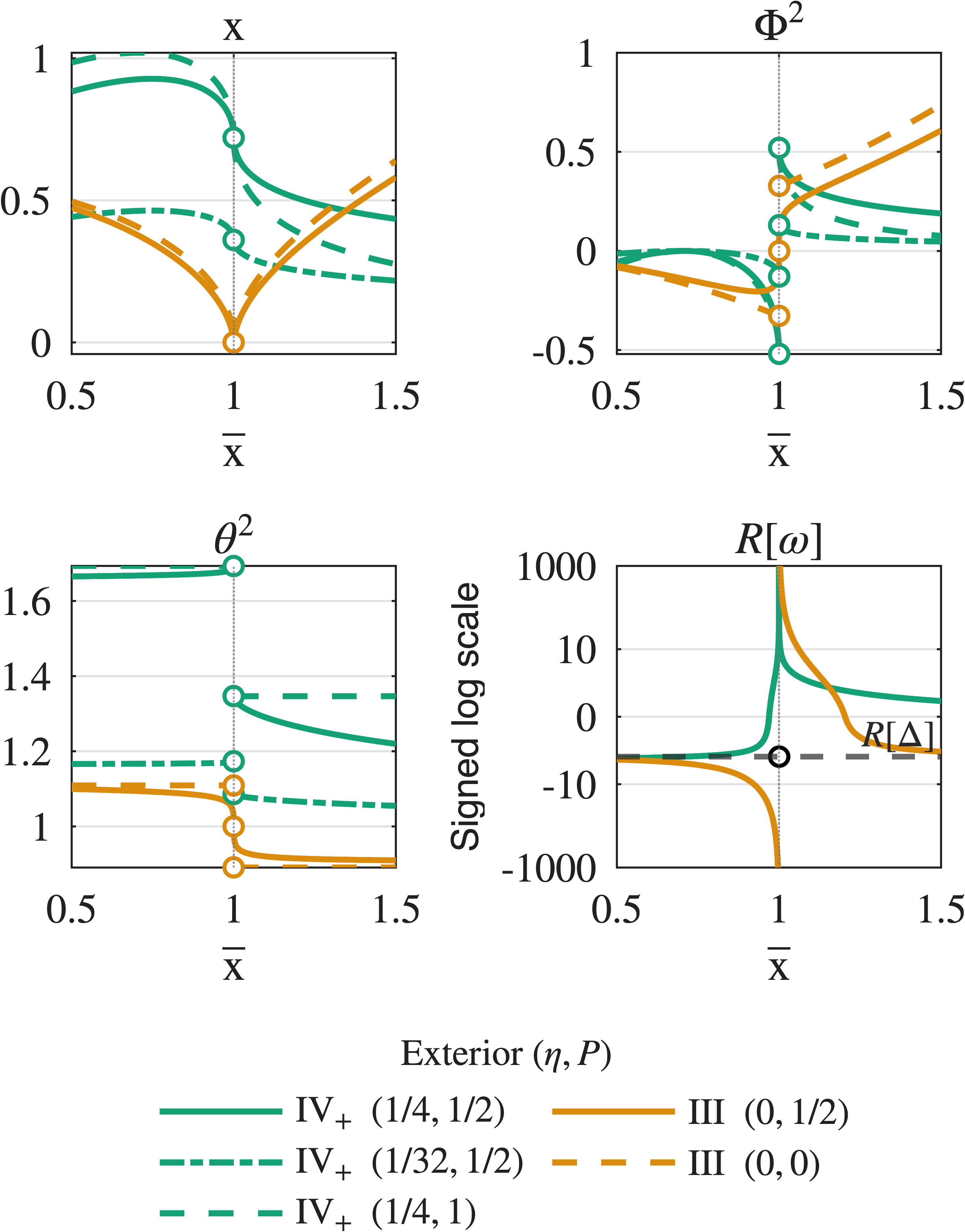}
    \caption{One-sided BTZ horizon profiles from Eqs.~\eqref{eq:13-all}, \eqref{eq:14-fields}, and \eqref{eq:14-dilaton} with $l=\mu=1$. Type-III uses $D=1/8$ on both sides. Type-$\mathrm{IV}_{+}$ uses $D=\eta P$ inside, $D=-\eta P$ outside, and $\tilde D=3P/2$.
    Open circles mark finite limits from either side of the dotted horizon, with a single circle for a common limit. For Type-$\mathrm{IV}_{+}$, the dilaton is continuous and the jump magnitudes in $\Phi^2$ and $\theta^2$ scale as $\eta^{2/3}$. For Type-III with $\eta=0$, the dilaton vanishes at the horizon. The two scalars have common limits for $P>0$ and finite jumps for $P=0$.
    The dashed gray curve $R[\Delta]$ also gives $R[\omega]$ for Type-$\mathrm{IV}_{+}$ at $P=\sqrt{\mu}$ and Type-III at $P=0$. The scalar jumps persist in both of these cases with regular curvature. Coincident curvature curves are drawn once.}
    \label{fig:BTZ_horizon_limits}
\end{figure}

In the final case, the black hole exterior is described by the Type-$\mathrm{IV}_{\pm}$ solution (\ref{EMT_theta_neq0_4_fields}). For $\Lambda>0$, the appropriate coordinate transformation is
\begin{equation}\label{eq:14-z}
\begin{array}{lll}
\text{upper sign }(+):
&\displaystyle \mathrm{z}=\arcsin\frac{\bar{\mathrm{x}}}{\sqrt\mu}-\frac{\pi}{4},
\\[8pt]
\text{lower sign }(-):
&\displaystyle \mathrm{z}=\arcsin\frac{\bar{\mathrm{x}}}{\sqrt\mu}-\frac{3\pi}{4}.
\end{array}
\end{equation}
while when  \(\Lambda<0\), the corresponding relations are
\begin{equation}\label{eq:14-zout}
\mathrm{z}=-\operatorname{arcosh}\frac{\bar{\mathrm{x}}}{\sqrt\mu},\qquad
 e^{\pm\mathrm{z}}=\frac{\bar{\mathrm{x}}\mp\sqrt{-\Lambda}}{\sqrt\mu}.
\end{equation}
With the exception of the dilaton, all fields can be expressed in the $\bar{\mathrm{x}}$ coordinate using a common expression for both sign choices:
\begin{equation}\label{eq:14-fields}
    \begin{aligned}
        \phi^{\paral}&=\mathrm{K}^{\perp}=0,\hspace{2mm}\phi^\perp=\pm\frac{\mathrm{x}}{\sqrt{|\Lambda|}}\frac{\bar{\mathrm{x}}\mp\sqrt{|\Lambda|}}{\bar{\mathrm{x}}\pm\mathrm{sgn}(\Lambda)\sqrt{|\Lambda|}},\\[3pt]
        2l\Lambda \mathrm{K}^{\paral}&=-\frac{2\sqrt\mu(\sqrt\mu-P)}{\bar{\mathrm{x}}\pm\mathrm{sgn}(\Lambda)\sqrt{|\Lambda|}},\\[3pt]
        \theta^2&=1+\frac{[1+\mathrm{sgn}(\Lambda)]\mu \mathrm{x}^2}{3[\bar{\mathrm{x}}\pm\mathrm{sgn}(\Lambda)\sqrt{|\Lambda|}]^2}+\frac{\eta[\bar{\mathrm{x}}\pm\mathrm{sgn}(\Lambda)\sqrt{|\Lambda|}]}{\sqrt\mu\,\mathrm{x}}.
    \end{aligned}
\end{equation}
The constants appearing in Eq.~\eqref{eq:14-fields} belong to the exterior solution. If the exterior is parametrized by $(\eta,P)$, the corresponding interior parameters are $\left(\eta\sqrt{2},-P\sqrt{2}\right)$. The exterior source has $D=\mp\eta P$ in Eq.~\eqref{EMT_theta_neq0_sources}. Matching the sign and normalization of the coefficient $T^{\perp\perp}$ on the two patches gives $D=\pm\eta P$ in the interior. Likewise, the continuity of the dilaton fixes the exterior constant to $\tilde{D}=\frac{3}{2}P$. The resulting horizon limit of $\mathrm{x}$ is well defined from either side:
\begin{equation}\label{eq:14-xh}
    \lim_{\bar{\mathrm{x}}\to\sqrt\mu^\pm}\mathrm{x}^3=\frac{3}{2}\eta.
\end{equation}
Although the dilaton is continuous across the horizon, for generic values of the constants it cannot be represented by a single expression in $\bar{\mathrm{x}}$. Instead, it has the piecewise form
\begin{equation}\label{eq:14-dilaton}
    \begin{array}{ll}
        \displaystyle\frac23\left(\frac{\sqrt\mu\,\mathrm{x}}{\bar{\mathrm{x}}\pm\sqrt\Lambda}\right)^3=\eta\frac{P\bar{\mathrm{x}}\pm \sqrt{\mu\Lambda}}{P\bar{\mathrm{x}}\pm(2\sqrt\mu-P)\sqrt\Lambda},\\[13pt]
        \displaystyle\frac23\left(\frac{\sqrt\mu\,\mathrm{x}}{\bar{\mathrm{x}}\mp\sqrt{-\Lambda}}\right)^3=\frac\eta{2P}\left[3P-\sqrt\mu+\frac{\mu(\sqrt\mu-P)}{(\bar{\mathrm{x}}\mp\sqrt{-\Lambda})^2}\right],
    \end{array}
\end{equation}
with the first line applying to $\Lambda>0$ and the second to $\Lambda<0$. With a Type-$\mathrm{IV}_{+}$ exterior, $\mathrm{x}>0$ and $\theta^2>0$ throughout both open patches if and only if $\eta>0$ and $0<P\leq\sqrt{\mu}$. The interior rational factor permits the wider range $0<P\leq2\sqrt{\mu}$, but the exterior bracket imposes the tighter bound because $\mu/(\bar{\mathrm{x}}-\sqrt{-\Lambda})^2$ becomes arbitrarily large. With a Type-$\mathrm{IV}_{-}$ exterior, $\cos\mathrm{z}$ vanishes at $\bar{\mathrm{x}}=\sqrt{\mu/2}$ in the interior, so the solution is confined to connected intervals that exclude this point (dashed violet line in Fig.~\ref{fig:BTZ_matchings}). For the full exterior and the adjacent interior interval $\sqrt{\mu/2}<\bar{\mathrm{x}}<\sqrt{\mu}$, Eq.~\eqref{eq:14-dilaton} gives $\mathrm{x}>0$ and $\theta^2>0$ precisely for $\eta>0$ together with either $P<0$ or $P\geq\sqrt{\mu}$. A single expression for the dilaton is possible for a special choice of the constants. In particular, setting $P=\sqrt{\mu}$ gives
\begin{equation}
    \mathrm{x}=\left(\frac{3\eta}{2}\right)^{1/3}\frac{\bar{\mathrm{x}}\pm\mathrm{sgn}(\Lambda)\sqrt{|\Lambda|}}{\sqrt\mu}.\label{eq:14-special}
\end{equation}
For this choice, however, the contorsion vanishes as well.

An alternative convention is to require \(T^{\perp\perp}\) to retain the \(1/[\Lambda\sqrt{|\Lambda|}]\) dependence in Eq.~\eqref{EMT_theta_neq0_sources} with the same signed $D$ on both patches. In the interior, this condition fixes \(D=\mp\eta P\), so the interior dilaton equation takes the form
\begin{equation}\label{eq:14-alt-interior}
\frac23\left(\frac{\sqrt\mu\,\mathrm{x}}
{\bar{\mathrm{x}}\pm\sqrt\Lambda}\right)^3
=\frac{\pm\eta(\sqrt\mu-P)\sqrt\Lambda}
{P\bar{\mathrm{x}}\pm(2\sqrt\mu-P)\sqrt\Lambda}.
\end{equation}
Equality of the one-sided dilaton limits then fixes \(\tilde{D}=P/2\) and yields \(\mathrm{x}^3\to0\) at the horizon. This alternative also excludes \(P=\sqrt\mu\), because at that value the dilaton equations on both sides force \(\mathrm{x}\) to vanish identically, which lies outside the assumed branch. For the upper sign in this alternative, $\mathrm{x}>0$ and $\theta^2>0$ on both full open patches require $\eta>0$ and $0<P<\sqrt{\mu}$. The main convention also admits the endpoint $P=\sqrt{\mu}$, which gives Eq.~\eqref{eq:14-special}. For the lower sign in the alternative convention, the full exterior and the same interior interval are admissible for $\eta>0$ together with either $P<0$ or $P>\sqrt{\mu}$. The two conventions impose distinct branchwise matching conditions, and the field equations on the individual open patches do not determine which convention to use.

Under the main matching convention for Eq.~\eqref{EMT_theta_neq0_4_fields}, the field \(\theta^2\) experiences a finite jump
\begin{equation}
    \lim_{\Lambda\to0^+}\theta^2-\lim_{\Lambda\to0^-}\theta^2=\frac23\left(\frac{3\eta}{2}\right)^{2/3}.
\end{equation}
The jump cannot vanish because \(\eta\neq0\) on this branch. Fig.~\ref{fig:BTZ_horizon_limits} shows how the scalar jumps decrease with $\eta$ and remain finite when $P=\sqrt{\mu}$ makes $R[\omega]$ regular. In the alternative convention the term proportional to $\eta/\mathrm{x}$ in $\theta^2$ diverges as $\mathrm{x}\to0$. In solution \eqref{eq:14-special}, all fields are expressed in terms of a single function on both sides of the horizon. Requiring \(\mathrm{x}>0\) in that solution throughout both full open patches amounts to selecting the plus sign and taking \(\eta>0\).
}

\subsection{Comparison of the background metrics}

For the BTZ matchings considered here, the same metric admits three distinct limits of the internal radius $l\mathrm{x}$ at the horizon. It diverges for a Type-II exterior, vanishes for Type-III, and approaches a common finite value from the two sides for either Type-$\mathrm{IV}_{\pm}$ exterior under the first matching convention (see Eq.~\eqref{eq:14-dilaton} and Fig.~\ref{fig:BTZ_matchings}). Equation~\eqref{eq:14-xh} fixes this finite value in terms of $\eta$. The source in Eq.~\eqref{EMT_theta_neq0_sources} fixes the stress trace through $D$, and the trace diverges at the horizon in all these cases. The parameter $P$ enters the contorsion (see Eq.~\eqref{eq:14-fields}) and changes the allowed range of the fields. At $P=\sqrt{\mu}$ the contorsion vanishes in the Type-$\mathrm{IV}_{\pm}$ solution \eqref{eq:14-special}. The jumps in $\Phi^2$ and $\theta^2$ nevertheless persist at finite $\eta$, as shown in Fig.~\ref{fig:BTZ_horizon_limits}.

On the static AdS background, the positivity conditions in Eqs.~\eqref{eq:ads_cosh_bound} and \eqref{eq:ads_exp_bound} allow Type-II and Type-$\mathrm{IV}_{\pm}$ fields to extend over the entire spatial line. For Type-II with $D>0$, this requires $|P|\leq2$ together with the bound on $\eta$ obtained from the limiting value $D/(1+|P|/2)$ of the left-hand side of Eq.~\eqref{eq:ads_cosh_bound} at spatial infinity. The plotted $P=3$ solution reaches a pole at $\bar{\mathrm{x}}=-2/\sqrt{5}$, where $2\sqrt{1+\bar{\mathrm{x}}^2}+P\bar{\mathrm{x}}$ in Eq.~\eqref{eq:ads_cosh_fields} vanishes. At this pole as the dilaton and $\theta^2$ diverge while the Riemann--Cartan scalar $R[\omega]$ remains finite. Equation~\eqref{eq:ads_sinh_bounds} can admit both Type-III half-lines for the same constants. The dilaton then vanishes and $R[\omega]$ diverges at the origin, which prevents a regular continuation between them. Figs.~\ref{fig:AdS_profiles} and \ref{fig:ds_ads_parameter_space} show the field behavior and the corresponding bounds.

On the expanding de Sitter background, the zeros of $\cos\mathrm{z}(t)$, with $\mathrm{z}(t)$ defined in Eq.~\eqref{eq:ds_coordinates}, appear at the times $t_n$ in Eq.~\eqref{eq:ds_cos_zeros} and divides the Type-I solution into open epochs. The positivity conditions in Eq.~\eqref{eq:ds_time_bound} determine which epochs are admissible in full. Admitting every sufficiently late epoch requires $\eta=0$ and $D>0$. For $P\neq0$, the last zero of the dilaton denominator $Ht-\tfrac P2\sin\mathrm{z}(t)$ in Eq.~\eqref{eq:ds_fields} sets the past cutoff of this sequence and generically gives a dilaton pole. With the same $\eta$ and $D$, $P=0$ admits all epochs. At a generic cosine zero, the internal sphere collapses and $R[\omega]$ diverges, while $R[\Delta]=2H^2$ remains constant. If the cosine and the denominator vanish together at an admissible endpoint with $P=2(-1)^nHt_n$, Eq.~\eqref{eq:ds_rc_curvature} gives the finite limit $R[\omega]\to H^2-l^{-2}$, and the sphere still collapses. The allowed range for the epoch $t_0<t<t_1$ is shown in Fig.~\ref{fig:ds_ads_parameter_space}, and the field profiles for the massive scalar example are displayed in Fig.~\ref{fig:Polja_RSF}.

The Minkowski metric admits both spacelike and timelike Killing translations, so we can compare cosmological and static solutions on the same flat background. Equations~\eqref{eq:mink_cos_bound} and \eqref{eq:mink_cos_curvature} give a sequence of complete open Type-I epochs for $\eta=0$, $D>0$, and $|P|\leq2$. The exceptional cancelation in $R[\omega]$ at fixed $P=\pm2$ occurs at every other cosine zero, where the dilaton denominator $1-\tfrac P2\sin(\tau/l)$ in Eq.~\eqref{eq:mink_cos_fields} also vanishes. In the static case, Type-II with $P=0$, for which the dilaton denominator $1-\tfrac P2\sinh(r/l)$ in Eq.~\eqref{eq:mink_cosh_fields} is unity, can cover the full spatial line with bounded $R[\omega]$. When both Type-III half-lines are admitted in full, they meet at a curvature singularity at $r=0$. The full-line Type-$\mathrm{IV}_{\pm}$ solutions have unbounded curvature at one spatial end, where $e^{\mp r/l}$ in Eq.~\eqref{eq:mink_exp_fields} diverges. Figs.~\ref{fig:minkowski_parameter_space} and \ref{fig:Minkowski_profiles} show how the bounds from Eqs.~\eqref{eq:mink_cosh_bound}--\eqref{eq:mink_exp_bound} restrict the spatial domain, even though the metric is flat and the stress trace is constant.

The Schwarzschild matchings reproduce the three BTZ dilaton limits, as shown in Fig.~\ref{fig:Schwarzschild_matchings}. The Type-II tuning $P=-1/\bar{\mathrm{x}}_{\mathrm H}$, where $\bar{\mathrm{x}}_{\mathrm H}$ is the horizon location in Eq.~\eqref{eq:schwarzschild_metric}, admits a sourced matching with opposite signs of $D$ on the two sides, as required by the dilaton denominators in Eq.~\eqref{eq:schwarzschild_12_tuned}. The dilaton divergence is stronger than in the untuned solution, and $R[\omega]$ remains finite with a jump in $\Phi^2$ (see Eqs.~\eqref{eq:schwarzschild_12_tuned_limits} and \eqref{eq:schwarzschild_12_tuned_jump}). The Type-$\mathrm{IV}_{+}$ exterior can extend to infinity in BTZ, whereas on Schwarzschild, it terminates at a finite radius under either matching convention (see Eqs.~\eqref{eq:schwarzschild_14_upper_cutoff} and \eqref{eq:schwarzschild_14_alt}). The lower sign on Schwarzschild can cover both complete open patches under Eq.~\eqref{eq:schwarzschild_14_lower_bounds}. Fig.~\ref{fig:schwarzschild_parameter_space} also shows how the finite-radius interior bound and the asymptotic exterior bound restrict Type-III (see Eqs.~\eqref{eq:schwarzschild_13_in_bound} and \eqref{eq:schwarzschild_13_out_bound}). In the complete Schwarzschild exteriors, the stress trace in Eq.~\eqref{eq:schwarzschild_invariants} tends to the Minkowski value $-6k\pi^2D/l^2$ as the two-dimensional metric approaches flat spacetime.

In conclusion, Eqs.~\eqref{EMT_theta_neq0_1_fields}--\eqref{EMT_theta_neq0_4_fields} show how the four types of solutions determine the possible limits of the internal radius. For Type-I, the sphere collapses whenever an admissible patch reaches a zero of $\cos\mathrm{z}$ with a finite dilaton bracket. In de Sitter and cosmological Minkowski, successive admissible epochs give repeated collapses, which are generically sudden-like torsion singularities. At the exceptional coincident zeros, the sphere still collapses and $R[\omega]$ remains finite. For Type-II, a zero of the dilaton denominator reached at finite $\mathrm{z}$ from an admissible side gives a divergence of both $\mathrm{x}$ and $\theta^2$. This occurs at the BTZ and Schwarzschild horizons and can also occur away from any horizon, as in the AdS solution with $P=3$. For Type-III, positivity of $\theta^2$ bounds $\lvert\mathrm{x}/\sinh\mathrm{z}\rvert$, so the dilaton vanishes when an admissible patch reaches $\mathrm{z}=0$. This occurs at the horizons in the BTZ and Schwarzschild matchings and at the origin for the AdS and static Minkowski half-lines that reach it. For Type-$\mathrm{IV}_{\pm}$, the bracket in Eq.~\eqref{EMT_theta_neq0_4_fields} remains finite at a horizon reached at finite $\mathrm{z}$. The two matching conventions used for BTZ and Schwarzschild give a common positive dilaton limit and a vanishing one, respectively. In all four types, the stress trace $T^\mu{}_\mu=-6k\pi^2D/(l^2\sqrt{|\Lambda|})$ diverges at a Killing horizon for $D\neq0$, independently of the dilaton limit and the behavior of $R[\omega]$. In the sector with vanishing contorsion current, the source constraint in Eq.~\eqref{EMT_theta_neq0_sources} enforces this divergence even when the two-dimensional metric extends smoothly across the horizon. We interpret it as a condensation of matter stress at the horizon induced by the coupling to the non-vanishing torsion. At spatial infinity it tends to zero in BTZ and AdS and to the nonzero value $-6k\pi^2D/l^2$ in the complete Schwarzschild and static Minkowski solutions.


\section{Adding matter minimally coupled to gravity}\label{Sec:Full_DR5DCS:adding_matter}

In this section, we examine how various matter fields couple to gravity. The fields are assumed to be minimally coupled, and therefore the matter Lagrangian takes the form $\mathcal{L}_{\mathrm{M}}=\mathcal{L}_{\mathrm{M}}\left(g^{\mu\nu},\omega_{\mu},\phi_{r},\tilde{\nabla}_{\mu}\phi_{r}\right)$. The set $\phi_{r}$ denotes the complete matter sector of the theory. The notation used for each type of matter field follows the conventions summarized in Tab.~\ref{tab:placeholder_1}.
\begin{table}[h]
    \begin{tabular}{c|c|c}
        Field & Label & Additional fields\\\hline
        Real scalar field & $F$ & /\\
        Complex scalar field & $f$ & $f\equiv Fe^{i\gamma}$\\
        U(1) gauge field & $\mathcal{A}$ & $\mathcal{F}_{\mu\nu}\equiv\partial_{\mu}\mathcal{A}_{\nu}-\partial_{\nu}\mathcal{A}_{\mu}$\\
        Spinor field & $\psi$ & $\psi=\begin{pmatrix}
        \varphi e^{i\alpha} &\chi e^{i\beta}\end{pmatrix}^{T}$\\
        Ideal fluid & $u^{\mu}$ & $\rho$, $p$
    \end{tabular}
    \caption{Field content}
    \label{tab:placeholder_1}
\end{table}

We begin by examining configurations in which a single field is present. Next, we consider the localization of the $U(1)$ symmetry, which leads to scalar electrodynamics. We then turn to ideal fluid hydrodynamics. In all of these cases, the contorsion current $T^{\mu}_{\mathrm{K}}$ vanishes, so the energy-momentum tensor (EMT) is the only remaining source. When $\theta$ is set to zero, the theory reduces to its purely Riemannian sector, as described in the previous section. We examine the Riemannian solutions for pure electrodynamics and otherwise focus on configurations with a non-vanishing $\theta$ field. In the latter sector, the sourced solutions considered here are characterized by $T_{\mathrm{K}}^{\mu}=0$, $\theta\neq0$, and $\mathcal{Z}\neq0$ (corresponding to the first four entries in Tab.~\ref{tab:placeholder}). Throughout this section we take $k>0$.

After eliminating the additional gravity-related fields, the full set of gravitational equations of motion simplifies to Eqs.~\eqref{EMT_theta_neq0_sources}. Hence, the EMT is entirely determined in terms of the single metric function $\Lambda$. To obtain a complete description, these equations must be supplemented by the equations of motion for the matter fields. The contorsion can vanish for $D\neq0$, as in the tuned solution \eqref{eq:14-special}.

\subsection{Real scalar field theory}\label{Sec:RSF}
A free massless scalar cannot source the branch with $D\neq0$ and $\theta\neq0$. For that reason we investigate a more general theory with an arbitrary scalar potential. In other words, we investigate the interacting scalar field theories within this subsection. Therefore, the action for the real scalar field, minimally-coupled to gravity, is given by:
\begin{equation}
    S_{\mathrm{RSF}}=-\int\diff^{2}x\sqrt{-g}\left[\frac{1}{2}\left(\nabla F\right)^{2}+V[F]\right],\label{action_RSF}
\end{equation}
where $V[F]$ is the scalar potential. The variation with respect to the metric gives the following energy-momentum tensor:
\begin{equation}
    T_{\mu\nu}=\partial_{\mu}F\partial_{\nu}F-\left[\frac{1}{2}\left(\nabla F\right)^{2}+V[F]\right]g_{\mu\nu},\label{RSF_EMT}
\end{equation}
which, after applying the symmetric ansatz of App.~\ref{App:Sim_ansatz}, more precisely Eq.~(\ref{2-form_ansatz}), reduces to:
\begin{align}
    l^{2}T^{\perp\perp}&=\frac{1}{2}\left(\frac{\diff F}{\mathrm{d\bar{x}}}\right)^{2}+\frac{l^{2}}{\Lambda}V[F],\label{RSE_EMT_perp_perp}\\
    l^{2}T^{\paral\paral}&=\frac{1}{2}\left(\frac{\diff F}{\mathrm{d\bar{x}}}\right)^{2}-\frac{l^{2}}{\Lambda}V[F],\label{RSE_EMT_paral_paral}
\end{align}
where we have employed the $\bar{\mathrm{x}}$ coordinate defined in Eq.~(\ref{metrika_standard}). The equation of motion for the scalar field is:
\begin{equation}
    \Box F=\frac{\diff V}{\diff F}\equiv V'[F]\hspace{2mm}\Longrightarrow\hspace{2mm}\frac{\diff}{\mathrm{d\bar{x}}}\left(\Lambda\frac{\diff F}{\mathrm{d\bar{x}}}\right)+l^{2}V'[F]=0.\label{RSE_F_Eq}
\end{equation}

Using the conditions for sources (\ref{EMT_theta_neq0_sources}) together with the expressions (\ref{RSE_EMT_perp_perp}) and (\ref{RSE_EMT_paral_paral}) we arrive at the following two equations:
\begin{equation}
    V[F]=\frac{3k\pi^{2}D}{l^{2}}\frac{1}{\sqrt{|\Lambda|}},\hspace{2mm}\left(\frac{\diff F}{\mathrm{d\bar{x}}}\right)^{2}=\frac{6k\pi^{2}D}{\Lambda}\frac{1}{\sqrt{|\Lambda|}}.\label{qqqq}
\end{equation}
It is obvious that $V=0$ implies $D=0$, in other words, the complete vanishing of the EMT. For that reason we must have a non-vanishing scalar potential. Using Eq.~(\ref{qqqq}), Eq.~(\ref{RSE_F_Eq}) is automatically satisfied. With the help of these equations, all relevant physical quantities are expressed in terms  of $F$ as follows:
\begin{equation}
    \begin{aligned}
        \diff s^{2}&=\frac{1}{V}\left[\left(\frac{3k\pi^{2}D}{l^{2}}\right)^{2}\frac{\diff t^{2}}{|V|}-\frac{1}{2}\diff F^{2}\right],\\
        R&=8V\sqrt{|V|}\frac{\diff^{2}}{\diff F^{2}}\left(\frac{1}{\sqrt{|V|}}\right),\hspace{2mm}\mathrm{z}=\pm\int\frac{\diff F}{\sqrt{2l^{2}|V|}},\\
        \kappa&=\sqrt{2}\frac{6k\pi^{2}|D|}{l^{2}}\left|\frac{\diff}{\diff F}\left(\frac{1}{\sqrt{|V|}}\right)\right|_{\mathrm{H}}.
    \end{aligned}\label{RSE_gen_sol}
\end{equation}
The last equation in Eq.~(\ref{RSE_gen_sol}) represents an expression for surface gravity if the horizon exists. From the first expression, we conclude that, if the horizon exists, it is given by $|V[F_{H}]|=\infty$.

For the Minkowski solutions presented in Sec.~\ref{sec:Minkowski_fields}, Eq.~\eqref{qqqq} yields $V[F]=3k\pi^2D/l^2$. The Minkowski case therefore amounts to introducing a cosmological constant within the framework of real scalar field theory. In the cosmological case, the potential must be positive and $D>0$; in the static case, the potential must be negative and $D<0$. The static sign allows the Type-$\mathrm{IV}_{\pm}$ family on the full line, provided its positivity bounds \eqref{eq:mink_exp_bound} are satisfied, whereas the full-line Type-II family requires $D>0$ (see Eq.~\eqref{eq:mink_cosh_bound}).

\subsubsection{Massive real scalars}

Let us now analyze the free real scalar field theory, defined by $V[F]=\frac{1}{2}m^{2}F^{2}$. Since $\Lambda>0$, we redefine coordinate (\ref{z-koordinata}) by taking $\tau = l\mathrm{z}$ as the new time coordinate, and defining the spatial coordinate as $r = 2mlt$. The solution is a de Sitter spacetime:
\begin{equation}
    \Lambda=(2ml)^{2}e^{4m\tau},\hspace{2mm}F=\pm\sqrt{\frac{3k\pi^{2}D}{(ml)^{3}}}e^{-m\tau}.\label{qqqq1}
\end{equation}
The curvature is $R=8m^{2}$, meaning that the de Sitter radius is $1/(2m)$. After placing Eq.~(\ref{qqqq1}) into the Type-I solution (\ref{EMT_theta_neq0_1_fields}) we arrive at the following final solution for the free scalar field theory:
\begin{equation}
    \begin{aligned}
        \diff s^{2}&=-\diff\tau^{2}+e^{4m\tau}\diff r^{2},\hspace{2mm}F=\pm\sqrt{\frac{3k\pi^{2}D}{(ml)^{3}}}e^{-m\tau},\\
        \mathrm{x}&=\cos{\frac{\tau}{l}}\left[\frac{3}{2}\left(\frac{D\cos{\frac{\tau}{l}}}{2mle^{2m\tau}-\frac{P}{2}\sin{\frac{\tau}{l}}}+\eta\right)\right]^{\frac{1}{3}},\\
        l\mathrm{K}^{\paral}&=\left[1+\frac{1}{2ml}\tan{\frac{\tau}{l}}-\frac{P}{8(ml)^{2}}\frac{e^{-2m\tau}}{\cos{\frac{\tau}{l}}}\right]e^{-2m\tau},\\
        \phi^{\paral}&=\mathrm{K}^{\perp}=0,\hspace{2mm}\phi^{\perp}=\frac{\mathrm{x}}{2ml}\tan{\frac{\tau}{l}}e^{-2m\tau},\\
        \theta^{2}&=1+\frac{1}{3}\left(\frac{\mathrm{x}}{\cos{\frac{\tau}{l}}}\right)^{2}+\eta\frac{\cos{\frac{\tau}{l}}}{\mathrm{x}}.
    \end{aligned}\label{Full_DR5DCS:RSF_gen_sol}
\end{equation}

\begin{figure*}[hptb]
    \centering
    \includegraphics[width=0.99\linewidth]{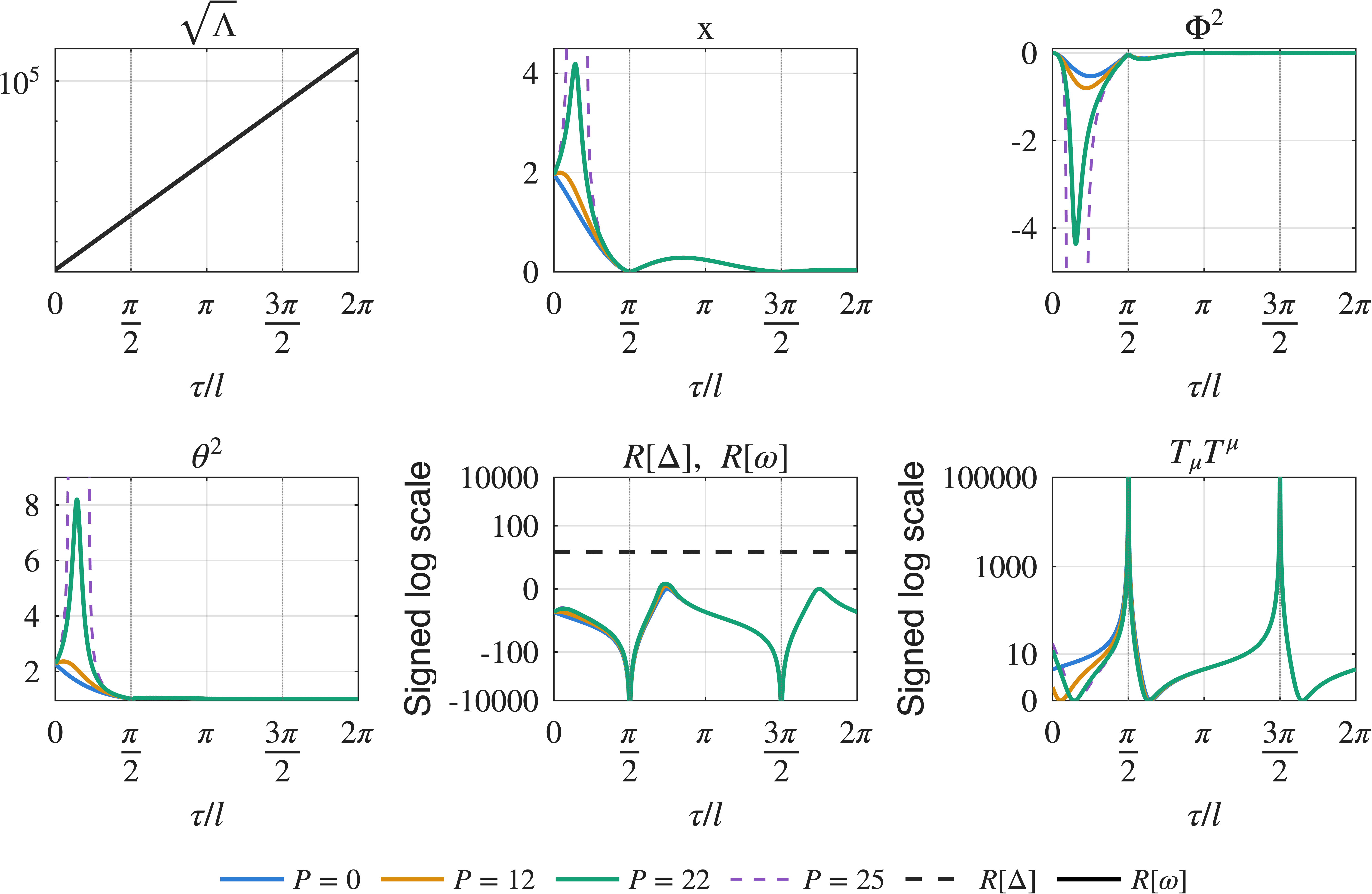}
    \caption{Field profiles for the massive real scalar solution with \(m=l=1\), \(D=10\), and \(\eta=0\), for \(P=0,12,22,25\). The radial direction expands throughout the plotted interval, while the internal radius \(l\mathrm{x}\) vanishes at the epoch boundaries \(\cos(\tau/l)=0\), indicated by vertical dotted lines. The peak internal radius decreases in successive complete epochs. The thin dashed purple profiles with \(P=25>P_{\mathrm{max}}\) are shown to illustrate why this value is excluded when every positive-time epoch must be admitted in full. The dilaton diverges at \(\tau/l\simeq0.290\) and \(0.691\), and \(\mathrm{x}>0\) fails between the two poles. At the epoch boundaries, \(R[\omega]\) and \(T_\mu T^\mu\) diverge while \(R[\Delta]=8m^2\) remains constant. The gray dashed curve denotes \(R[\Delta]\), and the colored curves denote \(R[\omega]\). The \(\sqrt{\Lambda}\) panel uses a logarithmic scale, and the curvature and torsion panels use signed logarithmic scales.}
    \label{fig:Polja_RSF}
\end{figure*}

{

Although the metric is that of de Sitter spacetime and thus allows the coordinate $\tau$ to range over the entire real line, one must first examine the behavior of the remaining fields before concluding that this is actually admissible. The real line is partitioned into infinitely many intervals, called epochs, by successive zeros of $\cos(\tau/l)$ lying $\pi l$ apart. We require $\mathrm{x}>0$ at regular intervals since $l\mathrm{x}$ is the radius of the internal $\mathbb{S}^{3}$ in the five-dimensional theory. From Eqs.~\eqref{Full_DR5DCS:RSF_gen_sol}, it follows that positivity in every sufficiently late epoch requires $\eta=0$. For nonzero $\eta$, only alternating epochs are admissible at sufficiently late times. We therefore set $\eta=0$. Then the internal volume is proportional to
\begin{equation}
    \mathrm{x}^{3}=\frac{3D}{2}\frac{\cos^{4}(\tau/l)}{2mle^{2m\tau}-\frac{P}{2}\sin(\tau/l)}.
\end{equation}
For $D>0$, positivity of $\mathrm{x}$ requires a positive denominator away from the cosine zeros. For $P\neq0$, there are infinitely many negative-time roots $\tau_n$ of
\begin{equation}
    2mle^{2m\tau_{n}}-\frac{P}{2}\sin\frac{\tau_{n}}{l}=0,\label{oo1}
\end{equation}
and only finitely many positive-time roots. We select the portion extending to arbitrarily late times by taking $\tau$ greater than the largest root of Eq.~\eqref{oo1}, with the cosine zeros excluded from its regular intervals. This gives a $P$-dependent past endpoint $\tau=\tau_{P}$, generically with $\mathrm{x}\to+\infty$. A simple denominator zero gives $\mathrm{x}\propto|\tau-\tau_n|^{-1/3}$, while a double zero gives $\mathrm{x}\propto|\tau-\tau_n|^{-2/3}$. If the endpoint also satisfies $\cos(\tau_n/l)=0$, the numerator removes the divergence and $\mathrm{x}\to0$ instead; for example, $P=4ml e^{\pi ml}$ gives the largest root $\tau_n=\pi l/2$. At a coincident zero, Eq.~\eqref{eq:ds_rc_curvature} of Sec.~\ref{sec:dS_fields} with $H=2m$ gives \[\lim_{\tau\to\tau_n}R[\omega]=4m^2-\frac{1}{l^{2}}.\] for the Riemann-Cartan curvature. When $P=0$, the denominator is positive for all $\tau$, and there is no finite past endpoint of this type.

If the denominator is to have no zeros for $\tau\ge0$, both an upper and a lower bound on $P$ are needed. The upper threshold is
\begin{equation}
    P_{\mathrm{max}}=4ml\sqrt{1+\left(2ml\right)^{2}}e^{2ml\arctan\frac{1}{2ml}}.
\end{equation}
The corresponding parameter range and time domain are
\begin{equation}
    \eta=0,\hspace{2mm}D>0,\hspace{2mm}-e^{2\pi ml}P_{\mathrm{max}}<P<P_{\mathrm{max}},\hspace{2mm}\tau\ge0.
\end{equation}
At either threshold a double denominator zero appears at positive time, even though its sign does not change there. Crossing a threshold produces a bifurcation of the zeros. Therefore, if $P$ is outside of these bounds, the time must be cut-off at $\tau_{P}>0$. The same construction is given in App.~\ref{sec:dS_fields}, see Eqs.~\eqref{eq:ds_fields}--\eqref{eq:ds_rc_curvature}, with $H=2m$ and the values of $P$ and $D$ divided by $2ml$ to account for the normalization of the Killing vector. The upper left panel of Fig.~\ref{fig:ds_ads_parameter_space} shows the bounds for the single open epoch $t_0<t<t_1$. The upper bound in this panel can be saturated since the denominator vanishes at the initial boundary of the open epoch. Fixed $P$, $D$ set the amplitudes through $\mathrm{x}\propto D^{1/3}$ and $F\propto D^{1/2}$, whereas $P$ changes the internal evolution and its admissible time domain. The two-dimensional metric and its Riemannian scalar $R[\Delta]=8m^2$ are independent of $D$ and $P$. The Riemann--Cartan scalar $R[\omega]$ depends on $P$.

Note that the parallel component of contorsion exhibits many poles in time, in particular whenever $\tau_{n}=(2n+1)\frac{\pi}{2}l$ the $\cos\frac{\tau}{l}$ vanishes leading to a divergence, provided the denominator in $\mathrm{x}^{3}$ is nonzero there. All other functions remain finite at these instants, although their derivatives need not remain finite, as is illustrated in Fig.~\ref{fig:Polja_RSF}. This situation can be interpreted as a sequence of torsion singularities on the regular two-dimensional de Sitter metric. Specifically, in this setup the parallel component of the contorsion, and subsequently, the torsion invariant $T_{\mu}T^{\mu}$ becomes divergent. At these generic cosine zeros, $R[\omega]$ has a double pole. Analogous sudden singularities have been analyzed in various gravitational theories \cite{Barrow2004,deHaro2023}.

In the five-dimensional theory, the line element takes the form
\begin{equation}
    \mathrm{d}s^{2}=-\mathrm{d}\tau^{2}+e^{4m\tau}\mathrm{d}r^{2}+l^{2}\mathrm{x}^{2}(\tau)\mathrm{d}\Omega_{3}^{2}.
\end{equation}
It is apparent that the spatial sector displays two distinct types of evolution. The de Sitter radial direction expands exponentially in time, whereas the $\mathbb{S}^{3}$ component undergoes oscillations between the big bang and big crunch events, with its maximum radius in successive complete epochs decreasing progressively as time advances. For generic $P\neq0$, the initial epoch begins at the $P$-dependent boundary of infinite internal volume described above. Both this boundary and the internal-collapse events are singular in the five-dimensional metric.
}

\subsection{Spinor field theory}\label{Sec:Spinor_field_theory}

In this subsection, we investigate how matter composed of Dirac spinor fields influences the gravitational equations of motion. We employ the symmetric Dirac action presented in App.~\ref{App:Spinor} and defined in Eq.~(\ref{Dirakovo_dejstvo}). For convenience we rewrite it here:
\begin{equation}
    S_{D}=-\int\diff^{2}x\sqrt{-g}\left[\frac{1}{2}\bar{\psi}\gamma^{\mu}\tilde{\nabla}_{\mu}\psi-\frac{1}{2}\tilde{\nabla}_{\mu}\bar{\psi}\gamma^{\mu}\psi-V\left[\sigma\right]\right],\label{S_D}
\end{equation}
where $V\left[\sigma\right]$ denotes the spinor potential, and we denote the bilinear invariant by $\sigma=\bar{\psi}\psi$. For a free massive spinor field one has $V[\bar{\psi}\psi]=m\bar{\psi}\psi$, while the Lorentz-covariant derivatives take the form:
\begin{equation}
    \tilde{\nabla}_{\mu}\psi=\left(\partial_{\mu}+\omega_{\mu}\frac{\sigma_{3}}{2}\right)\psi,\hspace{5mm}\tilde{\nabla}_{\mu}\bar\psi=\partial_{\mu}\bar{\psi}-\bar{\psi}\frac{\sigma_{3}}{2}\omega_{\mu}.
\end{equation}
Further details regarding the spinor conventions are provided in App.~\ref{App:Spinor}. Since $\omega_{\mu}=\Delta_{\mu}+\mathrm{K}_{\mu}$, the covariant derivatives contain the contorsion. Varying the action with respect to the contorsion yields:
\begin{equation}
    T^{\mu}_{\mathrm{K}}=\frac{1}{2}\bar{\psi}\left\{\frac{\sigma_{3}}{2},\gamma^{\mu}\right\}\psi\hspace{5mm}\Longrightarrow\hspace{5mm}T^{\mu}_{\mathrm{K}}=0,\label{DD1}
\end{equation}
where the anticommutator manifestly vanishes because $\gamma^{\mu}$ is a linear combination of $i\sigma_{1}$ and $\sigma_{2}$. The spin-connection contributions to the action thus cancel off shell. Consequently, the contorsion current is zero even in the presence of minimally coupled Dirac spinors, in agreement with the statement made at the beginning of this section. Variation with respect to the metric and the Dirac field then produces the following EMT of the Dirac field and the usual Dirac equation of motion:
\begin{equation}
    \begin{aligned}
        T_{\mu\nu}&=\frac{1}{4}\bigg{[}\bar{\psi}\gamma_{\mu}\tilde{\nabla}_{\nu}\psi+\bar{\psi}\gamma_{\nu}\tilde{\nabla}_{\mu}\psi\\
        &\hspace{6mm}-\left(\tilde{\nabla}_{\mu}\bar{\psi}\right)\gamma_{\nu}\psi-\left(\tilde{\nabla}_{\nu}\bar{\psi}\right)\gamma_{\mu}\psi\bigg{]}\\
        &-g_{\mu\nu}\bigg{[}\frac{1}{2}\bar{\psi}\gamma^{\rho}\tilde{\nabla}_{\rho}\psi
        -\frac{1}{2}\left(\tilde{\nabla}_{\rho}\bar{\psi}\right)\gamma^{\rho}\psi-V[\sigma]\bigg{]},\\
        &\bigg{(}\gamma^{\mu}\nabla_{\mu}-V'\left[\sigma\right]\bigg{)}\psi=0.
    \end{aligned}\label{EMT_EoM_Dirac}
\end{equation}

We first solve the Dirac equation using the symmetric spinor ansatz from Eq.~\eqref{ansatz_spinor}. On a static patch with $\Lambda<0$, the Dirac equation in Eq.~(\ref{EMT_EoM_Dirac}) simplifies, upon separating its real and imaginary parts, to the following four equations:
\begin{align}
    &\frac{\mathrm{d}}{\mathrm{d}\bar{x}}\ln\left(\varphi(-\Lambda)^{\frac{1}{4}}\right)=\frac{lV'\left[\sigma\right]}{\sqrt{-\Lambda}}\frac{\chi}{\varphi}\sin(\beta-\alpha),\label{DD3}\\
    &\frac{\mathrm{d}}{\mathrm{d}\bar{x}}\ln\left(\chi(-\Lambda)^{\frac{1}{4}}\right)=\frac{lV'\left[\sigma\right]}{\sqrt{-\Lambda}}\frac{\varphi}{\chi}\sin(\beta-\alpha),\label{DD4}\\
    &\frac{\mathrm{d}\alpha}{\mathrm{d}\bar{\mathrm{x}}}=-\frac{lV'\left[\sigma\right]}{\sqrt{-\Lambda}}\frac{\chi}{\varphi}\cos(\beta-\alpha),\label{DD5}\\
    &\frac{\mathrm{d}\beta}{\mathrm{d}\bar{\mathrm{x}}}=\frac{lV'\left[\sigma\right]}{\sqrt{-\Lambda}}\frac{\varphi}{\chi}\cos(\beta-\alpha).\label{DD6}
\end{align}

Expressing this system in terms of the coordinate $\mathrm{z}$ from Eq.~(\ref{z-koordinata}), we obtain:
\begin{align}
    &\frac{\mathrm{d}\alpha}{\mathrm{dz}}=lV'[\sigma]\frac{\chi}{\varphi}\cos(\beta-\alpha),\\
    &\frac{\mathrm{d}\beta}{\mathrm{dz}}=-lV'[\sigma]\frac{\varphi}{\chi}\cos(\beta-\alpha),\\
    &\frac{\mathrm{d}}{\mathrm{dz}}\left(\frac{\varphi}{\chi}\right)=lV'[\sigma]\left[\left(\frac{\varphi}{\chi}\right)^{2}-1\right]\sin(\beta-\alpha),\label{DD7}\\
    &\frac{\mathrm{d}}{\mathrm{dz}}\ln\left(\varphi\chi\sqrt{-\Lambda}\right)=-lV'[\sigma]\left(\frac{\varphi}{\chi}+\frac{\chi}{\varphi}\right)\sin(\beta-\alpha),\label{DD8}
\end{align}
where the last two relations follow from subtracting and adding Eqs.~(\ref{DD3}) and (\ref{DD4}), respectively. The first three equations constitute a closed subsystem for $\alpha$, $\beta$, and the ratio $\frac{\varphi}{\chi}$, for a given $V'[\sigma]$ along the solution. Nonetheless, this subsystem can be integrated to express the phases in terms of $\frac{\varphi}{\chi}$. When $\varphi\neq\chi$ we get:
\begin{equation}
    \begin{aligned}
        \cos(\beta-\alpha)&=\frac{\omega}{2}\left(\frac{\varphi}{\chi}-\frac{\chi}{\varphi}\right),\\
        \sin(\gamma_{0}-\alpha-\beta)&=\frac{\omega}{2\sqrt{1+\omega^{2}}}\left(\frac{\varphi}{\chi}+\frac{\chi}{\varphi}\right),\\
        \cos(\gamma_{0}-\alpha-\beta)&=\frac{\sin(\beta-\alpha)}{\sqrt{1+\omega^{2}}},
    \end{aligned}\label{Spinor:alpha_beta_sol}
\end{equation}
where $\omega$ and $\gamma_{0}$ are integration constants. Eq.~\eqref{DD7} fixes the sign of $\sin(\beta-\alpha)$ along the solution where $V'[\sigma]\neq0$. The last two relations in Eq.~\eqref{Spinor:alpha_beta_sol} then fix the phase sum modulo $2\pi$, including its continuation through a turning point. The static solution with $\varphi=\chi$ is given below.

For $\Lambda>0$ we use the time coordinate $\mathrm{z}=\tau/l$. In the Killing-adapted frame Eq.~\eqref{EMT_EoM_Dirac} gives
\begin{equation}
    \gamma^{\hat{0}}\frac{\mathrm{d}}{\mathrm{dz}}(\Lambda^{1/4}\psi)=lV'[\sigma]\Lambda^{1/4}\psi.
\end{equation} 
This equation and the static equations~\eqref{DD3}--\eqref{DD6} give the first integrals
\begin{equation}
    \frac{\mathrm{d}}{\mathrm{dz}}
    \left[\sqrt{|\Lambda|}\left(\varphi^2+(\mathrm{sgn}\Lambda)\chi^2\right)\right]=0,
        \hspace{3mm}\sigma=\frac{\Xi}{\sqrt{|\Lambda|}},\label{DD9}
\end{equation}
where we used $\sigma=\bar{\psi}\psi=-2\varphi\chi\cos(\beta-\alpha)$, and $\Xi$ represents the integration constant. The derivative of $\sqrt{|\Lambda|}\,\sigma$ vanishes for $\varphi=\chi$ as well.

\subsubsection{Massive fermions}

We now give the explicit solutions for the massive potential $V[\sigma]=m\sigma$ with $\Xi\neq0$. We center the static profile at a minimum of $\sqrt{-\Lambda}(\varphi^2+\chi^2)$ and the cosmological profile at a maximum of $\sqrt{\Lambda}(\varphi^2-\chi^2)$. Since the gravitational solution fixes the origin of $\mathrm{z}$, the location of this extremum is part of the spinor initial data. At the chosen origin, $\beta(0)-\alpha(0)=\pi(1+\mathrm{sgn}\Xi)/2$. For the static solution with $\varphi\neq\chi$, Eq.~\eqref{Spinor:alpha_beta_sol} fixes $\alpha(0)+\beta(0)=\gamma_0-\tfrac{\pi}{2}\mathrm{sgn}\omega$. For the other solutions we take $\gamma_0=\alpha(0)+\beta(0)$.

For $\Lambda<0$, the upper signs correspond to $\varphi>\chi$ with $\omega\Xi<0$, and the lower signs to $\varphi<\chi$ with $\omega\Xi>0$. The final result is as follows
\begin{equation}
    \begin{aligned}
    \begin{pmatrix}\varphi\\\chi\end{pmatrix}
    &=\left[\frac{|\Xi|}{2|\omega|\sqrt{-\Lambda}}\right]^{1/2}
    \begin{pmatrix}
        \sqrt{\sqrt{1+\omega^2}\cosh(2ml\mathrm{z})\pm1}\\
        \sqrt{\sqrt{1+\omega^2}\cosh(2ml\mathrm{z})\mp1}
    \end{pmatrix},\\
    \alpha&=\alpha(0)-\mathrm{sgn}\Xi\,
        \arctan\!\left[\frac{\chi(0)}{\varphi(0)}\tanh(ml\mathrm{z})\right],\\
    \beta&=\beta(0)+\mathrm{sgn}\Xi\,
        \arctan\!\left[\frac{\varphi(0)}{\chi(0)}\tanh(ml\mathrm{z})\right].
\end{aligned}
\label{DD11}
\end{equation}
For the static solution with $\varphi=\chi$, the same phase formulas apply with $\chi(0)/\varphi(0)=1$, and the common amplitude is
\begin{equation}
    \varphi=\chi=\left[\frac{|\Xi|\cosh(2ml\mathrm{z})}{2\sqrt{-\Lambda}}\right]^{1/2}.
\end{equation}
For $\Lambda>0$ we take $\omega=-\Xi/[\sqrt{\Lambda}(\varphi^2+\chi^2)]$, with $0<|\omega|\leq1$ and $\omega\Xi<0$. The solution is
\begin{equation}
\begin{aligned}
    \begin{pmatrix}\varphi\\\chi\end{pmatrix}
    &=\left[\frac{|\Xi|}{2|\omega|\sqrt{\Lambda}}\right]^{1/2}
    \begin{pmatrix}
        \sqrt{1+\sqrt{1-\omega^2}\cos(2ml\mathrm{z})}\\
        \sqrt{1-\sqrt{1-\omega^2}\cos(2ml\mathrm{z})}
    \end{pmatrix},\\
    \alpha&=\alpha(0)+\arg\!\left[
        \cos(ml\mathrm{z})+i\,\mathrm{sgn}\Xi
        \frac{\chi(0)}{\varphi(0)}\sin(ml\mathrm{z})\right],\\
    \beta&=\beta(0)+\arg\!\left[
        \cos(ml\mathrm{z})+i\,\mathrm{sgn}\Xi
        \frac{\varphi(0)}{\chi(0)}\sin(ml\mathrm{z})\right].
\end{aligned}
\label{DD_cosmological_solution}
\end{equation}
The arguments are taken continuously from zero at $\mathrm{z}=0$. For $|\omega|=1$ the amplitudes are equal throughout, and both phases have slope $ml\,\mathrm{sgn}\Xi$. The factor $\cos(\beta-\alpha)$ varies inversely with $\sqrt{|\Lambda|}\,\varphi\chi$, keeping the rescaled bilinear $\sqrt{|\Lambda|}\,\sigma=\Xi$ fixed as in Eq.~\eqref{DD9}.

Note that the EMT displays the same qualitative behavior as the contorsion current (\ref{DD1}). In particular, all spin-connection contributions collect into anticommutator terms that identically vanish. Consequently, it depends only on ordinary partial derivatives. On a static patch with $\Lambda<0$, the on-shell EMT reads
\begin{align}
    T_{\mu\nu}=&\frac{1}{l\sqrt{-\Lambda}}\left(\varphi^{2}\frac{\mathrm{d}\alpha}{\mathrm{d}\bar{\mathrm{x}}}-\chi^{2}\frac{\mathrm{d}\beta}{\mathrm{d}\bar{\mathrm{x}}}\right)\varepsilon_{\mu\rho}\varepsilon_{\nu\sigma}\xi^{\rho}\xi^{\sigma}\label{DD2}\\
    &+\frac{1}{2l\sqrt{-\Lambda}}\left(\varphi^{2}\frac{\mathrm{d}\alpha}{\mathrm{d}\bar{\mathrm{x}}}+\chi^{2}\frac{\mathrm{d}\beta}{\mathrm{d}\bar{\mathrm{x}}}\right)\left(\varepsilon_{\mu\rho}\xi_{\nu}+\varepsilon_{\nu\rho}\xi_{\mu}\right)\xi^{\rho}\nonumber\\
    &-g_{\mu\nu}\bigl(\sigma V'[\sigma]-V[\sigma]\bigr).\nonumber
\end{align}
It is immediately evident that, in the massless case $V=0$, the derivatives of both phases $\alpha$ and $\beta$ vanish. As a consequence, the entire EMT in Eq.~(\ref{DD2}) is zero. Thus $D=0$ in the massless case. A non-vanishing spinor potential is required to source the $D\neq0$ branch considered here.

We now proceed to impose the conditions (\ref{EMT_theta_neq0_sources}). The condition $T^{\paral\perp}=0$ is automatically satisfied on the solution of the Dirac equation for either sign of $\Lambda$. The diagonal components of the EMT are given by
\begin{equation}
    T^{\paral\paral}=-\frac{\sigma V'[\sigma]-V[\sigma]}{\Lambda},\qquad T^{\perp\perp}=-\frac{V[\sigma]}{\Lambda}.
\end{equation}
The vanishing parallel component requires $V[\sigma]=\sigma V'[\sigma]$. The perpendicular source condition then gives
\begin{equation}
    \sigma V'[\sigma]=-\frac{6k\pi^{2}D}{l^{2}\sqrt{|\Lambda|}},\label{DD10}
\end{equation}
For $D\neq0$, Eq.~\eqref{DD9} gives $\Xi\neq0$. Equation~\eqref{DD10} fixes $V'[\sigma]=m\neq0$ on the range of $\sigma$ reached by the solution, and the parallel constraint fixes $V[\sigma]=m\sigma$ on that range. For constant $\Lambda$, these conditions fix the value and slope of the potential at a single $\sigma$. The constant $\Xi$ is then fixed in terms of the spinor mass:
\begin{equation}
    \Xi=-\frac{6k\pi^{2}D}{ml^{2}}.
\end{equation}

The spinor initial data fix $\Xi$ and hence the source normalization. The function $\Lambda(\bar{\mathrm{x}})$ remains locally arbitrary on patches of either fixed sign. When $\sigma$ varies, the condition $T^{\paral\paral}=0$ forces the spinor potential to take the massive form $V[\sigma]=m\sigma$. For $P=\eta=0$ and $D>0$, the Type-I and Type-II solutions in Eqs.~\eqref{EMT_theta_neq0_1_fields} and \eqref{EMT_theta_neq0_2_fields} give $\mathrm{x}>0$, $\theta^2>0$, and $\mathcal{Z}>0$ on the respective regular intervals. For $\Lambda>0$ these intervals lie between successive zeros of $\cos\mathrm{z}$. At a boundary where $\Lambda\to0$, $\lvert\sigma\rvert$ and the stress trace diverge for $D\neq0$.

\subsection{Pure electrodynamics}\label{Sec:Full_5DCS:Pure_ED}

The action for pure electrodynamics is formulated in terms of the $U(1)$ gauge potential $\mathcal{A}=\mathcal{A}_{\mu}\mathrm{d}x^{\mu}$ and depends solely on the field strength tensor $\mathcal{F}=\mathrm{d}\mathcal{A}$. Because the exterior derivative is insensitive to torsion, the action keeps exactly the same form as in the Riemannian sector, namely:
\begin{equation}
    S_{\mathrm{ED}}=-\frac{1}{4}\int\mathrm{d}^{2}x\sqrt{-g}\,\mathcal{F}_{\mu\nu}\mathcal{F}^{\mu\nu}.\label{S_ED}
\end{equation}
Varying this action with respect to the metric and the gauge field leads to the following EMT and Maxwell equation:
\begin{equation}
    T_{\mu\nu}=\mathcal{F}_{\mu\rho}\mathcal{F}_{\nu}^{\hspace{1.5mm}\rho}-\frac{1}{4}g_{\mu\nu}\mathcal{F}_{\alpha\beta}\mathcal{F}^{\alpha\beta},\hspace{5mm}\nabla_{\mu}\mathcal{F}^{\mu\nu}=0.\label{ED1}
\end{equation}
In two spacetime dimensions, any rank-2 antisymmetric tensor must be proportional to the Levi-Civita tensor. Consequently, Eq.~(\ref{ED1}) simplifies to
\begin{equation}
    \mathcal{F}_{\mu\nu}=\mathcal{F}\varepsilon_{\mu\nu}\hspace{2mm}\Longrightarrow\hspace{2mm}T_{\mu\nu}=-\frac{1}{2}\mathcal{F}^{2}g_{\mu\nu},\hspace{2mm}\partial_{\mu}\mathcal{F}=0.\label{ED_T_sol}
\end{equation}
Hence, the scalar function $\mathcal{F}$ must be constant. Interpreting this constant as the electric charge, we denote it by $\mathcal{F}=Q$. Implementing the symmetric ansatz of App.~\ref{App:Sim_ansatz} yields
\begin{align}
    &T_{\mu\nu}=-\frac{Q^{2}}{2\Lambda}\left(\xi_{\mu}\xi_{\nu}-\varepsilon_{\mu\rho}\varepsilon_{\nu\sigma}\xi^{\rho}\xi^{\sigma}\right),\label{ED2}\\
    &\mathcal{F}_{\mu\nu}=\frac{1}{l}\frac{\mathrm{d}}{\mathrm{d}\bar{\mathrm{x}}}\left(\Lambda \mathcal{A}^{\paral}\right)\varepsilon_{\mu\nu},\label{ED3}
\end{align}
where we have used expression (\ref{e3}) in the second line. On the other hand, the constraints (\ref{EMT_theta_neq0_sources}) enforce $T^{\paral\paral}=0$, which immediately leads to $T^{\perp\perp}=0$. For $\mathcal{Z}=0$, Eq.~\eqref{EoM_metrika} likewise requires $T_{\mu\nu}=0$ for this matter action. A nonzero charge $Q$ therefore restricts the solution to the Riemannian branch. Similarly, a free massless scalar requires $D=0$ in the sector with non-vanishing $\theta$, while a non-vanishing scalar potential allows a sourced solution. By analogy, a massive vector field might also support solutions; however, since a mass term explicitly breaks the $U(1)$ gauge symmetry, we do not pursue that possibility here.

Note that the field strength tensor in Eq.~(\ref{ED3}) is independent of the perpendicular component of the electromagnetic potential. The reason is that this component amounts to the gauge transformation.

\subsubsection{Charged black hole in the Riemannian sector}

It turns out that the Riemannian sector admits charged black hole solutions. Inserting the EMT components from Eq.~(\ref{ED2}) into the general static solution (\ref{EMT_theta_0_fields}) of the Riemannian theory with vanishing $\theta$ field, yields
\begin{align}
    &\frac{\mathrm{d}}{\mathrm{dx}}\bigg{(}\mathrm{x}^{2}+1+\Lambda\mathcal{D}^{2}\bigg{)}^{2}=\frac{l^{2}Q^{2}}{3k\pi^{2}},\\
    &\bigg{(}\mathrm{x}^{2}+1+\Lambda\mathcal{D}^{2}\bigg{)}\left(\mathcal{D}^{2}\frac{\de\Lambda}{\mathrm{dx}}+2\mathrm{x}\right)=\frac{l^{2}Q^{2}}{6k\pi^{2}}.
\end{align}
If we multiply the second equation by 2 and subtract it from the first, we obtain that $\mathcal{D}$ is constant on the non-null patch for $Q\neq0$. The normalization and orientation of the Killing field are chosen so that $\mathcal{D}=1$. The metric function $\Lambda$ is then determined by integrating the first equation. Choosing $D=(\mu+1)^2$ in Eq.~\eqref{EMT_theta_0_fields}, and taking the positive square root, gives
\begin{equation}
    \Lambda=-\left(\mathrm{x}^{2}+1-\sqrt{(\mu+1)^{2}+\frac{Q^{2}l^{2}}{3k\pi^{2}}\mathrm{x}}\right).
\end{equation}
For $\mu>0$, this form is chosen so that, in the limit $Q\to0$, the solution reduces to the BTZ black hole, which represents the general vacuum configuration in the Riemannian sector of the theory \cite{DjordjevicRiemannianDR5DCS}.

To check whether the singularity shifts away from the hypersurface $\mathrm{x}=0$, we calculate the scalar curvature:
\begin{equation}
    l^{2}R=\frac{\mathrm{d}^{2}\Lambda}{\mathrm{dx}^{2}}=-2-\left(\frac{Q^{2}l^{2}}{6k\pi^{2}}\right)^{2}\left((\mu+1)^{2}+\frac{Q^{2}l^{2}}{3k\pi^{2}}\mathrm{x}\right)^{-\frac{3}{2}}.
\end{equation}
For $Q\neq0$, the two-dimensional curvature varies with $\mathrm{x}$ and approaches $-2/l^2$ at infinity. In the five-dimensional uplift, the angular sectional curvature $(1+\Lambda)/(l^{2}\mathrm{x}^{2})$ diverges at $\mathrm{x}=0$, so the singularity stays at $\mathrm{x}_{\mathrm{S}}=0$ once the black hole is charged.

To locate the horizon, we solve $\Lambda=0$. For $\mu>0$, this equation admits two real roots, one negative and one positive. Because we restrict to $\mathrm{x}>0$, only the positive root is physically relevant, so there is a single horizon. This is in contrast to the Reissner–Nordström charged black hole, which possesses two horizons—an inner and an outer one \cite{Kerol}. Finally, we evaluate the surface gravity:
\begin{equation}
    \kappa=\frac{1}{l}\left[\mathrm{x}_{\mathrm{H}}-\frac{Q^{2}l^{2}}{12k\pi^{2}}\left((\mu+1)^{2}+\frac{Q^{2}l^{2}}{3k\pi^{2}}\mathrm{x}_{\mathrm{H}}\right)^{-\frac{1}{2}}\right].
\end{equation}
As equation $\Lambda=0$ is a quartic equation for $\mathrm{x}_{\mathrm{H}}$, a closed-form expression for the horizon location does exist, but we do not present it here as it is an extremely cumbersome combination of nested radicals.

Pure electrodynamics also supports the constant-dilaton solution \eqref{BTZ}. Its source condition gives $l^{2}Q^{2}/(6k\pi^{2})=2\mathrm{x}(\mathrm{x}^{2}+1)$, fixing the internal radius $l\mathrm{x}$ for $k>0$ and $Q\neq0$.

\subsection{Scalar electrodynamics}

Here we study how a $U(1)$-localized complex scalar field theory modifies the gravitational equations of motion. Accordingly, the matter action is
\begin{equation}
    S_{\mathrm{mat}}=-\int\mathrm{d}^{2}x\sqrt{-g}\bigg{[}\left(D_{\mu}f\right)^{*}D^{\mu}f+V\left[|f|\right]+\frac{1}{4}\mathcal{F}_{\mu\nu}\mathcal{F}^{\mu\nu}\bigg{]},
\end{equation}
where $V\left[|f|\right]$ denotes the potential of the scalar field, and the $U(1)$-covariant derivative is defined in the usual way as $D_{\mu}f=\nabla_{\mu}f+iq\mathcal{A}_{\mu}f$, with $q$ being the electric charge carried by the complex scalar field particles. We begin by examining the electromagnetic sector. Varying the action with respect to the gauge field leads to
\begin{equation}
    \nabla_{\nu}\mathcal{F}^{\mu\nu}=iq\bigg{(}f^{*}D^{\mu}f-f\left(D^{\mu}f\right)^{*}\bigg{)}\equiv J^{\mu},
\end{equation}
from which we recover the standard $U(1)$ current associated with the scalar field. Implementing the symmetric ansatz of App.~\ref{App:Sim_ansatz}, this equation becomes
\begin{align}
    &\left[\frac{\mathrm{d}^{2}}{\mathrm{d}\bar{\mathrm{x}}^{2}}\left(\Lambda\mathcal{A}^{\paral}\right)+2(ql)^{2}F^{2}\mathcal{A}^{\paral}\right]\xi_{\mu}\nonumber\\
    &\hspace{2cm}+2qlF^{2}\left[\frac{\mathrm{d}\gamma}{\mathrm{d}\bar{\mathrm{x}}}+ql\mathcal{A}^{\perp}\right]\varepsilon_{\mu\nu}\xi^{\nu}=0,\label{SED1}
\end{align}
where we have used the notation introduced in Tab.~\ref{tab:placeholder_1} for the complex scalar field. For $qF\neq0$, the normal component of Eq.~\eqref{SED1} sets the gauge-invariant combination $\diff\gamma/\diff\bar{\mathrm{x}}+ql\mathcal{A}^{\perp}$ to zero, so one may choose $\gamma=\mathcal{A}^{\perp}=0$ locally. We now vary the action with respect to the scalar field and obtain:
\begin{equation}
    \Box F-F(\partial_{\mu}\gamma+q\mathcal{A}_{\mu})(\partial^{\mu}\gamma+q\mathcal{A}^{\mu})=\frac{1}{2}V'\left[F\right],
\end{equation}
which, after the implementation of the symmetric ansatz, becomes
\begin{equation}
    \frac{\diff}{\mathrm{d\bar{x}}}\left(\Lambda\frac{\diff F}{\mathrm{d\bar{x}}}\right)+(ql)^{2}\Lambda\mathcal{A}^{\paral2}F+\frac{l^{2}}{2}V'\left[F\right]=0.\label{SED2}
\end{equation}
We now turn to the gravitational sector of the theory. The EMT of the matter fields is
\begin{align}
    T_{\mu\nu}=&\left(D_{\mu}f\right)^{*}D_{\nu}f+\left(D_{\nu}f\right)^{*}D_{\mu}f\nonumber\\
    &-g_{\mu\nu}\bigg{(}\left(D_{\alpha}f\right)^{*}D^{\alpha}f+V[F]+\frac{1}{2}\mathcal{F}^{2}\bigg{)},
\end{align}
where we have employed the reduced form of the electromagnetic EMT obtained in Eq.~(\ref{ED_T_sol}). Implementing the symmetric ansatz for the EMT and imposing the constraints (\ref{EMT_theta_neq0_sources}) leads to the following pair of equations:
\begin{align}
    &\Lambda\bigg[\left(\frac{\mathrm{d}F}{\mathrm{d}\bar{\mathrm{x}}}\right)^{2}+(ql)^{2}F^{2}\mathcal{A}^{\paral2}\bigg]=l^{2}V[F]+\frac{1}{2}\left(
        \frac{\mathrm{d\left(\Lambda\mathcal{A}^{\paral}\right)}}{\mathrm{d}\bar{\mathrm{x}}}\right)^{2},\label{SED4}\\
    &\frac{6k\pi^{2}D}{\sqrt{|\Lambda|}}=\Lambda\left(\left(\frac{\mathrm{d}F}{\mathrm{d}\bar{\mathrm{x}}}\right)^{2}+(ql)^{2}F^{2}\mathcal{A}^{\paral2}\right)\nonumber\\
    &\hspace{3cm}+l^{2}V[F]+\frac{1}{2}\left(\frac{\mathrm{d\left(\Lambda\mathcal{A}^{\paral}\right)}}{\mathrm{d}\bar{\mathrm{x}}}\right)^{2}.\label{SED5}
\end{align}
Combining these two equations and using the parallel component of Eq.~\eqref{SED1} gives the following first-order system.
\begin{align}
    &\left(\frac{\mathrm{d}F}{\mathrm{d}\bar{\mathrm{x}}}\right)^{2}=\frac{3k\pi^{2}D}{\Lambda}\frac{1}{\sqrt{|\Lambda|}}-(ql)^{2}F^{2}\mathcal{A}^{\paral2},\\
    &\left(\frac{\mathrm{d\left(\Lambda\mathcal{A}^{\paral}\right)}}{\mathrm{d}\bar{\mathrm{x}}}\right)^{2}=\frac{6k\pi^{2}D}{\sqrt{|\Lambda|}}-2l^{2}V[F],\\
    &\frac{3k\pi^{2}D}{|\Lambda|^{3/2}}\frac{\mathrm{d}|\Lambda|}{\mathrm{d}\bar{\mathrm{x}}}=4(ql)^{2}F^{2}\mathcal{A}^{\paral}\frac{\mathrm{d\left(\Lambda\mathcal{A}^{\paral}\right)}}{\mathrm{d}\bar{\mathrm{x}}}-2l^{2}V'[F]\frac{\mathrm{d}F}{\mathrm{d}\bar{\mathrm{x}}}.
\end{align}
On intervals where $\Lambda\mathcal{A}^{\paral}$ is constant, the parallel component of Eq.~\eqref{SED1} must be imposed independently.

For the Minkowski solutions of Sec.~\ref{sec:Minkowski_fields}, Eqs.~\eqref{SED4} and \eqref{SED5} give $\Lambda D>0$ and $V[F]+\mathcal F^2/2=3k\pi^2D/l^2$. At $V=0$, the nonzero electric field is constant and Eq.~\eqref{SED1} forces $F^2\mathcal A^{\paral}=0$ for $q\neq0$, which is incompatible with the nonzero source. Flat patches with a nonconstant potential can be obtained by solving the Maxwell equation and the scalar slope constraint on a monotone interval of $F$, then reconstructing $V[F]$ from the electric field. The static case requires $V[F]<0$ along the solution.

\begin{figure*}[hptb]
    \centering
    \includegraphics[width=0.99\linewidth]{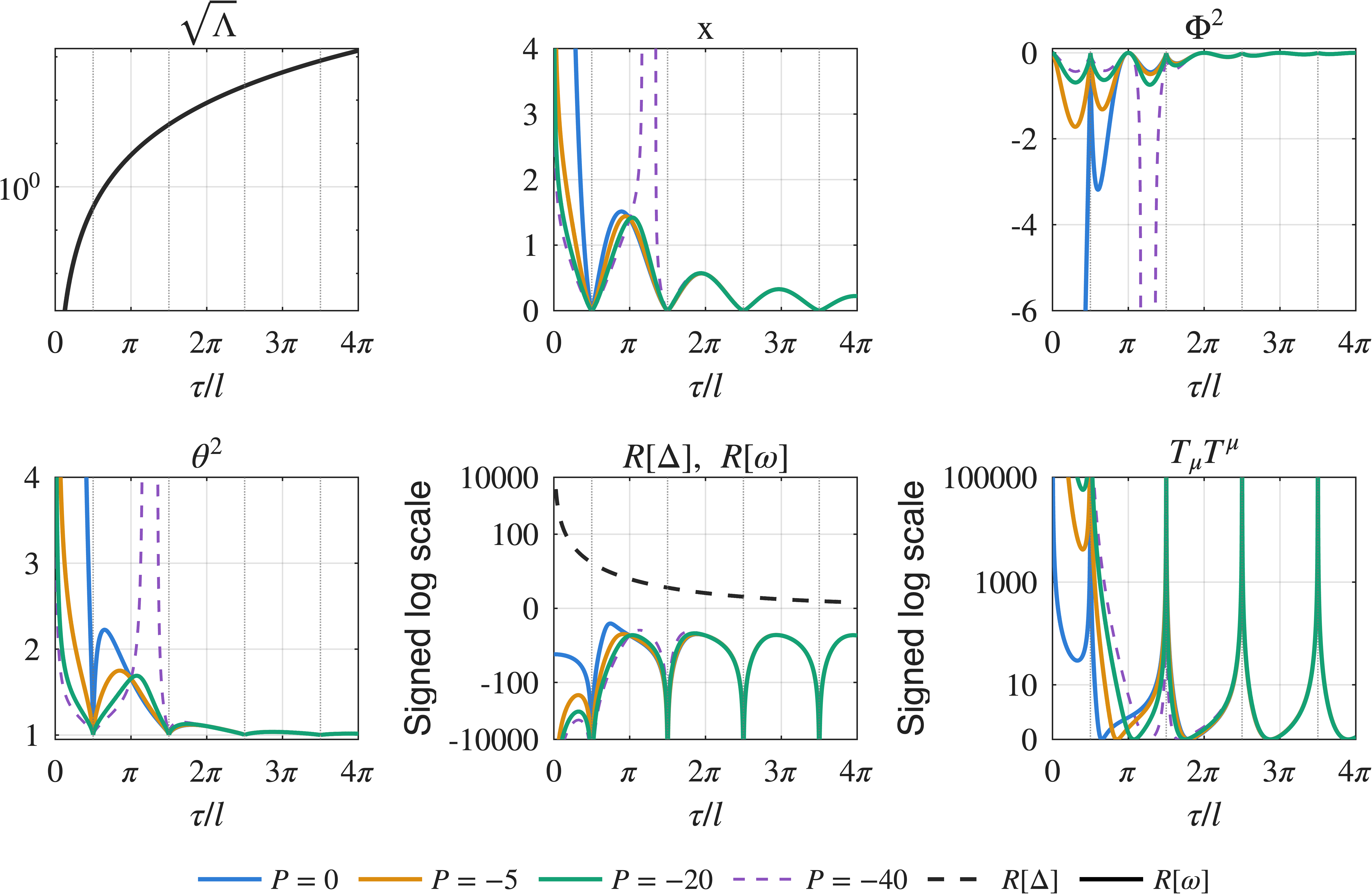}
    \caption{Field profiles for the massless scalar electrodynamics solution with \(l=1\), \(Qq=1\), \(D=10\), and \(\eta=0\), for \(P=0,-5,-20,-40\). The initial cosmological singularity occurs at \(\tau=0\), where \(R[\Delta]=24/\tau^2\) diverges. At the later internal collapses \(\cos(\tau/l)=0\), indicated by vertical dotted lines, \(R[\Delta]\) is finite while \(R[\omega]\) and \(T_\mu T^\mu\) diverge. The thin dashed purple profiles with \(P=-40<P_{\mathrm{min}}\) are shown to illustrate why this value is excluded on the full domain \(\tau>0\). The dilaton diverges at \(\tau/l\simeq3.669\) and \(4.221\), and \(\mathrm{x}>0\) fails between these poles. The torsion invariant remains finite at both poles. For \(P=-20\), the contorsion changes sign at \(\tau/l\simeq3.376\), where \(T_\mu T^\mu\) vanishes smoothly. The gray dashed curve denotes \(R[\Delta]\), and the colored curves denote \(R[\omega]\). The \(\sqrt{\Lambda}\) panel uses a logarithmic scale, and the curvature and torsion panels use signed logarithmic scales.}
    \label{fig:Polja_Skalarna_ED}
\end{figure*}

This system of equations can in principle be solved numerically. Nonetheless, we confine our subsequent analysis to the simplest, massless case with $V[F]=0$. From Eq.~(\ref{SED4}) it follows that $\Lambda>0$, and Eq.~(\ref{SED5}) further requires $D>0$. Consequently, we are looking for cosmological solutions. Expressing the system in terms of the $\mathrm{z}$ coordinate (\ref{z-koordinata}) and introducing a new constant $Q$ via $6k\pi^{2}D=Q^{2}$, we obtain:
\begin{equation}
    \begin{aligned}
        &\frac{\mathrm{d\left(\Lambda\mathcal{A}^{\paral}\right)}}{\mathrm{d}\mathrm{z}}=Q\Lambda^{1/4},\\
        &\frac{\mathrm{d}\Lambda}{\mathrm{dz}}=\frac{8(ql)^{2}}{Q}F^{2}\left(\Lambda\mathcal{A}^{\paral}\right)\Lambda^{3/4},\\
        &\Lambda\left(\frac{\mathrm{d}F}{\mathrm{dz}}\right)^{2}+(ql)^{2}F^{2}\left(\Lambda\mathcal{A}^{\paral}\right)^{2}=\frac{Q^{2}}{2}\sqrt{\Lambda}.
    \end{aligned}\label{SED6}
\end{equation}
If $F$ is constant on an interval, Eq.~\eqref{SED2} must also be imposed independently on that interval.
This system is invariant under scale transformations, which motivates the following particular power-law solution, written with $q,Q>0$:
\begin{equation}
    \Lambda=\left(\frac{Qql}{3\sqrt{2}}\right)^{4}\mathrm{z}^{8},\hspace{2mm}\Lambda\mathcal{A}^{\paral}=\frac{Q^{2}ql}{9\sqrt{2}}\mathrm{z}^{3},\hspace{2mm}F=\frac{\sqrt{3}}{ql}\mathrm{z}^{-1}.\label{Power_law}
\end{equation}
Since the gauge potential itself is not directly physical, we instead determine the electric field. The resulting physical configuration of fields is
\begin{equation}
    \begin{aligned}
        \mathrm{d}s^{2}&=-\mathrm{d}\tau^{2}+\left(\frac{Qq}{3l\sqrt{2}}\right)^{4}\tau^{8}l^{2}\mathrm{d}r^{2},\\
        \mathcal{F}&=\frac{3\sqrt{2}}{q}\tau^{-2},\hspace{2mm}F=\frac{\sqrt{3}}{q}\tau^{-1},\hspace{2mm}R=24\tau^{-2},\\
        \frac{\mathrm{x}}{\cos{\frac{\tau}{l}}}&=\left[\frac{3}{2}\left(\frac{D\cos{\frac{\tau}{l}}}{\left(\frac{Qq}{3l\sqrt{2}}\right)^{2}\tau^{4}-\frac{P}{2}\sin{\frac{\tau}{l}}}+\eta\right)\right]^{\frac{1}{3}},\\
        l\Lambda\mathrm{K}^{\paral}&=\left(4l+\tau\tan\frac{\tau}{l}\right)\left(\frac{Qq}{3l\sqrt{2}}\right)^{2}\tau^{3}-\frac{P}{2\cos\frac{\tau}{l}},\\
        \phi^{\paral}&=\mathrm{K}^{\perp}=0,\hspace{2mm}\phi^{\perp}=\frac{\mathrm{x}}{\left(\frac{Qq}{3l\sqrt{2}}\right)^{2}}\tan{\frac{\tau}{l}}\tau^{-4},\\
        \theta^{2}&=1+\frac{1}{3}\left(\frac{\mathrm{x}}{\cos{\frac{\tau}{l}}}\right)^{2}+\eta\frac{\cos{\frac{\tau}{l}}}{\mathrm{x}}.
    \end{aligned}
\end{equation}
{
where we have introduced the time coordinate $\tau=l\mathrm{z}$, rescaled the spatial coordinate by $t=lr$, and rewritten the Type-I solution (\ref{EMT_theta_neq0_1_fields}). The cosmological singularity occurs at $\tau=0$, where the scale factor along $r$ vanishes and the scalar curvature diverges. At this same point both the electric field and the scalar field become divergent as well. We consider the expanding solution with $\tau>0$. Analogously to the case of a real scalar field, the parallel component of the contorsion displays a sequence of torsion singularities due to division by $\cos\frac{\tau}{l}$, provided the denominator in $\mathrm{x}^{3}$ is nonzero there. As in Sec.~\ref{sec:dS_fields}, the Riemannian scalar $R[\Delta]=24/\tau^2$ remains finite at these positive-time cosine zeros, while the Riemann--Cartan scalar $R[\omega]$ has a double pole. The behavior of all relevant scalar quantities is illustrated in Fig.~\ref{fig:Polja_Skalarna_ED}.

Let us now discuss the admissible ranges of the parameters. As in the real scalar field case of Sec.~\ref{Sec:RSF}, requiring $\mathrm{x}>0$ throughout all sufficiently late regular epochs sets $\eta=0$, and $D>0$. Away from the cosine zeros, positivity then requires $\sqrt{\Lambda}-\frac{P}{2}\sin(\tau/l)>0$. For $P>0$ this denominator is negative just to the right of $\tau=0$, and for $P=0$ it is positive throughout $\tau>0$. For $P<0$ it first develops a zero when $P$ reaches the threshold
\begin{equation}
    P_{\mathrm{min}}=-2\left(\frac{Qql}{3\sqrt{2}}\right)^{2}\mathrm{z}^{3}\sqrt{\mathrm{z}^{2}+16},
\end{equation}
where $\mathrm{z}\approx3.9164$ is the smallest positive root of $\tan\mathrm{z}=\mathrm{z}/4$. The denominator is positive throughout the fixed domain $\tau>0$ under the conditions
\begin{equation}
     \eta=0,\hspace{2mm}D=\frac{Q^{2}}{6k\pi^{2}},\hspace{2mm}P_{\mathrm{min}}<P\leqslant0.
\end{equation}
As in the analysis following Eq.~\eqref{eq:ds_time_bound} of App.~\ref{sec:dS_fields}, the threshold follows from the minimum of $2\sqrt{\Lambda}/|\sin\mathrm{z}|$, here on the first negative sine lobe.
For $P\leqslant P_{\mathrm{min}}$ or $P>0$, the portion extending to arbitrarily late times lies to the right of the largest positive denominator zero $\tau_n$, similarly to the real scalar field construction. If $\cos(\tau_n/l)\neq0$, the radius diverges as $|\tau-\tau_n|^{-1/3}$ at a simple zero and as $|\tau-\tau_n|^{-2/3}$ at a double zero. At $P=P_{\mathrm{min}}$ the zero is double and the denominator keeps its sign. If the denominator and cosine vanish together, $\mathrm{x}\propto|\tau-\tau_n|$ on the admissible side and the internal volume vanishes there. The curvature pole cancels, giving $\lim_{\tau\to\tau_n}R[\omega]=12/\tau_n^2-l^{-2}$. Earlier positive-radius intervals can occur separately.

From the perspective of the five-dimensional theory, on branches reaching $\tau=0$ the $\mathbb{S}^{3}$ part has infinite volume at that boundary. As time progresses, the 3-sphere undergoes successive epochs of contraction and expansion, reaching a smaller peak radius in each successive complete epoch. In contrast, the one-dimensional direction grows without bound, as can be seen in Fig.~\ref{fig:Polja_Skalarna_ED}. Observe that $\Phi^{2}$ diverges at $\tau=0$ for $P=0$, whereas it tends to zero for $P<0$. The internal collapses are singular in the five-dimensional metric, and the regular epochs are treated separately.

}

Note that this does not represent the general solution of system (\ref{SED6}). With
\begin{equation}
    u=\frac{\sqrt{\Lambda}}{qlF(\Lambda\mathcal{A}^{\paral})}\frac{\diff F}{\diff\mathrm{z}},\hspace{2mm}v=\frac{ql(\Lambda\mathcal{A}^{\paral})^{2}}{Q\Lambda^{3/4}},
\end{equation}
the massless system reduces locally to the Abel equation of the second kind
\[
    \big[(1+u^{2})v+u\big]\frac{\diff v}{\diff u}
    =\frac{1-2u^{2}}{1+u^{2}}v
\]
on intervals with $F\Lambda\mathcal{A}^{\paral}\neq0$ and $\diff u/\diff\mathrm{z}\neq0$. The power law (\ref{Power_law}) corresponds to the stationary values $u=-1/\sqrt{2}$ and $v=\sqrt{2}/3$. At fixed $Q,q,l$, 
the power law represents a saddle in the reduced dynamics.

\subsection{Ideal fluid dynamics}

In this subsection, we examine how the geometry responds to the matter content described by the energy–momentum tensor of an ideal fluid, namely:
\begin{equation}
    T_{\mu\nu}=(p+\rho)u_{\mu}u_{\nu}+pg_{\mu\nu}.
\end{equation}
Expressing this using the symmetric ansatz introduced in App.~\ref{App:Sim_ansatz}, we obtain:
\begin{equation}
    \begin{aligned}
    T_{\mu\nu}=&\left[(p+\rho)u^{\paral2}+\frac{p}{\Lambda}\right]\xi_{\mu}\xi_{\nu}\\
    &+(p+\rho)u^{\paral}u^{\perp}\left(\varepsilon_{\mu\rho}\xi_{\nu}+\varepsilon_{\nu\rho}\xi_{\mu}\right)\xi^{\rho}\\
    &+\left[(p+\rho)u^{\perp2}-\frac{p}{\Lambda}\right]\varepsilon_{\mu\rho}\varepsilon_{\nu\sigma}\xi^{\rho}\xi^{\sigma}.
    \end{aligned}\label{IFD1}
\end{equation}
To the constraints of Eq.~(\ref{EMT_theta_neq0_sources}), we must supplement a condition on the four–velocity, namely:
\begin{equation}
    u_{\mu}u^{\mu}=-1\hspace{5mm}\Longrightarrow\hspace{5mm}\Lambda\left(u^{\paral2}-u^{\perp2}\right)=-1.\label{IFD2}
\end{equation}
We first impose the condition $T^{\paral\perp}=0$. This leads to the conclusion that either $u^{\paral}=0$ or $u^{\perp}=0$, since for $p+\rho=0$ the remaining constraint $T^{\paral\paral}=p/\Lambda=0$ makes the pure-fluid EMT vanish.
\begin{itemize}[leftmargin=*]
    \item $\underline{u^{\paral}=0}$: In this case, the condition $T^{\paral\perp}=0$ is automatically fulfilled. From Eq.~(\ref{IFD2}) we obtain the normal component of the four-velocity:
    \begin{equation}
        u^{\perp}=\pm\frac{1}{\sqrt{\Lambda}},
    \end{equation}
    which requires $\Lambda>0$. Thus, we are dealing with the cosmological solution. The vanishing of the parallel component of the EMT imposes $p=0$, while its normal component yields the density as a function of the metric function $\Lambda$, that is:
    \begin{equation}
        p=0,\hspace{5mm}\rho=\frac{6k\pi^{2}D}{l^{2}\sqrt{\Lambda}}.
    \end{equation}
    \item $\underline{u^{\perp}=0}$: In an analogous way, the condition $T^{\paral\perp}=0$ is again satisfied, and Eq.~(\ref{IFD2}) now provides the parallel component of the four-velocity:
    \begin{equation}
        u^{\paral}=\pm\frac{1}{\sqrt{-\Lambda}},
    \end{equation}
    which enforces $\Lambda<0$. Consequently, we are considering a local static fluid solution. Unlike the previous case, the constraint $T^{\paral\paral}=0$ implies $\rho=0$, and from the normal component of the EMT we obtain the pressure as a function of $\Lambda$:
    \begin{equation}
        p=-\frac{6k\pi^{2}D}{l^{2}\sqrt{-\Lambda}},\hspace{5mm}\rho=0.
    \end{equation}
\end{itemize}

Note that in both branches the fluid constraints and stress conservation leave $\Lambda$ undetermined on regular patches before an equation of state is imposed. The cosmological branch admits the dust law $p(\rho)=0$. In the static branch, a single-valued law $p=p(\rho)$ fixes $p=p(0)$, which fixes $\Lambda$ to a constant for an admissible nonzero $p(0)$ and excludes $D\neq0$ if $p(0)=0$. In Sec.~\ref{sec:Minkowski_fields}, the cosmological Type-I solution is therefore supported by constant-density dust, and the static solution requires $p(0)=-6k\pi^2D/l^2$. For $k>0$, the full-line Type-II family requires $p(0)<0$.

A source-free electromagnetic field, of Sec.~\ref{Sec:Full_5DCS:Pure_ED},  shifts the neutral fluid’s EMT by $T^{\mathrm{ED}}_{\mu\nu}=-\frac{Q^{2}}{2}g_{\mu\nu}$, yielding:
\begin{equation}
    \begin{dcases}
        p=\frac{Q^{2}}{2},\hspace{2mm}\land\hspace{2mm}\rho=\frac{6k\pi^{2}D}{l^{2}\sqrt{\Lambda}}-\frac{Q^{2}}{2},&u^{\paral}=0,\\
        p=-\frac{6k\pi^{2}D}{l^{2}\sqrt{-\Lambda}}+\frac{Q^{2}}{2},\hspace{2mm}\land\hspace{2mm}\rho=-\frac{Q^{2}}{2},&u^{\perp}=0.
    \end{dcases}
\end{equation}
For $D\neq0$ in the static branch, a single-valued equation of state fixes $p$ at $\rho=-Q^{2}/2$. When compatible with the source constraints, this gives constant $\Lambda$ and a locally flat two-dimensional metric. In the cosmological branch, constant $\Lambda$ follows if the equation of state takes the value $p=Q^{2}/2$ only at isolated densities. A plateau at that pressure permits varying $\Lambda$. Setting $|\Lambda|=1$ in the above conditions gives the fluid and electric field sources for Sec.~\ref{sec:Minkowski_fields}.

{
To construct a finite torsion star, the timelike outer surface must match the induced metric, including the internal radius $l\mathrm{x}$, to the chosen exterior of Sec.~\ref{Sec:Full_DR5DCS:gen_sym_vac}. Without surface sources, stress conservation requires continuity of the normal stress, as in the standard fluid matching condition \cite{NolanNolan2004}. In vacuum this stress vanishes, whereas in the static interior it is $p-Q^{2}/2=-6k\pi^{2}D/(l^{2}\sqrt{-\Lambda})$, including the uncharged case $Q=0$. Thus a vacuum exterior at a regular finite surface requires either a transition region where the fixed-$D$ relation no longer applies and the total normal stress reaches zero, or a surface layer that balances its jump. The timelike junction equations of the reduced theory must also hold for the independent gravitational fields and any localized sources. A nonzero interior $Q$ requires electric charge in the transition region or, for a jump to zero, on the surface.

For a massless real scalar field added to the cosmological fluid, Eq.~\eqref{RSE_F_Eq} makes $\Lambda\,\diff F/\diff\bar{\mathrm{x}}$ constant. The source constraints give
\begin{equation}
    p=-\frac{(\Lambda\,\diff F/\diff\bar{\mathrm{x}})^{2}}{2l^{2}\Lambda},
    \qquad
    \rho=p+\frac{6k\pi^{2}D}{l^{2}\sqrt{\Lambda}}.
\end{equation}
For $\Lambda=1$, an affine $F(\tau)$ and constant fluid variables obeying these conditions support the cosmological Minkowski solution of Sec.~\ref{sec:Minkowski_fields}. Where $\rho(\Lambda)$ is locally invertible, eliminating $\Lambda$ gives a barotropic law compatible with a varying metric. With a scalar potential, the resulting metric depends on both $V[F]$ and the chosen equation of state.
}
\section{Adding quantum corrections}\label{Sec:Q_CORRS}

In this section, we incorporate Polyakov–Liouville quantum corrections introduced in App.~\ref{App:PL}. We focus exclusively on the eternal black hole configuration with scalar matter. Because the Polyakov–Liouville action (\ref{SPL}) does not involve any contorsion terms, this setup still corresponds to the situation in which the only non-vanishing source is the EMT, given in Eq.~\eqref{sim_ansatz_PL_TEI}. The EMT must satisfy the same constraints as in all the theories considered in the previous section, namely those in Eq.~\eqref{EMT_theta_neq0_sources}. Hence, the following two equations must hold:
\begin{align}
    &\Lambda\frac{\mathrm{d}^{2}\Lambda}{\mathrm{d}\bar{\mathrm{x}}^{2}}-\frac{1}{4}\left(\frac{\mathrm{d}\Lambda}{\mathrm{d}\bar{\mathrm{x}}}\right)^{2}=\Xi,\label{YYYY1}\\
    &\frac{6k\pi^{2}D}{\sqrt{|\Lambda|}}=-\frac{\hbar}{24\pi\Lambda}\left[\Xi+\frac{1}{4}\left(\frac{\mathrm{d}\Lambda}{\mathrm{d}\bar{\mathrm{x}}}\right)^{2}\right],\label{YYYY2}
\end{align}
where $t_{\pm}(\sigma^{\pm})=\frac{1}{4l^{2}}\Xi$ is a constant that characterizes the quantum vacuum state. For the Hartle–Hawking state, we have $t_{\pm}(\sigma^{\pm})=-\frac{\kappa^{2}}{4}$, which implies $\Xi=-(\kappa l)^{2}$. Differentiating Eq.~\eqref{YYYY1} shows that $\sqrt{|\Lambda|}\,\mathrm{d}^{2}\Lambda/\mathrm{d}\bar{\mathrm{x}}^{2}$ is constant, and Eq.~\eqref{YYYY2} fixes its value to $-2D/\varepsilon$. The solution in terms of the $\mathrm{z}$ coordinate (\ref{z-koordinata}) takes the form
\begin{equation}
    \sqrt{|\Lambda|}=\begin{dcases}
        \frac{D}{2\varepsilon}\left[(\mathrm{z}-\mathrm{z}_{0})^{2}-\left(\frac{\varepsilon\kappa l}{D}\right)^{2}\right],&\Lambda<0,\\
        \frac{D}{2\varepsilon}\left[\left(\frac{\varepsilon\kappa l}{D}\right)^{2}-(\mathrm{z}-\mathrm{z}_{0})^{2}\right],&\Lambda>0,
    \end{dcases}\label{Full_DR5DCS_q_corr_Lambda_sol}
\end{equation}
with $\mathrm{z}_{0}$ an integration constant and $\varepsilon=\frac{\hbar}{72k\pi^{3}}$. From this expression, it is immediately evident that two Killing horizons are present. They are determined by the condition $\Lambda=0$, and thus located at
\begin{equation}
    \mathrm{z}_{\pm}=\mathrm{z}_{0}\pm\frac{\varepsilon\kappa l}{D}.\label{Full_DR5DCS_q_corr_horizon}
\end{equation}
At fixed $D$ and $\kappa$, the coordinate separation between the horizons tends to zero as $\varepsilon\to0$. This solution is obtained by solving the semiclassical equations without expanding in $\varepsilon$. Moreover, these horizons are singular and non-extremal, because $\kappa\neq0$ and $|R[\Delta]|\to\infty$ at the horizon locations.

\begin{figure*}
     \centering
    \begin{subfigure}[b]{0.46\textwidth}
        \centering
        \includegraphics[width=\textwidth]{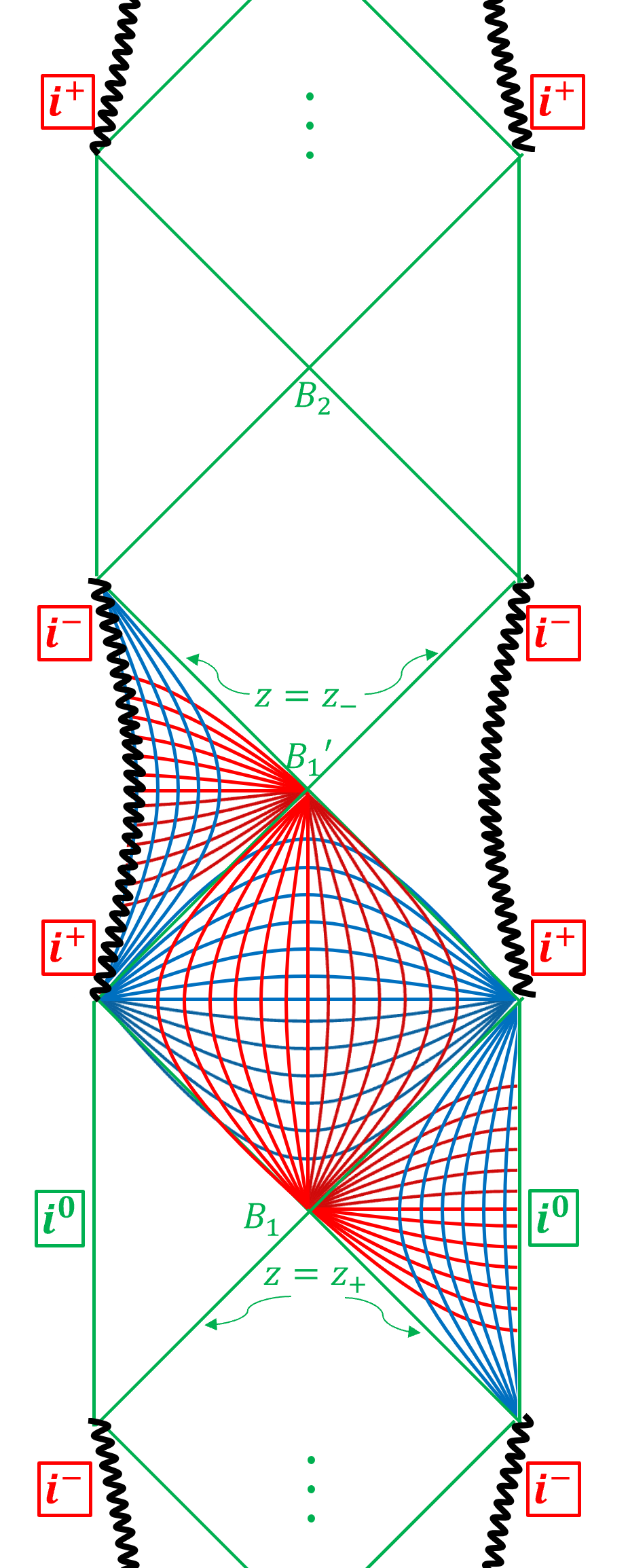}
        \caption{non-extremal case}\label{fig:Full_DR5DCS:Penrose_daiagram_q_corrs_non_ext}
    \end{subfigure}
    \hspace{1cm}
    \begin{subfigure}[b]{0.46\textwidth}
        \centering
        \includegraphics[width=0.7\textwidth]{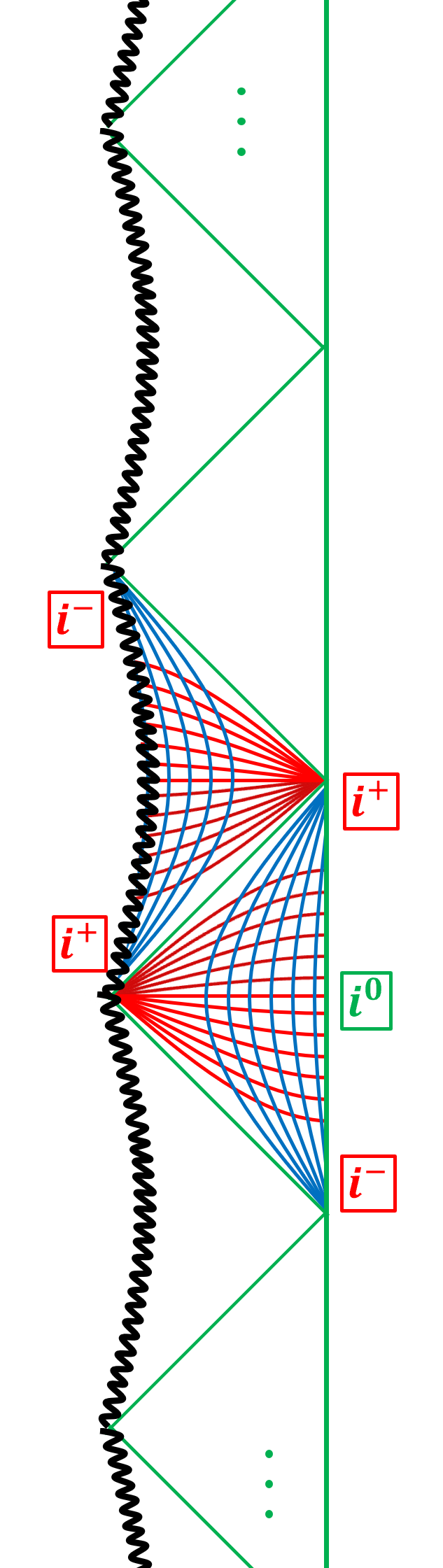}
        \caption{extremal case}\label{fig:Full_DR5DCS:Penrose_daiagram_q_corrs_ext}
    \end{subfigure}
    \caption{Penrose diagrams of the semiclassical eternal black hole with nonvanishing axial torsion. The two singular horizons coalesce into a single degenerate horizon in the extremal limit, shown schematically in panel (b).}\label{fig:Penrose_q_corrs}
\end{figure*}

For the following construction we take $\varepsilon>0$ and $D>0$. Consequently, $\Lambda>0$ between the two horizons, i.e. for $\mathrm{z}\in(\mathrm{z_{-}},\mathrm{z}_{+})$, while $\Lambda<0$ for $\mathrm{z}<\mathrm{z}_{-}$ or $\mathrm{z}>\mathrm{z}_{+}$. For the static patches we choose the sign of the tortoise coordinate opposite to that in Eq.~\eqref{tortuozna_koord}. A straightforward calculation of the tortoise coordinate yields
\begin{equation}
    \frac{\sigma}{l}=\frac{1}{\kappa l}\ln\left|\frac{\mathrm{z}-\mathrm{z}_{+}}{\mathrm{z}-\mathrm{z}_{-}}\right|.\label{Full_DR5DCS_q_corr_sigma_sol}
\end{equation}
To continue the metric across the singular horizons, we introduce Kruskal coordinates using the surface gravity:
\begin{equation}
    |\kappa x^{\pm}|=e^{\pm\kappa\sigma^{\pm}},
\end{equation}
where the overall sign is chosen according to the quadrant of spacetime covered by the coordinates. We begin by examining the region $\mathrm{z}>\mathrm{z}_{+}$, which corresponds to the exterior of the black hole. In this domain, the Kruskal coordinates are defined as
\begin{equation}
    \kappa x^{+}=e^{\kappa\sigma^{+}}\hspace{5mm}\land\hspace{5mm}\kappa x^{-}=-e^{-\kappa\sigma^{-}}.
\end{equation}
In the limit $\mathrm{z}\to\mathrm{z}_{+}$, we find $\sigma\to-\infty$, so that $x^{+}\to 0$ and $x^{-}\to 0$ at fixed $t$. The two null branches of the horizon are $x^+=0$ and $x^-=0$, and their intersection is the bifurcation point of the continued metric. Conversely, taking $\mathrm{z}\to\infty$ leads to $\sigma\to 0$, which implies $\kappa^{2}x^{+}x^{-}=-1$. This is the timelike conformal boundary at spatial infinity. Therefore, the region $\mathrm{z}>\mathrm{z}_{+}$ exhibits a Poincar\'e-patch-like structure, even though the underlying geometry is not that of pure AdS spacetime. It corresponds to the first quadrant in Fig.~\ref{fig:Full_DR5DCS:Penrose_daiagram_q_corrs_non_ext}.

To access the region located between the two horizons, i.e., $\mathrm{z}_{-}<\mathrm{z}<\mathrm{z}_{+}$, one must first cross the outer horizon at $\mathrm{z}=\mathrm{z}_{+}$. Consequently, this intermediate region lies in the second quadrant of Fig.~\ref{fig:Full_DR5DCS:Penrose_daiagram_q_corrs_non_ext}. Within it, both $x^{+}>0$ and $x^{-}>0$ hold. On both sides of the outer horizon, the metric is
\begin{equation}
    \mathrm{d}s^{2}=-\frac{D^{2}(\mathrm{z}-\mathrm{z}_{-})^{4}}{4\varepsilon^{2}}\,\mathrm{d}x^{+}\mathrm{d}x^{-}.
\end{equation}
The coefficient has the same finite, nonzero limit at $\mathrm{z}=\mathrm{z}_{+}$, giving a continuous metric continuation across the curvature singularity. This construction joins open solution patches and leaves the field equations at the singular boundary unspecified. Approaching the inner horizon $\mathrm{z}=\mathrm{z}_{-}$ drives $\sigma\to+\infty$, which in turn implies $x^{+}\to\infty$ and $x^{-}\to\infty$ at fixed $t$. The intersection of the corresponding hypersurfaces defines the second bifurcation point. Since we have not yet entered the $\mathrm{z}<\mathrm{z}_{-}$ domain, we introduce a redefined tortoise coordinate in Eq.~\eqref{Full_DR5DCS_q_corr_sigma_sol}, now adapted to a new set of Kruskal coordinates centered at this second bifurcation point (in direct analogy with the Reissner–Nordström case \cite{Kerol,Soltani_2023}):
\begin{equation}
    \frac{\sigma'}{l}=\frac{1}{\kappa l}\ln\left|\frac{\mathrm{z}-\mathrm{z}_{-}}{\mathrm{z}-\mathrm{z}_{+}}\right|,\hspace{5mm}|\kappa x'^{\pm}|=e^{\pm\kappa\sigma'^{\pm}},
\end{equation}
because the fourth quadrant relative to the second bifurcation point is equivalent to the second quadrant of the first bifurcation point. In this coordinate system, the limit $\sigma'\to-\infty$—or, equivalently, $x'^{+}=0$ or $x'^{-}=0$ in Kruskal coordinates—identifies the inner horizon $\mathrm{z}=\mathrm{z}_{-}$. On both sides of this horizon the metric is
\begin{equation}
    \mathrm{d}s^{2}=-\frac{D^{2}(\mathrm{z}-\mathrm{z}_{+})^{4}}{4\varepsilon^{2}}\,\mathrm{d}x'^{+}\mathrm{d}x'^{-}.
\end{equation}
The coefficient has the same finite, nonzero limit on both sides. Passing through this horizon in the continuous metric continuation takes us into the black hole interior characterized by $\mathrm{z}<\mathrm{z}_{-}$, which, as seen from the second bifurcation point, lies in quadrant III. In the limit $\mathrm{z}\to-\infty$, we obtain $\sigma'=0$, or in terms of Kruskal coordinates $\kappa^{2}{x'^{+}x'^{-}}=-1$, signaling the approach to the second timelike conformal boundary at spatial infinity, if that asymptotic region lies in the physical domain of the fields. Repeating the continuation of the metric in all remaining quadrants generates two further bifurcation points, and iterating the construction indefinitely yields an infinite tower–like arrangement of metric patches, analogous to that of the Reissner–Nordström spacetime \cite{Soltani_2023} and closely resembling that of the rotating three-dimensional BTZ black hole \cite{BTZ}.

{
\subsection{Field content constraints}\label{Sec:Q_corrs_Filed_constraints}

The presence of two horizons motivates us to construct a solution analogous to a Reissner–Nordström or rotating BTZ black hole spacetime. We therefore seek a regular right exterior for $\mathrm{z}\in(\mathrm{z}_{+},+\infty)$ and a regular region between the horizons for $\mathrm{z}\in(\mathrm{z}_{-},\mathrm{z}_{+})$, allowing for a possible singularity at $\mathrm{z}=\mathrm{z}_{\mathrm{S}}<\mathrm{z}_{-}$.The endpoint $\mathrm{z}_{\mathrm S}$ is fixed by requiring the field content in the inner static region to satisfy both conditions: $\mathrm{x}>0$ and $\theta^{2}>0$. The second static patch then occupies the interval $\mathrm{z}\in(\mathrm{z}_{\mathrm{S}},\mathrm{z}_{-})$. Since the condensation-driven singularity cannot be eliminated from the horizons, we allow it to remain. We demand the fields to be regular in all three patches of the spacetime. This constrains the allowed values of the integration constants that appear in the appropriate solutions. A detailed derivation of these bounds for all three possibilities of the static patch solutions, as well as the inter-horizon patch, is given in App.~\ref{App:For_Sec_VIII}.

We require the dilaton field $\mathrm{x}$ to approach the same finite, positive value from either side of every singular horizon. This continuity gives the three-sphere an identical limiting radius on both sides and ensures continuity of the five-dimensional metric. As shown in App.~\ref{App:For_Sec_VIII}, at a horizon where the dilaton is positive, $\Phi^{2}$ and the torsion scalar invariant $T_{\mu}T^{\mu}=\Lambda\mathrm{K}^{\paral2}$ do not admit a common finite limit. It turns out that the positivity of the dilaton field does not add any additional bounds on the parameter domain. In addition, we require the axial torsion $\theta^{2}$ to be continuous. This condition, however, severely restricts the allowed parameter space.

Each static patch admits three possible choices, so we defer the analysis of all patch combinations to App.~\ref{App:For_Sec_VIII}. Here we consider the III--I--II construction, in which a Type-III exterior (\ref{EMT_theta_neq0_3_fields}) is joined to a Type-II inner static patch (\ref{EMT_theta_neq0_2_fields}) through the Type-I region. This construction is the most illustrative because it exhibits all three possible types of endpoint $\mathrm{z}_{\mathrm{S}}$: one at which the dilaton vanishes, one at which the axial torsion vanishes, and one at which the dilaton diverges.

At fixed $P$, the requirements $\mathrm{x}>0$ and $\theta^2>0$ give bounds on $\eta$ at each point of a pole-free interval. The sharp bounds are obtained by comparing the restrictions at interior stationary points with their limits at the ends of the interval. Saturation in the open interval is excluded. At a horizon, admissibility is decided by the one-sided behavior of the fields, and the matching requires a finite positive dilaton limit.

For the Type-III exterior, Eqs.~\eqref{eq:quantum_type_iii_interval} and \eqref{eq:quantum_type_iii_negative} give the bounds shown in the right panel of Fig.~\ref{fig:quantum_type_iii_bounds}. The constants obtained by matching at $\mathrm{z}_{+}$ must satisfy the Type-I bound in Eq.~\eqref{Eq:App:VIII:constraints_type_I} throughout the inter-horizon interval, as illustrated in Fig.~\ref{fig:quantum_type_i_bounds}. Starting from $\mathrm{z}_{-}$ and moving inward, the first dilaton pole or zero of $\mathrm{x}$ or $\theta^2$ determines the endpoint $\mathrm{z}_{\mathrm S}$. The corresponding Type-II bound is given in Eq.~\eqref{Eq:App:VIII:constraints_type_II}, and the three endpoints are illustrated in the left panel of Fig.~\ref{fig:quantum_type_ii_bounds}.

Next, we impose the continuity of the dilaton field across both horizons. The constants $P$ and $\eta$ are chosen separately in the three patches, while $D$, $\varepsilon$, $\kappa$ and $\mathrm{z}_{0}$ are common to all of them. We denote the constants of the right static, inter-horizon and inner static patches by the subscripts $+$, $\mathrm{I}$ and $-$, respectively. We start from the right static patch and evaluate Eq.~\eqref{EMT_theta_neq0_3_fields} at $\mathrm{z}_{+}$. Since $\sqrt{-\Lambda}\to0$, the exterior limit $\mathrm{x}_{+}$ is given by
\begin{equation}
    \frac{2}{3}\left(\frac{\mathrm{x}_{+}}{\sinh\mathrm{z}_{+}}\right)^{3}
    =\frac{2D}{P_{+}}\tanh\mathrm{z}_{+}-\eta_{+}.
    \label{eq:quantum_dilaton_exterior_limit}
\end{equation}
Using Eq.~\eqref{EMT_theta_neq0_1_fields}, equality of the two limits at $\mathrm{z}_{+}$ fixes $\eta_{\mathrm I}$ once $P_{\mathrm I}$ is chosen. The same Type-I solution then determines the limit $\mathrm{x}_{-}$ at $\mathrm{z}_{-}$. Finally, equality with the inner Type-II limit fixes $\eta_{-}$ once $P_{-}$ is chosen. In order, these relations read
\begin{align}
    \eta_{\mathrm I}
    &=\frac{2}{3}\left(\frac{\mathrm{x}_{+}}{\cos\mathrm{z}_{+}}\right)^3
      +\frac{2D}{P_{\mathrm I}}\cot\mathrm{z}_{+},\nonumber\\
    \frac{2}{3}\left(\frac{\mathrm{x}_{-}}{\cos\mathrm{z}_{-}}\right)^3
    &=\eta_{\mathrm I}-\frac{2D}{P_{\mathrm I}}\cot\mathrm{z}_{-},\nonumber\\
    \eta_{-}
    &=\frac{2}{3}\left(\frac{\mathrm{x}_{-}}{\cosh\mathrm{z}_{-}}\right)^3
      +\frac{2D}{P_{-}}\coth\mathrm{z}_{-}.
    \label{eq:quantum_dilaton_matching_type_ii}
\end{align}
The complete Type-III exterior with finite positive dilaton requires $\mathrm{z}_{+}>0$ and $P_{+}\neq0$. Finiteness of a positive Type-I dilaton requires $P_{\mathrm I}\neq0$ and nonzero sine and cosine at both horizons. The absence of poles then places both horizons in the same open quadrant, as in Eq.~\eqref{eq:quantum_type_i_matching_quadrant},
\[
    \frac{m\pi}{2}<\mathrm{z}_{-}<\mathrm{z}_{+}<\frac{(m+1)\pi}{2},
    \qquad m=0,1,2,\ldots .
\]
In particular, $\varepsilon\kappa l/D<\pi/4$ and $\mathrm{z}_{-}>0$, so the inner Type-II limit also requires $P_{-}\neq0$. For any pole-free exterior satisfying the Type-III bounds with $\mathrm{x}_{+}>0$, the admissible $P_{\mathrm I}$ are precisely those for which the first two lines of Eq.~\eqref{eq:quantum_dilaton_matching_type_ii} give $\mathrm{x}_{-}>0$ and satisfy the pole condition and Eq.~\eqref{Eq:App:VIII:constraints_type_I} on the whole middle interval. The last line then determines $\eta_{-}$ for each $P_{-}$. We keep precisely those choices for which the inner denominator is nonzero and Eq.~\eqref{Eq:App:VIII:constraints_type_II} holds throughout the inner interval.

If we further require continuity of $\theta^2$, we first evaluate its exterior limit $\theta_{+}^{2}$ from Eq.~\eqref{EMT_theta_neq0_3_fields}. The Type-I $\theta^{2}$ equation then fixes $\eta_{\mathrm I}$. The resulting Type-I solution determines $\theta_{-}^{2}$, which fixes $\eta_{-}$ in the same way. The two conditions read
\begin{align}
    \eta_{\mathrm I}
    &=\frac{\mathrm{x}_{+}}{\cos\mathrm{z}_{+}}
      \left(\theta_{+}^{2}-1-\frac{\mathrm{x}_{+}^{2}}{3\cos^{2}\mathrm{z}_{+}}\right),\nonumber\\
    \eta_{-}
    &=\frac{\mathrm{x}_{-}}{\cosh\mathrm{z}_{-}}
      \left(\theta_{-}^{2}-1-\frac{\mathrm{x}_{-}^{2}}{3\cosh^{2}\mathrm{z}_{-}}\right).
    \label{eq:quantum_theta_matching}
\end{align}
Substitution in Eq.~\eqref{eq:quantum_dilaton_matching_type_ii} gives
\begin{align}
    P_{\mathrm I}&=
       -\frac{2D\cos^{2}\mathrm{z}_{+}}
         {\mathrm{x}_{+}\sin\mathrm{z}_{+}\,\mathcal{Z}_{\mathrm I,+}},\nonumber\\
    P_{-}&=
       -\frac{2D\cosh^{2}\mathrm{z}_{-}}
         {\mathrm{x}_{-}\sinh\mathrm{z}_{-}\mathcal{Z}_{-}},
    \label{eq:quantum_theta_matching_p}
\end{align}
where $\mathcal{Z}_{\mathrm I,+}=1-\theta_{+}^{2}+\mathrm{x}_{+}^{2}/\cos^{2}\mathrm{z}_{+}$ and $\mathcal{Z}_{-}=1-\theta_{-}^{2}+\mathrm{x}_{-}^{2}/\cosh^{2}\mathrm{z}_{-}$ are evaluated on the Type-I side of $\mathrm{z}_{+}$ and the Type-II side of $\mathrm{z}_{-}$, respectively. The first line fixes $P_{\mathrm I}$ before the inner-horizon limits are evaluated. A zero of either denominator excludes the corresponding finite match. Hence continuity of $\theta^2$ fixes the remaining constants and is possible precisely when the resulting fields satisfy the same exact open-patch bounds. If $\theta_{-}^{2}=0$ at positive dilaton, the Type-II bound requires $P_{-}<-2\kappa l\cosh\mathrm{z}_{-}$, as follows from the one-sided test in App.~\ref{App:For_Sec_VIII}.

\begin{figure}[hptb]
    \centering
    \includegraphics[width=0.9\columnwidth]{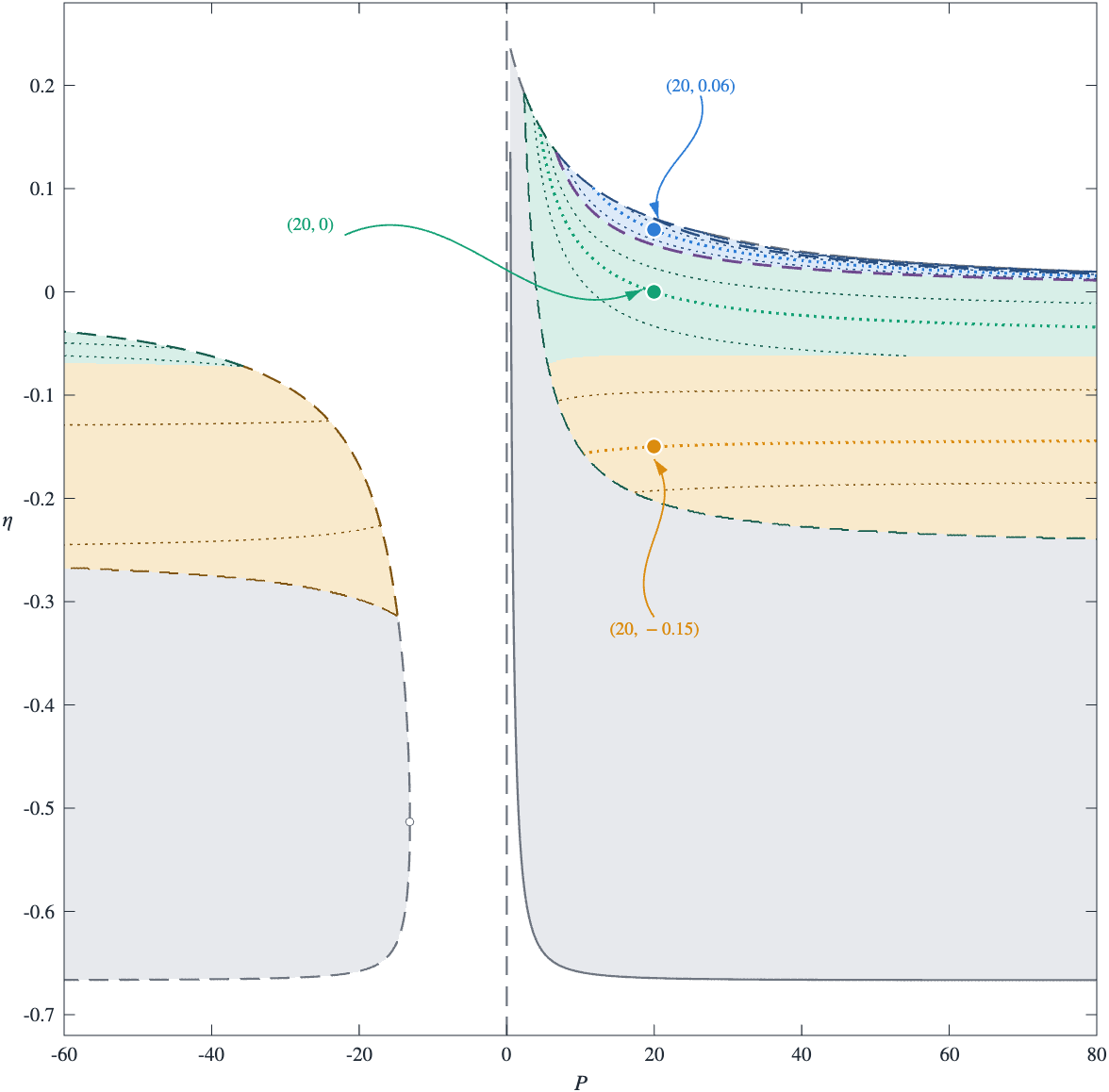}
    \caption{Parameter diagram for the III--I--II construction with $D=1$, $\varepsilon=0.05$, $\kappa l=1$, and $\mathrm{z}_{0}=1$ is depicted in this figure. The axes represent the exterior constants $P$ and $\eta$. White areas do not meet the exterior requirements, gray areas permit only dilaton matching, and colored areas additionally allow $\theta^2$ to remain continuous. In the yellow, green, and blue areas, the inner patches terminate at $\theta^2=0$, a dilaton pole, and $\mathrm{x}=0$, respectively. Dotted curves trace constant values of $\mathrm{z}_{\mathrm S}$. Equality is included at solid boundaries and excluded at dashed ones. The isolated dashed curves in blue and violet rule out divergent $P_{\mathrm I}$ and $P_{-}$, respectively. The three marked points correspond to the field profiles shown in Fig.~\ref{fig:Polja_q_corr}.}
    \label{fig:quantum_matching_viii}
\end{figure}
\begin{figure*}[hptb]
    \centering
    \includegraphics[width=0.99\linewidth]{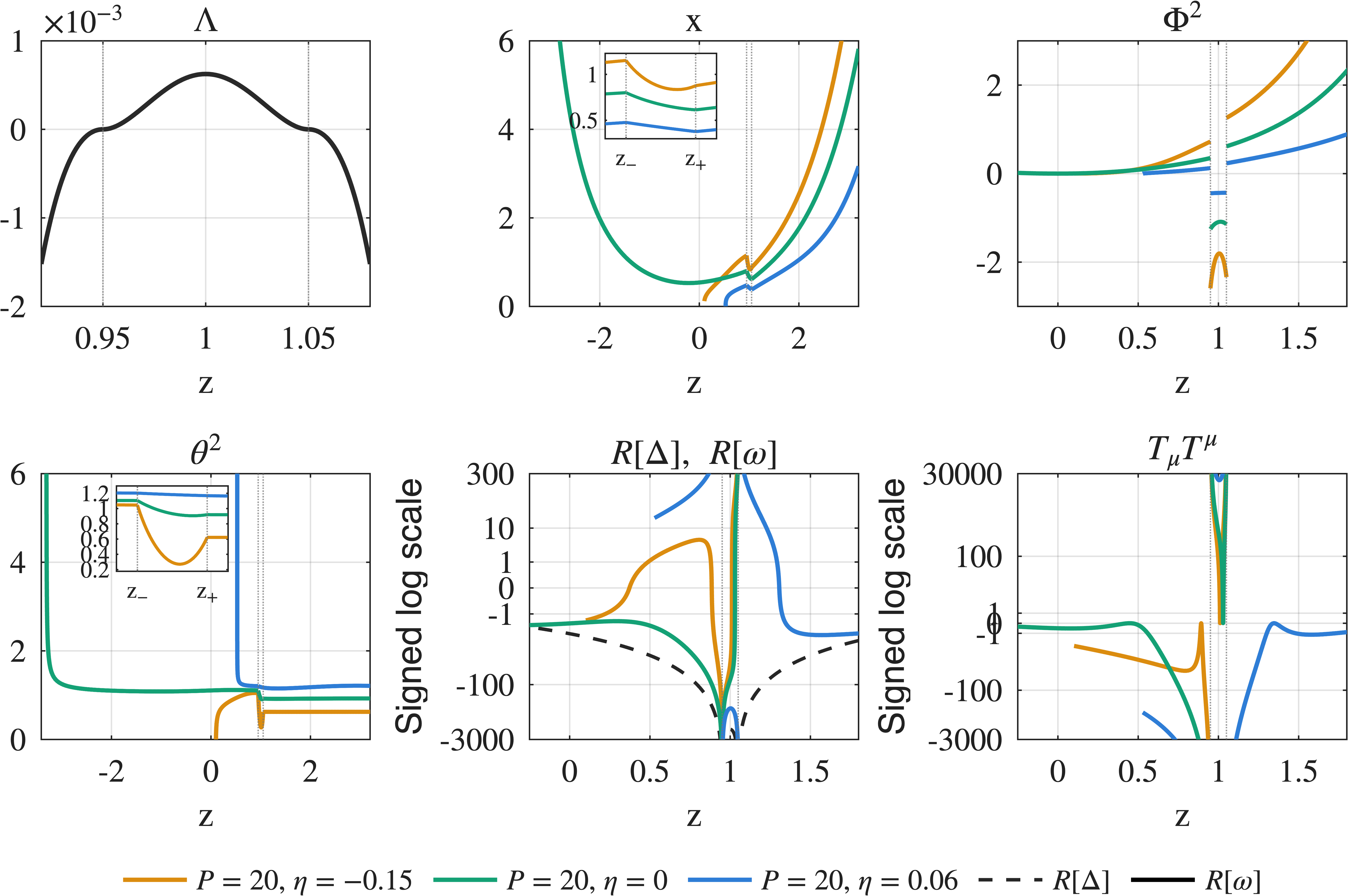}
    \caption{Field profiles for the three III--I--II solutions identified in Fig.~\ref{fig:quantum_matching_viii}, with $l=1$ are shown in this figure. In the exterior, $P=20$, while $\eta=-0.15$, $0$, and $0.06$ correspond to the yellow, green, and blue curves, respectively. Vertical dotted lines indicate the horizons, where the matching of $\mathrm{x}$ and $\theta^2$ is shown in the insets. Dashed curves represent $R[\Delta]$, and solid curves represent $R[\omega]$. The curvature and torsion panels are plotted on a signed logarithmic scale.}
    \label{fig:Polja_q_corr}
\end{figure*}

The three examples in Figs.~\ref{fig:quantum_matching_viii} and \ref{fig:Polja_q_corr} have the same exterior $P$ and differ in $\eta$. In the yellow solution $\theta^2$ first vanishes at $\mathrm{z}_{\mathrm S}\simeq0.101$, where $\mathrm{x}>0$ and the two-dimensional metric is regular. The green solution reaches a dilaton pole at $\mathrm{z}_{\mathrm S}\simeq-3.310$, while in the blue solution $\mathrm{x}$ vanishes at $\mathrm{z}_{\mathrm S}\simeq0.529$.

Once the exterior has a finite positive dilaton at $\mathrm{z}_{+}$ and both horizons lie in the same open quadrant, continuity of $\mathrm{x}$ across both horizons places no further restriction on the exterior constants. Imposing continuity of $\theta^2$ fixes the remaining constants and restricts the exterior domain through the Type-I bounds, with additional excluded curves determined by the choice of inner solution. As shown in App.~\ref{sec:quantum_horizon_matching}, different inner branches can give different endpoints for the same exterior and the same horizon values of $\mathrm{x}$ and $\theta^2$. The matched dilaton gives a common finite internal radius at each horizon. The quantum stress still diverges there, and $\Phi^2$ and $T_\mu T^\mu$ have no common finite limit across either horizon.
}

The curvature singularities occur on a branch that requires non-vanishing contorsion. The trace of the Polyakov--Liouville EMT, $T^\mu{}_\mu=\hbar R[\Delta]/(24\pi)$, diverges at the same locations. Therefore, we interpret this divergence as a condensation of quantum matter stress at the horizons induced by the nonvanishing torsion. In this way, we distinguish these solutions from vacuum naked singularities.

Let us now compare the Type-III exterior near its horizon with the Riemannian Hartle--Hawking solution of \cite{DjordjevicRiemannianDR5DCS}. The dilaton $\mathrm{x}$ provides a natural variable for the comparison, since the internal sphere has radius $l\mathrm{x}$. With the aid of Eq.~\eqref{eq:quantum_dilaton_exterior_limit}, we fix the exterior constants so that both solutions share the horizon value $\mathrm{x}_+=\sqrt{\mu}$. If $(\diff\mathrm{x}/\diff\mathrm{z})_+$ is finite and positive in the Type-III exterior, Eq.~\eqref{Full_DR5DCS_q_corr_Lambda_sol} yields $\sqrt{-\Lambda}\simeq\kappa l(\mathrm{z}-\mathrm{z}_+)$. Rewriting the near-horizon expressions in terms of the dilaton, we obtain
\begin{equation}
    -\Lambda\simeq
    \begin{dcases}
        \dfrac{(\kappa l)^2(\mathrm{x}-\mathrm{x}_+)^2}
        {\left[(\diff\mathrm{x}/\diff\mathrm{z})_+\right]^2},
        & \hspace{-2mm}\text{Type-III},\\[4pt]
        \left(2\sqrt{\mu}-\dfrac{\varepsilon}{1+\mu}\right)
        (\mathrm{x}-\mathrm{x}_+),
        & \hspace{-2mm}\text{Riemannian}.
    \end{dcases}
    \label{eq:quantum_hartle_hawking_lapse_comparison}
\end{equation}
In the Type-III case, the zero of $\Lambda$ is quadratic when expressed in $\mathrm{x}$, whereas in $\bar{\mathrm{x}}$ it is simple for both solutions. Equation~\eqref{z-koordinata} shows why: near the Type-III horizon, the displacement in $\bar{\mathrm{x}}$ scales as $(\mathrm{x}-\mathrm{x}_+)^2$, so the quadratic zero in $\mathrm{x}$ is consistent with nonzero surface gravity.

The two solutions also differ in the behavior of the Riemannian scalar curvature of the two-dimensional spacetime. Near the horizon, the curvature takes the form
\begin{equation}
    R[\Delta]\simeq
    \begin{dcases}
        -\dfrac{2D}{\varepsilon\kappa l^3}
        \dfrac{(\diff\mathrm{x}/\diff\mathrm{z})_+}{\mathrm{x}-\mathrm{x}_+},
        & \text{Type-III},\\[6pt]
        -\dfrac{2}{l^2},
        & \text{Riemannian}.
    \end{dcases}
    \label{eq:quantum_hartle_hawking_curvature_comparison}
\end{equation}
The Type-III result is obtained from $R[\Delta]=-2D/(\varepsilon l^2\sqrt{-\Lambda})$, whereas the Riemannian curvature remains constant through first order in $\varepsilon$. At the same order, $\lvert\mathcal{D}\rvert=\lvert\diff\mathrm{x}/\diff\bar{\mathrm{x}}\rvert$ diverges like $(\mathrm{x}-\mathrm{x}_+)^{-1}$ in the Type-III case, while $\mathcal{D}$ equals $1$ in the Riemannian case.

The extremal limit is obtained by taking $\kappa \to 0$. In this limit, the two zeros of $\Lambda$ coalesce into a single degenerate horizon at $\mathrm{z}=\mathrm{z}_{0}$, and the inter-horizon region disappears. The resulting horizon is still singular because the curvature $R[\Delta]=-4/[l^{2}(\mathrm{z}-\mathrm{z}_{0})^{2}]$ diverges as $\mathrm{z}\to\mathrm{z}_{0}$. A terminal singularity at $\mathrm{z}_{\mathrm{S}}<\mathrm{z}_{0}$ can occur only if the chosen static branch respects the field bounds throughout the corresponding interval. In the extremal limit, the state functions vanish, $t_{\pm}(\sigma^{\pm})=0$, implementing the Boulware prescription on the static patches. In the Riemannian Boulware solution presented in \cite{DjordjevicRiemannianDR5DCS} with $\mu>0$, the first-order correction to $\Lambda$ has a logarithmic divergence at the classical horizon, whereas $R[\Delta]=-2/l^2$. Perturbation theory breaks down at the classical horizon and therefore cannot establish what happens to it in the Riemannian case. In the present study, by contrast, the horizon is always present.

The Penrose diagrams for the non-extremal and extremal cases are presented in Figs.~\ref{fig:Full_DR5DCS:Penrose_daiagram_q_corrs_non_ext} and \ref{fig:Full_DR5DCS:Penrose_daiagram_q_corrs_ext}, respectively. The non-extremal tower depicts the continuous joining of metric patches across null curvature singularities. The fields are defined on the admissible open intervals within those patches. Here, one finds an infinite sequence of bifurcation points labeled $B_{n}$ and $B_{n}'$. The points $B_{n}$ are associated with the outer horizon, while the $B_{n}'$ correspond to the inner horizon. Each $B_{n}$ bifurcation point partitions the spacetime into four distinct regions. Two of these regions represent the outer universes with timelike conformal boundaries at spatial infinity, while the remaining two describe the inter-horizon regions where $\Lambda>0$ and the roles of space and time are interchanged. The $B_{n}'$ bifurcation points, in turn, separate two static sectors from two inter-horizon regions. In the illustrated branch the terminal singularity at $\mathrm{z}_{\mathrm{S}}$ is timelike, since it lies in a static region with $\Lambda<0$. The extremal panel is schematic, as a global construction of the extremal continuation requires a separate analysis. The timelike conformal boundaries, null singular joins, and their intersections are drawn in green, whereas the terminal singularities are indicated by wavy black lines. Constant-time slices are shown in red, and hypersurfaces of constant $\mathrm{z}$ are drawn in blue.

{
\section{Final remarks and outlook}

In a broader research program, we would like to analyze how torsion affects the thermodynamic properties of gravitational systems. From the standpoint of coarse-grained entropy, numerous questions remain unresolved about the role of torsion in black hole thermodynamics. In certain models, torsion leads to a well-defined conserved quantity, often called torsion hair, whereas in others it effectively becomes a fundamental constant of spacetime, which sometimes can be regarded as secondary hair. In the latter case, the first law of thermodynamics does not treat torsion as a thermodynamic variable, but rather as a fixed parameter. This already makes the study of torsion in classical gravity an important and active field of research.

A further question is how torsion affects the “island rule” used to calculate fine-grained entropy in gravitational systems and, in turn, how it influences the Page curve. The answer to this question is presently unknown. The objective of this paper is therefore to obtain well-defined solutions with torsion, so that in future studies one can analyze the fine-grained entropy in a gravitational system that includes torsion. A suitable framework featuring a well-known BTZ-like black hole solution with non-zero torsion is a five-dimensional Chern-Simons theory. However, for studying fine-grained entropy, it is crucial to have a well-defined solution with non-zero torsion in two-dimensional spacetime. To this end, we perform a dimensional reduction of the 5DCS theory over a three-sphere, yielding an effective 2D theory. The resulting model is a two-dimensional dilaton gravity theory that not only contains extra fields originating from the five-dimensional torsion but also admits solutions with non-vanishing torsion in 2D. The present work directly extends the study of the Riemannian case in \cite{DjordjevicRiemannianDR5DCS} to the setting of Riemann–Cartan geometry.

We carry out the reduction in the first-order formalism using the most general ansatz for the vielbein and spin-connection compatible with spherical symmetry. We then recast the action in the second-order formalism, taking as fundamental fields the metric $g_{\mu\nu}$, the contorsion $\mathrm{K}_{\mu}$, the dilaton $\mathrm{x}$, and two fields arising from the higher-dimensional spin connection: the axial torsion $\theta$ and the vector field $\phi_{\mu}$. For matter independent of $\theta$, the square of the axial torsion acts effectively as a Lagrange multiplier, imposing an additional constraint that substantially restricts the admissible solutions when $\theta\neq0$.

After varying the reduced action, we use the symmetric Killing ansatz to express the full set of equations in terms of a single coordinate. Solving these equations reveals two branches. In the first branch, the vacuum metric for $\mu>0$ describes a two-dimensional BTZ black hole with axial torsion and a static exterior. This establishes a Birkhoff-type result for the metric in the Killing-symmetric sector. This branch includes the solution obtained by reducing the known five-dimensional black hole with axial torsion as well. In the second branch, some fields remain arbitrary functions of coordinates. This arbitrariness may reflect residual gauge freedom in the full 5DCS theory.

We also construct a classical gravitational collapse scenario and derive an expression for the resulting black hole mass, with $\mu=0$ corresponding to the massless reference spacetime. We consider two ansatzes for the sources. The first is the standard choice, in which only the ingoing component of the energy–momentum tensor is nonzero. The absence of a $\delta'$ term in this component requires $\theta^2$ to be continuous across the shell. This gives collapse at fixed axial torsion, which can be compared with the thermodynamics at fixed topological sector in \cite{andrianopoli2026}. If we instead allow a broader class of admissible sources to include $\delta'$ terms, Eq.~\eqref{Eq:theta_jump} expresses the jump in $\theta^{2}$ as a function of the contorsion source normalization $\zeta$. Whether this constant is a genuine asymptotic charge remains an open question that we will address in future work on the thermodynamics of this theory.

We next examine general symmetric solutions in the presence of nonvanishing matter fields. We restrict our analysis to purely two-dimensional matter, for which the energy–momentum tensor (EMT) $T_{\mu\nu}$ and the contorsion current $T_{\mu}^{\mathrm{K}}$ are the only possible nonzero sources. We consider three distinct cases. In the minimally coupled matter theories considered here, the EMT is the only nonzero source. When $\theta\neq0$ and $\mathcal{Z}\neq0$, the additional equation strongly constrains the EMT. Its only nonvanishing component is normal to the Killing vector and is determined by the metric function $\Lambda$, which gives the norm of that vector, and an additional constant $D$. The remaining fields can likewise be written in terms of $\Lambda$ and a spacetime coordinate. We distinguish four types of solutions according to the signs of the Killing vector norm and of $\mathrm{x}^{2}+\Lambda(\phi^{\perp})^{2}$. In the zero-current sourced sector, if the axial torsion vanishes, the solutions reduce to the Riemannian sector.

The remainder of the paper focuses on minimally coupled theories with nonvanishing axial torsion, for which these four types of solutions are relevant. Their most striking feature is the presence of singular horizons. For $D\neq0$, the trace of the EMT diverges as $\Lambda\to0$. We interpret this divergence as a condensation of matter stress at the horizon induced by the coupling to non-vanishing torsion. Every black-hole solution in this sourced sector exhibits this stress singularity, even when the metric itself extends smoothly across the horizon. The curvature can also diverge, as in the solution of Sec.~\ref{Sec:Q_CORRS}.

The BTZ and Schwarzschild examples establish that the horizon limit of the internal radius depends on the branch of the additional fields. For either metric, the radius can diverge, vanish, or approach a common finite value under the first Type-$\mathrm{IV}_{\pm}$ matching convention. The Type-$\mathrm{IV}_{+}$ BTZ example shows that continuity of the dilaton and finite Riemann--Cartan curvature can coexist with jumps in $\Phi^2$ and $\theta^2$ (see Eq.~\eqref{eq:14-special} and Fig.~\ref{fig:BTZ_horizon_limits}). The spatial extent of the fields depends on the background as well. In Schwarzschild the upper-sign exterior terminates at a finite radius, and the complete exteriors retain a nonzero stress trace at spatial infinity (see Figs.~\ref{fig:Schwarzschild_matchings} and \ref{fig:schwarzschild_parameter_space}).

The horizon-free backgrounds of App.~\ref{App:Dodatak_VI} show that finite endpoints also arise on a regular two-dimensional metric. The AdS and static Minkowski analyses identify branches that extend over the full spatial line and branches that are cut off by a dilaton pole, a vanishing dilaton, or a zero of $\theta^2$ (see Figs.~\ref{fig:ds_ads_parameter_space} and \ref{fig:minkowski_parameter_space}). In de Sitter and cosmological Minkowski, the internal sphere can collapse in finite proper time while the two-dimensional metric and the matter stress remain regular. When the cosine zero coincides with a zero of the dilaton denominator, Eqs.~\eqref{eq:ds_rc_curvature} and \eqref{eq:mink_cos_curvature} give exceptional cases in which the sphere collapses with finite Riemann--Cartan curvature.

A nonminimal coupling to the Riemann–Cartan curvature in the matter action allows a broader class of solutions in which the contorsion current can have a nonzero component along the Killing vector. For $\theta\neq0$, these solutions directly extend the four types described above and introduce one additional case. In the most general case, the contorsion current also has a nonzero component normal to the Killing vector. This occurs when the matter action includes an explicit coupling to torsion. We leave a detailed investigation of these two cases for future work. In particular, we expect the coupling to nonzero torsion to be a promising direction. The appendices provide a complete classification of Killing-symmetric solutions under the stated matter-source assumptions.

In the preceding examples, the metric is given, and the remaining fields are determined in terms of it. To obtain the metric from the matter equations, we examine various ways of coupling matter to gravity within the DR5DCS framework, choosing to treat matter as minimally coupled to the gravitational field. In this setup, we demonstrate that a real scalar field theory with a standard mass term yields an expanding two-dimensional de Sitter metric. The internal $\mathbb S^3$ oscillates between successive collapses. At these epoch boundaries the torsion invariant and the Riemann-Cartan curvature generically diverge, while Riemannian curvature remains finite. These singularities resemble the known sudden singularities. Furthermore, we showed that when a local $U(1)$ symmetry is introduced—thereby generating an interaction between a massless complex scalar field and the electromagnetic field—the resulting geometry is a power-law cosmology in the explicit solution, with an initial Riemannian curvature singularity at the origin on branches which reach that origin. Although the broader objective is to study the fine-grained entropy of cosmological spacetimes, this is not our present focus.

We find that pure electrodynamics with nonzero charge restricts the solutions to the Riemannian sector. The varying-dilaton branch then admits a charged black hole solution with a single horizon for $\mu>0$. This configuration is relevant for computing the Page curve and for analyzing how electric charge influences the fine-grained entropy in this model. Nevertheless, within this line of work, our main interest lies in solutions featuring non-vanishing torsion. A more promising case concerns the spinor field theory. We show that the equations of motion derived from the symmetrized, minimally coupled spinor theory in the sourced $\theta\neq0$ sector require $V[\sigma]=m\sigma$ on the range of $\sigma$ attained by the solution. For constant $\Lambda$, only the value and slope of the potential at a single $\sigma$ are fixed. Although this is a stringent restriction, once it is imposed, the equations of motion leave $\Lambda$ locally arbitrary. Several avenues, therefore, remain open. For instance, the analysis could be extended to fermionic soliton stars, or an additional field could be introduced that determines the metric without coupling to the spinors. Another possibility is to allow the spinor field to interact with other fields, as in spinor electrodynamics. Such interactions may lift the restriction found for the purely massive fermion case, making this a promising direction for future work.

We also analyzed ideal fluid hydrodynamics and showed that, in this case, the metric function $\Lambda$ remains undetermined before an equation of state is specified. Adding an electromagnetic field or a massless scalar field admits flat solutions for suitable fluid equations of state. The resulting solution has a Minkowski metric with nonzero matter stress and torsion. It would be worthwhile to explore the role of the Polyakov–Liouville quantum corrections \cite{Polyakov} in the ideal-fluid thermodynamic framework. An equation of state $p=p(\rho)$ may restrict the admissible metric functions $\Lambda$ because the Polyakov–Liouville EMT depends explicitly on the derivatives of $\Lambda$. Whether a unique metric is selected depends on the resulting equations and boundary data.

Finally, we included the Polyakov–Liouville quantum corrections for the massless scalar field in the Hartle–Hawking state. The Riemannian sector of the theory was studied in \cite{DjordjevicRiemannianDR5DCS}; here, we examine how the solution is modified by the extra constraint that arises when axial torsion is nonzero. Because the PL action contributes only an EMT source, the same four types of solutions remain relevant. We obtain a simple closed-form solution with two singular horizons. Its infinite tower of continuously joined metric patches is reminiscent of the Reissner–Nordström and rotating three-dimensional BTZ black hole solutions. We construct diagrams that identify the admissible regions of parameter space in which the field content exhibits regular behavior.

These parameter diagrams show how the bounds on each patch restrict the possible matchings across the two singular horizons. Once the exterior admits a finite positive dilaton at the outer horizon and the horizons lie in the same open quadrant, matching the dilaton across both horizons leaves the exterior bounds unchanged. Requiring continuity of $\theta^2$ fixes the remaining constants and further restricts the allowed exterior parameters. The quantum stress still diverges at the horizons, and $\Phi^2$ and $T_\mu T^\mu$ have no common finite limits there. Depending on the branch and the constants, an inner patch may end at $\mathrm{x}=0$, at a dilaton pole, or at $\theta^2=0$, where the two-dimensional metric can remain regular. When the horizons coalesce in the extremal limit, the resulting degenerate horizon remains curvature singular.

The direct extension of the results presented here is to study explicit matter couplings that give rise to a nonzero normal component of the contorsion current, $T_{\mathrm K}^{\perp}\neq0$. In particular, we would like to determine whether such a coupling allows the matter stress to remain finite at a Killing horizon. Other directions include nonminimal couplings to Riemann–Cartan curvature, the construction of fermionic stars, spinor electrodynamics, the study of the cosmological torsion singularities found here, and others.

We also plan to study the energy and coarse-grained entropy of the black holes obtained in this work. The collapse analysis raises the question of whether the jump in $\theta^2$ induced by infalling matter corresponds to a change in an independent asymptotic charge. We would like to determine under which boundary conditions such a charge can be defined and whether it enters the first law. 

Another intriguing question concerns whether the two singular horizons of the Hartle--Hawking solution have a dynamical counterpart in semiclassical collapse in the Unruh state for $\theta\neq0$, and which of their properties persist in the presence of a net outgoing flux.

In conclusion, this paper presents a broad class of solutions with nonzero torsion that we hope will prove useful in studying the fine-grained entropy of gravitational systems with torsion. This research program ultimately aims to generalize the Ryu–Takayanagi prescription to theories in which torsion is nonzero. The solutions presented here provide a setting in which to study how torsion enters the fine-grained entropy of gravitational systems and how it affects the island prescription and the Page curve.\\
}

{\bf Acknowledgments}
The work of S.\Dj. and D.\Dj. is supported by the funding provided by the Faculty of Physics, University of Belgrade through Grant No. 451-03-33/2026-03/200162, awarded by the Ministry of Science, Technological Development, and Innovations of the Republic of Serbia.  D.\Dj. acknowledges that his main contribution is related to the initial derivation of the reduced action. Nevertheless, he also took part in numerous discussions over the course of the project. The authors are grateful to Ana \Dj or\dj evi\'c (University of Belgrade) for preparing Figs.~\ref{fig:BTZ_class_collapse_torsion} and \ref{fig:Penrose_q_corrs} in this paper. The authors acknowledge that this research originated within the HINT project: "Towards a Holographic Description of Noncommutative Spacetime: Insights from Chern-Simons Gravity, Black Holes, and Quantum Information Theory", supported by the Science Fund of the Republic of Serbia under grant TF C1389-YF. Although all calculations were carried out by hand, ChatGPT 6.2 Astra was used to verify the results and review the manuscript prior to submission. ChatGPT was also used to generate the numerical plots.

\bibliography{Reference1}

@article{achucarro1986chern,
    author = "Achucarro, A. and Townsend, P. K.",
    editor = "Salam, A. and Sezgin, E.",
    title = "{A Chern-Simons Action for Three-Dimensional anti-De Sitter Supergravity Theories}",
    reportNumber = "Print-87-0078 (CAMBRIDGE)",
    doi = "10.1016/0370-2693(86)90140-1",
    journal = "Phys. Lett. B",
    volume = "180",
    pages = "89",
    year = "1986"
}

@article{AlmheiriEtAl2020PageCurve,
    author = {Almheiri, Ahmed and Mahajan, Raghu and Maldacena, Juan and Zhao, Ying},
    title = {The {Page} curve of {Hawking} radiation from semiclassical geometry},
    journal = {JHEP},
    volume = {2020},
    number = {03},
    pages = {149},
    year = {2020},
    doi = {10.1007/JHEP03(2020)149},
    eprint = {1908.10996},
    archivePrefix = {arXiv},
    primaryClass = {hep-th}
}

@misc{andrianopoli2026,
      title={Thermodynamics of Chern-Simons AdS$_5$ black holes coupled to $\mathrm{SU}(2)$ solitons}, 
      author={Laura Andrianopoli and Dušan Đorđević and Olivera Miskovic},
      year={2026},
      eprint={2604.11894},
      archivePrefix={arXiv},
      primaryClass={hep-th},
      url={https://arxiv.org/abs/2604.11894}, 
}

@article{Banados:1993ur,
    author = "Banados, Maximo and Teitelboim, Claudio and Zanelli, Jorge",
    title = "{Dimensionally continued black holes}",
    eprint = "gr-qc/9307033",
    archivePrefix = "arXiv",
    reportNumber = "IASSNS-AST-93-45",
    doi = "10.1103/PhysRevD.49.975",
    journal = "Phys. Rev. D",
    volume = "49",
    pages = "975--986",
    year = "1994"
}

@article{Barrow2004,
  author  = {Barrow, John D.},
  title   = {Sudden Future Singularities},
  journal = {Classical and Quantum Gravity},
  year    = {2004},
  volume  = {21},
  number  = {3},
  pages   = {L79--L82},
  doi     = {10.1088/0264-9381/21/3/L01}
}

@article{BPPcolaps,
   title={Semi-infinite throat as the end-state geometry of two-dimensional black hole evaporation},
   volume={52},
   ISSN={0556-2821},
   url={http://dx.doi.org/10.1103/PhysRevD.52.3512},
   DOI={10.1103/physrevd.52.3512},
   number={6},
   journal={Physical Review D},
   publisher={American Physical Society (APS)},
   author={Bose, Sukanta and Parker, Leonard and Peleg, Yoav},
   year={1995},
   month={Sep},
   pages={3512–3517}
}

@article{BPPislands,
   title={Page curves for a family of exactly solvable evaporating black holes},
   volume={103},
   ISSN={2470-0029},
   url={http://dx.doi.org/10.1103/PhysRevD.103.126026},
   DOI={10.1103/physrevd.103.126026},
   number={12},
   journal={Physical Review D},
   publisher={American Physical Society (APS)},
   author={Wang, Xuanhua and Li, Ran and Wang, Jin},
   year={2021},
   month={Jun}
}

@article{BrownHenneaux1986,
  author  = {Brown, J. David and Henneaux, Marc},
  title   = {Central charges in the canonical realization of asymptotic symmetries: An example from three-dimensional gravity},
  journal = {Communications in Mathematical Physics},
  year    = {1986},
  volume  = {104},
  number  = {2},
  pages   = {207--226},
  doi     = {10.1007/BF01211153}
}

@article{BTZ,
   title={Black hole in three-dimensional spacetime},
   volume={69},
   ISSN={0031-9007},
   url={http://dx.doi.org/10.1103/PhysRevLett.69.1849},
   DOI={10.1103/physrevlett.69.1849},
   number={13},
   journal={Physical Review Letters},
   publisher={American Physical Society (APS)},
   author={Bañados, Máximo and Teitelboim, Claudio and Zanelli, Jorge},
   year={1992},
   month=sep, pages={1849–1851} }

@article{Canfora:2007xs,
    author = "Canfora, Fabrizio and Giacomini, Alex and Troncoso, Ricardo",
    title = "{Black holes, parallelizable horizons and half-BPS states for the Einstein-Gauss-Bonnet theory in five dimensions}",
    eprint = "0707.1056",
    archivePrefix = "arXiv",
    primaryClass = "hep-th",
    reportNumber = "CECS-PHY-07-14",
    doi = "10.1103/PhysRevD.77.024002",
    journal = "Phys. Rev. D",
    volume = "77",
    pages = "024002",
    year = "2008"
}

@article{CGHS,
   title={Evanescent black holes},
   volume={45},
   ISSN={0556-2821},
   url={http://dx.doi.org/10.1103/PhysRevD.45.R1005},
   DOI={10.1103/physrevd.45.r1005},
   number={4},
   journal={Physical Review D},
   publisher={American Physical Society (APS)},
   author={Callan, Curtis G. and Giddings, Steven B. and Harvey, Jeffrey A. and Strominger, Andrew},
   year={1992},
   month={Feb},
   pages={R1005–R1009}
}

@article{chamseddine1989topological,
    author = "Chamseddine, Ali H.",
    title = "{Topological Gauge Theory of Gravity in Five-dimensions and All Odd Dimensions}",
    reportNumber = "Print-89-0828 (ZURICH)",
    doi = "10.1016/0370-2693(89)91312-9",
    journal = "Phys. Lett. B",
    volume = "233",
    pages = "291--294",
    year = "1989"
}

@article{chern-simons-1974,
    author = "Chern, Shiing-Shen and Simons, James",
    title = "{Characteristic forms and geometric invariants}",
    doi = "10.2307/1971013",
    journal = "Annals Math.",
    volume = "99",
    pages = "48--69",
    year = "1974"
}

@article{Cvetkovic:2017nkg,
    author = "Cvetkovi\'c, Branislav and Simi\'c, Dejan",
    title = "{A black hole with torsion in 5D Lovelock gravity}",
    eprint = "1707.01258",
    archivePrefix = "arXiv",
    primaryClass = "gr-qc",
    doi = "10.1088/1361-6382/aaa3a7",
    journal = "Class. Quant. Grav.",
    volume = "35",
    number = "5",
    pages = "055005",
    year = "2018"
}

@article{deHaro2023,
  author  = {de Haro, Jaume and Nojiri, Shin'ichi and Odintsov, S. D. and Oikonomou, V. K. and Pan, Supriya},
  title   = {Finite-time cosmological singularities and the possible fate of the Universe},
  journal = {Physics Reports},
  year    = {2023},
  volume  = {1034},
  pages   = {1--114},
  doi     = {10.1016/j.physrep.2023.09.003}
}

@article{deser1982topologically,
author = {Deser, S. and Jackiw, R. and Templeton, S.},
year = {1982},
pages = {372--411},
title = {Topologically Massive Gauge Theories},
volume = {140},
number = {2},
journal = {Annals of Physics},
doi = {10.1016/0003-4916(82)90164-6}
}

@article{Donoghue1994EFT,
    author = {Donoghue, John F.},
    title = {General relativity as an effective field theory: The leading quantum corrections},
    journal = {Phys. Rev. D},
    volume = {50},
    number = {6},
    pages = {3874--3888},
    year = {1994},
    doi = {10.1103/PhysRevD.50.3874},
    eprint = {gr-qc/9405057},
    archivePrefix = {arXiv}
}

@article{DREH2,
  title = {Collapse scenario and final state of evaporation for Schwarzschild black hole in dimensionally reduced model of dilaton gravity},
  author = {\DJ{}or\dj{}evi\ifmmode \acute{c}\else \'{c}\fi{}, Stefan and Radovanovi\ifmmode \acute{c}\else \'{c}\fi{}, Voja},
  journal = {Phys. Rev. D},
  volume = {113},
  issue = {10},
  pages = {105010},
  numpages = {33},
  year = {2026},
  month = {May},
  publisher = {American Physical Society},
  doi = {10.1103/q2n7-qnc1},
  url = {https://link.aps.org/doi/10.1103/q2n7-qnc1}
}

@article{DREH3,
  title = {Page curve for an evaporating Schwarzschild black hole in dimensionally reduced model of dilaton gravity},
  author = {\DJ{}or\dj{}evi\ifmmode \acute{c}\else \'{c}\fi{}, Stefan and Radovanovi\ifmmode \acute{c}\else \'{c}\fi{}, Voja},
  journal = {Phys. Rev. D},
  volume = {113},
  issue = {10},
  pages = {105020},
  numpages = {20},
  year = {2026},
  month = {May},
  publisher = {American Physical Society},
  doi = {10.1103/nc2z-hx6s},
  url = {https://link.aps.org/doi/10.1103/nc2z-hx6s}
}

@article{FanChenLu2016,
    author = {Fan, Zhong-Ying and Chen, Bin and L{\"u}, Hong},
    title = {Criticality in {Einstein--Gauss--Bonnet} gravity: gravity without graviton},
    journal = {Eur. Phys. J. C},
    volume = {76},
    pages = {542},
    year = {2016},
    doi = {10.1140/epjc/s10052-016-4389-x},
    eprint = {1606.02728},
    archivePrefix = {arXiv},
    primaryClass = {hep-th}
}

@article{Jackiw,
    author = "Jackiw, R.",
    editor = "Baier, R. and Satz, H.",
    title = "{Lower Dimensional Gravity}",
    reportNumber = "MIT-CTP-1203",
    doi = "10.1016/0550-3213(85)90448-1",
    journal = "Nucl. Phys. B",
    volume = "252",
    pages = "343--356",
    year = "1985"
}

@article{JT1,
    author = "Teitelboim, C.",
    title = "{Gravitation and Hamiltonian Structure in Two Space-Time Dimensions}",
    doi = "10.1016/0370-2693(83)90012-6",
    journal = "Phys. Lett. B",
    volume = "126",
    pages = "41--45",
    year = "1983"
}

@article{JT2,
    author = "Jackiw, R.",
    editor = "Baier, R. and Satz, H.",
    title = "{Lower Dimensional Gravity}",
    reportNumber = "MIT-CTP-1203",
    doi = "10.1016/0550-3213(85)90448-1",
    journal = "Nucl. Phys. B",
    volume = "252",
    pages = "343--356",
    year = "1985"
}

@book{Kerol,
    author = "Carroll, Sean M.",
    title = "{Spacetime and Geometry}",
    isbn = "978-0-8053-8732-2, 978-1-108-48839-6, 978-1-108-77555-7",
    publisher = "Cambridge University Press",
    month = "7",
    year = "2019"
}

@article{Kosmann1972,
  author    = {Kosmann, Yvonne},
  title     = {Dérivées de Lie des spineurs},
  journal   = {Annali di Matematica Pura ed Applicata},
  series    = {IV},
  volume    = {91},
  year      = {1972},
  pages     = {317--395},
}

@article{Lovelock:1971yv,
    author = "Lovelock, D.",
    title = "{The Einstein tensor and its generalizations}",
    doi = "10.1063/1.1665613",
    journal = "J. Math. Phys.",
    volume = "12",
    pages = "498--501",
    year = "1971"
}

@article{MaldecenaJT,
   title={Replica wormholes and the entropy of Hawking radiation},
   volume={2020},
   ISSN={1029-8479},
   url={http://dx.doi.org/10.1007/JHEP05(2020)013},
   DOI={10.1007/jhep05(2020)013},
   number={5},
   journal={Journal of High Energy Physics},
   publisher={Springer Science and Business Media LLC},
   author={Almheiri, Ahmed and Hartman, Thomas and Maldacena, Juan and Shaghoulian, Edgar and Tajdini, Amirhossein},
   year={2020},
   month={May}
}

@article{Ortin:2002qb,
    author = "Ortin, Tomas",
    title = "{A Note on Lie-Lorentz derivatives}",
    eprint = "hep-th/0206159",
    archivePrefix = "arXiv",
    reportNumber = "IFT-UAM-CSIC-02-23",
    doi = "10.1088/0264-9381/19/15/101",
    journal = "Class. Quant. Grav.",
    volume = "19",
    pages = "L143--L150",
    year = "2002"
}

@article{Page_1993,
   title={Information in black hole radiation},
   volume={71},
   ISSN={0031-9007},
   url={http://dx.doi.org/10.1103/PhysRevLett.71.3743},
   DOI={10.1103/physrevlett.71.3743},
   number={23},
   journal={Physical Review Letters},
   publisher={American Physical Society (APS)},
   author={Page, Don N.},
   year={1993},
   month={Dec},
   pages={3743–3746}
}

@article{Page_2013,
   title={Time dependence of Hawking radiation entropy},
   volume={2013},
   ISSN={1475-7516},
   url={http://dx.doi.org/10.1088/1475-7516/2013/09/028},
   DOI={10.1088/1475-7516/2013/09/028},
   number={09},
   journal={Journal of Cosmology and Astroparticle Physics},
   publisher={IOP Publishing},
   author={Page, Don N},
   year={2013},
   month={Sep},
   pages={028–028}
}

@misc{penington2020replica,
      title={Replica wormholes and the black hole interior}, 
      author={Geoff Penington and Stephen H. Shenker and Douglas Stanford and Zhenbin Yang},
      year={2020},
      eprint={1911.11977},
      archivePrefix={arXiv},
      primaryClass={hep-th}
}

@article{Polyakov,
  title={Quantum Geometry of Bosonic Strings},
  author={Alexander M. Polyakov},
  journal={Physics Letters B},
  year={1981},
  volume={103},
  pages={207-210}
}

@article{RST1,
  title = {End point of Hawking radiation},
  author = {Russo, Jorge G. and Susskind, Leonard and Thorlacius, L\'arus},
  journal = {Phys. Rev. D},
  volume = {46},
  issue = {8},
  pages = {3444--3449},
  numpages = {0},
  year = {1992},
  month = {Oct},
  publisher = {American Physical Society},
  doi = {10.1103/PhysRevD.46.3444},
  url = {https://link.aps.org/doi/10.1103/PhysRevD.46.3444}
}

@article{RSTislands,
   title={Islands in asymptotically flat 2D gravity},
   volume={2020},
   ISSN={1029-8479},
   url={http://dx.doi.org/10.1007/JHEP07(2020)022},
   DOI={10.1007/jhep07(2020)022},
   number={7},
   journal={Journal of High Energy Physics},
   publisher={Springer Science and Business Media LLC},
   author={Hartman, Thomas and Shaghoulian, Edgar and Strominger, Andrew},
   year={2020},
   month={Jul}
}

@article{Soltani_2023,
   title={Global Kruskal-Szekeres coordinates for Reissner-Nordström spacetime},
   volume={108},
   ISSN={2470-0029},
   url={http://dx.doi.org/10.1103/PhysRevD.108.124002},
   DOI={10.1103/physrevd.108.124002},
   number={12},
   journal={Physical Review D},
   publisher={American Physical Society (APS)},
   author={Soltani, Farshid},
   year={2023},
   month=Dec }

@article{TavesEtAl2012,
    author = {Taves, T. and Leonard, C. D. and Kunstatter, G. and Mann, R. B.},
    title = {Hamiltonian formulation of scalar field collapse in {Einstein--Gauss--Bonnet} gravity},
    journal = {Class. Quantum Grav.},
    volume = {29},
    pages = {015012},
    year = {2012},
    doi = {10.1088/0264-9381/29/1/015012},
    eprint = {1110.1154},
    archivePrefix = {arXiv},
    primaryClass = {gr-qc}
}

@article{Teitelboim,
    author = "Teitelboim, C.",
    title = "{Gravitation and Hamiltonian Structure in Two Space-Time Dimensions}",
    doi = "10.1016/0370-2693(83)90012-6",
    journal = "Phys. Lett. B",
    volume = "126",
    pages = "41--45",
    year = "1983"
}

@article{witten19882,
    author = "Witten, Edward",
    title = "{(2+1)-Dimensional Gravity as an Exactly Soluble System}",
    reportNumber = "IASSNS-HEP-88-32",
    doi = "10.1016/0550-3213(88)90143-5",
    journal = "Nucl. Phys. B",
    volume = "311",
    pages = "46",
    year = "1988"
}

@article{witten1989quantum,
    author = "Witten, Edward",
    editor = "Mitra, Asoke N.",
    title = "{Quantum Field Theory and the Jones Polynomial}",
    reportNumber = "IASSNS-HEP-88-33",
    doi = "10.1007/BF01217730",
    journal = "Commun. Math. Phys.",
    volume = "121",
    pages = "351--399",
    year = "1989"
}

@article{Zanelli2012,
  author  = {Zanelli, Jorge},
  title   = {Chern–Simons forms in gravitation theories},
  journal = {Classical and Quantum Gravity},
  year    = {2012},
  volume  = {29},
  number  = {13},
  pages   = {133001},
  doi     = {10.1088/0264-9381/29/13/133001}
}

@article{Zbire_5DCS,
   title={Noncommutative $D=5$ Chern–Simons gravity: Kaluza–Klein reduction and chiral gravitational anomaly},
   volume={82},
   ISSN={1434-6052},
   url={http://dx.doi.org/10.1140/epjc/s10052-022-10657-7},
   DOI={10.1140/epjc/s10052-022-10657-7},
   number={8},
   journal={The European Physical Journal C},
   publisher={Springer Science and Business Media LLC},
   author={\Dj{or\dj evi\'c}, Du\v{s}an and Go\v{c}anin, Dragoljub},
   year={2022},
   month=Aug }

@article{BlagojevicCvetkovic2006,
    author = {Blagojevi{\'c}, Milutin and Cvetkovi{\'c}, Branislav},
    title = {Black hole entropy in {3D} gravity with torsion},
    journal = {Class. Quantum Grav.},
    volume = {23},
    pages = {4781--4795},
    year = {2006},
    doi = {10.1088/0264-9381/23/14/013},
    eprint = {gr-qc/0601006},
    archivePrefix = {arXiv}
}

@article{HehlEtAl1976,
    author = {Hehl, Friedrich W. and von der Heyde, Paul and Kerlick, G. David and Nester, James M.},
    title = {General relativity with spin and torsion: Foundations and prospects},
    journal = {Rev. Mod. Phys.},
    volume = {48},
    pages = {393--416},
    year = {1976},
    doi = {10.1103/RevModPhys.48.393}
}

@article{GallegosGursoy2020,
    author = {Gallegos, A. D. and G{\"u}rsoy, U.},
    title = {Holographic spin liquids and {Lovelock Chern--Simons} gravity},
    journal = {JHEP},
    volume = {2020},
    number = {11},
    pages = {151},
    year = {2020},
    doi = {10.1007/JHEP11(2020)151},
    eprint = {2004.05148},
    archivePrefix = {arXiv},
    primaryClass = {hep-th}
}

@misc{DjordjevicRiemannianDR5DCS,
    author = {\DJ{}or\dj{}evi{\'c}, Stefan},
    title = {Spherical reduction of five-dimensional torsionless {Chern--Simons} gravity: eternal and evaporating {BTZ} black holes},
    year={2026},
    eprint={2612.41452},
    archivePrefix={arXiv},
    primaryClass={hep-th},
    url={https://arxiv.org/abs/2612.41452}, 
}

@misc{DjordjevicGocanin2026TorsionHEE,
    author = {\DJ{}or\dj{}evi{\'c}, Du{\v{s}}an and Go{\v{c}}anin, Dragoljub},
    title = {Holographic entanglement entropy in {Chern--Simons} gravity with torsion},
    year = {2026},
    eprint = {2602.12197},
    archivePrefix = {arXiv},
    primaryClass = {hep-th}
}

@article{NolanNolan2004,
    author = {Nolan, Brien C. and Nolan, Louise V.},
    title = {On isotropic cylindrically symmetric stellar models},
    journal = {Class. Quantum Grav.},
    volume = {21},
    pages = {3693--3703},
    year = {2004},
    doi = {10.1088/0264-9381/21/15/005},
    eprint = {gr-qc/0407041},
    archivePrefix = {arXiv}
}

@article{KatanaevVolovich1986,
    author = {Katanaev, M. O. and Volovich, I. V.},
    title = {String model with dynamical geometry and torsion},
    journal = {Phys. Lett. B},
    volume = {175},
    pages = {413--416},
    year = {1986},
    doi = {10.1016/0370-2693(86)90615-5},
    eprint = {hep-th/0209014},
    archivePrefix = {arXiv}
}

@article{KatanaevKummerLiebl1996,
    author = {Katanaev, M. O. and Kummer, W. and Liebl, H.},
    title = {Geometric interpretation and classification of global solutions in generalized dilaton gravity},
    journal = {Phys. Rev. D},
    volume = {53},
    pages = {5609--5618},
    year = {1996},
    doi = {10.1103/PhysRevD.53.5609},
    eprint = {gr-qc/9511009},
    archivePrefix = {arXiv}
}

@article{Cvetkovic:2026uzi,
    author = "Cvetkovi\'c, B. and Simi\'c, D.",
    title = "{Maximally symmetric black holes with torsion in Lovelock gravity}",
    journal = "Phys. Rev. D",
    eprint = "2610.10348",
    archivePrefix = "arXiv",
    primaryClass = "hep-th",
    doi = "10.1103/4swd-j3wx",
    note = "accepted",
    month = "12",
    year = "2026"
}
\appendix
\setcounter{figure}{0}
\renewcommand{\thefigure}{A\arabic{figure}}
\newpage
\section*{APPENDIX}

\begingroup
\small
\renewcommand{\tocname}{Contents of the appendices}
\renewcommand{\color}[2][]{}
\makeatletter
\renewcommand{\l@f@section}{\addvspace{0.35\baselineskip}}
\let\AppendixContentsLine\contentsline
\@for\AppendixLetter:=A,B,C,D,E,F,G\do{%
  \expandafter\let\csname AppendixContents@appendix@\AppendixLetter\endcsname\@empty
}
\@for\AppendixLetter:=E,F,G\do{%
  \expandafter\let\csname AppendixContents@subsection@\AppendixLetter\endcsname\@empty
}
\def\AppendixContentsSelect#1.#2.#3\@nil{%
  \ifcsname AppendixContents@#1@#2\endcsname
    \expandafter\@firstofone
  \else
    \expandafter\@gobble
  \fi
}
\renewcommand{\contentsline}[4]{%
  \AppendixContentsSelect#4..\@nil{\AppendixContentsLine{#1}{#2}{#3}{#4}}%
}
\makeatother
\tableofcontents
\endgroup

\section{Riemann-Cartan geometry and spinors}\label{App:Spinor}
The key distinction between Riemannian and Riemann-Cartan geometries lies in the presence of a non-vanishing torsion in the latter case. Then, the geometry is determined by two fundamental fields: vielbeins $e^{a}$ and spin-connection $\omega^{ab}$. Vielbeins $e^{a}=e^{a}_{\hspace{1.5mm}\mu}\de x^{\mu}$ represent a specific basis in a 1-form space. They also satisfy the condition of orthogonality, so that the metric has a following form:
\begin{equation}
    g=\eta_{ab}e^{a}\otimes e^{b}.\label{metrika_veil}
\end{equation}
In this basis, the components of the metric are $\eta_{ab}$, that is, a flat Minkowski metric. For this reason, the frame defined by $e^{a}$ is called local Lorentz frame, and the Latin indices $a,b,c,...$ ($\hat{0},\hat{1},\hat{2},...$) are called the local Lorentz indices. On the other hand, global space-time indices are denoted by Greek letters $\mu,\nu,\rho,...$ ($0,1,2,...$). We adopt the $(-,+)$ signature, and adhere to the convention $\varepsilon^{\hat{0}\hat{1}} = +1$ for the Levi-Civita tensor. The vector field space is spanned by inverse vielbein $e_{a}=e_{a}^{\hspace{1.5mm}\mu}\partial_{\mu}$, so that the relations of biorthogonality are satisfied:
\begin{equation}
    e^{a}_{\hspace{1.5mm}\mu}e_{b}^{\hspace{1.5mm}\mu}=\delta^{a}_{\hspace{1.5mm}b},\hspace{5mm}e^{a}_{\hspace{1.5mm}\mu}e_{a}^{\hspace{1.5mm}\nu}=\delta_{\mu}^{\hspace{1.5mm}\nu}.\label{biorto_veil}
\end{equation}
\par The construction of a Riemannian space equipped with the Levi-Civita connection does not allow for the non-vanishing torsion. Riemann-Cartan spaces are equipped with spin-connection which allows for non-zero torsion. For the purpose of defining parallel transport of different objects on a manifold, a Riemann-Cartan covariant derivative is defined by:
\begin{equation}
    \Diff=\de+\frac{1}{2}\omega^{ab}\Sigma_{ab}\equiv\tilde{\nabla}_{\mu}\de x^{\mu},\label{covar_izvod}
\end{equation}
where $\de$ represents the exterior derivative, and $\Sigma_{ab}$ denotes the local Lorentz generators within a specific representation of the Lorentz group, under which the corresponding object transforms. For example, in a case of a vector field, generators are given by:
\begin{equation}
    \left(\Sigma_{ab}\right)^{c}_{\hspace{1.5mm}d}=\delta_{a}^{\hspace{1.5mm}c}\eta_{bd}-\delta_{b}^{\hspace{1.5mm}c}\eta_{ad}.\label{Sigma_vektorska_rep}
\end{equation}
Using Eq.~(\ref{Sigma_vektorska_rep}) the action  of the Riemann-Cartan covariant derivative on a vector field $A=A^{a}e_{a}$is given  by:
\begin{equation}
    \Diff A^{a}\equiv\tilde{\nabla}_{\mu}A^{a}\de x^{\mu}=\left(\partial_{\mu}A^{a}+\omega^{a}_{\hspace{1.5mm}b\mu}A^{b}\right)\de x^{\mu}.\label{Kovarijantni_izvod_na_vektor_1}
\end{equation}
On the other hand, the Riemann-Cartan connection coefficients $\tilde{\Gamma}^{\rho}_{\nu\mu}$ are defined as usual: 
\begin{equation}
    \tilde{\nabla}_{\mu}A^{\nu}=\partial_{\mu}A^{\nu}+\tilde{\Gamma}^{\nu}_{\rho\mu}A^{\rho}.\label{Kovarijantni_izvod_na_vektor_2}
\end{equation}
Demanding that these two Eqs.~(\ref{Kovarijantni_izvod_na_vektor_1}) and (\ref{Kovarijantni_izvod_na_vektor_2}) are consistent yields the metricity condition:
\begin{equation}
    \tilde{\nabla}_{\mu}e^{a}_{\hspace{1.5mm}\nu}\equiv\partial_{\mu}e^{a}_{\hspace{1.5mm}\nu}+\omega^{ab}_{\hspace{3mm}\mu}e_{b\nu}-\tilde{\Gamma}^{\rho}_{\nu\mu}e^{a}_{\hspace{1.5mm}\rho}=0.
\end{equation}
After preforming antisymmetrization with respect to $\mu$ and $\nu$ indices and solving for $\omega^{ab}_{\hspace{3mm}\mu}$ results into:
\begin{equation}
    \omega^{ab}_{\hspace{3mm}\mu}=\Delta^{ab}_{\hspace{3mm}\mu}+\mathrm{K}^{ab}_{\hspace{3mm}\mu},\label{spin-connection}
\end{equation}
where $\mathrm{K}^{ab}_{\hspace{3mm}\mu}$ is contorsion, while $\Delta^{ab}_{\hspace{3mm}\mu}$ is called Ricci coefficient of rotation. They are given by:
\begin{align}
    \mathrm{K}_{\mu\rho\nu}&=-\frac{1}{2}\left(T_{\mu\rho\nu}-T_{\nu\mu\rho}+T_{\rho\nu\mu}\right),\label{contorsion}\\
    \Delta_{abc}&=\frac{1}{2}\left(c_{abc}-c_{cab}+c_{bca}\right),\label{Ricci_coef}
\end{align}
where $T^{\mu}_{\hspace{1.5mm}\nu\rho}=\tilde{\Gamma}^{\mu}_{\rho\nu}-\tilde{\Gamma}^{\mu}_{\nu\rho}$ and $c^{a}_{\hspace{1.5mm}\mu\nu}=\partial_{\mu}e^{a}_{\hspace{1.5mm}\nu}-\partial_{\nu}e^{a}_{\hspace{1.5mm}\mu}$. Since $T^{\mu}_{\hspace{1.5mm}\nu\rho}$ is the antisymmetric part of the connection coefficients, $\tilde{\Gamma}^{\rho}_{\mu\nu}$ are expressed as:
\begin{equation}
    \tilde{\Gamma}^{\rho}_{\mu\nu}=\Gamma^{\rho}_{\mu\nu}+\mathrm{K}^{\rho}_{\hspace{1.5mm}\mu\nu},
\end{equation}
where $\Gamma^{\rho}_{\mu\nu}$ are the Christoffel symbols. Then the decomposition of the Riemann-Cartan covariant derivative into the Riemannian part and the remainder is as follows:
\begin{equation}
    \tilde{\nabla}_{\nu}A_{\mu}=\nabla_{\nu}A_{\mu}-\mathrm{K}^{\rho}_{\hspace{1.5mm}\mu\nu}A_{\rho},\label{Cov_der_decomp}
\end{equation}
where $\nabla_{\mu}$ is the covariant derivative with respect to the Christoffel symbols. The torsion and the curvature are defined as covariant derivatives of the spin-connection and the vielbein in the following manner:
\begin{align}
    \tilde{R}^{ab}&=\diff\omega^{ab}+\omega^{a}_{\hspace{1.5mm}c}\wedge\omega^{cb},\label{Krivina_def}\\
    T^{a}&=\diff e^{a}+\omega^{a}_{\hspace{1.5mm}b}\wedge e^{b}.\label{Torzija_def}
\end{align}
Then it is easy to show that the components of torsion $T^{\mu}_{\hspace{1.5mm}\nu\rho}$ are indeed the antisymmetric part of the connection coefficients $\tilde{\Gamma}^{\mu}_{\nu\rho}$. The two-dimensional space-time has higher symmetry, which results in the simplified expressions for the spin-connection, contorsion, and curvature:
\begin{align}
    \omega^{ab}_{\hspace{3mm}\mu}&=\varepsilon^{ab}\omega_{\mu},\hspace{3mm}\mathrm{K}^{ab}_{\hspace{3mm}\mu}=\varepsilon^{ab}\mathrm{K}_{\mu},\hspace{3mm}\Delta^{ab}_{\hspace{3mm}\mu}=\varepsilon^{ab}\Delta_{\mu},\nonumber\\
    \tilde{R}^{ab}_{\hspace{3mm}\mu\nu}&=-\frac{1}{2}\varepsilon^{ab}\varepsilon_{\mu\nu}\tilde{R},\hspace{3mm}\tilde{R}=2\varepsilon^{\mu\nu}\partial_{\mu}\omega_{\nu},\hspace{3mm}R=2\varepsilon^{\mu\nu}\partial_{\mu}\Delta_{\nu},\nonumber\\
    T^{a}_{\hspace{1.5mm}\mu\nu}&=e^{a}_{\hspace{1.5mm}\alpha}\mathrm{K}^{\alpha}\varepsilon_{\mu\nu},\label{symmetric_conditions}
\end{align}
where $R$ is the Riemannian part of the scalar curvature. The following two identities involving the Levi-Civita tensor always hold in a two-dimensional spacetime:
\begin{align}
    &\varepsilon_{\alpha\beta}\varepsilon_{\gamma\delta}=-g_{\alpha\gamma}g_{\beta\delta}+g_{\alpha\delta}g_{\beta\gamma},\label{Levi_Civita_1}\\
    &g_{\alpha\beta}\varepsilon_{\gamma\delta}+g_{\beta\gamma}\varepsilon_{\delta\alpha}+g_{\delta\beta}\varepsilon_{\alpha\gamma}=0.\label{Levi_civita_2}
\end{align}
\par With this newly defined notation, we can now move on to rewriting the Dirac equation for a massive spinor field in curved space-time. The minimal coupling to the geometry gives the following:
\begin{equation}
    \left(\gamma^{\mu}\tilde{\nabla}_{\mu}-\frac{1}{2}T^{\nu}_{\hspace{1.5mm}\nu\mu}\gamma^{\mu}-m\right)\psi=0,\label{Dirak_j_na}
\end{equation}
where $\tilde{\nabla}_{\mu}$ represents the covariant derivative within the spinor representation and $\gamma^{\mu}=e_{a}^{\hspace{1.5mm}\mu}\gamma^{a}$ are the coordinate-dependent $\gamma$-matrices due to their requirement to satisfy the Clifford algebra associated with the metric $g_{\mu\nu}$. The torsion-trace term follows from integration by parts in the variation of the symmetrized action~\eqref{Dirakovo_dejstvo}. In two dimensions it cancels the contorsion contribution to the spinor derivative, leaving the Levi-Civita Dirac equation. Notice that the covariant derivative in Eq.~(\ref{Dirak_j_na}) lacks an imaginary unit prefix. This is because the signature is $(-,+)$ instead of the usual $(+,-)$ typically used in the context of the Dirac equation. Additionally, we define local $\gamma$-matrices $\gamma^{a}$ that adhere to the Clifford algebra corresponding to the metric $\eta_{ab}$, specifically:
\begin{equation}
    \{\gamma^{a},\gamma^{b}\}=2\eta^{ab}.\label{Local_Cliford}
\end{equation}
Next, we make the following choice:
\begin{equation}
    \gamma^{\hat{0}}=i\sigma_{1}\hspace{5mm}\land\hspace{5mm}\gamma^{\hat{1}}=\sigma_{2},\label{izbor_gama_matrica}
\end{equation}
where $\sigma_{1,2}$ are Pauli matrices. Now the generators of the Lorentz group in two dimensions can be expressed as:
\begin{equation}
    \Sigma_{ab}\equiv\frac{1}{4}\left[\gamma_{a},\gamma_{b}\right]=-\frac{\sigma_{3}}{2}\varepsilon_{ab}
\end{equation}
The Lorentz conjugate is given by the following:
\begin{equation}
    \bar{\psi}=i\psi^{\dag}\gamma^{\hat{0}}.\label{Konjugat_psi_bar}
\end{equation}
Lorentz covariant derivatives for the spinor field and its conjugate are:
\begin{equation}
    \tilde{\nabla}_{\mu}\psi=\left(\partial_{\mu}+\omega_{\mu}\frac{\sigma_{3}}{2}\right)\psi,\hspace{2mm}\tilde{\nabla}_{\mu}\bar\psi=\partial_{\mu}\bar{\psi}-\bar{\psi}\frac{\sigma_{3}}{2}\omega_{\mu}.
\end{equation}
Finally, the symmetrized action for the massive Dirac fermion is expressed as:
\begin{equation}
    S_{D}=-\int\diff^{2}x\sqrt{-g}\left[\frac{1}{2}\bar{\psi}\gamma^{\mu}\tilde{\nabla}_{\mu}\psi-\frac{1}{2}\tilde{\nabla}_{\mu}\bar{\psi}\gamma^{\mu}\psi-m\bar{\psi}\psi\right].\label{Dirakovo_dejstvo}
\end{equation}
For the metric written in a conformal gauge $\diff s^{2}=-e^{2\rho}\diff x^{+}\diff x^{-}$, the appropriate choice of vielbeins is given by:
\begin{align}
    e^{\hat{+}}_{\hspace{1.5mm}-}&=e^{\hat{-}}_{\hspace{1.5mm}+}=0,\\
    e^{\hat{+}}_{\hspace{1.5mm}+}&=e^{\hat{-}}_{\hspace{1.5mm}-}=e^{\rho},
\end{align}
and the inverse vielbeins are:
\begin{align}
    e_{\hat{+}}^{\hspace{1.5mm}-}&=e_{\hat{-}}^{\hspace{1.5mm}+}=0,\\
    e_{\hat{+}}^{\hspace{1.5mm}+}&=e_{\hat{-}}^{\hspace{1.5mm}-}=e^{-\rho},
\end{align}
The Ricci rotation coefficients can be represented using the metric as follows:
\begin{equation}
    \Delta_{\mu}=\frac{1}{2}\varepsilon^{\alpha\beta}\left(\partial_{\alpha}g_{\mu\beta}-e^{a}_{\hspace{1.5mm}\beta}\partial_{\mu}e_{a\alpha}\right)
\end{equation}
Substituting metric in a conformal gauge results in:
\begin{equation}
    \Delta_{+}=\partial_{+}\rho,\hspace{5mm}\Delta_{-}=-\partial_{-}\rho.\label{Ricci_coef_rotation_delta_mu}
\end{equation}

\section{Symmetric ansatz setup for two-dimensional spacetime}\label{App:Sim_ansatz}
We consider an ansatz for symmetric solutions in a two-dimensional spacetime. That implies the presence of at least one Killing vector. We focus on configurations with a single Killing vector, which may be either time-like or space-like. Because these two situations are analogous with respect to the ansatz for the field content of the theory,, we will present the procedure specifically for the case of a time-like Killing vector.

In two dimensions, any stationary spacetime is necessarily static. This indicates that the existence of a time-like Killing vector is the only requirement for the geometry to be static. The ansatz for the metric is taken to have the form:
\begin{equation}
    \mathrm{d} s^{2}=-e^{2\rho}\mathrm{d} x^{+}\mathrm{d} x^{-},\label{Konformni_gauge}
\end{equation}
so that the conformal gauge is satisfied. This is always possible in two dimensions. Using this ansatz, the Christoffel symbols and scalar curvature are as follows:
\begin{equation}
    \Gamma^{\pm}_{\pm\pm}=2\partial_{\pm}\rho,\hspace{5mm}R=8e^{-2\rho}\partial_{+}\partial_{-}\rho.\label{2D_Cristofel}
\end{equation}
In this gauge, for an arbitrary function $f$, the scalar quantities are given by:
\begin{equation}
    \Box f=-4e^{-2\rho}\partial_{+}\partial_{-}f,\hspace{5mm}(\nabla f)^{2}=-4e^{-2\rho}\partial_{+}f\partial_{-}f.\label{Scalar_field_scalar_invariants}
\end{equation}
Let us assume that there exists a time-like Killing vector:
\begin{equation}
    \xi=\partial_{t}=\mathrm{F}^{-}(x^{-})\partial_{-}-\mathrm{F}^{+}(x^{+})\partial_{+}.\label{Killing_vector}
\end{equation}
The functions $\mathrm{F}^{\pm}$ are the coordinate transformations from arbitrary coordinates $x^{\pm}$ to the Eddington–Finkelstein–type coordinates $\sigma^{\pm}=t\pm\sigma$, defined by the following relation:
\begin{equation}
    \frac{\mathrm{d}\sigma^{\pm}}{\mathrm{d}x^{\pm}}=\mp\frac{1}{\mathrm{F}^{\pm}}.\label{2D_dil_grav:coord_trans}
\end{equation}
Stating that the spacetime is in the Eddington-Finkelstein gauge amounts to fixing $\mathrm{F}^{+}=-1$ and $\mathrm{F}^{-}=1$. In this way, we preserve the arbitrary choice of the coordinates within the conformal gauge. Note that we use the same label $\xi$ to denote both the Killing vector and the associated Killing one-form. 
\par The reduced field $\mathrm{x}$ can always be introduced by selecting one of the dilatons such that:
\begin{equation}\label{x_coord_deff}
    L\,\mathrm{x}=\frac{1}{\lambda_{r}}e^{-\phi_r}\equiv r,
\end{equation} 
where $L$ is the characteristic length scale of the model (for the AdS spacetime, it is the AdS radius $l$ as in Eq.~(\ref{x_deff}), while for the Schwarzschild black hole, it equals the Schwarzschild radius $a$). The quantity $r$ therefore acts as the radial coordinate in the higher-dimensional theory. In two dimensions, we can similarly take $L\mathrm{x}$ to serve as the radial coordinate. This choice is also convenient for comparing the two-dimensional theory with the higher-dimensional one from which it is derived.

For any scalar field $f$, including the remaining dilaton fields, the presence of a time-like Killing vector implies $\xi^{\mu}\nabla_{\mu}f=0$, which means that $f$ depends only on the spatial coordinate, $f=f(\mathrm{x})$. The norm of $\xi$ defines the metric function $\Lambda(\mathrm{x})$:
\begin{equation}
    \xi^{2}=\xi^{\mu}\xi_{\mu}=\mathrm{F}^{+}\mathrm{F}^{-}e^{2\rho}\equiv\Lambda(\mathrm{x}),\label{Lambda_deff}
\end{equation}
which represents the $g_{tt}$ component of the metric in the $(t,r)$ coordinates. It depends only on the dilaton field (coordinate $r$) since there is a time-like Killing vector.
\par In two-dimensional spacetime, a basis in the space of 1-forms can be chosen to be $\{\xi,\star\xi\}$, since these two are orthogonal in a sense $\xi^{\mu}(\star\xi)_{\mu}=0$. There are also restrictions on the vector fields (1-forms) related to the existence of $\xi$. Any 1-form $A$ can be expressed as:
\begin{equation}
    A=A^{\paral}(x^{+},x^{-})\xi-A^{\perp}(x^{+},x^{-})\star\xi,\label{a1}
\end{equation}
where $A^{\paral}$ and $A^{\perp}$ are parallel and perpendicular components of 1-form $A$ with regard to Killing 1-form $\xi$. Then, the restrictions are given by:
\begin{equation}
    \mathcal{L}_{\xi}A=0\hspace{5mm}\Longleftrightarrow\hspace{5mm}\xi^{\alpha}\nabla_{\alpha}A_{\beta}+A^{\alpha}\nabla_{\beta}\xi_{\alpha}=0,\label{a2}
\end{equation}
where $\mathcal{L}_{\xi}$ is a Lie derivative along the $\xi$ vector field. Inserting ansatz (\ref{a1}) reduces Eq.~(\ref{a2}) to:
\begin{equation}
    \left(\xi^{\alpha}\nabla_{\alpha}A^{\paral}\right)\xi_{\beta}+\left(\xi^{\alpha}\nabla_{\alpha}A^{\perp}\right)\varepsilon_{\beta\delta}\xi^{\delta}=0.\label{a3}
\end{equation}
The terms in Eq.~(\ref{a3}) are mutually orthogonal, which implies that each one of them is equal to zero. This in turn means that $A^{\paral}=A^{\paral}(\mathrm{x})$ and $A^{\perp}=A^{\perp}(\mathrm{x})$. We conclude that any 1-form can be expressed as:
\begin{equation}
    A_{\mu}=A^{\paral}(\mathrm{x})\xi_{\mu}+A^{\perp}(\mathrm{x})\varepsilon_{\mu\nu}\xi^{\nu}.\label{vektor_anzac}
\end{equation}
The 1-form $\nabla_{\mu}\mathrm{x}$ can also be written in form Eq.~(\ref{vektor_anzac}), but the condition $\xi^{\mu}\nabla_{\mu}\mathrm{x}=0$ implies that there is no parallel component:
\begin{equation}
    \nabla_{\mu}\mathrm{x}=\frac{1}{L}\mathcal{D}(\mathrm{x})\varepsilon_{\mu\nu}\xi^{\nu}.\label{dx_anzac}
\end{equation}
By applying the same reasoning, namely that $\mathcal{L}_{\xi}T=0$ for a rank-2 tensor $T$, we are led to the following ansatz for $T$:
\begin{equation}
    \begin{aligned}
    T_{\mu\nu}=&T^{\paral\paral}(\mathrm{x})\xi_{\mu}\xi_{\nu}+T^{\perp\perp}(\mathrm{x})\varepsilon_{\mu\rho}\varepsilon_{\nu\sigma}\xi^{\rho}\xi^{\sigma}\\
    &\hspace{0.7cm}+\left(T^{\paral\perp}(\mathrm{x})\xi_{\mu}\varepsilon_{\nu\rho}+T^{\perp\paral}(\mathrm{x})\xi_{\nu}\varepsilon_{\mu\rho}\right)\xi^{\rho}.
    \end{aligned}\label{2-form_ansatz}
\end{equation}
This procedure can be easily generalized to tensors of any rank. A symmetric ansatz for a spinor field can likewise be formulated. We begin by writing the Kosmann-Lie derivative for a spinor field \cite{Kosmann1972, Ortin:2002qb}:
\begin{equation}
    \mathcal{L}_{\xi}\psi=\xi^{\mu}\nabla_{\mu}\psi+\frac{1}{4}\nabla_{a}\xi_{b}\gamma^{a}\gamma^{b}\psi.   
\end{equation}
For further information on the spinor notation employed in this work, refer to App.~\ref{App:Spinor}. Imposing that the spinor field satisfies the symmetry condition leads to the following equation:
\begin{widetext}
\begin{equation}
    \mathcal{L}_{\xi}\psi\equiv\begin{pmatrix}
        -\mathrm{F}^{+}\partial_{+}+\mathrm{F}^{-}\partial_{-}+\frac{1}{4}\left(\partial_{+}\mathrm{F}^{+}+\partial_{-}\mathrm{F}^{-}\right)&0\\
        0&-\mathrm{F}^{+}\partial_{+}+\mathrm{F}^{-}\partial_{-}-\frac{1}{4}\left(\partial_{+}\mathrm{F}^{+}+\partial_{-}\mathrm{F}^{-}\right)
    \end{pmatrix}\psi=0.
\end{equation}
\end{widetext}
Then, the ansatz for the spinor field is given by:
\begin{equation}
    \psi=\begin{pmatrix}
        \left|\frac{\mathrm{F}^{+}}{\mathrm{F}^{-}}\right|^{\frac{1}{4}}\varphi(\mathrm{x})e^{i\alpha(\mathrm{x})}\\
        \left|\frac{\mathrm{F}^{-}}{\mathrm{F}^{+}}\right|^{\frac{1}{4}}\chi(\mathrm{x})e^{i\beta(\mathrm{x})}
    \end{pmatrix},\label{ansatz_spinor}
\end{equation}
where $\varphi$, $\chi$, $\alpha$, and $\beta$ denote unknown functions that depend solely on the dilaton field $\mathrm{x}$.

Now, we can express the tortoise coordinate $\sigma(\mathrm{x})=\frac{1}{2}(\sigma^{+}-\sigma^{-})=-\frac{1}{2}\left(\int\frac{\mathrm{d} x^{+}}{\mathrm{F}^{+}}+\int\frac{\mathrm{d} x^{-}}{\mathrm{F}^{-}}\right)$ and subsequently the metric in the $(t,L\mathrm{x})$ coordinates:
\begin{align}
    \frac{\sigma}{L}&=-\int\frac{\mathrm{d}\mathrm{x}}{\Lambda\mathcal{D}}=-\frac{1}{2L}\left(\int\frac{\mathrm{d} x^{+}}{\mathrm{F}^{+}}+\int\frac{\mathrm{d} x^{-}}{\mathrm{F}^{-}}\right),\label{tortuozna_koord}\\
    \mathrm{d} s^{2}&=\Lambda\mathrm{d} t^{2}-\frac{L^{2}\mathrm{dx}^{2}}{\Lambda\mathcal{D}^{2}}.\label{metrika_anzac}
\end{align}
Eq.~(\ref{tortuozna_koord}) gives the coordinate dependence of the dilaton field $\mathrm{x}=\mathrm{x}(x^{+},x^{-})$, while Eq.~(\ref{metrika_anzac}) implies that another coordinate transformation can be performed to change the metric to a standard form associated with the black hole solutions:
\begin{equation}
    \frac{\mathrm{d}\mathrm{x}}{\mathrm{d}\bar{\mathrm{x}}}=\mathcal{D}\hspace{5mm}\Longrightarrow\hspace{5mm}\mathrm{d} s^{2}=\Lambda(\bar{\mathrm{x}})\mathrm{d} t^{2}-\frac{L^{2}\mathrm{d}\bar{\mathrm{x}}^{2}}{\Lambda(\bar{\mathrm{x}})}.\label{metrika_standard}
\end{equation}
Using $\mathrm{x}$ as a coordinate requires $\mathrm{d}\mathrm{x}\neq0$. For constant-dilaton solutions, one must instead work directly in $\bar{\mathrm{x}}$, with $\mathcal{D}=\mathrm{d}\mathrm{x}/\mathrm{d}\bar{\mathrm{x}}=0$ while the other fields may still depend on $\bar{\mathrm{x}}$. In some cases, another coordinate transformation may be performed:
\begin{equation}
    \frac{\mathrm{dz}}{\mathrm{d}\bar{\mathrm{x}}}=-\frac{1}{\sqrt{-\Lambda}}\hspace{5mm}\Longrightarrow\hspace{5mm}\mathrm{d} s^{2}=\Lambda(\mathrm{z})\mathrm{d} t^{2}+L^{2}\mathrm{d}\mathrm{z}^{2},\label{z-koordinata}
\end{equation}
when $\Lambda<0$. In a case when $\Lambda>0$ a substitution $\mathrm{z}=i\tilde{\mathrm{z}}$ is consistent. New coordinate $\tilde{\mathrm{z}}$ is time-like, implying that the Killing vector $\xi$ is space-like. In this case, we have a cosmological solution.
\par To summarize, by demanding the existence of a time-like Killing vector field $\xi$ the two-component vector field $A^{\mu}$ is replaced with two scalar functions $A^{\paral}(\mathrm{x})$ and $A^{\perp}(\mathrm{x})$, one orthogonal and the other perpendicular to the Killing field; the two-component spinor field $\psi$ is equivalent to four scalar functions $\varphi(\mathrm{x})$, $\chi(\mathrm{x})$, $\alpha(\mathrm{x})$ and $\beta(\mathrm{x})$; metric is replaced with a function $\Lambda(\mathrm{x})$, while the dilaton field $\mathrm{x}$ is regarded as a coordinate and a derivatives of a dilaton field introduce another scalar function $\mathcal{D}(\mathrm{x})$.
\par Note that the arguments presented here are not applicable when the Killing vector is light-like, because $\xi$ and $\star\xi$ cease to span the entirety of the 1-form space. Since we had to include an auxiliary function $\mathcal{D}$ to play the role of the derivative of the dilaton, an additional integration constant may appear when solving the equations of motion. This constant has no physical significance and therefore must be fixed by imposing suitable conditions. Up to this point, we have not specified the asymptotic behavior of the solution. Requiring the spacetime to be asymptotically flat yields extra conditions on the norm of the time-like Killing vector at infinity and on the behavior of the tortoise coordinate (\ref{tortuozna_koord}) at large distances. Interpreting the dilaton $\mathrm{x}$ as a radial coordinate, these two constraints read:
\begin{equation}
    \lim_{\mathrm{x}\to\infty}\Lambda=-1\hspace{5mm}\land\hspace{5mm}\lim_{\mathrm{x}\to\infty}\sigma=+\infty.\label{sim_ansatz_flat_conditions}
\end{equation}
If, instead, the spacetime approaches AdS at infinity, a different set of asymptotic conditions must be enforced:
\begin{equation}
    \begin{aligned}
        &\Lambda\sim-\bar{\mathrm{x}}^{2},\qquad R\to-\frac{2}{L^{2}},\\
        &\sigma\sim-\frac{L}{\bar{\mathrm{x}}},\qquad\bar{\mathrm{x}}\to+\infty.
    \end{aligned}\label{sim_ansatz_AdS_conditions}
\end{equation}
These AdS conditions use the standard coordinate $\bar{\mathrm{x}}$ of Eq.~\eqref{metrika_standard}, with the additive constant in $\sigma$ chosen so that the AdS boundary is at $\sigma=0$. For $\mathcal{D}\to1$ and $\mathrm{x}\to+\infty$, the same leading forms hold with $\bar{\mathrm{x}}$ replaced by $\mathrm{x}$. The tortoise coordinate remains finite at the AdS boundary. 

At the end of this subsection, we give a collection of useful expressions involving different vector fields is given here:
\begin{align}
    \nabla_{\mu}\xi_{\nu}&=\frac{\mathcal{D}}{2L}\frac{\mathrm{d}\Lambda}{\mathrm{d}\mathrm{x}}\varepsilon_{\mu\nu},\label{e1}\\
    \nabla_{\mu}A^{\mu}&=-\frac{\mathcal{D}}{L}\frac{\mathrm{d}}{\mathrm{d}\mathrm{x}}\left(\Lambda A^{\perp}\right),\label{e2}\\
    \varepsilon^{\mu\nu}\nabla_{\mu}A_{\nu}&=-\frac{\mathcal{D}}{L}\frac{\mathrm{d}}{\mathrm{d}\mathrm{x}}\left(\Lambda A^{\paral}\right),\label{e3}\\
    \varepsilon^{\mu\nu}A_{\mu}B_{\nu}&=\Lambda\left(A^{\paral}B^{\perp}-A^{\perp}B^{\paral}\right),\label{e4}\\
    A^{\mu}B_{\mu}&=\Lambda\left(A^{\paral}B^{\paral}-A^{\perp}B^{\perp}\right),\label{e5}
\end{align}
where $\xi$ is the Killing vector field, $\Lambda=\xi^{2}$, while $A$ and $B$ are two arbitrary vector fields. For the scalars, we have the following set of formulas:
\begin{align}    
    R&=\frac{\mathcal{D}}{L^{2}}\frac{\mathrm{d}}{\mathrm{d}\mathrm{x}}\left(\mathcal{D}\frac{\mathrm{d}\Lambda}{\mathrm{dx}}\right),\label{e6}\\
    \tilde{R}&=\frac{\mathcal{D}}{L^{2}}\frac{\mathrm{d}}{\mathrm{d}\mathrm{x}}\left(\mathcal{D}\frac{\mathrm{d}\Lambda}{\mathrm{dx}}-2L\Lambda\mathrm{K}^{\paral}\right),\label{e7}\\
    \Box\mathrm{x}&=-\frac{\mathcal{D}}{L^{2}}\frac{\mathrm{d}}{\mathrm{d}\mathrm{x}}\left(\Lambda\mathcal{D}\right),\label{e8}\\
    \left(\nabla\mathrm{x}\right)^{2}&=-\frac{\Lambda\mathcal{D}^{2}}{L^{2}},\label{e9}
\end{align}
where $\mathrm{K}^{\paral}$ is a component of contorsion parallel to the Killing field $\xi$, $\tilde{R}$ is the Riemann-Cartan scalar curvature, while $R$ is the Riemannian scalar curvature. Finally, for the rank-2 tensor field $T_{\mu\nu}$ we have:
\begin{align}
    g^{\mu\nu}T_{\mu\nu}&\equiv T=\Lambda\left(T^{\paral\paral}-T^{\perp\perp}\right),\label{e10}\\
    \mathrm{F}^{\pm2}T_{\pm\pm}&=\frac{\Lambda^{2}}{4}\left[T^{\paral\paral}+T^{\perp\perp}\mp\left(T^{\paral\perp}+T^{\perp\paral}\right)\right].\label{e11}
\end{align}
Note that, in the case of a symmetric tensor, we obtain $T^{\paral\perp}=T^{\perp\paral}$.

\section{Polyakov-Liouville quantum corrections}\label{App:PL}

To study semiclassical effects of quantum gravity, like Hawking radiation, it is necessary to account for the back-reaction of quantum fields on the classical geometry. This is achieved by adding the Polyakov–Liouville action \cite{Polyakov}, which represents the 1-loop effective action of a two-dimensional massless scalar field, namely:
\begin{equation}
e^{\frac{i}{\hbar}S_{\mathrm{PL}}}=\int\mathcal{D}\chi e^{\frac{i}{\hbar}\int\mathrm{d}^{2}x\sqrt{-g}\left(-\frac{1}{2}(\nabla \chi)^{2}\right)},   
\end{equation}
After computing this Gaussian functional integral, we arrive at:
\begin{align}\label{SPL}
S_{\text{PL}}=-\frac{\hbar}{96\pi}\int\de^{2}x\int&\de^{2}x'\sqrt{-g(x)}\sqrt{-g(x')}\nonumber \\
&\times R(x)G(x,x')R(x'),
\end{align}
Here, $G(x,y)$ denotes the Green’s function of the massless Klein–Gordon equation in a curved (1+1)-dimensional spacetime, defined by \[\Box_{x} G(x,y) = \frac{1}{\sqrt{-g(x)}} \delta^{(2)}(x - y).\]  
A striking feature of this action is that it is 1-loop exact. In the form given above, the action is manifestly nonlocal. However, one can render it local by introducing an auxiliary scalar field $\psi$, in terms of which the action becomes:
\begin{equation}
    S_{PL}=-\frac{\hbar}{96\pi}\int d^{2}x\sqrt{-g}\left[2R\psi+(\nabla\psi)^{2}\right],
\end{equation}
which is on-shell equivalent to Eq.~(\ref{SPL}), up to boundary terms and with the boundary conditions for $\psi$ matched to those of $G$. The field equation of the auxiliary field is as follows:
\begin{equation}
\Box\psi=R.\label{EoM:psi}
\end{equation}
\noindent By varying the action with respect to the metric we obtain the following energy-momentum tensor of the quantum fields:
\begin{align} \label{TEIpolja}
\langle\Delta T_{\mu\nu}^{(f)}\rangle&=\frac{-2}{\sqrt{-g}}\frac{\delta S_{\text{PL}}}{\delta g^{\mu\nu}}
=\frac{\hbar}{48\pi} \Bigg[-2\nabla_{\mu}\nabla_{\nu}\psi\nonumber\\
&+\nabla_{\mu}\psi\nabla_{\nu}\psi
+g_{\mu\nu}\left(2\Box\psi-\frac{1}{2}(\nabla\psi)^{2}\right)\Bigg].
\end{align}
It corresponds to the expectation value of the quantum energy-momentum tensor operator. The limitation of this approach is that it requires the introduction of an additional field. However, Eq.~(\ref{EoM:psi}) can be readily solved once we substitute Eq.~(\ref{2D_Cristofel}) into it:
\begin{equation}
    \psi=-2\rho+f_{+}(x^{+})+f_{-}(x^{-}),\label{2D_dil_grav:axillary_psi_sol}
\end{equation}
where $f_{\pm}$ represent a set of arbitrary functions. Using this result, the energy-momentum tensor is given by:
\begin{equation}
    \begin{aligned}
        \langle\Delta T^{f}_{\pm\pm}\rangle&=\frac{\hbar}{12\pi}\bigg{[}\partial^{2}_{\pm}\rho-\left(\partial_{\pm}\rho\right)^{2}-t_{\pm}(x^{\pm})\bigg{]},\\
        \langle\Delta T^{f}_{+-}\rangle&=-\frac{\hbar}{12\pi}\partial_{+}\partial_{-}\rho,
        \end{aligned}\label{tei}
\end{equation}
where $t_{\pm}(x^{\pm})=\frac{1}{2}\partial_{\pm}^{2}f_{\pm}-\frac{1}{4}(\partial_{\pm}f_{\pm})^{2}$ is a function related to the state of the quantum fields. 
Under a conformal coordinate transformation $y^{\pm}=y^{\pm}(x^{\pm})$ the energy-momentum tensor changes according to (we only consider the quantum correction):
\begin{equation}
\langle\Delta T^{(f)}_{\pm\pm}(y)\rangle=\left(\frac{d x^{\pm}}{d y^{\pm}}\right)^{2}\langle\Delta T^{(f)}_{\pm\pm}(x)\rangle.    
\end{equation}
For the conformal factor $\rho$, on the other hand, we have the following transformation law:
\begin{equation}
\rho(y)=\rho(x)-\frac{1}{2}\ln\bigl|\frac{d y^{+}}{d x^{+}}\frac{d y^{-}}{d x^{-}}\bigr|. \end{equation}
These give the transformation law for $t_{\pm}$:
\begin{equation}\label{t_change}
t_{\pm}(y^{\pm})=\left(\frac{d x^{\pm}}{d y^{\pm}}\right)^{2}\left[t_{\pm}(x^{\pm})-\frac{1}{2}D_{x^{\pm}}[y^{\pm}]\right],    
\end{equation}
with the Schwartz derivative defined by: \begin{equation}
D_{x^{\pm}}[y^{\pm}]=\frac{(y^{\pm})'''}{(y^{\pm})'}-\frac{3}{2}\left(\frac{(y^{\pm})''}{(y^{\pm})'}\right)^{2},\label{t_pm_trans}    
\end{equation}
where the derivatives are with respect to $x^{\pm}$.

The vacuum state of the quantum fields and the corresponding set of creation/annihilation operators depend on the reference frame, i.e., on the coordinate system. If we introduce normal ordering of the energy-momentum operator for one choice of the vacuum state $\vert 0; x\rangle$, say in the coordinate system $x^{\pm}$, the energy-momentum operator can be decomposed as:
\begin{equation}\label{separation}
\hat{T}^{(f)}_{\pm\pm}(x^{\pm})=:\hat{T}^{(f)}_{\pm\pm}(x^{\pm}):+\langle 0;x\vert\hat{T}^{(f)}_{\pm\pm}(x^{\pm})\vert 0;x\rangle.     
\end{equation}
The transformation law for the normally ordered part is given by
\begin{equation}\label{normal}
:\hat{T}^{(f)}_{\pm\pm}(y^{\pm}):=\left(\frac{d x^{\pm}}{d y^{\pm}}\right)^{2}\left[:\hat{T}^{(f)}_{\pm\pm}(x^{\pm}):+\frac{\hbar}{24\pi}D_{x^{\pm}}[y^{\pm}]\right].     
\end{equation}
Comparing (\ref{t_change}), (\ref{separation}) and (\ref{normal}), we can establish the following relationship:
\begin{equation}
    \langle:\hat{T}^{(f)}_{\pm\pm}(x^{\pm}):\rangle=-\frac{\hbar}{12\pi} t_{\pm}(x^{\pm}), 
\end{equation}
which provides an interpretation for the quantity $t_{\pm}$. Here normal ordering is defined relative to $\vert0;x\rangle$, while the expectation value is taken in the state encoded by $t_{\pm}$. In $\vert0;x\rangle$, the normal-ordered expectation value vanishes and $t_{\pm}=0$; the full renormalized EMT need not vanish because the geometric terms in Eq.~\eqref{tei} remain.
The quantity $\varepsilon\propto \frac{\hbar}{12\pi}$ serves as a natural expansion parameter in perturbation theory. 

Finally, we rewrite the EMT of the PL action (\ref{TEIpolja}) once more, now employing the symmetric ansatz introduced in App.~\ref{App:Sim_ansatz}:
\begin{widetext}
\begin{align}
    \langle \Delta T_{\mu\nu}^{(f)}\rangle&=-\frac{\hbar}{12\pi}\frac{1}{(2L\Lambda)^{2}}\bigg{\{}\left[4L^{2}\big(t_{+}(\sigma^{+})+t_{-}(\sigma^{-})\big)+\frac{1}{2}\Big(\mathcal{D}\frac{\mathrm{d}\Lambda}{\mathrm{dx}}\Big)^{2}-2\Lambda\mathcal{D}\frac{\mathrm{d}}{\mathrm{dx}}\Big(\mathcal{D}\frac{\mathrm{d}\Lambda}{\mathrm{dx}}\Big)\right]\xi_{\mu}\xi_{\nu}\nonumber\\
    &+\left[4L^{2}\big(t_{+}(\sigma^{+})+t_{-}(\sigma^{-})\big)+\frac{1}{2}\Big(\mathcal{D}\frac{\mathrm{d}\Lambda}{\mathrm{dx}}\Big)^{2}\right]\varepsilon_{\mu\rho}\varepsilon_{\nu\sigma}\xi^{\rho}\xi^{\sigma}-4L^{2}\big(t_{+}(\sigma^{+})-t_{-}(\sigma^{-})\big)\big(\varepsilon_{\mu\rho}\xi_{\nu}+\varepsilon_{\nu\rho}\xi_{\mu}\big)\xi^{\rho}\bigg{\}},\label{sim_ansatz_PL_TEI}
\end{align}
\end{widetext}
where we have used the form of the EMT in the arbitrary coordinates $x^{\pm}$, namely expression (\ref{tei}), together with the observation that, after inserting the metric ansatz (\ref{Konformni_gauge}), the functions $t_{\pm}(x^{\pm})$ transform to the Eddington–Finkelstein coordinates, due to the appearance of the coordinate transformation functions $\mathrm{F}^{\pm}$:
\begin{align}
    &\left(\partial_{\pm}\rho\right)^{2}-\partial^{2}_{\pm}\rho+t_{\pm}(x^{\pm})=\frac{1}{4}\left(\partial_{\pm}\ln{|\mathrm{F}^{\pm}|}\right)^{2}+\frac{1}{2}\partial_{\pm}^{2}\ln{|\mathrm{F}^{\pm}|}\nonumber\\
    &+t_{\pm}(x^{\pm})+\left(\frac{\lambda}{2\mathrm{F}^{\pm}}\right)^{2}\mathcal{F}=\frac{t_{\pm}(\sigma^{\pm})}{\mathrm{F}^{\pm2}}+\left(\frac{\lambda}{2\mathrm{F}^{\pm}}\right)^{2}\mathcal{F}.\label{medju}
\end{align}
where $\mathcal{F}=\mathcal{F}[\mathrm{x}]$ is given explicitly by
\begin{equation}
\begin{aligned}
\mathcal{F}={}&\frac{1}{4\lambda^{2}L^{2}}\bigg[
\left(\mathcal{D}\frac{\mathrm{d}\Lambda}{\mathrm{d}\mathrm{x}}\right)^{2}-2\Lambda\mathcal{D}\frac{\mathrm{d}}{\mathrm{d}\mathrm{x}}
\left(\mathcal{D}\frac{\mathrm{d}\Lambda}{\mathrm{d}\mathrm{x}}\right)\bigg].
\end{aligned}\label{PL_F_deff}
\end{equation} Note that for Eq.~(\ref{sim_ansatz_PL_TEI}) to be only a function of the dilaton $\mathrm{x}$, functions $t_{\pm}(\sigma^{\pm})$ must have a constant value.

\section{EoM derivation details}\label{App:EoM}

In this section we derive the equations of motion for the complete dimensionally-reduced 5DCS theory defined by the action (\ref{dim_red:DRCS_5}). Since we do not impose vanishing torsion from the outset, the full set of independent fields is $\{g_{\mu\nu},\mathrm{K}_{\mu},\phi,\phi_{\mu},\theta\}$. We start by varying the action with respect to the metric. In the metric variation, $\mathrm{K}_{\mu}$, $\phi_{\mu}$, $\phi$, and $\theta$ are held fixed. The EMT is defined in a standard way, $T_{\mu\nu}=-\frac{2}{\sqrt{-g}}\frac{\delta S_{\mathrm{mat}}}{\delta g^{\mu\nu}}$. The corresponding field equation is:
\begin{widetext}
\begin{align}
        &(\mathrm{x}^{2}+1)\nabla_{\mu}\nabla_{\nu}\mathrm{x}-\frac{1}{l}\nabla_{\alpha}\phi^{\alpha}\phi_{\mu}\phi_{\nu}+\frac{1}{2l}\left(\phi_{\mu}\nabla_{\nu}\Phi^{2}+\phi_{\nu}\nabla_{\mu}\Phi^{2}\right)-\nabla_{\mu}\nabla_{\nu}\left(\mathrm{x}\theta^{2}\right)+g_{\mu\nu}\left(\Box\left(\mathrm{x}\theta^{2}\right)-\frac{\mathrm{x}\theta^{2}}{l^{2}}\right)\nonumber\\
        &-2\varepsilon^{\alpha\beta}\left(\nabla_{\alpha}\mathrm{x}+\frac{1}{l}\phi_{\alpha}\right)\mathrm{K}_{\beta}\phi_{\mu}\phi_{\nu}-\left[\left(\nabla_{\mu}\mathrm{x}+\frac{1}{l}\phi_{\mu}\right)\nabla_{\nu}\Phi^{2}+\left(\nabla_{\nu}\mathrm{x}+\frac{1}{l}\phi_{\nu}\right)\nabla_{\mu}\Phi^{2}\right]+\frac{1}{2l}\varepsilon^{\rho\sigma}\nabla_{\rho}\phi_{\sigma}\bigg{(}\phi_{\mu}\varepsilon_{\nu\alpha}+\phi_{\nu}\varepsilon_{\mu\alpha}\bigg{)}\phi^{\alpha}\nonumber\\
        &+\left(\nabla^{\alpha}\mathrm{x}+\frac{1}{l}\phi^{\alpha}\right)\phi^{\sigma}\varepsilon^{\rho\delta}\nabla_{\delta}\phi^{\lambda}\bigg{[}\varepsilon_{\lambda\alpha}\bigg{(}g_{\mu\sigma}g_{\nu\rho}+g_{\nu\sigma}g_{\mu\rho}\bigg{)}+\varepsilon_{\sigma\rho}\bigg{(}\varepsilon_{\mu\alpha}\varepsilon_{\nu\lambda}+\varepsilon_{\nu\alpha}\varepsilon_{\mu\lambda}\bigg{)}\bigg{]}+2\mathrm{x}\left(\nabla_{\mu}\mathrm{x}+\frac{1}{l}\phi_{\mu}\right)\left(\nabla_{\nu}\mathrm{x}+\frac{1}{l}\phi_{\nu}\right)\nonumber\\
        &-\frac{1}{2}\Phi^{2}\left[\nabla_{\mu}\left(\nabla_{\nu}\mathrm{x}+\frac{1}{l}\phi_{\nu}\right)+\nabla_{\nu}\left(\nabla_{\mu}\mathrm{x}+\frac{1}{l}\phi_{\mu}\right)\right]+g_{\mu\nu}\left[2\left(\nabla^{\alpha}\mathrm{x}+\frac{1}{l}\phi^{\alpha}\right)\nabla_{\alpha}\left(\Phi^{2}-\frac{1}{2}\mathrm{x}^{2}\right)+\Phi^{2}\nabla_{\alpha}\left(\nabla^{\alpha}\mathrm{x}+\frac{1}{l}\phi^{\alpha}\right)\right]\nonumber\\
        &-g_{\mu\nu}\left[(\mathrm{x}^{2}+1)\Box\mathrm{x}-\frac{\mathrm{x}}{l^{2}}\bigg{(}\mathrm{x}^{2}+1-\Phi^{2}\bigg{)}+\frac{1}{2l}\phi^{\alpha}\nabla_{\alpha}\Phi^{2}\right]=-\frac{1}{6k\pi^{2}}T_{\mu\nu}\label{EoM_metrika_1}
\end{align}
where we have already eliminated the original dilaton $\phi$ in favor of the reduced dilaton field $\mathrm{x}$ defined in Eq.~(\ref{x_deff}). Notice that only a single term involves the two-dimensional contorsion. Varying the action with respect to the contorsion then gives:
\begin{equation}
    \bigg{(}\mathrm{x}^{2}+1-\theta^{2}-\Phi^{2}\bigg{)}\left(\nabla_{\mu}\mathrm{x}+\frac{1}{l}\phi_{\mu}\right)-\mathrm{x}\nabla_{\mu}\theta^{2}=\frac{1}{6k\pi^{2}}\varepsilon_{\mu\nu}T^{\nu}_{\mathrm{K}},\label{EoM_contorzija}
\end{equation}
where we have introduced the contorsion current $T^{\mu}_{\mathrm{K}}=-\frac{1}{\sqrt{-g}}\frac{\delta S_{\mathrm{mat}}}{\delta\mathrm{K}_{\mu}}$. In an analogous manner, variation with respect to the scalar field associated with the five-dimensional torsion function, $\theta$, yields:
\begin{equation}
    \mathrm{x}\theta\left[\mathrm{R}+2\varepsilon^{\alpha\beta}\partial_{\alpha}\mathrm{K}_{\beta}+\frac{2}{l^{2}}-\frac{2}{l\mathrm{x}}\varepsilon^{\alpha\beta}\phi_{\alpha}\mathrm{K}_{\beta}\right]=-\frac{1}{6k\pi^{2}}T_{(\theta)},\label{EoM_teheta}
\end{equation}
with $T_{(\theta)}=-\frac{1}{\sqrt{-g}}\frac{\delta S_{\mathrm{mat}}}{\delta\theta}$. Notice that for $T_{(\theta)}=0$, vanishing contorsion, and $\mathrm{x}\neq0$, this equation fixes the scalar curvature to $\mathrm{R}=-2/l^{2}$ on the branch $\theta\neq0$. Therefore, we may interpret $\theta^{2}$ as a Lagrange multiplier only restricted to this nonzero-$\theta$ branch: at $\theta=0$, the equation imposes no curvature constraint. Finally, varying the action (\ref{dim_red:DRCS_5}) with respect to the vector field $\phi^{\mu}$ and the dilaton field $\phi$ gives:
\begin{align}
    &\varepsilon_{\sigma}^{\hspace{1.5mm}\nu}\left[\varepsilon_{\rho\mu}\nabla^{\sigma}\phi^{\rho}-\phi_{\mu}\mathrm{K}^{\sigma}-\frac{\mathrm{x}}{l}\varepsilon_{\mu}^{\hspace{1.5mm}\sigma}\right]\left(\nabla_{\nu}\mathrm{x}+\frac{1}{l}\phi_{\nu}\right)-\frac{1}{2l}\bigg{(}\mathrm{x}^{2}+1-\theta^{2}-\Phi^{2}\bigg{)}\varepsilon_{\mu\nu}\mathrm{K}^{\nu}=\frac{1}{12k\pi^{2}}T_{\mu}^{(\phi)},\label{EoM_phi_mi}\\
    &\bigg{(}\mathrm{x}^{2}+1-\theta^{2}-\Phi^{2}\bigg{)}\left[\mathrm{R}+2\varepsilon^{\alpha\beta}\partial_{\alpha}\mathrm{K}_{\beta}+\frac{2}{l^{2}}\right]+\frac{4\mathrm{x}^{2}}{l^{2}}+\frac{4\mathrm{x}}{l}\left(\nabla_{\alpha}\phi^{\alpha}-\varepsilon^{\alpha\beta}\phi_{\alpha}\mathrm{K}_{\beta}\right)\nonumber\\
    &\hspace{4cm}-2\left(\nabla_{\mu}\phi_{\nu}\nabla^{\nu}\phi^{\mu}-\nabla_{\mu}\phi^{\mu}\nabla_{\nu}\phi^{\nu}-\varepsilon^{\alpha\beta}\mathrm{K}_{\alpha}\nabla_{\beta}\Phi^{2}\right)=-\frac{1}{3k\pi^{2}}\frac{1}{\mathrm{x}}T^{(\phi)},\label{EoM_dilaton}
\end{align}
where the matter sources for $\phi^{\mu}$ and $\phi$ are defined as $T^{(\phi)}_{\mu}=-\frac{1}{\sqrt{-g}}\frac{\delta S_{\mathrm{mat}}}{\delta\phi^{\mu}}$ and $T^{(\phi)}=-\frac{1}{\sqrt{-g}}\frac{\delta S_{\mathrm{mat}}}{\delta\phi}$, respectively.

All equations of motion (\ref{EoM_metrika_1})-(\ref{EoM_dilaton}) are explicitly written so that, upon imposing $\phi_{\mu}=-l\nabla_{\mu}\mathrm{x}$, $\mathrm{K}_{\mu}=0$ and $\theta=0$, they reduce to the Riemannian sector of the theory \cite{DjordjevicRiemannianDR5DCS}. Using Eqs.~(\ref{EoM_contorzija}) and (\ref{EoM_phi_mi}), the metric Eq.~(\ref{EoM_metrika_1}) can be further recast in the following form:
\begin{equation}
    \begin{aligned}
        &\bigg{(}\mathrm{x}^{2}+1-\theta^{2}-\Phi^{2}\bigg{)}\left\{\nabla_{\mu}\phi_{\nu}+\nabla_{\nu}\phi_{\mu}-\frac{1}{\mathrm{x}}\left(\phi_{\mu}\nabla_{\nu}\mathrm{x}+\phi_{\nu}\nabla_{\mu}\mathrm{x}\right)-\frac{2}{l\mathrm{x}}\phi_{\mu}\phi_{\nu}+(\phi_{\mu}\varepsilon_{\nu\sigma}+\phi_{\nu}\varepsilon_{\mu\sigma})\mathrm{K^{\sigma}}\right.\\
        &\left.\hspace{70mm}-2g_{\mu\nu}\left[\nabla_{\alpha}\phi^{\alpha}-\frac{1}{\mathrm{x}}\phi^{\alpha}\nabla_{\alpha}\mathrm{x}-\frac{1}{l\mathrm{x}}\Phi^{2}+\frac{\mathrm{x}}{l}\right]\right\}=\frac{l}{3k\pi^{2}}\bar{T}_{\mu\nu},
    \end{aligned}\label{EoM_metrika}
\end{equation}
where we have introduced a reduced EMT, which incorporates contributions from additional sources beyond the standard EMT, and is defined as
\begin{align}
    \bar{T}_{\mu\nu}=T_{\mu\nu}-\frac{1}{2l\mathrm{x}}\left(\phi_{\mu}\varepsilon_{\nu\sigma}+\phi_{\nu}\varepsilon_{\mu\sigma}\right)T^{\sigma}_{\mathrm{K}}+\frac{1}{2}\left(g_{\mu\sigma}\varepsilon_{\nu\rho}+g_{\nu\sigma}\varepsilon_{\mu\rho}\right)\nabla^{\sigma}T^{\rho}_{\mathrm{K}}&-g_{\mu\nu}\varepsilon^{\alpha\beta}\left(\nabla_{\alpha}T_{\beta}^{\mathrm{K}}-\frac{1}{l\mathrm{x}}\phi_{\alpha}T_{\beta}^{\mathrm{K}}\right)\nonumber\\
    &-\frac{1}{2}\left(\phi_{\mu}T^{(\phi)}_{\nu}+\phi_{\nu}T^{(\phi)}_{\mu}\right).
\end{align}
In this representation, the equation makes it manifest that, even in the presence of non-zero torsion, the enhanced symmetry of the 5DCS theory ensures the appearance of the simple prefactor $\mathrm{x}^{2}+1-\theta^{2}-\Phi^{2}$, in complete analogy with the Riemannian sector.

Because the full theory's equations of motion are extremely complicated, we restrict our analysis to solutions that admit at least one Killing vector. When this vector is time-like, we focus on static, black-hole-type configurations. Conversely, if it is space-like, the resulting solutions describe cosmological spacetimes. Consequently, we proceed directly to implementing the symmetric ansatz introduced in App.~\ref{App:Sim_ansatz}. We require the remaining fields to share the Killing symmetry. The decomposition below applies on patches with $\Lambda\neq0$. Employing Eqs.~(\ref{vektor_anzac}), (\ref{dx_anzac}), and (\ref{metrika_anzac}), we obtain the following ansatz for $\phi_{\mu}$, $\mathrm{K}_{\mu}$, $\nabla_{\mu}\mathrm{x}$, and the metric:
\begin{align}
    \phi_{\mu}=\phi^{\paral}(\mathrm{x})\xi_{\mu}+\phi^{\perp}(\mathrm{x})\varepsilon_{\mu\nu}\xi^{\nu},\hspace{2mm}
    \mathrm{K}_{\mu}=\mathrm{K}^{\paral}(\mathrm{x})\xi_{\mu}+\mathrm{K}^{\perp}(\mathrm{x})\varepsilon_{\mu\nu}\xi^{\nu},\hspace{2mm}
    \nabla_{\mu}\mathrm{x}=\frac{1}{l}\mathcal{D}(\mathrm{x})\varepsilon_{\mu\nu}\xi^{\nu},\hspace{2mm}
    \xi^{2}=\Lambda(\mathrm{x}).\label{an1-an4}
\end{align}
For constant-dilaton configurations, the equations must first be expressed in the coordinate $\bar{\mathrm{x}}$ of App.~\ref{App:Sim_ansatz}, using $\mathcal{D}\,\mathrm{d}/\mathrm{d}\mathrm{x}=\mathrm{d}/\mathrm{d}\bar{\mathrm{x}}$ before taking the constant-dilaton limit. One then allows $\mathrm{d}\mathrm{x}/\mathrm{d}\bar{\mathrm{x}}=0$ while retaining the possible $\bar{\mathrm{x}}$-dependence of the other fields.

Using Eq.~(\ref{an1-an4}) equations of motion (\ref{EoM_contorzija}-\ref{EoM_metrika}) can be rewritten in the following form:
\begin{align}
        &\Lambda^{2}\bigg{(}\mathrm{x}^{2}+1-\theta^{2}-\Phi^{2}\bigg{)}\left\{\mathcal{D}\frac{\diff\phi^{\perp}}{\mathrm{dx}}-\frac{1}{\mathrm{x}}\left(\phi^{\paral2}+\phi^{\perp}\left(\phi^{\perp}+\mathcal{D}\right)\right)+l\left(\phi^{\paral}\mathrm{K}^{\perp}+\phi^{\perp}\mathrm{K}^{\paral}\right)\right.\nonumber\\
        &\hspace{5cm}\left.\mp\left[\mathcal{D}\frac{\diff\phi^{\paral}}{\mathrm{dx}}-\frac{1}{\mathrm{x}}\phi^{\paral}\left(2\phi^{\perp}+\mathcal{D}\right)+l\left(\phi^{\paral}\mathrm{K}^{\paral}+\phi^{\perp}\mathrm{K}^{\perp}\right)\right]\right\}=\frac{2l^{2}}{3k\pi^{2}}\mathrm{F}^{\pm2}\bar{T}_{\pm\pm},\label{pmpm_j_na_torsion}\\
        &\bigg{(}\mathrm{x}^{2}+1-\theta^{2}-\Phi^{2}\bigg{)}\left[\mathcal{D}\frac{\diff}{\mathrm{dx}}\left(\Lambda\phi^{\perp}\right)+\frac{1}{\mathrm{x}}\Lambda\left(\phi^{\paral2}-\phi^{\perp}\left(\phi^{\perp}+\mathcal{D}\right)\right)-2\mathrm{x}+l\Lambda\left(\phi^{\paral}\mathrm{K}^{\perp}-\phi^{\perp}\mathrm{K}^{\paral}\right)\right]=\frac{l^{2}}{6k\pi^{2}}\bar{T},\label{trag_j_na_torsion}
\end{align}
\begin{align}
        &\Lambda\bigg{(}\mathrm{x}^{2}+1-\theta^{2}-\Phi^{2}\bigg{)}\phi^{\paral}=\frac{l}{6k\pi^{2}}\varepsilon^{\mu\nu}\xi_{\mu}T_{\nu}^{\mathrm{K}},\label{K_paralel_j_na_torsion}\\
        &\Lambda\left[\bigg{(}\mathrm{x}^{2}+1-\theta^{2}-\Phi^{2}\bigg{)}\left(\phi^{\perp}+\mathcal{D}\right)-\mathrm{x}\mathcal{D}\frac{\diff\theta^{2}}{\mathrm{dx}}\right]=\frac{l}{6k\pi^{2}}\xi^{\mu}T_{\mu}^{\mathrm{K}},\label{K_normal_j_na_torsion}\\
        &\mathrm{x}\theta\left[\mathcal{D}\frac{\diff}{\mathrm{dx}}\left(\mathcal{D}\frac{\diff\Lambda}{\mathrm{dx}}-2l\Lambda\mathrm{K}^{\paral}\right)+2+\frac{2}{\mathrm{x}}l\Lambda\left(\phi^{\perp}\mathrm{K}^{\paral}-\phi^{\paral}\mathrm{K}^{\perp}\right)\right]=-\frac{l^{2}}{6k\pi^{2}}T^{(\theta)},\label{theta_j_na_torsion}\\
        &\phi^{\paral}\left[\mathcal{D}\left(2\Lambda\frac{\diff\phi^{\perp}}{\mathrm{dx}}+\left(2\phi^{\perp}+\mathcal{D}\right)\frac{\diff\Lambda}{\mathrm{dx}}\right)-2\mathrm{x}+2l\Lambda\left(\phi^{\paral}\mathrm{K}^{\perp}-\left(\phi^{\perp}+\mathcal{D}\right)\mathrm{K}^{\paral}\right)\right]\nonumber\\
        &\hspace{9cm}-l\bigg{(}\mathrm{x}^{2}+1-\theta^{2}-\Phi^{2}\bigg{)}\mathrm{K}^{\perp}=\frac{l^{2}}{6k\pi^{2}}\frac{\xi^{\mu}T^{(\phi)}_{\mu}}{\Lambda},\label{phi_normal_j_na_torsion}\\
        &\mathcal{D}\left[2\Lambda\phi^{\paral}\frac{\diff\phi^{\paral}}{\mathrm{dx}}+\left(\phi^{\paral2}+\phi^{\perp}\left(\phi^{\perp}+\mathcal{D}\right)\right)\frac{\diff\Lambda}{\mathrm{dx}}\right]-2\mathrm{x}\left(\phi^{\perp}+\mathcal{D}\right)+2l\Lambda\phi^{\perp}\left(\phi^{\paral}\mathrm{K}^{\perp}-\left(\phi^{\perp}+\mathcal{D}\right)\mathrm{K}^{\paral}\right)\nonumber\\
        &\hspace{9cm}-l\bigg{(}\mathrm{x}^{2}+1-\theta^{2}-\Phi^{2}\bigg{)}\mathrm{K}^{\paral}=\frac{l^{2}}{6k\pi^{2}}\frac{\varepsilon^{\mu\nu}\xi_{\mu}T_{\nu}^{(\phi)}}{\Lambda},\label{phi_paralel_j_na_torsion}\\
        &\bigg{(}\mathrm{x}^{2}+1-\theta^{2}-\Phi^{2}\bigg{)}\left[\mathcal{D}\frac{\de}{\mathrm{dx}}\left(\mathcal{D}\frac{\de\Lambda}{\mathrm{dx}}-2l\Lambda\mathrm{K}^{\paral}\right)+2\right]+4\mathrm{x}^{2}-4\mathrm{x}\mathcal{D}\frac{\de\left(\Lambda\phi^{\perp}\right)}{\mathrm{dx}}-\mathcal{D}\frac{\de\Phi^{2}}{\mathrm{dx}}\left(\mathcal{D}\frac{\de\Lambda}{\mathrm{dx}}-2l\Lambda\mathrm{K}^{\paral}\right)\nonumber\\
        &\hspace{10cm}-4l\mathrm{x}\Lambda(\phi^{\paral}\mathrm{K}^{\perp}-\phi^{\perp}\mathrm{K}^{\paral})=-\frac{l^{2}}{3k\pi^{2}}\frac{1}{\mathrm{x}}T^{(\phi)}.\label{phi_j_na_torsion}
\end{align}
\end{widetext}
The first pair of Eqs.~(\ref{pmpm_j_na_torsion}-\ref{trag_j_na_torsion}) describe, respectively, the "$\pm\pm$" component and the trace of the metric equation of motion (\ref{EoM_metrika}). The following two Eqs.~(\ref{K_paralel_j_na_torsion}-\ref{K_normal_j_na_torsion}) give the parallel and normal components of the contorsion Eq.~(\ref{EoM_contorzija}). The equation of motion for the $\theta$ field (\ref{EoM_teheta}) simplifies to Eq.~(\ref{theta_j_na_torsion}) once the symmetric ansatz is imposed. Eqs.~(\ref{phi_normal_j_na_torsion}-\ref{phi_paralel_j_na_torsion}) represent the normal and parallel components of the Eq.~(\ref{EoM_phi_mi}) for the vector field $\phi^{\mu}$. Finally, the last Eq.~(\ref{phi_j_na_torsion}) is equivalent to Eq.~(\ref{EoM_dilaton}) for the dilaton field.

Within the scope of this paper, we restrict ourselves to theories whose matter content is strictly two-dimensional implying that the matter action is independent of $\phi$, $\phi^{\mu}$, and $\theta$, that is:
\begin{equation}
    T^{(\phi)}=T_{\mu}^{(\phi)}=T^{(\theta)}=0.\label{uslov_1}
\end{equation}
Thus, the only potentially non-vanishing sources are the EMT, $T_{\mu\nu}$, and the contorsion current, $T_{\mu}^{\mathrm{K}}$. Since Eqs.~(\ref{theta_j_na_torsion}-\ref{phi_j_na_torsion}) contain no sources, they act as constraints inherited from the five-dimensional theory and, as such, are analyzed later. We first turn to the Eqs.~(\ref{pmpm_j_na_torsion}-\ref{trag_j_na_torsion}), rewriting them in terms of the symmetric ansatz components of the EMT. Employing Eqs.~(\ref{e10}) and (\ref{e11}), they take the form:
\begin{widetext}
\begin{align}
    &\bigg{(}\mathrm{x}^{2}+1-\theta^{2}-\Phi^{2}\bigg{)}\left[\mathcal{D}\frac{\diff\phi^{\perp}}{\mathrm{dx}}-\frac{1}{\mathrm{x}}\left(\phi^{\paral2}+\phi^{\perp}\left(\phi^{\perp}+\mathcal{D}\right)\right)+l\left(\phi^{\paral}\mathrm{K}^{\perp}+\phi^{\perp}\mathrm{K}^{\paral}\right)\right]\nonumber\\
    &\hspace{4cm}=\frac{l^{2}}{6k\pi^{2}}\left(T^{\paral\paral}+T^{\perp\perp}\right)+\frac{l}{6k\pi^{2}}\left[\mathcal{D}\frac{\diff T^{\paral}_{\mathrm{K}}}{\mathrm{dx}}-\frac{1}{\mathrm{x}}\left(\phi^{\paral}T^{\perp}_{\mathrm{K}}+\phi^{\perp}T^{\paral}_{\mathrm{K}}\right)\right],\label{Eq_perp}\\
    &\bigg{(}\mathrm{x}^{2}+1-\theta^{2}-\Phi^{2}\bigg{)}\left[\mathcal{D}\frac{\diff\phi^{\paral}}{\mathrm{dx}}-\frac{1}{\mathrm{x}}\phi^{\paral}\left(2\phi^{\perp}+\mathcal{D}\right)+l\left(\phi^{\paral}\mathrm{K}^{\paral}+\phi^{\perp}\mathrm{K}^{\perp}\right)\right]\nonumber\\
    &\hspace{4cm}=\frac{l^{2}}{3k\pi^{2}}T^{\paral\perp}+\frac{l}{6k\pi^{2}}\left[\mathcal{D}\frac{\diff T^{\perp}_{\mathrm{K}}}{\mathrm{dx}}-\frac{1}{{\mathrm{x}}}\left(\phi^{\paral}T^{\paral}_{\mathrm{K}}+\phi^{\perp}T^{\perp}_{\mathrm{K}}\right)\right],\label{Eq_paral}\\
    &\bigg{(}\mathrm{x}^{2}+1-\theta^{2}-\Phi^{2}\bigg{)}\left[\mathcal{D}\frac{\diff}{\mathrm{dx}}\left(\Lambda\phi^{\perp}\right)+\frac{\Lambda}{\mathrm{x}}\left(\phi^{\paral2}-\phi^{\perp}\left(\phi^{\perp}+\mathcal{D}\right)\right)-2\mathrm{x}+l\Lambda\left(\phi^{\paral}\mathrm{K}^{\perp}-\phi^{\perp}\mathrm{K}^{\paral}\right)\right]\nonumber\\
    &\hspace{3.5cm}=\frac{l^{2}\Lambda}{6k\pi^{2}}\left(T^{\paral\paral}-T^{\perp\perp}\right)+\frac{l}{6k\pi^{2}}\left[\mathcal{D}\frac{\diff\left(\Lambda T^{\paral}_{\mathrm{K}}\right)}{\mathrm{dx}}+\frac{\Lambda}{\mathrm{x}}\left(\phi^{\paral}T^{\perp}_{\mathrm{K}}-\phi^{\perp}T^{\paral}_{\mathrm{K}}\right)\right].\label{Eq_trag}
\end{align}
Using Eqs.~(\ref{K_paralel_j_na_torsion}) and (\ref{K_normal_j_na_torsion}), including the derivative of Eq.~(\ref{K_paralel_j_na_torsion}), together with Eqs.~(\ref{phi_normal_j_na_torsion}) and (\ref{phi_paralel_j_na_torsion}), Eq.~(\ref{Eq_paral}) reduces to
\begin{equation}
    \bigg{(}\mathrm{x}^{2}+1-\theta^{2}-\Phi^{2}\bigg{)}{\phi^{\paral}2l\mathrm{K}^{\paral}}=\frac{l^{2}}{3k\pi^{2}}T^{\paral\perp}.\label{Eq_T_paral_perp}
\end{equation}
If one multiplies Eq.~(\ref{Eq_perp}) by $\Lambda$ and subtracts it from Eq.~(\ref{Eq_trag}), then uses Eq.~(\ref{Eq_T_K_perp}) to cancel the terms proportional to $\Lambda\phi^{\paral2}/\mathrm{x}$, one finds:
\begin{align}
    \bigg{(}\mathrm{x}^{2}+1-\theta^{2}-\Phi^{2}\bigg{)}&\left[\mathcal{D}\phi^{\perp}\frac{\diff\Lambda}{\mathrm{dx}}-2\mathrm{x}-2l\Lambda\phi^{\perp}\mathrm{K}^{\paral}\right]=-\frac{l^{2}}{3k\pi^{2}}\Lambda T^{\perp\perp}+\frac{l}{6k\pi^{2}}\mathcal{D}\frac{\diff\Lambda}{\mathrm{dx}}T^{\paral}_{\mathrm{K}}.\label{Eq_T_perp_perp}
\end{align}
Conversely, adding instead of subtracting yields:
\begin{align}
    \bigg{(}\mathrm{x}^{2}+1-\theta^{2}-\Phi^{2}\bigg{)}&\bigg{[}2\Lambda\left(\mathcal{D}\frac{\diff\phi^{\perp}}{\mathrm{dx}}-\frac{1}{\mathrm{x}}\phi^{\perp}\left(\phi^{\perp}+\mathcal{D}\right)\right)+\mathcal{D}\phi^{\perp}\frac{\diff\Lambda}{\mathrm{dx}}-2\mathrm{x}+2l\Lambda\phi^{\paral}\mathrm{K}^{\perp}\bigg{]}\nonumber\\
    &=\frac{l}{6k\pi^{2}}\left[2l\Lambda T^{\paral\paral}+\mathcal{D}\left(\frac{\diff\Lambda}{\mathrm{dx}}T^{\paral}_{\mathrm{K}}+2\Lambda\frac{\diff T^{\paral}_{\mathrm{K}}}{\mathrm{dx}}\right)-\frac{2}{\mathrm{x}}\Lambda\phi^{\perp}T^{\paral}_{\mathrm{K}}\right].\label{Eq_T_paral_paral}
\end{align}
\end{widetext}
The relations (\ref{K_normal_j_na_torsion}-\ref{K_paralel_j_na_torsion}) admit no substantial further simplification and read:
\begin{align}
    &\bigg{(}\mathrm{x}^{2}+1-\theta^{2}-\Phi^{2}\bigg{)}\phi^{\paral}=\frac{l}{6k\pi^{2}}T_{\mathrm{K}}^{\perp},\label{Eq_T_K_perp}\\
    &\bigg{(}\mathrm{x}^{2}+1-\theta^{2}-\Phi^{2}\bigg{)}\left(\phi^{\perp}+\mathcal{D}\right)-\mathrm{x}\mathcal{D}\frac{\diff\theta^{2}}{\mathrm{dx}}=\frac{l}{6k\pi^{2}}T_{\mathrm{K}}^{\paral}.\label{Eq_T_K_paral}
\end{align}
For later convenience, we now define the following auxiliary source-dependent functions:
\begin{equation}
    \begin{aligned}
        \tilde{T}^{\perp\perp}&=\frac{l}{6k\pi^{2}}\left(2l\Lambda T^{\perp\perp}-T^{\paral}_{\mathrm{K}}\frac{\diff\Lambda}{\diff\bar{\mathrm{x}}}\right),\\
        \tilde{T}^{\paral\paral}&=\frac{l}{6k\pi^{2}}\left(2l\Lambda T^{\paral\paral}+T^{\paral}_{\mathrm{K}}\frac{\diff\Lambda}{\diff\bar{\mathrm{x}}}+2\Lambda\frac{\diff T^{\paral}_{\mathrm{K}}}{\diff\bar{\mathrm{x}}}\right),\\
        \tilde{T}^{\paral\perp}&=\frac{l}{6k\pi^{2}}2l\Lambda T^{\paral\perp},\hspace{2mm}{\tilde{T}_{\mathrm{K}}^{\paral/\perp}}=\frac{l}{6k\pi^{2}}{T_{\mathrm{K}}^{\paral/\perp}},
    \end{aligned}\label{reduced_EMT}
\end{equation}
and, analogously, we introduce auxiliary functions for the fields:
\begin{align}
    \mathcal{Z}&=\mathrm{x}^{2}+1-\theta^{2}-\Phi^{2},\label{Z_deff}\\
    \mathcal{S}&=\frac{\diff\Lambda}{\diff\bar{\mathrm{x}}}-2l\Lambda\mathrm{K}^{\paral}.\label{S_deff}
\end{align}

The complete symmetric system of equations of motion is represented by the equations containing the sources: the EMT (\ref{Eq_T_paral_perp}-\ref{Eq_T_paral_paral}) and the contorsion current (\ref{Eq_T_K_perp}-\ref{Eq_T_K_paral}). In addition to this set, four constraints (\ref{theta_j_na_torsion}-\ref{phi_j_na_torsion}) must be imposed. These constraints originate from the dimensional reduction procedure. Further details can be found in Sec.~\ref{sec:dim_red_Full_5DCS}.

\section{Solutions to the gravity EoM}\label{App:solutions}

Here, we address the gravitational equations of motion by rewriting the additional fields in terms of the metric function $\Lambda$ and the sources $T_{\mu\nu}$ and $T_{\mathrm{K}}^{\mu}$, and we obtain the resulting system of equations that determines the solution once the matter fields are specified. The section is not organized according to which component of the contorsion current vanishes as is Tab.~\ref{tab:placeholder}. Instead, we directly solve the equations and thereby explain why the various cases appear. The discussion is structured around three main scenarios: two scenarios with $\mathcal{Z}\neq0$, distinguished by whether $\theta$ is present or absent, and a third scenario with $\mathcal{Z}=0$. Moreover, when $\mathcal{Z}\neq0$, we further distinguish three cases according to which components of the contorsion current are non-vanishing. Throughout all of these cases, we assume that both the dilaton field and the metric are non-zero, i.e., $\mathrm{x}\neq0$ and $\Lambda\neq0$.

\subsection{Solutions when \texorpdfstring{$\mathcal{Z}\neq0$}{Z} and \texorpdfstring{$\theta\neq0$}{t}}\label{Sec:Full_DR5DCS:general_solution_with_matter}

We begin by analyzing the constraint equations. Since $\theta\neq0$, condition (\ref{theta_j_na_torsion}) is satisfied, and consequently the dilaton field Eq.~(\ref{phi_j_na_torsion}) becomes considerably simpler, as the scalar curvature term drops out. After additionally substituting Eqs.~(\ref{phi_normal_j_na_torsion}) and (\ref{phi_paralel_j_na_torsion}) into Eq.~(\ref{phi_j_na_torsion}), we obtain:
\begin{equation}
    \begin{aligned}
        \frac{4}{\mathrm{x}}l\left(\mathrm{x}^{2}-\Phi^{2}\right)&\varepsilon^{\alpha\beta}\phi_{\alpha}\mathrm{K}_{\beta}=\frac{2}{\mathrm{x}}\Lambda\phi^{\perp}\mathcal{D}\frac{\diff}{\mathrm{dx}}\left(\mathrm{x}^{2}-\Phi^{2}\right)\\
        &\hspace{-5mm}+\frac{4}{\mathrm{x}}\left(\mathrm{x}^{2}-\Phi^{2}\right)\left(\mathrm{x}-\mathcal{D}\frac{\diff\left(\Lambda\phi^{\perp}\right)}{\mathrm{dx}}\right)\\
        &\hspace{-5mm}-\mathcal{D}\left(\frac{\diff\Phi^{2}}{\mathrm{dx}}-\frac{2}{\mathrm{x}}\Phi^{2}\right)\left(\mathcal{D}\frac{\diff\Lambda}{\mathrm{dx}}-2l\Lambda\mathrm{K}^{\paral}\right).
    \end{aligned}\label{phi_j_na_1}
\end{equation}
Observe that Eq.~(\ref{phi_j_na_1}) is identically fulfilled when $\Phi^{2}=\mathrm{x}^{2}$, indicating that this special case must be treated independently. Accordingly, the subsection is split into five parts, distinguished by which components of the contorsion current vanish and by whether the condition $\Phi^{2}=\mathrm{x}^{2}$ holds.

\subsubsection{Completely vanishing contorsion current}

Here we solve the equations of motion in the case where $T^{\paral}_{\mathrm{K}}=T^{\perp}_{\mathrm{K}}=0$. Because $\mathcal{Z}\neq0$, Eq.~(\ref{Eq_T_K_perp}) enforces $\phi^{\paral}=0$, which in turn simplifies Eq.~(\ref{phi_normal_j_na_torsion}) to $\mathrm{K}^{\perp}=0$. From Eq.~(\ref{Eq_T_paral_perp}) we further obtain $T^{\paral\perp}=0$. Consequently, the system of equations simplifies to:
\begin{align}
    &\mathcal{Z}\left[\phi^{\perp}\frac{\diff\Lambda}{\diff\bar{\mathrm{x}}}-2\mathrm{x}-2l\Lambda\phi^{\perp}\mathrm{K}^{\paral}\right]=-\tilde{T}^{\perp\perp},\label{3a1}\\
    &\mathcal{Z}\left[2\Lambda\left(\frac{\diff\phi^{\perp}}{\diff\bar{\mathrm{x}}}-\frac{1}{\mathrm{x}}\phi^{\perp}\left(\phi^{\perp}+\mathcal{D}\right)\right)+\phi^{\perp}\frac{\diff\Lambda}{\diff\bar{\mathrm{x}}}-2\mathrm{x}\right]=\tilde{T}^{\paral\paral},\label{3a2}\\
    &\mathcal{Z}\left(\phi^{\perp}+\mathcal{D}\right)=\mathrm{x}\frac{\diff\theta^{2}}{\diff\bar{\mathrm{x}}},\label{3a3}\\
    &\left(\phi^{\perp}+\mathcal{D}\right)\left[\phi^{\perp}\frac{\diff\Lambda}{\diff\bar{\mathrm{x}}}-2\mathrm{x}-2l\Lambda\phi^{\perp}\mathrm{K}^{\paral}\right]=l\mathcal{Z}\mathrm{K}^{\paral},\label{3a4}\\
    &\frac{\diff}{\diff\bar{\mathrm{x}}}\left(\frac{\diff\Lambda}{\diff\bar{\mathrm{x}}}-2l\Lambda\mathrm{K}^{\paral}\right)+2+\frac{2}{\mathrm{x}}l\Lambda\phi^{\perp}\mathrm{K}^{\paral}=0,\label{3a5}\\
    &\left[2\Lambda\left(\frac{\diff\phi^{\perp}}{\diff\bar{\mathrm{x}}}-\frac{1}{\mathrm{x}}\phi^{\perp}\left(\phi^{\perp}+\mathcal{D}\right)\right)+\phi^{\perp}\frac{\diff\Lambda}{\diff\bar{\mathrm{x}}}-2\mathrm{x}\right]\label{3a6}\\
    &\hspace{2.6cm}\times\left[\phi^{\perp}\frac{\diff\Lambda}{\diff\bar{\mathrm{x}}}-2\mathrm{x}-2l\Lambda\phi^{\perp}\mathrm{K}^{\paral}\right]=0.\nonumber
\end{align}
By imposing that the second bracket in Eq.~(\ref{3a6}) vanishes, the EMT is set to zero, implying $T^{\paral\paral}=T^{\perp\perp}=0$, and the resulting solution coincides exactly with Eq.~(\ref{RCI}). This case is not of particular interest, since we are focusing on configurations where at least one EMT component is non-zero. Consequently, the first bracket in Eq.~(\ref{3a6}) must vanish, which leads to
\begin{equation}
    \frac{\diff}{\diff\bar{\mathrm{x}}}\left(\Lambda\phi^{\perp2}+\mathrm{x}^{2}\right)=\frac{2}{\mathrm{x}}\left(\Lambda\phi^{\perp2}+\mathrm{x}^{2}\right)\left(\phi^{\perp}+\mathcal{D}\right).\label{3a6'}
\end{equation}
Taken together with Eq.~(\ref{3a2}), this condition also eliminates the parallel component of the EMT, i.e. $T^{\paral\paral}=0$, while the normal component remains non-zero. Depending on the signs of $\Lambda$ and $\Lambda\phi^{\perp2}+\mathrm{x}^{2}$, four distinct cases must be considered. In all of these cases, the coordinate $\mathrm{z}$, defined by Eq.~(\ref{z-koordinata}), is employed.
\begin{itemize}[leftmargin=*]
    \item $\underline{\Lambda>0}:$ Integrating Eq.~(\ref{3a6'}) results into the following solution for $\phi^{\perp}$:
    \begin{equation}
        \phi^{\perp}=\frac{\mathrm{x}}{\sqrt{\Lambda}}\tan\mathrm{z}.\label{sol_3a6}
    \end{equation}
    Using this solution as well as the definition of the $\mathrm{z}$ coordinate (\ref{z-koordinata}), Eq.~(\ref{3a3}) can be integrated resulting in a solution for the $\theta$ field:
    \begin{equation}
        \theta^{2}=1+\frac{1}{3}\left(\frac{\mathrm{x}}{\cos{\mathrm{z}}}\right)^{2}+\eta\frac{\cos{\mathrm{z}}}{\mathrm{x}},\label{sol_3a3}
    \end{equation}
    where $\eta$ is an integration constant. Next, direct integration of Eq.~(\ref{3a5}) results into:
    \begin{equation}
        2l\Lambda\mathrm{K}^{\paral}=\frac{\diff\Lambda}{\diff\bar{\mathrm{x}}}+2\sqrt{\Lambda}\tan\mathrm{z}-\frac{P}{\cos\mathrm{z}},\label{sol_3a5}
    \end{equation}
    where $P$ is another integration constant. Using the solutions (\ref{sol_3a6}-\ref{sol_3a5}) makes Eq.~(\ref{3a4}) integrable, giving the following solution for the dilaton field:
    \begin{equation}
        \frac{2}{3}\left(\frac{\mathrm{x}}{\cos{\mathrm{z}}}\right)^{3}=\frac{D\cos{\mathrm{z}}}{\sqrt{\Lambda}-\frac{P}{2}\sin{\mathrm{z}}}+\eta,\label{sol_3a4}
    \end{equation}
    where $D$ is the final integration constant. Placing solutions (\ref{sol_3a6}-\ref{sol_3a4}) in the last remaining Eq.~(\ref{3a1}) gives a condition for the EMT: \begin{equation}
        T^{\perp\perp}=\frac{6k\pi^{2}D}{l^{2}}\frac{1}{\Lambda^{3/2}}.\label{sol_3a1}
    \end{equation}
    \item $\underline{\Lambda<0\hspace{1mm}\land\hspace{1mm}\mathrm{x}^{2}+\Lambda\phi^{\perp2}>0}:$ In this case, the solution to the Eq.~(\ref{3a6'}) is given by the following expression:
    \begin{equation}
        \phi^{\perp}=\frac{\mathrm{x}}{\sqrt{-\Lambda}}\tanh{\mathrm{z}}.\label{sol_3a6_c2}
    \end{equation}
    Integrating Eqs.~(\ref{3a3}) and (\ref{3a5}) yields:
    \begin{align}
        \theta^{2}&=1+\frac{1}{3}\left(\frac{\mathrm{x}}{\cosh{\mathrm{z}}}\right)^{2}+\eta\frac{\cosh{\mathrm{z}}}{\mathrm{x}},\label{sol_3a3_c2}\\
        2l\Lambda\mathrm{K}^{\paral}&=\frac{\diff\Lambda}{\diff\bar{\mathrm{x}}}-2\sqrt{-\Lambda}\tanh\mathrm{z}-\frac{P}{\cosh\mathrm{z}},\label{sol_3a5_c2}
    \end{align}
    respectively. The solution to Eq.~(\ref{3a4}) and the constraint on the perpendicular component of the EMT are given by:
    \begin{align}
        \frac{2}{3}\left(\frac{\mathrm{x}}{\cosh{\mathrm{z}}}\right)^{3}&=\frac{D\cosh{\mathrm{z}}}{\sqrt{-\Lambda}-\frac{P}{2}\sinh{\mathrm{z}}}+\eta,\label{sol_3a4_c2}\\
        T^{\perp\perp}&=-\frac{6k\pi^{2}D}{l^{2}}\frac{1}{\left(-\Lambda\right)^{3/2}}.\label{sol_3a1_c2}
    \end{align}
    Similarly to the previous case, the solution depends on three constants $\eta,P$ and $D$.
    \item $\underline{\Lambda<0\hspace{1mm}\land\hspace{1mm}\mathrm{x}^{2}+\Lambda\phi^{\perp2}<0}:$ Eq.~(\ref{3a6'}) gives the following solution:
    \begin{equation}
        \phi^{\perp}=\frac{\mathrm{x}}{\sqrt{-\Lambda}}\coth{\mathrm{z}}.\label{sol_3a6_c3}
    \end{equation}
    Eqs.~(\ref{3a3}) and (\ref{3a5}) reduce to:
    \begin{align}
        \theta^{2}&=1-\frac{1}{3}\left(\frac{\mathrm{x}}{\sinh{\mathrm{z}}}\right)^{2}+\eta\frac{\sinh{\mathrm{z}}}{\mathrm{x}},\label{sol_3a3_c3}\\
        2l\Lambda\mathrm{K}^{\paral}&=\frac{\diff\Lambda}{\diff\bar{\mathrm{x}}}-2\sqrt{-\Lambda}\coth\mathrm{z}-\frac{P}{\sinh\mathrm{z}},\label{sol_3a5_c3}
    \end{align}
    respectively. The answer to Eq.~(\ref{3a4}) along with the condition on the perpendicular component of the EMT is expressed as:
    \begin{align}
        \frac{2}{3}\left(\frac{\mathrm{x}}{\sinh{\mathrm{z}}}\right)^{3}&=\frac{D\sinh{\mathrm{z}}}{\sqrt{-\Lambda}+\frac{P}{2}\cosh{\mathrm{z}}}-\eta,\label{sol_3a4_c3}\\
        T^{\perp\perp}&=-\frac{6k\pi^{2}D}{l^{2}}\frac{1}{\left(-\Lambda\right)^{3/2}}.\label{sol_3a1_c3}
    \end{align}
    In a manner akin to the earlier situations, the solution relies on three constants: $\eta, P$, and $D$.
    \item $\underline{\Lambda<0\hspace{1mm}\land\hspace{1mm}\mathrm{x}^{2}+\Lambda\phi^{\perp2}=0}:$ The specific condition in this case automatically satisfies Eq.~(\ref{3a6'}) and implies:
    \begin{equation}
        \phi^{\perp}=\pm\frac{\mathrm{x}}{\sqrt{-\Lambda}}\label{sol_3a6_c4}
    \end{equation}
    It is straight-forward to integrate both Eqs.~(\ref{3a3}) and (\ref{3a5}). The solution is given by:
    \begin{align}
        \theta^{2}&=1+\frac{\eta}{\mathrm{x}}e^{\pm\mathrm{z}}.\label{sol_3a3_c4}\\
        2l\Lambda\mathrm{K}^{\paral}&=\frac{\diff\Lambda}{\diff\bar{\mathrm{x}}}\mp2\sqrt{-\Lambda}+2Pe^{\mp\mathrm{z}}.\label{sol_3a5_c4}
    \end{align}
    In this instance, solving the integral of Eq.~(\ref{3a4}) results in:
    \begin{equation}
        \frac{2}{3}\left(\mathrm{x}e^{\mp\mathrm{z}}\right)^{3}=\frac{\eta}{P}\left[\left(\pm\sqrt{-\Lambda}-\frac{P}{2}e^{\mp\mathrm{z}}\right)e^{\mp\mathrm{z}}+\tilde{D}\right],\label{sol_3a4_c4}
    \end{equation}
    while the constraint imposed on the EMT is given by:
    \begin{equation}
        T^{\perp\perp}=\pm\frac{6k\pi^{2}\eta P}{l^{2}}\frac{1}{(-\Lambda)^{3/2}}.\label{sol_3a1_c4}
    \end{equation}
    We conclude that, in this final case, the solution once again depend on there constants $\eta$ and $P$ and $\tilde{D}$. The standard third constant is fixed: $D=\mp\eta P$, so both $\eta, P\neq0$.
\end{itemize}
\subsubsection{Non-vanishing parallel component of contorsion current}
In this section, we assume that $T^{\paral}_{\mathrm{K}}\neq0$ while $T^{\perp}_{\mathrm{K}}=0$. Due to analogous reasons presented in the preceding section, it holds that $\phi^{\paral}=\mathrm{K}^{\perp}=T^{\paral\perp}=0$. Consequently, we have the following system of equations remaining:
\begin{align}
    &\mathcal{Z}\left[\phi^{\perp}\frac{\diff\Lambda}{\diff\bar{\mathrm{x}}}-2\mathrm{x}-2l\Lambda\phi^{\perp}\mathrm{K}^{\paral}\right]=-\tilde{T}^{\perp\perp},\label{3b1}\\
    &\mathcal{Z}\left[2\Lambda\left(\frac{\diff\phi^{\perp}}{\diff\bar{\mathrm{x}}}-\frac{1}{\mathrm{x}}\phi^{\perp}\left(\phi^{\perp}+\mathcal{D}\right)\right)+\phi^{\perp}\frac{\diff\Lambda}{\diff\bar{\mathrm{x}}}-2\mathrm{x}\right]\label{3b2}\\
    &\hspace{5cm}=\tilde{T}^{\paral\paral}-\frac{2}{\mathrm{x}}\Lambda\phi^{\perp}\tilde{T}^{\paral}_{\mathrm{K}},\nonumber\\
    &\mathcal{Z}\left(\phi^{\perp}+\mathcal{D}\right)-\mathrm{x}\frac{\diff\theta^{2}}{\diff\bar{\mathrm{x}}}=\tilde{T}^{\paral}_{\mathrm{K}},\label{3b3}\\
    &\left(\phi^{\perp}+\mathcal{D}\right)\left[\phi^{\perp}\frac{\diff\Lambda}{\diff\bar{\mathrm{x}}}-2\mathrm{x}-2l\Lambda\phi^{\perp}\mathrm{K}^{\paral}\right]=l\mathcal{Z}\mathrm{K}^{\paral},\label{3b4}\\
    &\frac{\diff}{\diff\bar{\mathrm{x}}}\left(\frac{\diff\Lambda}{\diff\bar{\mathrm{x}}}-2l\Lambda\mathrm{K}^{\paral}\right)+2+\frac{2}{\mathrm{x}}l\Lambda\phi^{\perp}\mathrm{K}^{\paral}=0,\label{3b5}\\
    &\left[2\Lambda\left(\frac{\diff\phi^{\perp}}{\diff\bar{\mathrm{x}}}-\frac{1}{\mathrm{x}}\phi^{\perp}\left(\phi^{\perp}+\mathcal{D}\right)\right)+\phi^{\perp}\frac{\diff\Lambda}{\diff\bar{\mathrm{x}}}-2\mathrm{x}\right]\label{3b6}\\
    &\hspace{3cm}\left[\phi^{\perp}\frac{\diff\Lambda}{\diff\bar{\mathrm{x}}}-2\mathrm{x}-2l\Lambda\phi^{\perp}\mathrm{K}^{\paral}\right]=0.\nonumber
\end{align}
In contrast to the previous section, setting the second bracket in Eq.~(\ref{3b6}) to zero does not lead to the EMT disappearing, as $T^{\paral}_{\mathrm{K}}$ remains non-zero. Then Eqs.~(\ref{3b4}) and (\ref{3b1}) reduce to $\mathrm{K}^{\paral}=0$ and $\tilde{T}^{\perp\perp}=0$, respectively. The metric function $\Lambda$ is completely determined from Eq.~(\ref{3b5}), that is:
\begin{equation}
    \Lambda=-\left(\bar{\mathrm{x}}^{2}-\mu\right),\label{sol_3b5-sl1}
\end{equation}
where $\mu$ is an integration constant. Using this solution (\ref{sol_3b5-sl1}) together with Eq.~(\ref{3b6}) results in the following:
\begin{equation}
    \mathrm{x}=-\bar{\mathrm{x}}\phi^{\perp}(\bar{\mathrm{x}}).\label{sol_3b6-sl1}
\end{equation}
Putting Eq.~(\ref{sol_3b5-sl1}) and Eq.~(\ref{sol_3b6-sl1}) into Eq.~(\ref{3b2}) results into a condition for the EMT, given by:
\begin{equation}
    \tilde{T}^{\paral\paral}+\frac{2}{\bar{\mathrm{x}}}\Lambda\tilde{T}^{\paral}_{\mathrm{K}}=0.\label{sol_3b2-sl1}
\end{equation}
The last Eq.~(\ref{3b3}) can be directly integrated giving a solution for the $\theta$ filed:
\begin{equation}
    \theta^{2}=1+\frac{1}{3}\mu\phi^{\perp2}+\frac{1}{\phi^{\perp}}\left(\eta+\int\frac{\diff\bar{\mathrm{x}}}{\bar{\mathrm{x}}}\tilde{T}^{\paral}_{\mathrm{K}}\right),\label{{sol_3b3-sl1}}
\end{equation}
where $\eta$ is the integration constant.
\par Choosing the first bracket in Eq.~(\ref{3b6}) to vanish we arrive at the same Eq.~(\ref{3a6'}) as in the case when the entire contorsion current vanishes, namely:
\begin{equation}
    \frac{\diff}{\diff\bar{\mathrm{x}}}\left(\Lambda\phi^{\perp2}+\mathrm{x}^{2}\right)=\frac{2}{\mathrm{x}}\left(\Lambda\phi^{\perp2}+\mathrm{x}^{2}\right)\left(\phi^{\perp}+\mathcal{D}\right).\label{3b6'}
\end{equation}
To proceed further, we must examine four separate cases due to the varying options for the signs of $\Lambda$ and $\mathrm{x}^{2}+\Lambda\phi^{\perp2}$.
\begin{itemize}[leftmargin=*]
    \item $\underline{\Lambda>0}:$ Similarly to the previous section, Eqs.~(\ref{3b6'}), (\ref{3b2}) and (\ref{3b5}) reduce to the following:
    \begin{align}
        \phi^{\perp}&=\frac{\mathrm{x}}{\sqrt{\Lambda}}\tan{\mathrm{z}},\label{sol_3b6}\\
        \tilde{T}^{\paral\paral}&=2\sqrt{\Lambda}\tilde{T}^{\paral}_{\mathrm{K}}\tan{\mathrm{z}},\label{sol_3b2}\\
        2l\Lambda\mathrm{K}^{\paral}&=\frac{\diff\Lambda}{\diff\bar{\mathrm{x}}}+2\sqrt{\Lambda}\tan{\mathrm{z}}-\frac{P}{\cos{\mathrm{z}}},\label{sol_3b5}
    \end{align}
    where $P$ is the standard integration constant related to the parallel component of the contorsion. Eq.~(\ref{3b3}) can be directly integrated using Eq.~(\ref{sol_3b6}) resulting in:
    \begin{equation}
        \theta^{2}=1+\frac{1}{3}\left(\frac{\mathrm{x}}{\cos{\mathrm{z}}}\right)^{2}+\frac{\cos{\mathrm{z}}}{\mathrm{x}}\left(\eta+I\right),\label{sol_3b3}
    \end{equation}
    where $\eta$ is another constant and $I=-\int\frac{\diff\mathrm{z}\sqrt{\Lambda}}{\cos{\mathrm{z}}}\tilde{T}^{\paral}_{\mathrm{K}}$. Eq.~(\ref{3b1}) gives the solution for $\mathrm{x}$ in the following form:
    \begin{equation}
        \frac{2}{3}\left(\frac{\mathrm{x}}{\cos{\mathrm{z}}}\right)^{3}=\frac{\tilde{T}^{\perp\perp}\sqrt{\Lambda}}{2}\frac{\cos{\mathrm{z}}}{\sqrt{\Lambda}-\frac{P}{2}\sin{\mathrm{z}}}+\eta+I,\label{sol_3b1}
    \end{equation}
    The final Eq.~(\ref{3b4}) gives another condition for the EMT:
    \begin{equation}
        \frac{\diff}{\mathrm{dz}}\left(\sqrt{\Lambda}\tilde{T}^{\perp\perp}\right)-\frac{2\sqrt{\Lambda}\tilde{T}^{\paral}_{\mathrm{K}}}{\cos{\mathrm{z}}}\frac{\sqrt{\Lambda}-\frac{P}{2}\sin{\mathrm{z}}}{\cos{\mathrm{z}}}=0.\label{sol_3b4}
    \end{equation}
    \item $\underline{\Lambda<0\hspace{1mm}\land\hspace{1mm}\mathrm{x}^{2}+\Lambda\phi^{\perp2}>0}:$ Analogues to the previous case, integration of Eqs.~(\ref{3b6'}), (\ref{3b2}) and (\ref{3b5}) results into:
    \begin{align}
        \phi^{\perp}&=\frac{\mathrm{x}}{\sqrt{-\Lambda}}\tanh{\mathrm{z}},\label{sol_3b6_c2}\\
        \tilde{T}^{\paral\paral}&=-2\sqrt{-\Lambda}\tilde{T}^{\paral}_{\mathrm{K}}\tanh{\mathrm{z}},\label{sol_3b2_c2}\\
        2l\Lambda\mathrm{K}^{\paral}&=\frac{\diff\Lambda}{\diff\bar{\mathrm{x}}}-2\sqrt{-\Lambda}\tanh{\mathrm{z}}-\frac{P}{\cosh{\mathrm{z}}}.\label{sol_3b5_c2}
    \end{align}
    The other three equations provide solutions for the $\theta$ and $\mathrm{x}$ fields, along with an additional constraint for the EMT:
    \begin{align}
        &\theta^{2}=1+\frac{1}{3}\left(\frac{\mathrm{x}}{\cosh{\mathrm{z}}}\right)^{2}+\frac{\cosh{\mathrm{z}}}{\mathrm{x}}\left(\eta+I\right),\label{sol_3b3_c2}\\
        &\frac{2}{3}\left(\frac{\mathrm{x}}{\cosh{\mathrm{z}}}\right)^{3}=\frac{\tilde{T}^{\perp\perp}\sqrt{-\Lambda}}{2}\frac{\cosh{\mathrm{z}}}{\sqrt{-\Lambda}-\frac{P}{2}\sinh{\mathrm{z}}}+\eta+I,\label{sol_3b1_c2}\\
        &\frac{\diff}{\mathrm{dz}}\left(\sqrt{-\Lambda}\tilde{T}^{\perp\perp}\right)+\frac{2\sqrt{-\Lambda}\tilde{T}^{\paral}_{\mathrm{K}}}{\cosh{\mathrm{z}}}\frac{\sqrt{-\Lambda}-\frac{P}{2}\sinh{\mathrm{z}}}{\cosh{\mathrm{z}}}=0,\label{sol_3b4_c2}
    \end{align}
    where the integral $I$ is given by:
    \begin{equation}
        I=\int\frac{\mathrm{dz}\sqrt{-\Lambda}}{\cosh{\mathrm{z}}}\tilde{T}^{\paral}_{\mathrm{K}}.
    \end{equation}
    \item $\underline{\Lambda<0\hspace{1mm}\land\hspace{1mm}\mathrm{x}^{2}+\Lambda\phi^{\perp2}<0}:$ Solving Eqs.~(\ref{3b6'}), (\ref{3b2}) and (\ref{3b5}) yileds:
    \begin{align}
        \phi^{\perp}&=\frac{\mathrm{x}}{\sqrt{-\Lambda}}\coth{\mathrm{z}},\label{sol_3b6_c3}\\
        \tilde{T}^{\paral\paral}&=-2\sqrt{-\Lambda}\tilde{T}^{\paral}_{\mathrm{K}}\coth{\mathrm{z}},\label{sol_3b2_c3}\\
        2l\Lambda\mathrm{K}^{\paral}&=\frac{\diff\Lambda}{\diff\bar{\mathrm{x}}}-2\sqrt{-\Lambda}\coth{\mathrm{z}}-\frac{P}{\sinh{\mathrm{z}}}.\label{sol_3b5_c3}
    \end{align}
    Once again, the remaining equations reduce to the expected solutions:
    \begin{align}
        &\theta^{2}=1-\frac{1}{3}\left(\frac{\mathrm{x}}{\sinh{\mathrm{z}}}\right)^{2}+\frac{\sinh{\mathrm{z}}}{\mathrm{x}}\left(\eta+I\right),\label{sol_3b3_c3}\\
        &\frac{2}{3}\left(\frac{\mathrm{x}}{\sinh{\mathrm{z}}}\right)^{3}=\frac{\tilde{T}^{\perp\perp}\sqrt{-\Lambda}}{2}\frac{\sinh{\mathrm{z}}}{\sqrt{-\Lambda}+\frac{P}{2}\cosh{\mathrm{z}}}-(\eta+I),\label{sol_3b1_c3}\\
        &\frac{\diff}{\mathrm{dz}}\left(\sqrt{-\Lambda}\tilde{T}^{\perp\perp}\right)-\frac{2\sqrt{-\Lambda}\tilde{T}^{\paral}_{\mathrm{K}}}{\sinh{\mathrm{z}}}\frac{\sqrt{-\Lambda}+\frac{P}{2}\cosh{\mathrm{z}}}{\sinh{\mathrm{z}}}=0,\label{sol_3b4_c3}
    \end{align}
    where the integral $I$ is given by:
    \begin{equation}
        I=\int\frac{\mathrm{dz}\sqrt{-\Lambda}}{\sinh{\mathrm{z}}}\tilde{T}^{\paral}_{\mathrm{K}}.
    \end{equation}
    \item $\underline{\Lambda<0\hspace{1mm}\land\hspace{1mm}\mathrm{x}^{2}+\Lambda\phi^{\perp2}=0}:$ According to the condition defining this case, Eq.~(\ref{3b6'}) is solved, resulting in:
    \begin{equation}
        \phi^{\perp}=\pm\frac{\mathrm{x}}{\sqrt{-\Lambda}}.\label{sol_3b6_c4}
    \end{equation}
    The solutions to Eqs.~(\ref{3b2}) and (\ref{3b5}) have the standard form:
    \begin{align}
        \tilde{T}^{\paral\paral}&=\mp2\sqrt{-\Lambda}\tilde{T}^{\paral}_{\mathrm{K}},\label{sol_3b2_c4}\\
        2l\Lambda\mathrm{K}^{\paral}&=\frac{\diff\Lambda}{\diff\bar{\mathrm{x}}}\mp2\sqrt{-\Lambda}+2Pe^{\mp\mathrm{z}}.\label{sol_3b5_c4}
    \end{align}
    Integrating Eq.~(\ref{3b3}) yields:
    \begin{equation}
        \theta^{2}=1+\frac{e^{\pm\mathrm{z}}}{\mathrm{x}}\left(\eta+I\right),\label{sol_3b3_c4}
    \end{equation}
    where $I=\int\diff\mathrm{z}\sqrt{-\Lambda}\tilde{T}^{\paral}_{\mathrm{K}}e^{\mp\mathrm{z}}$. Eq.~(\ref{3b1}) reduces to a constraint for the $T^{\perp\perp}$, that is:
    \begin{equation}
        \frac{1}{2}\sqrt{-\Lambda}\tilde{T}^{\perp\perp}\pm P(\eta+I)=0,\label{sol_3b1_c4}
    \end{equation}
    while the final Eq.~(\ref{3b4}) gives the following solution for $\mathrm{x}$:
    \begin{align}
        \frac{2}{3}P\left(\mathrm{x}e^{\mp\mathrm{z}}\right)^{3}&=(\eta+I)\left(\pm\sqrt{-\Lambda}-\frac{P}{2}e^{\mp\mathrm{z}}\right)e^{\mp\mathrm{z}}\label{sol_3b4_c4}\\
        +\eta D&-\int\mathrm{dz}\sqrt{-\Lambda}\tilde{T}^{\paral}_{\mathrm{K}}\left(\pm\sqrt{-\Lambda}-\frac{P}{2}e^{\mp\mathrm{z}}\right)e^{\mp2\mathrm{z}}.\nonumber
    \end{align}
\end{itemize}
Eq.~\eqref{sol_3b4_c4} determines the dilaton field $\mathrm{x}$ for $P\neq0$.
For $P=0$, Eqs.~\eqref{sol_3b6_c4}, \eqref{sol_3b5_c4}, and \eqref{3b4} imply
$\mathcal{S}\phi^\perp=2\mathrm{x}$ and $\mathrm{K}^{\parallel}=0$. This case belongs to the
$\mu=0$ sector of the branch described by Eqs.~\eqref{sol_3b5-sl1}--\eqref{{sol_3b3-sl1}}.

We conclude that if a non-zero parallel component of the contorsion current is present, the solutions depend on three integration constants $\eta$, $P$, and $D$ similar to those in the prior section. Moreover, by taking the limit $T^{\paral}_{\mathrm{K}}\to0$, these solutions align with those derived earlier.
\subsubsection{Non-vanishing normal component of contorsion current when \texorpdfstring{$\Phi^{2}\neq\mathrm{x}^{2}$}{p} and \texorpdfstring{$\phi^{\perp}\neq0$}{f}}
Here, we derive the most general solution to the equations of motion (\ref{pmpm_j_na_torsion}-\ref{phi_j_na_torsion}). In the previous two sections, the condition $\phi^{\perp}\neq0$ was assumed, which does not automatically hold when $T^{\perp}_{\mathrm{K}}\neq0$. This particular situation is analyzed independently in the following sections.
\par After multiplying Eq.~(\ref{theta_j_na_torsion}) by $\mathrm{x}^{2}-\Phi^{2}$ and substituting Eq.~(\ref{phi_j_na_1}) into this modified equation, we reach an integrable form. Upon integration, the resulting expression is as follows:
\begin{equation}
    \frac{\diff\Lambda}{\diff\bar{\mathrm{x}}}+\frac{2}{\mathrm{x}}\Lambda\phi^{\perp}-2l\Lambda\mathrm{K}^{\paral}=\frac{P}{\mathrm{x}}\sqrt{\left|\mathrm{x}^{2}-\Phi^{2}\right|},\label{K_paral_res}
\end{equation}
where $P$ is an arbitrary integration constant. We use a following convention:
\begin{equation}
    \mathrm{x}^{2}-\Phi^{2}=\pm\left|\mathrm{x}^{2}-\Phi^{2}\right|.\label{Konvencija}
\end{equation}
Placing Eq.~(\ref{K_paral_res}) in Eq.~(\ref{phi_j_na_1}) we arrive at the following expression for $\mathrm{K}^{\perp}$:
\begin{equation}
    \begin{aligned}
        2l\Lambda\phi^{\paral}\mathrm{K}^{\perp}&=P\left[\frac{\diff}{\diff\bar{\mathrm{x}}}\sqrt{\left|\mathrm{x}^{2}-\Phi^{2}\right|}-\frac{1}{\mathrm{x}}\left(\phi^{\perp}+\mathcal{D}\right)\sqrt{\left|\mathrm{x}^{2}-\Phi^{2}\right|}\right]\\
        -&\left[2\Lambda\left(\frac{\diff\phi^{\perp}}{\diff\bar{\mathrm{x}}}-\frac{1}{\mathrm{x}}\phi^{\perp}\left(\phi^{\perp}+\mathcal{D}\right)\right)+\phi^{\perp}\frac{\diff\Lambda}{\diff\bar{\mathrm{x}}}-2\mathrm{x}\right].
    \end{aligned}\label{K_perp_res}
\end{equation}
Substituting solutions for $\mathrm{K}^{\paral}$ (\ref{K_paral_res}) and $\mathrm{K}^{\perp}$ (\ref{K_perp_res}) in Eqs.~(\ref{phi_normal_j_na_torsion}) and (\ref{phi_paralel_j_na_torsion}) gives:
\begin{align}
    l\mathcal{Z}\mathrm{K}^{\paral}&=P\phi^{\perp}\frac{\diff}{\diff\bar{\mathrm{x}}}\sqrt{\left|\mathrm{x}^{2}-\Phi^{2}\right|}-\frac{\diff}{\diff\bar{\mathrm{x}}}\left(\mathrm{x}^{2}-\Phi^{2}\right),\label{lll1}\\
    l\mathcal{Z}\mathrm{K}^{\perp}&=P\phi^{\paral}\frac{\diff}{\diff\bar{\mathrm{x}}}\sqrt{\left|\mathrm{x}^{2}-\Phi^{2}\right|}.\label{lll2}
\end{align}
Eq.~(\ref{Eq_T_paral_perp}), together with Eq.~(\ref{Eq_T_K_perp}), implies that the parallel component of the contorsion, as well as the variable $\mathcal{S}$, as defined in Eq.~(\ref{S_deff}), are fully specified by the sources and the metric function $\Lambda$, leading to:
\begin{equation}
    \mathrm{K}^{\paral}=\frac{T^{\paral\perp}}{T^{\perp}_{\mathrm{K}}},\hspace{5mm}\mathcal{S}=\frac{\diff\Lambda}{\diff\bar{\mathrm{x}}}-2l\Lambda\frac{T^{\paral\perp}}{T^{\perp}_{\mathrm{K}}}\label{K_paral_sol}
\end{equation}
Eqs.~(\ref{K_paral_res}) and (\ref{K_perp_res}) can be regarded as solutions for $\mathrm{K}^{\paral}$ and $\mathrm{K}^{\perp}$, respectively, in terms of the metric and $\phi^{\mu}$ vector field. Using these, contorsion is removed from the equations of motion, leading to the following set of equations:
\begin{align}
    &\mathcal{Z}\left(\mathcal{S}\phi^{\perp}-2\mathrm{x}\right)=-\tilde{T}^{\perp\perp},\label{3c1}\\
    &\mathcal{Z}P\left[\frac{\diff}{\diff\bar{\mathrm{x}}}-\frac{1}{\mathrm{x}}\left(\phi^{\perp}+\mathcal{D}\right)\right]\sqrt{\left|\mathrm{x}^{2}-\Phi^{2}\right|}=\tilde{T}^{\paral\paral}-\frac{2}{\mathrm{x}}\Lambda\phi^{\perp}\tilde{T}^{\paral}_{\mathrm{K}},\label{3c2}\\
    &\mathcal{Z}\phi^{\paral}=\tilde{T}^{\perp}_{\mathrm{K}},\label{3c3}\\
    &\mathcal{Z}\left(\phi^{\perp}+\mathcal{D}\right)-\mathrm{x}\frac{\diff\theta^{2}}{\diff\bar{\mathrm{x}}}=\tilde{T}^{\paral}_{\mathrm{K}},\label{3c4}\\
    &\frac{\mathcal{Z}}{2\Lambda}\left(\frac{\diff\Lambda}{\diff\bar{\mathrm{x}}}-\mathcal{S}\right)=P\phi^{\perp}\frac{\diff}{\diff\bar{\mathrm{x}}}\sqrt{\left|\mathrm{x}^{2}-\Phi^{2}\right|}-\frac{\diff}{\diff\bar{\mathrm{x}}}\left(\mathrm{x}^{2}-\Phi^{2}\right),\label{3c5}\\
    &\mathcal{Z}\left(\frac{\diff\mathcal{S}}{\diff\bar{\mathrm{x}}}+2\right)=2P\mathrm{x}\frac{\diff}{\diff\bar{\mathrm{x}}}\sqrt{\left|\mathrm{x}^{2}-\Phi^{2}\right|}-\mathcal{S}\frac{\diff}{\diff\bar{\mathrm{x}}}\left(\mathrm{x}^{2}-\Phi^{2}\right),\label{3c6}\\
    &\mathcal{S}\mathrm{x}+2\Lambda\phi^{\perp}=P\sqrt{\left|\mathrm{x}^{2}-\Phi^{2}\right|}.\label{3c7}
\end{align}
Eqs.~(\ref{3c1}-\ref{3c4}) are analogous to the initial Eqs.~(\ref{Eq_T_perp_perp}-\ref{Eq_T_K_paral}); Eq.~(\ref{3c7}) is a reformulation of expression (\ref{K_paral_res}). Moreover, Eq.~(\ref{3c5}) corresponds to Eq.~(\ref{lll1}), whereas Eq.~(\ref{3c6}) is obtained from $\phi^{\paral}$ times Eq.~(\ref{lll2}) minus $\phi^{\perp}$ times Eq.~(\ref{lll1}), using Eq.~(\ref{theta_j_na_torsion}).
\par All fields can be expressed in terms of $\sqrt{\left|\mathrm{x}^{2}-\Phi^{2}\right|}$, $\mathcal{Z}$ and sources. By concurrently solving Eqs.~(\ref{3c1}) and (\ref{3c7}) with respect to $\mathrm{x}$ and $\phi^{\perp}$, we obtain:
\begin{align}
        \left(\mathcal{S}^{2}+4\Lambda\right)\phi^{\perp}&=\sqrt{\left|\mathrm{x}^{2}-\Phi^{2}\right|}\left[2P-\frac{\mathcal{S}\tilde{T}^{\perp\perp}}{\mathcal{Z}\sqrt{\left|\mathrm{x}^{2}-\Phi^{2}\right|}}\right],\label{sol_3c1}\\
        \left(\mathcal{S}^{2}+4\Lambda\right)\mathrm{x}&=\sqrt{\left|\mathrm{x}^{2}-\Phi^{2}\right|}\left[P\mathcal{S}+\frac{2\Lambda\tilde{T}^{\perp\perp}}{\mathcal{Z}\sqrt{\left|\mathrm{x}^{2}-\Phi^{2}\right|}}\right],\label{sol_3c7}
\end{align}
while $\phi^{\paral}$ is determined from Eq.~(\ref{3c3}):
\begin{equation}
    \phi^{\paral}=\frac{\tilde{T}^{\perp}_{\mathrm{K}}}{\mathcal{Z}}.\label{sol_3c3}
\end{equation}
Next, we examine expression (\ref{3c7}) by taking its square. After multiplication by $\mathcal{Z}^{2}$ and substitution of Eqs.~(\ref{3c1}) and (\ref{3c3}) we arrive at:
\begin{align}
    \left(\mathcal{S}^{2}+4\Lambda\mp P^{2}\right)&\mathcal{Z}^{2}\left(\mathrm{x}^{2}-\Phi^{2}\right)\nonumber\\
    &=\Lambda\left(\tilde{T}^{\perp\perp2}-\left(\mathcal{S}^{2}+4\Lambda\right)\tilde{T}^{\perp2}_{\mathrm{K}}\right),\label{3c1_3c3_3c7'}
\end{align}
where we have used the convention defined in Eq.~(\ref{Konvencija}). Eqs.~(\ref{3c5}) and (\ref{3c6}) are transformed into the following equivalent set of equations:
\begin{align}
    &\frac{\mathcal{Z}}{2}\frac{\diff}{\diff\bar{\mathrm{x}}}\left(\mathcal{S}^{2}+4\Lambda\right)=-\left(\mathcal{S}^{2}+4\Lambda\mp P^{2}\right)\frac{\diff}{\diff\bar{\mathrm{x}}}\left(\mathrm{x}^{2}-\Phi^{2}\right),\label{3c5'}\\
    &\frac{\mathcal{Z}^{2}}{2\Lambda}\left[\mathcal{S}^{2}+4\Lambda+2\Lambda\frac{\diff\mathcal{S}}{\diff\bar{\mathrm{x}}}-\mathcal{S}\frac{\diff\Lambda}{\diff\bar{\mathrm{x}}}\right]=P\tilde{T}^{\perp\perp}\frac{\diff}{\diff\bar{\mathrm{x}}}\sqrt{\left|\mathrm{x}^{2}-\Phi^{2}\right|}.\label{3c6'}
\end{align}
with the help of expression (\ref{3c7}). Observe that these two equations are identical when $\mathcal{S}^{2}+4\Lambda=0$, which indicates that we need to revisit the original set of equations in this scenario. Observing this new set of Eqs.~(\ref{sol_3c1}-\ref{3c6'}), together with Eqs.~(\ref{3c2}) and (\ref{3c4}), we conclude that the solving procedure branches depending on whether $\mathcal{S}^{2}+4\Lambda\in\{0,\pm P^{2}\}$ and whether constant $P$ vanishes. Let us first examine the cases where $P\neq0$.
\begin{itemize}[leftmargin=*]
\item $\underline{P\neq0}:$ Combining Eqs.~(\ref{3c2}) and (\ref{3c4}) leads to an integrable equation, the solution of which is given by:
\begin{equation}
    \theta^{2}=1+\frac{1}{3}\left(\mathrm{x}^{2}-\Phi^{2}\right)+\frac{1}{P}\frac{\eta+I}{\sqrt{\left|\mathrm{x}^{2}-\Phi^{2}\right|}},\label{sol_3c2_P_neq0}
\end{equation}
where $\eta$ is an integration constant, while integral $I$ is defined as:
\begin{equation}
    I=-\int\diff\bar{\mathrm{x}}\left(\tilde{T}^{\paral\paral}+\mathcal{S}\tilde{T}^{\paral}_{\mathrm{K}}\right).
\end{equation}
Now, we have also expressed $\mathcal{Z}$ solely in terms of $\left|\mathrm{x}^{2}-\Phi^{2}\right|$ and the sources. Here, we have another branching of the solution depending on whether the quantity $\mathcal{S}^{2}+4\Lambda\mp P^{2}$ and/or $\mathcal{S}^{2}+4\Lambda$ is non-zero.
\begin{itemize}[label=$\star$,leftmargin=*]
    \item $\underline{\mathcal{S}^{2}+4\Lambda\mp P^{2}\neq0\hspace{1mm}\land\hspace{1mm}\mathcal{S}^{2}+4\Lambda\neq0}:$ From Eq.~(\ref{3c1_3c3_3c7'}) we get a solution for $\left|\mathrm{x}^{2}-\Phi^{2}\right|$:
    \begin{equation}
        \pm\frac{2}{3}\left|\mathrm{x}^{2}-\Phi^{2}\right|^{\frac{3}{2}}=\mathcal{J}+\frac{\eta+I}{P},\label{sol_Z_P_neq0_c1}
    \end{equation}
    where we have introduced a function $\mathcal{J}$ in terms of sources, given by the following equation
    
    \begin{equation}
        \mathcal{J}=\pm'\sqrt{\frac{\pm\Lambda\left(\tilde{T}^{\perp\perp2}-\left(\mathcal{S}^{2}+4\Lambda\right)\tilde{T}^{\perp2}_{\mathrm{K}}\right)}{\mathcal{S}^{2}+4\Lambda\mp P^{2}}},\label{F_deff}
    \end{equation}
    with additional sign choice denoted by $\pm'$. The remaining three Eqs.~(\ref{3c5'}), (\ref{3c6'}) and (\ref{3c4}) reduce to the constraints placed upon the sources, given by:
    \begin{widetext}
        \begin{align}
            \tilde{T}^{\paral\paral}+\mathcal{S}\tilde{T}^{\paral}_{\mathrm{K}}&=\frac{P}{2}\mathcal{J}\frac{\diff}{\diff\bar{\mathrm{x}}}\ln{\left|\Lambda\left(\tilde{T}^{\perp\perp2}-\left(\mathcal{S}^{2}+4\Lambda\right)\tilde{T}^{\perp2}_{\mathrm{K}}\right)\right|},\label{sol_3c5_P_neq0_c1}\\
            \mathcal{S}^{2}+4\Lambda+2\Lambda\frac{\diff\mathcal{S}}{\diff\bar{\mathrm{x}}}-\mathcal{S}\frac{\diff\Lambda}{\diff\bar{\mathrm{x}}}&=\mp\frac{P\Lambda\tilde{T}^{\perp\perp}}{2\mathcal{J}}\frac{\diff}{\diff\bar{\mathrm{x}}}\ln{\left|\mathcal{S}^{2}+4\Lambda\mp P^{2}\right|},\label{sol_3c6_P_neq0_c1}\\
            \left(\mathcal{S}^{2}+4\Lambda\right)\left[\tilde{T}^{\paral}_{\mathrm{K}}\pm\frac{P\mathcal{S}}{2\mathcal{J}}\frac{\frac{\diff}{\diff\bar{\mathrm{x}}}\left(\Lambda\tilde{T}^{\perp2}_{\mathrm{K}}\right)}{\mathcal{S}^{2}+4\Lambda\mp P^{2}}\right]&=\left(2\Lambda\frac{\diff\tilde{T}^{\perp\perp}}{\diff\bar{\mathrm{x}}}+\tilde{T}^{\perp\perp}\frac{\diff\Lambda}{\diff\bar{\mathrm{x}}}\right)\left[1\pm\frac{P\mathcal{S}}{2\mathcal{J}}\frac{\tilde{T}^{\perp\perp}}{\mathcal{S}^{2}+4\Lambda\mp P^{2}}\right].\label{sol_3c4_P_neq0_c1}
        \end{align}
    \end{widetext}
    Lastly, the perpendicular component of contorsion is expressed as follows:
    \begin{equation}
        l\mathrm{K}^{\perp}=\mp\frac{P\tilde{T}^{\perp}_{\mathrm{K}}}{4\mathcal{J}}\frac{\diff}{\diff\bar{\mathrm{x}}}\ln{\left|\mathcal{S}^{2}+4\Lambda\mp P^{2}\right|}.\label{K_perp_sol_c1}
    \end{equation}
    \item $\underline{\mathcal{S}^{2}+4\Lambda=\pm P^{2}}:$ From Eq.~(\ref{3c1_3c3_3c7'}) we have a condition for the sources:
    \begin{equation}
        \tilde{T}^{\perp\perp2}=\pm P^{2}\tilde{T}^{\perp2}_{\mathrm{K}},\label{sol_3c1_3c3_3c7_P_neq0_c2}
    \end{equation}
    which implies that $\mathrm{x}^{2}>\Phi^{2}$, meaning the plus sign is applicable in this case. Eq.~(\ref{3c5'}) is automatically solved. Eq.~(\ref{3c4}) gives fourth, and final, condition for the sources, i.e.
    \begin{equation}
        4\Lambda\tilde{T}^{\paral}_{\mathrm{K}}=2\frac{\diff}{\diff\bar{\mathrm{x}}}\left(\Lambda\tilde{T}^{\perp\perp}\right)-\mathcal{S}\tilde{T}^{\perp\perp}+\mathcal{S}\tilde{T}^{\paral\paral}.\label{sol_3c4_P_neq0_c2}
    \end{equation}
    Unfortunately, within this scenario, equation for $\mathcal{J}=\mathcal{Z}\sqrt{\left|\mathrm{x}^{2}-\Phi^{2}\right|}$ cannot be solved in general. It is given by:
    \begin{equation}
        \frac{\diff\mathcal{J}}{\diff\bar{\mathrm{x}}}=\frac{P}{2\Lambda\tilde{T}^{\perp\perp}}\left(\frac{\diff\mathcal{S}}{\diff\bar{\mathrm{x}}}+2\right)\mathcal{J}^{2}+\frac{1}{P}\left(\tilde{T}^{\paral\paral}+{\mathcal{S}}\tilde{T}^{\paral}_{\mathrm{K}}\right).\label{sol_Z_P_neq0_c2}
    \end{equation}
    \item $\underline{\mathcal{S}^{2}+4\Lambda=0}:$ In this scenario, Eq.~(\ref{3c6'}) still holds, implying that:
    \begin{equation}
        \sqrt{\left|\mathrm{x}^{2}-\Phi^{2}\right|}=Q=\mathrm{const}.\label{sol_3c6_P_neq0_c2}
    \end{equation}
    This outcome annuls the right-hand side of both Eqs.~(\ref{3c5}) and (\ref{3c6}), leading to:
    \begin{equation}
        \mathcal{S}=-2\bar{\mathrm{x}},\hspace{2mm}\Lambda=-\bar{\mathrm{x}}^{2}.\label{sol_3c5_P_neq0_c2}
    \end{equation}
    Simultaneously solving Eqs.~(\ref{3c1}), (\ref{3c3}) and (\ref{3c7}) yields a solution for the fields $\mathrm{x}$ and $\phi^{\mu}$ in terms of the sources, as well as one condition for the EMT:
    \begin{align}
        \mathrm{x}&=\frac{Q\bar{\mathrm{x}}}{P}\left(\frac{P^{2}\tilde{T}^{\perp2}_{\mathrm{K}}}{\tilde{T}^{\perp\perp2}}\mp1\right)-\frac{PQ}{4\bar{\mathrm{x}}},\\
        \phi^{\perp}&=-\frac{Q}{P}\left(\frac{P^{2}\tilde{T}^{\perp2}_{\mathrm{K}}}{\tilde{T}^{\perp\perp2}}\mp1\right)-\frac{PQ}{4\bar{\mathrm{x}}^{2}},\\
        \phi^{\paral}&=-\frac{PQ}{\bar{\mathrm{x}}}\frac{\tilde{T}^{\perp}_{\mathrm{K}}}{\tilde{T}^{\perp\perp}},\\
        \pm\frac{2}{3}Q^{3}&=-\frac{\bar{\mathrm{x}}}{P}\tilde{T}^{\perp\perp}+\frac{\eta+I}{P}.
    \end{align}
    Since $\mathcal{S}$ and $\Lambda$ have a form given by Eq.~(\ref{sol_3c5_P_neq0_c2}), the contorsion vanishes entirely, i.e.
    \begin{equation}
        \mathrm{K}^{\paral}=\mathrm{K}^{\perp}=T^{\paral\perp}=0.
    \end{equation}
    The last remaining Eq.~(\ref{3c4}) reduces to another condition for the sources:
    \begin{align}
        \tilde{T}^{\paral}_{\mathrm{K}}=\left[\frac{\bar{\mathrm{x}}}{P^{2}}\left(\frac{P^{2}\tilde{T}^{\perp2}_{\mathrm{K}}}{\tilde{T}^{\perp\perp2}}\pm1\right)+\frac{1}{4\bar{\mathrm{x}}}\right]&\frac{\diff}{\diff\bar{\mathrm{x}}}\left(\bar{\mathrm{x}}\tilde{T}^{\perp\perp}\right)\\
        &-\frac{1}{\tilde{T}^{\perp\perp}}\frac{\diff}{\diff\bar{\mathrm{x}}}\left(\bar{\mathrm{x}}^{2}\tilde{T}^{\perp2}_{\mathrm{K}}\right).\nonumber
    \end{align}
\end{itemize}
\item $\underline{P=0}:$ Now, Eq.~(\ref{3c2}) gives a condition for the parallel component of the EMT:
\begin{equation}
    \tilde{T}^{\paral\paral}=\frac{2}{\mathrm{x}}\Lambda\phi^{\perp}\tilde{T}^{\paral}_{\mathrm{K}}.\label{sol_3c2_P_0}
\end{equation}
In addition, from Eq.~(\ref{lll2}) we conclude that:
\begin{equation}
    \mathrm{K}^{\perp}=0.\label{sol_K_perp_P_0}
\end{equation}
We further consider two separate cases, depending on whether $\mathcal{S}^{2}+4\Lambda$ vanishes or not.
\begin{itemize}[label=$\star$,leftmargin=*]
    \item $\underline{\mathcal{S}^{2}+4\Lambda\neq0}:$ Under the condition $P\to0$, the Eqs.~(\ref{sol_3c1}-\ref{sol_3c3}) remain valid, providing corresponding solutions for $\phi^{\mu}$ and $\mathrm{x}$. Meanwhile, Eqs.~(\ref{3c2}), (\ref{3c4}) and (\ref{3c6'}) simplify to the same constraints on sources as given by Eqs.~(\ref{sol_3c5_P_neq0_c1}-\ref{sol_3c4_P_neq0_c1}) in the limit $P\to0$. Consequently, Eq.~(\ref{3c1_3c3_3c7'}) yields the solution for $\theta$:
    \begin{equation}
        \theta^{2}=1+\mathrm{x}^{2}-\Phi^{2}-\frac{\mathcal{J}}{\sqrt{\left|\mathrm{x}^{2}-\Phi^{2}\right|}},
    \end{equation}
    where $\mathcal{J}$ is given by:
    \begin{equation}
        \mathcal{J}=\pm'\sqrt{\pm\left(\frac{\Lambda\tilde{T}^{\perp\perp2}}{\mathcal{S}^{2}+4\Lambda}-\Lambda\tilde{T}^{\perp2}_{\mathrm{K}}\right)}.
    \end{equation}
    Using the function $\mathcal{J}$, the integration of the final Eq.~(\ref{3c5'}) becomes straightforward, resulting in:
    \begin{equation}
        \pm\frac{2}{3}\left|\mathrm{x}^{2}-\Phi^{2}\right|^{\frac{3}{2}}=D-\frac{1}{2}\int\diff\bar{\mathrm{x}}\mathcal{J}\frac{\diff}{\diff\bar{\mathrm{x}}}\ln{\left|\mathcal{S}^{2}+4\Lambda\right|},
    \end{equation}
    where $D$ is an integration constant. Furthermore, condition (\ref{sol_3c6_P_neq0_c1}) allows us to determine $\mathcal{S}$ purely as a function of the metric. The solution is expressed as follows:
    \begin{equation}
        \mathcal{S}=\begin{dcases}
            -2\sqrt{\Lambda}\tan{\mathrm{z}};&\Lambda>0\\
            2\sqrt{-\Lambda}\coth{\mathrm{z}};&\Lambda<0,\hspace{1mm}\mathcal{S}^{2}+4\Lambda>0\\
            2\sqrt{-\Lambda}\tanh{\mathrm{z}};&\Lambda<0,\hspace{1mm}\mathcal{S}^{2}+4\Lambda<0
        \end{dcases},
    \end{equation}
    where we have used the $\mathrm{z}$ coordinate defined in Eq.~(\ref{z-koordinata}).
    \item $\underline{\mathcal{S}^{2}+4\Lambda=0}:$ The condition defining this case, can be rewritten in the following form:
    \begin{equation}
        \mathcal{S}=\pm2\sqrt{-\Lambda}.\label{P_0_1}
    \end{equation}
    From Eq.~(\ref{sol_3c2_P_0}) we have:
    \begin{equation}
        \tilde{T}^{\paral\paral}+\mathcal{S}\tilde{T}^{\paral}_{\mathrm{K}}=0.
    \end{equation}
    Eqs.~(\ref{3c1}) together with Eq.~(\ref{3c7}) gives the fourth condition for the sources:
    \begin{equation}
        \tilde{T}^{\perp\perp}=0.\label{sol_3c1_P_0_c2}
    \end{equation}
    Eqs.~(\ref{3c5}) and (\ref{3c6}) are equivalent in this case. With the help of Eq.~(\ref{3c6}), Eq.~(\ref{3c4}) becomes integrable, giving the following expression for $\mathrm{x}$ (and $\phi^{\perp}$ through Eq.~(\ref{3c1})):
    \begin{equation}
        \mathcal{Z}\mathrm{x}=\frac{{\mathcal{S}}\mathcal{Z}\phi^{\perp}}{2}=\frac{e^{\pm2\mathrm{z}}}{\sqrt{-\Lambda}}\left(\eta+\int\diff\mathrm{z}\Lambda\tilde{T}^{\paral}_{\mathrm{K}}e^{\mp2\mathrm{z}}\right),\label{sol_3c4_P_0_c2}
    \end{equation}
    where the $\pm$ notation is defined by Eq.~(\ref{P_0_1}). Direct calculation yields:
    \begin{equation}
        \theta^{2}=1+\mathrm{x}^{2}-\Phi^{2}\pm'\frac{\sqrt{-\Lambda}\tilde{T}^{\perp}_{\mathrm{K}}}{\sqrt{\mathrm{x}^{2}-\Phi^{2}}},
    \end{equation}
    where another sign convection $\pm'$ is defined. The last Eq.~(\ref{3c5}) can be directly integrated, resulting into:
    \begin{equation}
        \frac{2}{3}\left(\mathrm{x}^{2}-\Phi^{2}\right)^{\frac{3}2{}}=D{\mp'}\frac{1}{4}\int\diff\mathrm{z}\mathcal{S}{\tilde{T}^{\perp}_{\mathrm{K}}}\left(\frac{\diff\mathcal{S}}{\diff\bar{\mathrm{x}}}+2\right).\label{sol_3c5_p_0_c2}
    \end{equation}
\end{itemize}
\end{itemize}
\subsubsection{Non-vanishing normal component of contorsion current when \texorpdfstring{$\Phi^{2}=\mathrm{x}^{2}$}{p} and \texorpdfstring{$\phi^{\perp}\neq0$}{f}}
The defining condition gives a solution for $\phi^{\paral}$ in terms of $\phi^{\perp}$ and $\mathrm{x}$:
\begin{equation}
    \phi^{\paral}=\pm\sqrt{\frac{\mathrm{x}^{2}+\Lambda\phi^{\perp2}}{\Lambda}}\label{sol_3d_phi_paral}
\end{equation}
In this case, Eq.~(\ref{phi_j_na_1}) is solved. It is easy to see that the components of the contorsion satisfy the following condition:
\begin{equation}
    \phi^{\paral}\mathrm{K}^{\paral}=\phi^{\perp}\mathrm{K}^{\perp}.
\end{equation}
This equation, together with Eq.~(\ref{theta_j_na_torsion}) gives the solution for the contorsion $\mathrm{K}^{\mu}$ in terms of $\phi^{\mu}$ and $\mathrm{x}$:
\begin{equation}
    l\mathrm{K}^{\paral}=\frac{\phi^{\perp}}{2\mathrm{x}}\left(\frac{\diff\mathcal{S}}{\diff\bar{\mathrm{x}}}+2\right),\hspace{2mm}l\mathrm{K}^{\perp}=\frac{\phi^{\paral}}{2\mathrm{x}}\left(\frac{\diff\mathcal{S}}{\diff\bar{\mathrm{x}}}+2\right),\label{sol_3d_K}
\end{equation}
where $\mathcal{S}$ is given by:
\begin{equation}
    \mathcal{S}=\frac{\diff\Lambda}{\diff\bar{\mathrm{x}}}-2l\Lambda\frac{T^{\paral\perp}}{T^{\perp}_{\mathrm{K}}}.
\end{equation}
The full system of equations now simplifies to:
\begin{align}
    &\left(1-\theta^{2}\right)\left(\mathcal{S}\phi^{\perp}-2\mathrm{x}\right)=-\tilde{T}^{\perp\perp},\label{3d1}\\
    &\left(1-\theta^{2}\right)\left[\frac{\diff}{\diff\bar{\mathrm{x}}}-\frac{1}{\mathrm{x}}\left(\phi^{\perp}+\mathcal{D}\right)\right]\left(2\Lambda\phi^{\perp}+\mathcal{S}\mathrm{x}\right)\label{3d2}\\
    &\hspace{5cm}=\tilde{T}^{\paral\paral}-\frac{2}{\mathrm{x}}\Lambda\phi^{\perp}\tilde{T}^{\paral}_{\mathrm{K}},\nonumber\\
    &\left(1-\theta^{2}\right)\sqrt{\frac{\mathrm{x}^{2}+\Lambda\phi^{\perp2}}{\Lambda}}=\pm\tilde{T}^{\perp}_{\mathrm{K}},\label{3d3}\\
    &\left(1-\theta^{2}\right)\left(\phi^{\perp}+\mathcal{D}\right)-\mathrm{x}\frac{\diff\theta^{2}}{\diff\bar{\mathrm{x}}}=\tilde{T}^{\paral}_{\mathrm{K}},\label{3d4}\\
    &\left(1-\theta^{2}\right)\left(\frac{\diff\mathcal{S}}{\diff\bar{\mathrm{x}}}+2\right)=2\mathrm{x}\frac{\diff}{\diff\bar{\mathrm{x}}}\left(2\Lambda\phi^{\perp}+\mathcal{S}\mathrm{x}\right),\label{3d5}\\
    &\left(\frac{\diff\Lambda}{\diff\bar{\mathrm{x}}}-\mathcal{S}\right)=\frac{1}{\mathrm{x}}\Lambda\phi^{\perp}\left(\frac{\diff\mathcal{S}}{\diff\bar{\mathrm{x}}}+2\right),\label{3d6}
\end{align}
where $\phi^{\paral}$ and $\mathrm{K}^{\mu}$ have been entirely removed from the original equations by employing Eqs.~(\ref{sol_3d_phi_paral}) and (\ref{sol_3d_K}), respectively. Expressing $\mathcal{D}$ from Eq.~(\ref{3d4}) and substituting it into the Eq.~(\ref{3d2}), followed by integration, yields:
\begin{equation}
    \left(1-\theta^{2}\right)\left(2\Lambda\phi^{\perp}+\mathcal{S}\mathrm{x}\right)=\eta+I,\label{3d2'}
\end{equation}
where $\eta$ is an integration constant, and integral $I$ is defined by:
\begin{equation}
    I=\int\diff\bar{\mathrm{x}}\left(\tilde{T}^{\paral\paral}+\mathcal{S}\tilde{T}^{\paral}_{\mathrm{K}}\right).
\end{equation}
Solving Eqs.~(\ref{3d1}) and (\ref{3d2'}) in terms of $\phi^{\perp}$ and $\mathrm{x}$ yields:
\begin{align}
    &\left({\mathcal{S}^{2}}+4\Lambda\right)\mathcal{Z}\phi^{\perp}=2(\eta+I)-\mathcal{S}\tilde{T}^{\perp\perp},\label{sol_3d1}\\
    &\left({\mathcal{S}^{2}}+4\Lambda\right)\mathcal{Z}\mathrm{x}=\mathcal{S}(\eta+I)+2\Lambda\tilde{T}^{\perp\perp}.\label{sol_3d2}
\end{align}

If $\eta+I=0$ identically, Eqs.~\eqref{3d2'}, \eqref{3d5}, and \eqref{3d6} give a separate BTZ branch:
\begin{align*}
    &{\Lambda=\mu-\bar{\mathrm{x}}^{2},\qquad\mathcal{S}=-2\bar{\mathrm{x}},\qquad\mu>0,}\\
    &{\mathrm{K}^{\paral}=\mathrm{K}^{\perp}=T^{\paral\perp}=0,\qquad\theta^{2}=1-\mathcal{Z},}\\
    &{\mathrm{x}=\frac{\Lambda\tilde{T}^{\perp\perp}}{2\mu\mathcal{Z}},\quad
    \phi^{\perp}=\frac{\bar{\mathrm{x}}\tilde{T}^{\perp\perp}}{2\mu\mathcal{Z}},\quad
    \phi^{\paral}=\frac{\tilde{T}^{\perp}_{\mathrm{K}}}{\mathcal{Z}},}\\
    &{\tilde{T}^{\perp\perp2}=4\mu\tilde{T}^{\perp2}_{\mathrm{K}},\qquad
    \tilde{T}^{\paral\paral}+\mathcal{S}\tilde{T}^{\paral}_{\mathrm{K}}=0,}\\
    &{2\mu\tilde{T}^{\paral}_{\mathrm{K}}=
    \Lambda\frac{\diff\tilde{T}^{\perp\perp}}{\diff\bar{\mathrm{x}}}
    -\bar{\mathrm{x}}\tilde{T}^{\perp\perp}.}
\end{align*}
Here $\mathcal{Z}$ remains arbitrary, subject to $\mathcal{Z}\neq0$. In the following cases, we assume $\eta+I\neq0$.

Once again, a special case emerges when $\mathcal{S}^{2}+4\Lambda=0$, which is analyzed separately.
\begin{itemize}[leftmargin=*]
    \item $\underline{\mathcal{S}^{2}+4\Lambda\neq0}:$ Eqs.~(\ref{sol_3d1}) and (\ref{sol_3d2}) define a solution for $\mathcal{Z}\phi^{\perp}$ and $\mathcal{Z}\mathrm{x}$. Next, after substituting this solution into Eqs.~(\ref{3d3}) and (\ref{3d6}) we arrive at two conditions for the sources, given by:
    \begin{align}
        &\left(\eta+I\right)^{2}=\left(\mathcal{S}^{2}+4\Lambda\right)\Lambda\tilde{T}^{\perp2}_{\mathrm{K}}-\Lambda\tilde{T}^{\perp\perp2},\label{sol_3d3_c1}\\
        &\left(\eta+I\right)\left[\mathcal{S}^{2}+4\Lambda+2\Lambda\frac{\diff\mathcal{S}}{\diff\bar{\mathrm{x}}}-\mathcal{S}\frac{\diff\Lambda}{\diff\bar{\mathrm{x}}}\right]\label{sol_3d6_c1}\\
        &\hspace{3.5cm}=\frac{1}{2}\Lambda\tilde{T}^{\perp\perp}\frac{\diff}{\diff\bar{\mathrm{x}}}\left(\mathcal{S}^{2}+4\Lambda\right).\nonumber
    \end{align}
    Using Eqs.~(\ref{sol_3d1}), (\ref{sol_3d2}) as well as condition (\ref{sol_3d6_c1}), Eq.~(\ref{3d4}) becomes the following constraint for the sources:
    \begin{align}
        4\Lambda\tilde{T}^{\paral}_{\mathrm{K}}=2\Lambda\frac{\diff\tilde{T}^{\perp\perp}}{\diff\bar{\mathrm{x}}}&+\left(2\frac{\diff\Lambda}{\diff\bar{\mathrm{x}}}-\mathcal{S}\right)\tilde{T}^{\perp\perp}\label{sol_3d4_c1}\\
        &+\mathcal{S}\tilde{T}^{\paral\paral}-\left(\frac{\diff\mathcal{S}}{\diff\bar{\mathrm{x}}}+2\right)\left(\eta+I\right).\nonumber
    \end{align}
    The last remaining unknown function $\mathcal{Z}$ is determined by solving Eq.~(\ref{3d5}). The solution is as follows:
    \begin{equation}
        \frac{2}{3}\left(\frac{\eta+I}{\mathcal{Z}}\right)^{3}=D+\int\frac{\diff\bar{\mathrm{x}}{\left(\mathcal{S}^{2}+4\Lambda\right)}\left(\eta+I\right)^{2}}{\mathcal{S}\left(\eta+I\right)+2\Lambda\tilde{T}^{\perp\perp}}\left(\frac{\diff\mathcal{S}}{\diff\bar{\mathrm{x}}}+2\right).\label{sol_3d5_c1}
    \end{equation}
    Note that $\theta^{2}=1-\mathcal{Z}$.
    \item $\underline{\mathcal{S}^{2}+4\Lambda=0}:$ This scenario resembles the related situation where $\mathrm{x}^{2}\neq\Phi^{2}$ and $P\neq0$. We begin by examining Eq.~(\ref{3d6}), which can be rewritten in the following way:
    \begin{equation}
        \left(2\Lambda\phi^{\perp}+\mathcal{S}\mathrm{x}\right)\left(\frac{\diff\mathcal{S}}{\diff\bar{\mathrm{x}}}+2\right)=0.\label{3d6'}
    \end{equation}
    The first bracket in Eq.~(\ref{3d6'}) cannot be zero because this would lead to $\tilde{T}^{\perp}_{\mathrm{K}}=0$, contradicting the primary assumption. Then, Eq.~(\ref{3d6'}) gives the following solution for the metric:
    \begin{equation}
        \Lambda=-\bar{\mathrm{x}}^{2},\hspace{2mm}\mathcal{S}=-2\bar{\mathrm{x}}.\label{sol_3d6_c2}
    \end{equation}
    Consequentially, Eq.~(\ref{3d5}) implies:
    \begin{equation}
        2\Lambda\phi^{\perp}+\mathcal{S}\mathrm{x}=Q,\label{3d5'}
    \end{equation}
    where $Q\neq0$ is a constant. Then, simultaneously solving Eqs.~(\ref{3d3}) and (\ref{3d5'}) yields:
    \begin{align}
        \mathrm{x}&=Q\left[\frac{\bar{\mathrm{x}}\tilde{T}^{\perp2}_{\mathrm{K}}}{\tilde{T}^{\perp\perp2}}-\frac{1}{4\bar{\mathrm{x}}}\right],\label{sol_3d3_c2}\\
        \phi^{\perp}&=-{\frac{Q}{\bar{\mathrm{x}}}}\left[\frac{\bar{\mathrm{x}}\tilde{T}^{\perp2}_{\mathrm{K}}}{\tilde{T}^{\perp\perp2}}+\frac{1}{4\bar{\mathrm{x}}}\right].\label{sol_3d5_c2}
    \end{align}
    From Eq.~(\ref{3d1}) we have the following solution for the $\theta$-field:
    \begin{equation}
        \theta^{2}=1+\frac{\bar{\mathrm{x}}}{Q}\tilde{T}^{\perp\perp}.\label{sol_3d1_c2}
    \end{equation}
    Eqs.~(\ref{3d2'}) and (\ref{3d4}) reduce to two constraints placed upon the EMT and contorsion current, given by:
    \begin{align}
        -\bar{\mathrm{x}}\tilde{T}^{\perp\perp}&=\eta+I,\label{sol_3d2_c2}\\
        \tilde{T}^{\paral}_{\mathrm{K}}=&\left[\frac{\bar{\mathrm{x}}\tilde{T}^{\perp2}_{\mathrm{K}}}{\tilde{T}^{\perp\perp2}}+\frac{1}{4\bar{\mathrm{x}}}\right]\frac{\diff}{\diff\bar{\mathrm{x}}}\left(\bar{\mathrm{x}}\tilde{T}^{\perp\perp}\right)-\frac{1}{\tilde{T}^{\perp\perp}}\frac{\diff}{\diff\bar{\mathrm{x}}}\left(\bar{\mathrm{x}}^{2}\tilde{T}^{\perp2}_{\mathrm{K}}\right).\label{sol_3d2_c4}
    \end{align}
\end{itemize}
\subsubsection{Non-vanishing normal component of contorsion current when \texorpdfstring{$\phi^{\perp}=0$}{p}}\label{Sec:theta_neq0_phi_perp=0}
If the normal component of the contorsion current is zero, the equations of motion necessitate a non-zero $\phi^{\perp}$. Conversely, the presence of a non-vanishing $T^{\perp}_{\mathrm{K}}$ alters this condition. In the last two sections, we considered $\phi^{\perp}$ to be non-zero, hence the scenario where $\phi^{\perp}$ equals zero requires a separate analysis. It is easy to express all fields in terms of $\mathcal{Z}$, the EMT, and the contorsion current.
\begin{align}
    \mathrm{x}&=\frac{\tilde{T}^{\perp\perp}}{2\mathcal{Z}},\;\phi^{\paral}=\frac{\tilde{T}^{\perp}_{\mathrm{K}}}{\mathcal{Z}},\;\phi^{\perp}=0,\label{sol_3e_polja}\\
    2l\Lambda\mathrm{K}^{\paral}&=\frac{\tilde{T}^{\paral\perp}}{\tilde{T}^{\perp}_{\mathrm{K}}},\;2l\Lambda\mathrm{K}^{\perp}=\frac{\tilde{T}^{\paral\paral}+\tilde{T}^{\perp\perp}}{\tilde{T}^{\perp}_{\mathrm{K}}},\label{sol_3e_K}\\
    \theta^{2}&=\left(\frac{\tilde{T}^{\perp\perp}}{2\mathcal{Z}}\right)^{2}+1-\frac{\Lambda\tilde{T}^{\perp2}_{\mathrm{K}}}{\mathcal{Z}^{2}}-\mathcal{Z}.\label{sol_3e_Theta}
\end{align}
These expressions directly solve Eqs.~(\ref{Eq_T_paral_perp}-\ref{Eq_T_K_perp}). Eqs.~(\ref{phi_paralel_j_na_torsion}) and (\ref{theta_j_na_torsion}) become  conditions for the sources given by:
\begin{align}
    2\tilde{T}^{\paral}_{\mathrm{K}}&=\frac{\diff\tilde{T}^{\perp\perp}}{\diff\bar{\mathrm{x}}}+\frac{\tilde{T}^{\perp\perp}}{2\Lambda}\left(\frac{\diff\Lambda}{\diff\bar{\mathrm{x}}}-\mathcal{S}\right),\label{sol_3e6}\\
    \tilde{T}^{\paral\paral}&=\frac{1}{2}\tilde{T}^{\perp\perp}\frac{\diff\mathcal{S}}{\diff\bar{\mathrm{x}}}\label{sol_3e5},
\end{align}
where $\mathcal{S}$ defined by Eq.~(\ref{S_deff}) is expressed in terms of the sources as well:
\begin{equation}
    \mathcal{S}=\frac{\diff\Lambda}{\diff\bar{\mathrm{x}}}-2l\Lambda\frac{T^{\paral\perp}}{T^{\perp}_{\mathrm{K}}},
\end{equation}
the same as in the previous two sections. The remaining three equations read:
\begin{align}
    &\mathcal{Z}^{3}\frac{\tilde{T}^{\paral\paral}+\tilde{T}^{\perp\perp}}{2\Lambda\tilde{T}^{\perp2}_{\mathrm{K}}}=\frac{1}{2}\mathcal{S}\tilde{T}^{\perp\perp}\frac{\diff}{\diff\bar{\mathrm{x}}}\ln{\left(\frac{
    \tilde{T}^{\perp\perp}
    }{\mathcal{Z}}\right)}+\tilde{T}^{\paral\paral},\label{3e1}\\
    &\mathcal{Z}\left(\frac{\diff\mathcal{S}}{\diff\bar{\mathrm{x}}}+2\right)=\frac{\tilde{T}^{\paral\paral}\tilde{T}^{\perp\perp}}{\mathcal{Z}^{2}}+\mathcal{S}\frac{\diff}{\diff\bar{\mathrm{x}}}\left(\frac{\Lambda\tilde{T}^{\perp2}_{\mathrm{K}}}{\mathcal{Z}^{2}}\right),\label{3e2}\\
    &2\tilde{T}^{\paral}_{\mathrm{K}}=\frac{\diff\tilde{T}^{\perp\perp}}{\diff\bar{\mathrm{x}}}-\frac{1}{6}\frac{\diff}{\diff\bar{\mathrm{x}}}\left(\frac{\tilde{T}^{\perp\perp}}{\mathcal{Z}}\right)^{3}+\frac{\tilde{T}^{\perp\perp}}{\mathcal{Z}}\frac{\diff}{\diff\bar{\mathrm{x}}}\left(\frac{\Lambda\tilde{T}^{\perp2}_{\mathrm{K}}}{\mathcal{Z}^{2}}\right).\label{3e3}
\end{align}
Combining all three Eqs.~(\ref{3e1}-\ref{3e3}) we obtain an integrable equation, the solution of which is given by the following expression:
\begin{equation}
    \Lambda\tilde{T}^{\perp2}_{\mathrm{K}}=\frac{1}{4}\tilde{T}^{\perp\perp2}\left(1\mp\frac{\mathcal{S}^{2}}{P^{2}}\right),\label{sol_3e1}
\end{equation}
where $P\in(\mathbb{R}\setminus\{0\})\cup\{\infty\}$ represents a constant of integration. Note that the signs in Eq.~\ref{sol_3e1} follow from Eq.~\eqref{Konvencija}. In addition, when $P$ takes on an infinite value, it corresponds to the scenario previously encountered where $\mathrm{x}^{2}=\Phi^{2}$. Substituting Eq.~(\ref{sol_3e1}) into Eq.~(\ref{3e3}), using Eqs.~\eqref{sol_3e5} and \eqref{3e2}, eliminates $\mathcal{Z}$ form the equation, giving another constraint on the sources:
\begin{equation}
    2\tilde{T}^{\paral}_{\mathrm{K}}=\frac{\diff\tilde{T}^{\perp\perp}}{\diff\bar{\mathrm{x}}}\mp\frac{\mathcal{S}\tilde{T}^{\perp\perp}}{P^{2}\mp\mathcal{S}^{2}}\left(\frac{\diff\mathcal{S}}{\diff\bar{\mathrm{x}}}+2\right).\label{sol_3e3}
\end{equation}
In conclusion, the integration of Eq.~(\ref{3e2}) allows us to directly determine the unknown variable $\mathcal{Z}$, which is represented by the subsequent expression:
\begin{equation}
    \frac{1}{6}\left(\frac{\mathcal{S}\tilde{T}^{\perp\perp}}{\mathcal{Z}}\right)^{3}=D+\int\diff\bar{\mathrm{x}}\frac{P^{2}\mathcal{S}^{2}}{P^{2}\mp\mathcal{S}^{2}}\left(\frac{\diff\mathcal{S}}{\diff\bar{\mathrm{x}}}+2\right)\tilde{T}^{\perp\perp}.\label{sol_3e2}
\end{equation}
Note that the case corresponding to $P\to\infty$ results in the vanishing parallel component of contorsion. This can be easily seen by comparing Eqs.~(\ref{sol_3e6}) and (\ref{sol_3e3}). 
\subsection{Solutions when \texorpdfstring{$\mathcal{Z}\neq0$}{Z}, \texorpdfstring{$\theta=0$}{t} and \texorpdfstring{$\phi^{\perp}\neq0$}{p}}
In this section, we investigate the solutions to the equations of motion when $\theta=0$. This is a rather special case, since Eq.~(\ref{theta_j_na_torsion}) is trivially solved. We solve equations by expressing all fields in terms of $\mathcal{Z}$ and the sources, and then we solve the equation for $\mathcal{Z}$, defined in Eq.~(\ref{Z_deff}). The multiplication of Eq.~(\ref{phi_normal_j_na_torsion}) by $\phi^{\perp}$ followed by subtraction of $\phi^{\paral}$ times Eq.~(\ref{phi_paralel_j_na_torsion}) results in the following equation:
\begin{equation}
    l\phi^{\perp}\mathrm{K}^{\perp}=\phi^{\paral}\left[l\mathrm{K}^{\paral}+\frac{\diff}{\diff\bar{\mathrm{x}}}\ln{|\mathcal{Z}|}\right].\label{sol_K_perp_theta=0}
\end{equation}
Expression (\ref{sol_K_perp_theta=0}) represents a way to remove the orthogonal component of the contorsion from other equations. The $\phi^{\paral}$ is easily obtained form Eq.~(\ref{Eq_T_K_perp}):
\begin{equation}
    \phi^{\paral}=\frac{\tilde{T}^{\perp}_{\mathrm{K}}}{\mathcal{Z}}.\label{sol_phi_paral_theta=0}
\end{equation}
Eq.~(\ref{Eq_T_paral_perp}), as in previous sections, represents a constraint for the sources, that is:
\begin{equation}
    \left(\frac{\diff\Lambda}{\diff\bar{\mathrm{x}}}-\mathcal{S}\right)\tilde{T}^{\perp}_{\mathrm{K}}=\tilde{T}^{\paral\perp}.\label{Eq_T_paral_perp_theta=0}
\end{equation}
where we have used the definition for $\mathcal{S}$ (\ref{S_deff}) to eliminate $\mathrm{K}^{\paral}$ in the last step. Multiplying Eq.~(\ref{phi_paralel_j_na_torsion}) by $\mathcal{Z}^{2}$ and employing original Eqs.~(\ref{Eq_T_paral_perp}) and (\ref{Eq_T_K_paral}), as well as Eqs.~(\ref{sol_K_perp_theta=0}) and (\ref{sol_phi_paral_theta=0}) we arrive at:
\begin{equation}
    -\tilde{T}^{\perp\perp}\tilde{T}^{\paral}_{\mathrm{K}}+\frac{\diff}{\diff\bar{\mathrm{x}}}\left(\Lambda\tilde{T}^{\perp2}_{\mathrm{K}}\right)=\frac{\mathcal{Z}^{3}-2\Lambda\tilde{T}^{\perp2}_{\mathrm{K}}}{2\Lambda}\left(\frac{\diff\Lambda}{\diff\bar{\mathrm{x}}}-\mathcal{S}\right).\label{Eq_4_theta=0}
\end{equation}
Eq.~(\ref{Eq_T_paral_paral}) is transformed into the following form:
\begin{equation}
    \mathcal{Z}^{2}\frac{\diff\mathcal{Z}}{\diff\bar{\mathrm{x}}}+\tilde{T}^{\perp\perp}\tilde{T}^{\paral}_{\mathrm{K}}+\frac{\mathcal{Z}^{3}}{2\Lambda}\left(\frac{\diff\Lambda}{\diff\bar{\mathrm{x}}}-\mathcal{S}\right)=2\tilde{T}^{\paral}_{\mathrm{K}}\mathcal{Z}\mathrm{x}+\tilde{T}^{\paral\paral}\mathcal{Z}\phi^{\perp}.\label{Eq_2_theta=0}
\end{equation}
upon utilizing Eqs.~(\ref{Eq_T_K_paral}), (\ref{sol_K_perp_theta=0}), and (\ref{Eq_4_theta=0}). We rewrite Eqs.~(\ref{Eq_T_perp_perp}) and (\ref{Eq_T_K_paral}) in full:
\begin{align}
    \mathcal{Z}\left(\mathcal{S}\phi^{\perp}-2\mathrm{x}\right)&=-\tilde{T}^{\perp\perp},\label{Eq_1_theta=0}\\
    \mathcal{Z}\left(\phi^{\perp}+\mathcal{D}\right)&=\tilde{T}^{\paral}_{\mathrm{K}}.\label{Eq_3_theta=0}
\end{align}
Employing the quartet of equations obtained earlier (\ref{Eq_4_theta=0}-\ref{Eq_3_theta=0}), we reformulate the final Eq.~(\ref{phi_j_na_torsion}) as:
\begin{align}
    2\Lambda\frac{\diff\tilde{T}^{\perp\perp}}{\diff\bar{\mathrm{x}}}+\frac{\diff\Lambda}{\diff\bar{\mathrm{x}}}&\left(\tilde{T}^{\perp\perp}+\tilde{T}^{\paral\paral}\right)+2\Lambda\tilde{T}^{\paral}_{\mathrm{K}}\frac{\diff\mathcal{S}}{\diff\bar{\mathrm{x}}}\label{Eq_5_theta=0}\\
    &=2\frac{\frac{1}{2\Lambda}\left(\frac{\diff\Lambda}{\diff\bar{\mathrm{x}}}-\mathcal{S}\right)+\frac{\diff}{\diff\bar{\mathrm{x}}}\ln{\mathcal{Z}}}{\mathcal{Z}\phi^{\perp}}\frac{\diff}{\diff\bar{\mathrm{x}}}\left(\Lambda\tilde{T}^{\perp}_{\mathrm{K}}\right)^{2}.\nonumber
\end{align}
These five Eqs.~(\ref{Eq_4_theta=0}-\ref{Eq_5_theta=0}), together with the definition of $\mathcal{Z}=\mathrm{x}^{2}+1-\Phi^{2}$, form a complete set of equations when $\mathcal{D}\neq0$, for Eq.~\eqref{Eq_5_theta=0} replaces Eq.~\eqref{phi_j_na_torsion}. For constant-dilaton solutions, Eq.~\eqref{phi_j_na_torsion} must be checked independently. Substituting $\mathrm{x}$ from Eq.~(\ref{Eq_1_theta=0}) into the definition for $\mathcal{Z}$, we derive a quadratic equation for $\mathcal{Z}\phi^{\perp}$:
\begin{align}
    \left(\mathcal{S}^{2}+4\Lambda\right)&\left(\mathcal{Z}\phi^{\perp}\right)^{2}+2\mathcal{S}\tilde{T}^{\perp\perp}\left(\mathcal{Z}\phi^{\perp}\right)\label{Eq_phi_perp}\\
    &+\tilde{T}^{\perp\perp2}-4\Lambda\tilde{T}^{\perp2}_{\mathrm{K}}-4\mathcal{Z}^{2}\left(\mathcal{Z}-1\right)=0.\nonumber
\end{align}
Upon examining Eq.~(\ref{Eq_phi_perp}), it becomes clear that the scenario where $\mathcal{S}^{2}+4\Lambda=0$ requires independent examination. The solutions for $\mathrm{x}$ and $\phi^{\perp}$ are given by:
\begin{align}
    \mathcal{Z}\mathrm{x}&=\begin{dcases}
        \mathcal{M}\tilde{T}^{\perp\perp}\pm\sqrt{\mathcal{J}},\\
        \frac{1}{4}\tilde{T}^{\perp\perp}+\frac{{\Lambda\tilde{T}^{\perp2}_{\mathrm{K}}}+\mathcal{Z}^{2}\left(\mathcal{Z}-1\right)}{\tilde{T}^{\perp\perp}},
    \end{dcases}\label{sol_x_theta=0}\\
    \mathcal{S}\mathcal{Z}\phi^{\perp}&=\begin{dcases}
        \left(2\mathcal{M}-1\right)\tilde{T}^{\perp\perp}\pm2\sqrt{\mathcal{J}},\\
        -2\tilde{T}^{\perp\perp}\left[\frac{1}{4}-\frac{{\Lambda\tilde{T}^{\perp2}_{\mathrm{K}}}+\mathcal{Z}^{2}\left(\mathcal{Z}-1\right)}{\tilde{T}^{\perp\perp2}}\right],\label{sol_phi_normal_theta=0}\\
    \end{dcases}
\end{align}
where the first case applies when $\mathcal{S}^{2}+4\Lambda\neq0$, whereas the second applies when $\mathcal{S}^{2}+4\Lambda=0$. Note that Eq.~\eqref{sol_phi_normal_theta=0} determines $\phi^{\perp}$ only for $\mathcal{S}\neq0$; the second line also requires $\tilde{T}^{\perp\perp}\neq0$. Furthermore, we introduced two additional auxiliary quantities:
\begin{align}
    \mathcal{J}&=\left(2\mathcal{M}-1\right)\left[\frac{1}{2}\mathcal{M}\tilde{T}^{\perp\perp2}-\Lambda\tilde{T}^{\perp2}_{\mathrm{K}}-\mathcal{Z}^{2}\left(\mathcal{Z}-1\right)\right],\label{F_deff_theta=0}\\
    \mathcal{M}&=\frac{2\Lambda}{\mathcal{S}^{2}+4\Lambda}.\label{M_deff_theta=0}
\end{align}
This section is divided into three parts, akin to the previous section, contingent on which components of the contorsion current are non-zero. The cases depend on whether $\mathcal{S}^{2}+4\Lambda$ or $\mathcal{J}$ vanish, with $\mathcal{S}=0$ requiring separate consideration.

\subsubsection{Completely vanishing contorsion current}

From Eq.~(\ref{sol_phi_paral_theta=0}), we deduce $\phi^{\paral}=0$ because $\tilde{T}^{\perp}_{\mathrm{K}}=0$. Subsequently, using Eqs.~(\ref{sol_K_perp_theta=0}) and (\ref{Eq_T_paral_perp_theta=0}), it follows that $\mathrm{K}^{\perp}=0$ and $T^{\paral\perp}=0$, respectively. Additionally, since $\tilde{T}^{\paral}_{\mathrm{K}}$ is zero, Eq.~(\ref{Eq_4_theta=0}), implies:
\begin{equation}
    \frac{\diff\Lambda}{\diff\bar{\mathrm{x}}}=\mathcal{S},\;\mathrm{K}^{\paral}=0.\label{sol_4a_K_paral}
\end{equation}
We now arrive at the following system of equations:
\begin{align}
     &\mathcal{Z}^{2}\frac{\diff\mathcal{Z}}{\diff\bar{\mathrm{x}}}=\tilde{T}^{\paral\paral}\mathcal{Z}\phi^{\perp},\label{4a1}\\
     &\phi^{\perp}+\mathcal{D}=0,\label{4a2}\\
     &2\Lambda\frac{\diff\tilde{T}^{\perp\perp}}{\diff\bar{\mathrm{x}}}+\frac{\diff\Lambda}{\diff\bar{\mathrm{x}}}\left(\tilde{T}^{\perp\perp}+\tilde{T}^{\paral\paral}\right)=0,\label{4a3}
\end{align}
In this case $\tilde{T}^{\perp\perp}\neq0$, since otherwise it follows from Eq.~(\ref{4a3}) that $\tilde{T}^{\paral\paral}=0$, and the whole EMT vanishes.
\begin{itemize}[leftmargin=*]
    \item $\underline{\mathcal{S}^{2}+4\Lambda\neq0\hspace{1mm}\land\hspace{1mm}\mathcal{J}\neq0}:$ After making use of all the equations, Eq.~(\ref{4a2}) can be rewritten as:
\begin{equation}
    \mathcal{Z}^{3}\left(\frac{\diff\mathcal{S}}{\diff\bar{\mathrm{x}}}+2\right)=\tilde{T}^{\perp\perp}\tilde{T}^{\paral\paral}\label{4a2'}
\end{equation}
and we must now distinguish two separate subcases:
\begin{itemize}[label=$\star$,leftmargin=*]
    \item $\underline{\mathcal{S}'+2=0}:$ Since $\mathcal{S}=\frac{\diff\Lambda}{\diff\bar{\mathrm{x}}}$, this condition implies that the metric exactly coincides with that of the BTZ black hole:
    \begin{equation}
        \Lambda=-\left(\bar{\mathrm{x}}^{2}-\mu\right),
    \end{equation}
    where $\mu$ is a constant. From Eq.~(\ref{4a2'}) we immediately obtain:
    \begin{equation}
        \tilde{T}^{\paral\paral}=0,
    \end{equation}
    as a necessary condition for the EMT. The remaining two field equations can then be straightforwardly integrated, giving:
    \begin{equation}
        \mathcal{Z}=\mathrm{const.}\hspace{5mm}\tilde{T}^{\perp\perp}=\frac{D}{\sqrt{|\Lambda|}},
    \end{equation}
    where $D$ is another integration constant.
    \item $\underline{\mathcal{S}'+2\neq0}:$ In this case, $\mathcal{Z}$ is determined by Eq.~(\ref{4a2'}), namely:
    \begin{equation}
        \mathcal{Z}^{3}=\frac{\tilde{T}^{\perp\perp}\tilde{T}^{\paral\paral}}{\frac{\diff\mathcal{S}}{\diff\bar{\mathrm{x}}}+2}.\label{sol_4a_Z}
    \end{equation}
    Substituting this expression into Eq.~(\ref{4a1}) leads to the following constraint on the EMT:
    \begin{equation}
        \frac{\mathcal{S}}{3}\frac{\diff}{\diff\bar{\mathrm{x}}}{\left(\frac{\tilde{T}^{\perp\perp}\tilde{T}^{\paral\paral}}{\frac{\diff\mathcal{S}}{\diff\bar{\mathrm{x}}}+2}\right)}=\tilde{T}^{\paral\paral}\left[\left(2\mathcal{M}-1\right)\tilde{T}^{\perp\perp}\pm2\sqrt{\mathcal{J}}\right],
    \end{equation}
    where $\mathcal{J}$, after inserting Eq.~(\ref{sol_4a_Z}), becomes a function solely of the EMT components. The remaining Eq.~(\ref{4a3}) is already in the form of a covariant conservation law for the EMT.
\end{itemize}
\item $\underline{\mathcal{S}^{2}+4\Lambda\neq0\hspace{1mm}\land\hspace{1mm}\mathcal{J}=0{\hspace{1mm}\land\hspace{1mm}\mathcal{S}\neq0}}:$ Condition $\mathcal{J}=0$ reduces to:
\begin{equation}
    \Lambda\tilde{T}^{\perp\perp2}=\mathcal{Z}^{2}\left(\mathcal{Z}-1\right)\left(\mathcal{S}^{2}+4\Lambda\right).\label{uslov_4a}
\end{equation}
Using Eq.~(\ref{uslov_4a}), Eq.~(\ref{4a3}) takes the form:
\begin{equation}
    \mathcal{Z}^{3}\left(\frac{\diff\mathcal{S}}{\diff\bar{\mathrm{x}}}+2\right)=\tilde{T}^{\perp\perp}\tilde{T}^{\paral\paral}\label{4a3'}
\end{equation}
and Eq.~(\ref{4a2}) can be recast as:
\begin{equation}
    \left(3\mathcal{Z}-2\right)\tilde{T}^{\paral\paral}=0.\label{4a2''}
\end{equation}
Taken together with Eqs.~(\ref{4a1}) and (\ref{4a3'}), Eq.~(\ref{4a2''}) implies that both the metric and the EMT are completely fixed:
\begin{equation}
    \Lambda=-\left(\bar{\mathrm{x}}^{2}-\mu\right),\hspace{1mm}\tilde{T}^{\paral\paral}=0,\hspace{1mm}\Lambda\tilde{T}^{\perp\perp2}=4\mu\mathcal{Z}^{2}\left(\mathcal{Z}-1\right),
\end{equation}
with $\mu$ and $\mathcal{Z}$ constant.
\item $\underline{\mathcal{S}^{2}+4\Lambda=0\hspace{1mm}}:$ This relation, together with $\frac{\diff\Lambda}{\diff\bar{\mathrm{x}}}=\mathcal{S}$, immediately leads to:
\begin{equation}
    \Lambda=-\bar{\mathrm{x}}^{2},\hspace{2mm}\mathcal{S}=-2\bar{\mathrm{x}}.
\end{equation}
Under this condition, Eq.~(\ref{4a2}) simplifies to:
\begin{equation}
    \tilde{T}^{\paral\paral}=0,
\end{equation}
while the remaining Eqs.~(\ref{4a1}) and (\ref{4a3}) yield:
\begin{equation}
    \tilde{T}^{\perp\perp}=\frac{D}{\bar{\mathrm{x}}},\;\mathcal{Z}=const,
\end{equation}
where $D$ is another constant.

\item $\underline{\mathcal{S}=0}:$ Here $\mathcal{M}=1/2$ and $\mathcal{J}=0$ automatically, so Eq.~\eqref{uslov_4a} does not follow. Eqs.~\eqref{sol_4a_K_paral}--\eqref{4a3}, together with Eq.~\eqref{Eq_1_theta=0} and the definition of $\mathcal{Z}$, give
\begin{align*}
    &\Lambda=\mathrm{const.}\neq0,\qquad\tilde{T}^{\perp\perp}=D\neq0,\\
    &{\mathcal{Z}=\frac{D}{2\mathrm{x}},\qquad
    \phi^{\perp}=-\frac{\diff\mathrm{x}}{\diff\bar{\mathrm{x}}},\qquad
    \tilde{T}^{\paral\paral}=\frac{\mathcal{Z}^{2}}{\mathrm{x}},}\\
    &{\Lambda\left(\frac{\diff\mathrm{x}}{\diff\bar{\mathrm{x}}}\right)^{2}
    =\frac{D}{2\mathrm{x}}-1-\mathrm{x}^{2}.}
\end{align*}
The solutions are restricted to real intervals with $\mathrm{x}\neq0$ and $\diff\mathrm{x}/\diff\bar{\mathrm{x}}\neq0$.
\end{itemize}
\subsubsection{Non-vanishing parallel component of contorsion current}
Given that $\tilde{T}^{\perp}_{\mathrm{K}}=0$ and $\tilde{T}^{\paral}_{\mathrm{K}}\neq0$, we immediately deduce $\phi^{\paral}=\mathrm{K}^{\perp}=T^{\paral\perp}=0$. The system of equations then reduces to:
\begin{align}
    &\mathcal{Z}^{2}\frac{\diff\mathcal{Z}}{\diff\bar{\mathrm{x}}}=\tilde{T}^{\paral}_{\mathrm{K}}\tilde{T}^{\perp\perp}\label{4b1}+\mathcal{Z}\phi^{\perp}\left(\tilde{T}^{\paral\paral}+\mathcal{S}\tilde{T}^{\paral}_{\mathrm{K}}\right),\\
    &\mathcal{Z}\left(\phi^{\perp}+\mathcal{D}\right)=\tilde{T}^{\paral}_{\mathrm{K}},\label{4b2}\\
    &\frac{\mathcal{Z}^{3}}{2\Lambda}\left(\frac{\diff\Lambda}{\diff\bar{\mathrm{x}}}-\mathcal{S}\right)=-\tilde{T}^{\perp\perp}\tilde{T}^{\paral}_{\mathrm{K}},\label{4b3}\\
    &2\Lambda\frac{\diff\tilde{T}^{\perp\perp}}{\diff\bar{\mathrm{x}}}+\frac{\diff\Lambda}{\diff\bar{\mathrm{x}}}\left(\tilde{T}^{\perp\perp}+\tilde{T}^{\paral\paral}\right)+2\Lambda\tilde{T}^{\paral}_{\mathrm{K}}\frac{\diff\mathcal{S}}{\diff\bar{\mathrm{x}}}=0.\label{4b4}
\end{align}
Using all other equations Eq.~\ref{4b2} can be rewritten in the following form
\begin{widetext}
\begin{equation}
\left[\left(2\mathcal{M}-1\right)\tilde{T}^{\perp\perp}\pm2\sqrt{\mathcal{J}}\right]\left[\mathcal{S}\tilde{T}^{\paral}_{\mathrm{K}}-\left(\left(2\mathcal{M}-1\right)\tilde{T}^{\perp\perp}\pm2\sqrt{\mathcal{J}}\right)\right]\left[\frac{\Lambda\tilde{T}^{\paral}_{\mathrm{K}}}{\mathcal{M}}\left(2+\frac{\mathcal{S}\frac{\diff\mathcal{M}}{\diff\bar{\mathrm{x}}}}{2\mathcal{M}-1}\right)+\left(\frac{\diff\Lambda}{\diff\bar{\mathrm{x}}}-\mathcal{S}\right)\left(\tilde{T}^{\paral\paral}+\mathcal{S}\tilde{T}^{\paral}_{\mathrm{K}}\right)\right]=0.\label{4b2'}
\end{equation}
\end{widetext}
For $\mathcal{S}\neq0$ and $\mathcal{S}^{2}+4\Lambda\neq0$, Eq.~\eqref{4b2'} is satisfied because its third bracket is equivalent, to the original dilaton Eq.~\eqref{phi_j_na_torsion}, after using Eq.~\eqref{4b3}. In this case Eq.~\eqref{phi_j_na_torsion} reads
\begin{equation}
    \mathcal{Z}^{3}\left(\frac{\diff\mathcal{S}}{\diff\bar{\mathrm{x}}}+2\right)=\tilde{T}^{\perp\perp}\tilde{T}^{\paral\paral}.\label{4b_dilaton}
\end{equation}
The vanishing second bracket of Eq.~\eqref{4b2'} gives $\mathcal{D}=0$ and consequently a constant dilaton. We distinguish the following four cases.
\begin{itemize}[leftmargin=*]
\item $\underline{\mathcal{S}^{2}+4\Lambda\neq0\hspace{1mm}\land\hspace{1mm}\mathcal{J}\neq0}:$
\begin{itemize}[label=$\star$,leftmargin=*]
    \item $\underline{\tilde{T}^{\perp\perp}\neq0}:$ The vanishing third bracket of Eq.~\eqref{4b2'} yields the following reduced system:
\begin{align}
        &\left(\frac{\diff\Lambda}{\diff\bar{\mathrm{x}}}-\mathcal{S}\right)\left(\tilde{T}^{\paral\paral}+\mathcal{S}\tilde{T}^{\paral}_{\mathrm{K}}\right)=-\frac{\Lambda\tilde{T}^{\paral}_{\mathrm{K}}}{\mathcal{M}}\left(2+\frac{\mathcal{S}\frac{\diff\mathcal{M}}{\diff\bar{\mathrm{x}}}}{2\mathcal{M}-1}\right),\label{sol_4b2_c2}\\
        &\Lambda\tilde{T}^{\paral}_{\mathrm{K}}\tilde{T}^{\perp\perp}\frac{\diff}{\diff\bar{\mathrm{x}}}\left(\mathcal{S}^{2}+4\Lambda\right)=\left(\frac{\diff\Lambda}{\diff\bar{\mathrm{x}}}-\mathcal{S}\right)\frac{\diff}{\diff\bar{\mathrm{x}}}\left(\Lambda\tilde{T}^{\perp\perp2}\right),\label{sol_4b4_c2}\\
        &\mathcal{Z}^{3}\frac{\diff}{\diff\bar{\mathrm{x}}}\left(\mathcal{S}^{2}+4\Lambda\right)=-2\frac{\diff}{\diff\bar{\mathrm{x}}}\left(\Lambda\tilde{T}^{\perp\perp2}\right),\label{sol_4b3_c2}\\
        &\frac{\diff}{\diff\bar{\mathrm{x}}}\ln{\bigl|\mathcal{Z}^{2}\left(\mathcal{S}^{2}+4\Lambda\right)\bigr|}=\pm\frac{4\sqrt{\mathcal{J}}}{\mathcal{S}\mathcal{M}\tilde{T}^{\perp\perp}}\left[1+\frac{\mathcal{S}\frac{\diff\mathcal{M}}{\diff\bar{\mathrm{x}}}}{2\left(2\mathcal{M}-1\right)}\right].\label{sol_4b1_c2}
    \end{align}
    Since $\tilde{T}^{\perp\perp}\neq0$, it follows that $\frac{\diff\Lambda}{\diff\bar{\mathrm{x}}}\neq\mathcal{S}$. Eqs.~\eqref{sol_4b4_c2} and \eqref{sol_4b3_c2} recover Eq.~\eqref{4b3} only when $\frac{\diff}{\diff\bar{\mathrm{x}}}(\mathcal{S}^{2}+4\Lambda)\neq0$; otherwise Eq.~\eqref{4b3} must be retained independently. In the latter case, Eq.~\eqref{sol_4b3_c2} requires $\frac{\diff}{\diff\bar{\mathrm{x}}}(\Lambda\tilde{T}^{\perp\perp2})=0$ and does not determine $\mathcal{Z}$. For a nonzero denominator, it determines $\mathcal{Z}$, while the remaining equations constrain the sources.
    \item $\underline{\tilde{T}^{\perp\perp}=0}:$ Eq.~\eqref{4b3} gives $\frac{\diff\Lambda}{\diff\bar{\mathrm{x}}}=\mathcal{S}$, while Eq.~\eqref{4b_dilaton} gives $\frac{\diff\mathcal{S}}{\diff\bar{\mathrm{x}}}+2=0$. Taken together, these relations yield the following metric:
    \begin{equation}
        \Lambda=-\left(\bar{\mathrm{x}}^{2}-\mu\right),\;\mathcal{S}=-2\bar{\mathrm{x}},
    \end{equation}
    where $\mu$ is an integration constant. Integrating Eq.~(\ref{4b1}) under these conditions leads to:
    \begin{equation}
        \phi^{\perp}+\frac{1}{3}\mu\phi^{\perp3}=\eta-\int\frac{\diff\bar{\mathrm{x}}}{\bar{\mathrm{x}}}\tilde{T}^{\paral}_{\mathrm{K}},
    \end{equation}
    with $\eta$ another integration constant. The dilaton then follows directly from Eq.~(\ref{Eq_1_theta=0}):
    \begin{equation}
        \mathrm{x}=-\bar{\mathrm{x}}\phi^{\perp}.
    \end{equation}
    Under these assumptions, Eq.~(\ref{4b4}) reduces to the following condition on the sources:
    \begin{equation}
        \tilde{T}^{\paral\paral}=-\frac{2\Lambda}{\bar{\mathrm{x}}}\tilde{T}^{\paral}_{\mathrm{K}}.
    \end{equation}

\end{itemize}

\item $\underline{\mathcal{S}^{2}+4\Lambda\neq0\hspace{1mm}\land\hspace{1mm}\mathcal{J}=0{\hspace{1mm}\land\hspace{1mm}\mathcal{S}\neq0}}:$ Placing Eq.~(\ref{4b1}) into Eq.~(\ref{4b4}) transforms Eq.~(\ref{4b4}) as follows:
\begin{equation}
    \left[\mathcal{S}\left(3\mathcal{Z}-2\right)-\mathcal{Z}\frac{\diff\Lambda}{\diff\bar{\mathrm{x}}}\right]\frac{\diff}{\diff\bar{\mathrm{x}}}\left[\mathcal{Z}^{2}\left(\mathcal{S}^{2}+4\Lambda\right)\right]=0.\label{4b4''}
\end{equation}
Eqs.~\eqref{4b1}, \eqref{4b3}, and \eqref{4b_dilaton}, together with $\mathcal{J}=0$, require
\begin{equation}
    \mathcal{Z}^{2}\left(\mathcal{S}^{2}+4\Lambda\right)=Q\neq0,\label{4b_constant_Q}
\end{equation}
where $Q$ is an integration constant and $Q/(\mathcal{S}^{2}+4\Lambda)>0$. This satisfies Eq.~\eqref{4b4''}. Using Eq.~\eqref{4b2} then yields
\begin{equation}
    \left(3\mathcal{Z}-2\right)\left[\frac{2}{\mathcal{S}}\left(2\mathcal{M}-1\right)+\frac{\diff\mathcal{M}}{\diff\bar{\mathrm{x}}}\right]=0.\label{4b2''}
\end{equation}
This leads to a new branching of the solution space.
\begin{itemize}[label=$\star$,leftmargin=*]
    \item $\underline{\mathcal{Z}\neq2/3}:$ In this branch, $\mathcal{Z}$ is completely fixed. Consequently, Eqs.~(\ref{sol_phi_normal_theta=0}) and (\ref{sol_x_theta=0}) already provide the final forms of $\phi^{\perp}$ and $\mathrm{x}$, and Eq.~(\ref{4b4''}) is automatically fulfilled. The remaining Eqs.~(\ref{4b1}) and (\ref{4b3}), together with $\mathcal{J}=0$, impose the following constraints on the sources:
    \begin{align}
        \tilde{T}^{\paral\paral}&+\mathcal{S}\tilde{T}^{\paral}_{\mathrm{K}}=0,\\
        \tilde{T}^{\paral}_{\mathrm{K}}&=\frac{1}{2}\frac{\tilde{T}^{\perp\perp}}{\mathcal{S}^{2}+4\Lambda}\frac{\frac{\diff\Lambda}{\diff\bar{\mathrm{x}}}-\mathcal{S}}{\pm\sqrt{\frac{\mathcal{S}^{2}+4\Lambda}{Q}}-1},\\
        \Lambda\tilde{T}^{\perp\perp2}&=Q\left(\pm\sqrt{\frac{Q}{\mathcal{S}^{2}+4\Lambda}}-1\right),
    \end{align}
    respectively. Finally, Eq.~(\ref{4b2''}) determines $\mathcal{S}$ in terms of the metric:
    \begin{equation}
        \mathcal{S}=\begin{dcases}
            -2\sqrt{\Lambda}\tan{\mathrm{z}};&\Lambda>0\\
            2\sqrt{-\Lambda}\coth{\mathrm{z}};&\Lambda<0,\hspace{1mm}\mathcal{S}^{2}+4\Lambda>0\\
            2\sqrt{-\Lambda}\tanh{\mathrm{z}};&\Lambda<0,\hspace{1mm}\mathcal{S}^{2}+4\Lambda<0
        \end{dcases}.
    \end{equation}
    \item $\underline{\mathcal{Z}=2/3}:$ In this case, Eqs.~(\ref{4b4''}) and (\ref{4b2''}) are again identically satisfied, and $\mathcal{Z}$ is fully fixed, which in turn determines $\mathrm{x}$ and $\phi^{\perp}$. Under these two conditions, $\mathcal{S}$ can be written entirely in terms of $\Lambda$ as:
    \begin{equation}
        \mathcal{S}^{2}=\frac{9Q}{4}-4\Lambda.
    \end{equation}
    The leftover equations, (\ref{4b1}) and (\ref{4b3}), together with $\mathcal{J}=0$, become:
    \begin{align}
        \mathcal{S}\tilde{T}^{\paral\paral}&=4\Lambda\tilde{T}^{\paral}_{\mathrm{K}},\\
        \tilde{T}^{\paral}_{\mathrm{K}}&=\frac{4\tilde{T}^{\perp\perp}}{9Q}\left(\frac{\diff\Lambda}{\diff\bar{\mathrm{x}}}-\mathcal{S}\right),\\
        \Lambda\tilde{T}^{\perp\perp2}&=-\frac{Q}{3},
    \end{align}
    respectively.

\end{itemize}

\item $\underline{\mathcal{S}^{2}+4\Lambda=0}:$ We distinguish two different sub cases based on whether $\tilde{T}^{\perp\perp}$ vanishes.
\begin{itemize}[label=$\star$,leftmargin=*]
    \item $\underline{\tilde{T}^{\perp\perp}\neq0}:$ We begin by examining Eq.~(\ref{4b2}), which can be rewritten as:
\begin{align}
        \left(\frac{1}{4}-\frac{\mathcal{Z}^{2}\left(\mathcal{Z}-1\right)}{\tilde{T}^{\perp\perp2}}\right)&\left[2\Lambda\tilde{T}^{\paral}_{\mathrm{K}}-\mathcal{S}\tilde{T}^{\perp\perp}\left(\frac{1}{4}-\frac{\mathcal{Z}^{2}\left(\mathcal{Z}-1\right)}{\tilde{T}^{\perp\perp2}}\right)\right]\nonumber\\
        &\hspace{1cm}\times\left(\tilde{T}^{\paral\paral}+\mathcal{S}\tilde{T}^{\paral}_{\mathrm{K}}\right)=0.\label{4b2'''}
    \end{align}
    Eqs.~\eqref{4b3} and \eqref{4b_dilaton} yield \(\tilde{T}^{\paral\paral}+\mathcal{S}\tilde{T}^{\paral}_{\mathrm{K}}=0\), which, combined with Eq.~(\ref{4b4}), provides an EMT expressed via the metric:
    \begin{equation}
        \tilde{T}^{\perp\perp}=\frac{D}{\sqrt{-\Lambda}}.
    \end{equation}
    Together with Eq.~(\ref{4b1}), this leads to a solution for $\mathcal{Z}$:
    \begin{equation}
        \mathcal{Z}=\frac{\eta}{\sqrt{-\Lambda}}e^{\pm\mathrm{z}},
    \end{equation}
    where the coordinate $\mathrm{z}$ is defined by Eq.~(\ref{z-koordinata}). The last condition follows from Eq.~(\ref{4b3}):
    \begin{equation}
        \tilde{T}^{\paral}_{\mathrm{K}}=-\frac{\eta^{3}}{3D}\frac{\diff}{\diff\mathrm{z}}\left(\frac{e^{\pm3\mathrm{z}}}{\left(-\Lambda\right)^{\frac{3}{2}}}\right).
    \end{equation}
    Thus, this family of solutions is characterized by the two constants $\eta$ and $D$.
    \item $\underline{\tilde{T}^{\perp\perp}=0}:$ From Eq.~(\ref{4b3}) we obtain the metric:
    \begin{equation}
        \Lambda=-\bar{\mathrm{x}}^{2},\;\mathcal{S}=-2\bar{\mathrm{x}}.
    \end{equation}
    The remaining equations then become:
    \begin{align}
        \tilde{T}^{\paral\paral}&=2\bar{\mathrm{x}}\tilde{T}^{\paral}_{\mathrm{K}},\\
        \phi^{\perp}&=\eta-\int\frac{\diff\bar{\mathrm{x}}}{\bar{\mathrm{x}}}\tilde{T}^{\paral}_{\mathrm{K}},\\
        \mathrm{x}&=-\bar{\mathrm{x}}\left[\eta-\int\frac{\diff\bar{\mathrm{x}}}{\bar{\mathrm{x}}}\tilde{T}^{\paral}_{\mathrm{K}}\right].
    \end{align}

\end{itemize}

\item $\underline{\mathcal{S}=0}:$ Here $\mathcal{M}=1/2$ and $\mathcal{J}=0$ automatically. Eqs.~\eqref{Eq_1_theta=0}, \eqref{4b1}--\eqref{4b3}, and \eqref{4b_dilaton}, together with the definition of $\mathcal{Z}$, give
\begin{align}
    &{\tilde{T}^{\perp\perp}=2\mathcal{Z}\mathrm{x},\qquad
    \tilde{T}^{\paral\paral}=\frac{\mathcal{Z}^{2}}{\mathrm{x}},}\label{4b_S_zero_sources}\\
    &{\phi^{\perp2}=\frac{\mathcal{Z}-1-\mathrm{x}^{2}}{\Lambda},\qquad
    \frac{\diff\mathrm{x}}{\diff\bar{\mathrm{x}}}=\frac{\tilde{T}^{\paral}_{\mathrm{K}}}{\mathcal{Z}}-\phi^{\perp},}\label{4b_S_zero_fields}\\
    &{\frac{\diff\Lambda}{\diff\bar{\mathrm{x}}}=-\frac{4\Lambda\mathrm{x}\tilde{T}^{\paral}_{\mathrm{K}}}{\mathcal{Z}^{2}},}\label{4b_S_zero_metric}\\
    &{\frac{\diff\mathcal{Z}}{\diff\bar{\mathrm{x}}}=\frac{2\mathrm{x}\tilde{T}^{\paral}_{\mathrm{K}}}{\mathcal{Z}}+\frac{\mathcal{Z}\phi^{\perp}}{\mathrm{x}}.}\label{4b_S_zero_Z}
\end{align}
The real solutions require $(\mathcal{Z}-1-\mathrm{x}^{2})/\Lambda>0$.
\end{itemize}
\subsubsection{Non-vanishing normal component of contorsion current}
The system of equations defining this case is given by:

\begin{align}
    &\mathcal{Z}^{2}\frac{\diff\mathcal{Z}}{\diff\bar{\mathrm{x}}}=-\frac{\mathcal{Z}^{3}}{2\Lambda}\left(\frac{\diff\Lambda}{\diff\bar{\mathrm{x}}}-\mathcal{S}\right)+\mathcal{Z}\phi^{\perp}\left(\tilde{T}^{\paral\paral}+\mathcal{S}\tilde{T}^{\paral}_{\mathrm{K}}\right),\label{TOR_1}\\
    &\mathcal{Z}\left(\phi^{\perp}+\mathcal{D}\right)=\tilde{T}^{\paral}_{\mathrm{K}},\label{TOR_2}\\
    &-\tilde{T}^{\perp\perp}\tilde{T}^{\paral}_{\mathrm{K}}+\frac{\diff}{\diff\bar{\mathrm{x}}}\left(\Lambda\tilde{T}^{\perp2}_{\mathrm{K}}\right)=\frac{\mathcal{Z}^{3}-2\Lambda\tilde{T}^{\perp2}_{\mathrm{K}}}{2\Lambda}\left(\frac{\diff\Lambda}{\diff\bar{\mathrm{x}}}-\mathcal{S}\right),\label{TOR_3}\\
    &2\Lambda\frac{\diff\tilde{T}^{\perp\perp}}{\diff\bar{\mathrm{x}}}+\frac{\diff\Lambda}{\diff\bar{\mathrm{x}}}\left(\tilde{T}^{\perp\perp}+\tilde{T}^{\paral\paral}\right)+2\Lambda\tilde{T}^{\paral}_{\mathrm{K}}\frac{\diff\mathcal{S}}{\diff\bar{\mathrm{x}}}\label{TOR_4}
    \\
    &\hspace{2cm}=2\frac{\frac{1}{2\Lambda}\left(\frac{\diff\Lambda}{\diff\bar{\mathrm{x}}}-\mathcal{S}\right)+\frac{\diff}{\diff\bar{\mathrm{x}}}\ln{{|}\mathcal{Z}{|}}}{\mathcal{Z}\phi^{\perp}}\frac{\diff}{\diff\bar{\mathrm{x}}}\left(\Lambda\tilde{T}^{\perp}_{\mathrm{K}}\right)^{2},\nonumber
\end{align}
together with the solutions for $\phi^{\perp}$ and $\mathrm{x}$, given by Eqs.~(\ref{sol_phi_normal_theta=0}) and (\ref{sol_x_theta=0}) respectively, for $\mathcal{S}\neq0$. The method of solving of these equations mirrors that of the earlier section, with identical scenarios arising. The original dilaton equation~\eqref{phi_j_na_torsion} must also hold and takes the form
\begin{equation}
    \begin{aligned}
        \mathcal{Z}^{3}\bigg[\frac{\diff\mathcal{S}}{\diff\bar{\mathrm{x}}}+2-\frac{\mathcal{S}}{2\Lambda}\left(\frac{\diff\Lambda}{\diff\bar{\mathrm{x}}}-\mathcal{S}\right)\bigg]={}&\tilde{T}^{\perp\perp}\left(\tilde{T}^{\paral\paral}+\mathcal{S}\tilde{T}^{\paral}_{\mathrm{K}}\right).
    \end{aligned}\label{4c_dilaton}
\end{equation}
For $\mathcal{S}^{2}+4\Lambda\neq0$ and $\mathcal{J}\neq0$, Eq.~\eqref{TOR_2} yields
    \begin{widetext}
    \begin{equation}
    \left[\left(2\mathcal{M}-1\right)\tilde{T}^{\perp\perp}\pm2\sqrt{\mathcal{J}}\right]\left[\mathcal{S}\tilde{T}^{\paral}_{\mathrm{K}}-\left(\left(2\mathcal{M}-1\right)\tilde{T}^{\perp\perp}\pm2\sqrt{\mathcal{J}}\right)\right]\left[2+\frac{\mathcal{S}}{2\mathcal{M}-1}\frac{\diff\mathcal{M}}{\diff\bar{\mathrm{x}}}-\frac{2\mathcal{M}\tilde{T}^{\perp\perp}}{\mathcal{Z}^{3}}\left(\tilde{T}^{\paral\paral}+\mathcal{S}\tilde{T}^{\paral}_{\mathrm{K}}\right)\right]=0.\label{TOR_5}
    \end{equation}
\end{widetext}
Its third bracket vanishes by Eq.~\eqref{4c_dilaton}. The second bracket gives $\mathcal{D}=0$ and consequently a constant dilaton. We distinguish the following four cases.
\begin{itemize}[leftmargin=*]
    \item $\underline{\mathcal{S}^{2}+4\Lambda\neq0\hspace{1mm}\land\hspace{1mm}\mathcal{J}\neq0}:$ We distinguish two cases according to whether the normal component of the EMT vanishes.
    \begin{itemize}[label=$\star$,leftmargin=*]
        \item $\underline{\tilde{T}^{\perp\perp}\neq0}:$ The vanishing third bracket of Eq.~\eqref{TOR_5} yields the following reduced system:
        {\small\begin{equation}
            \begin{aligned}
                &\mathcal{Z}^{3}\frac{\diff}{\diff\bar{\mathrm{x}}}\left(\mathcal{S}^{2}+4\Lambda\right)=2\frac{\diff}{\diff\bar{\mathrm{x}}}\left[-\Lambda\tilde{T}^{\perp\perp2}+\Lambda\tilde{T}^{\perp2}_{\mathrm{K}}\left(\mathcal{S}^{2}+4\Lambda\right)\right],\\
                &\frac{\diff}{\diff\bar{\mathrm{x}}}\ln{{\bigl|}\mathcal{Z}^{2}\left(\mathcal{S}^{2}+4\Lambda\right){\bigr|}}=\pm\frac{4\sqrt{\mathcal{J}}}{\mathcal{S}\mathcal{M}\tilde{T}^{\perp\perp}}\left[1+\frac{\mathcal{S}\frac{\diff\mathcal{M}}{\diff\bar{\mathrm{x}}}}{2\left(2\mathcal{M}-1\right)}\right],\\
                &2\Lambda\tilde{T}^{\perp\perp}\tilde{T}^{\paral}_{\mathrm{K}}=2\Lambda\frac{\diff}{\diff\bar{\mathrm{x}}}\left(\Lambda\tilde{T}^{\perp2}_{\mathrm{K}}\right)-\left(\mathcal{Z}^{3}-2\Lambda\tilde{T}^{\perp2}_{\mathrm{K}}\right)\left(\frac{\diff\Lambda}{\diff\bar{\mathrm{x}}}-\mathcal{S}\right),\\
                &\mathcal{M}\tilde{T}^{\perp\perp}\left(\tilde{T}^{\paral\paral}+\mathcal{S}\tilde{T}^{\paral}_{\mathrm{K}}\right)=\mathcal{Z}^{3}\left[1+\frac{\mathcal{S}\frac{\diff\mathcal{M}}{\diff\bar{\mathrm{x}}}}{2\left(2\mathcal{M}-1\right)}\right].
            \end{aligned}\label{T^perp_1_sources}
        \end{equation}}
        The first equation determines $\mathcal{Z}$ only when $\frac{\diff}{\diff\bar{\mathrm{x}}}(\mathcal{S}^{2}+4\Lambda)\neq0$. Otherwise, its right-hand side must vanish and the remaining equations must be retained.

        \item $\underline{\tilde{T}^{\perp\perp}=0}:$ This case corresponds to setting the third bracket in Eq.~\eqref{TOR_5} as well. The remaining equations reduce to the following set:
        \begin{equation}
            \begin{aligned}
                &\frac{\mathcal{Z}^{3}-2\Lambda\tilde{T}^{\perp2}_{\mathrm{K}}}{2\Lambda}\left(\frac{\diff\Lambda}{\diff\bar{\mathrm{x}}}-\mathcal{S}\right)=\frac{\diff}{\diff\bar{\mathrm{x}}}\left(\Lambda\tilde{T}^{\perp2}_{\mathrm{K}}\right),\hspace{2mm}\tilde{T}^{\perp\perp}=0,\\
                &\left(\mathcal{S}^{2}+4\Lambda\right)\tilde{T}^{\paral}_{\mathrm{K}}=\frac{\mathcal{S}}{\mathcal{Z}^{3}}\left(\mathcal{Z}^{3}-2\Lambda\tilde{T}^{\perp2}_{\mathrm{K}}\right)\left(\tilde{T}^{\paral\paral}+\mathcal{S}\tilde{T}^{\paral}_{\mathrm{K}}\right),\\
                &\mathcal{Z}^{2}\frac{\diff\mathcal{Z}}{\diff\bar{\mathrm{x}}}+\frac{\mathcal{Z}^{3}}{2\Lambda}\left(\frac{\diff\Lambda}{\diff\bar{\mathrm{x}}}-\mathcal{S}\right)\\
                &\hspace{1cm}=\pm2\left(\tilde{T}^{\paral\paral}+\mathcal{S}\tilde{T}^{\paral}_{\mathrm{K}}\right)\sqrt{\frac{\Lambda\tilde{T}^{\perp2}_{\mathrm{K}}+\mathcal{Z}^{2}(\mathcal{Z}-1)}{\mathcal{S}^{2}+4\Lambda}},
            \end{aligned}\label{T^perp_2_sources}
        \end{equation}
        The first equation determines $\mathcal{Z}$ only if $\frac{\diff\Lambda}{\diff\bar{\mathrm{x}}}\neq\mathcal{S}$. The sign in the last equation follows the chosen $\phi^{\perp}$ branch. The other auxiliary function $\mathcal{S}$ is given by:
        \begin{equation}
            \mathcal{S}=\begin{dcases}
                -2\sqrt{\Lambda}\tan{\mathrm{z}};&\Lambda>0\\
                2\sqrt{-\Lambda}\coth{\mathrm{z}};&\Lambda<0,\hspace{1mm}\mathcal{S}^{2}+4\Lambda>0\\
                2\sqrt{-\Lambda}\tanh{\mathrm{z}};&\Lambda<0,\hspace{1mm}\mathcal{S}^{2}+4\Lambda<0
            \end{dcases}.
        \end{equation}
    \end{itemize}

    \item $\underline{\mathcal{S}^{2}+4\Lambda\neq0\hspace{1mm}\land\hspace{1mm}\mathcal{J}=0{\hspace{1mm}\land\hspace{1mm}\mathcal{S}\neq0}}:$ Using Eqs.~\eqref{TOR_1}--\eqref{TOR_3}, Eq.~\eqref{TOR_4} gives:
    {\small\begin{equation}
        \left[\mathcal{Z}^{2}(\mathcal{Z}-1)+\Lambda\tilde{T}_{\mathrm{K}}^{\perp2}+\frac{\Lambda\tilde{T}^{\perp\perp}\tilde{T}^{\paral}_{\mathrm{K}}}{\mathcal{S}}\right]\frac{\mathrm{d}}{\mathrm{d}\bar{\mathrm{x}}}\left[\mathcal{Z}^{2}\left(\mathcal{S}^{2}+4\Lambda\right)\right]
        =0.\label{TOR_6}
    \end{equation}}
    Eqs.~\eqref{TOR_1}, \eqref{4c_dilaton}, and $\mathcal{J}=0$ require
    \begin{equation}
        \mathcal{Z}^{2}\left(\mathcal{S}^{2}+4\Lambda\right)=Q\neq0,\label{4c_constant_Q}
    \end{equation}
    where $Q$ is an integration constant and $Q/(\mathcal{S}^{2}+4\Lambda)>0$. This satisfies Eq.~\eqref{TOR_6}. Using Eq.~\eqref{TOR_2} then yields
    \begin{equation}
        \left(3\mathcal{Z}-2\right)\left[\frac{2}{\mathcal{S}}\left(2\mathcal{M}-1\right)+\frac{\diff\mathcal{M}}{\diff\bar{\mathrm{x}}}\right]=0,\label{TOR_7}
    \end{equation}
    which is identical to Eq.~\eqref{4b2''}. We distinguish the following two cases.
    \begin{itemize}[label=$\star$,leftmargin=*]
        \item $\underline{\mathcal{Z}\neq2/3}:$ In this case, $\mathcal{Z}$ is fully fixed, so Eqs.~(\ref{sol_phi_normal_theta=0}) and (\ref{sol_x_theta=0}) already provide the final solutions for $\phi^{\perp}$ and $\mathrm{x}$. Eq.~(\ref{TOR_6}) is then automatically fulfilled. The remaining Eqs.~(\ref{TOR_1}) and (\ref{TOR_3}), together with $\mathcal{J}=0$, reduce to the following constraints on the sources:
        \begin{equation}
            \begin{aligned}
                \tilde{T}^{\paral\paral}&+\mathcal{S}\tilde{T}^{\paral}_{\mathrm{K}}=0,\\
                \tilde{T}^{\perp\perp}\tilde{T}^{\paral}_{\mathrm{K}}&=\frac{\diff}{\diff\bar{\mathrm{x}}}\left(\Lambda\tilde{T}^{\perp2}_{\mathrm{K}}\right)-\frac{\mathcal{Z}^{3}-2\Lambda\tilde{T}^{\perp2}_{\mathrm{K}}}{2\Lambda}\left(\frac{\diff\Lambda}{\diff\bar{\mathrm{x}}}-\mathcal{S}\right),\\
                \Lambda\tilde{T}^{\perp\perp2}&=\Lambda\tilde{T}^{\perp2}_{\mathrm{K}}\left(\mathcal{S}^{2}+4\Lambda\right)+Q\left(\pm\sqrt{\frac{Q}{\mathcal{S}^{2}+4\Lambda}}-1\right).\label{T^perp_3_sources}
            \end{aligned}
        \end{equation}
        Here, the auxiliary function $\mathcal{S}$ is completely determined by the metric as:
        \begin{equation}
            \mathcal{S}=\begin{dcases}
                -2\sqrt{\Lambda}\tan{\mathrm{z}};&\Lambda>0\\
                2\sqrt{-\Lambda}\coth{\mathrm{z}};&\Lambda<0,\hspace{1mm}\mathcal{S}^{2}+4\Lambda>0\\
                2\sqrt{-\Lambda}\tanh{\mathrm{z}};&\Lambda<0,\hspace{1mm}\mathcal{S}^{2}+4\Lambda<0
            \end{dcases}
        \end{equation}
        Note that in the limit $T^{\perp}_{\mathrm{K}}\to0$, this solution reduces to the corresponding solution obtained in the previous section.

        \item $\underline{\mathcal{Z}=2/3}:$ Under these conditions, Eqs.~(\ref{TOR_6}) and (\ref{TOR_7}) are again trivially satisfied, which fully fixes $\mathcal{Z}$ and therefore also $\mathrm{x}$ and $\phi^{\perp}$. Incorporating these conditions, $\mathcal{S}$ can be expressed solely in terms of $\Lambda$ as:
        \begin{equation}
            \mathcal{S}^{2}=\frac{9Q}{4}-4\Lambda.
        \end{equation}
        The remaining equations simplify to the following constraints that the sources must obey:
        \begin{equation}
            \begin{aligned}
                &\tilde{T}^{\perp\perp}\left(\tilde{T}^{\paral\paral}+\mathcal{S}\tilde{T}^{\paral}_{\mathrm{K}}\right)=-\frac{Q}{3\Lambda\mathcal{S}}\left(\frac{\diff\Lambda}{\diff\bar{\mathrm{x}}}-\mathcal{S}\right),\\
                &\tilde{T}^{\perp\perp}\tilde{T}^{\paral}_{\mathrm{K}}=\frac{\diff}{\diff\bar{\mathrm{x}}}\left(\Lambda\tilde{T}^{\perp2}_{\mathrm{K}}\right)-\frac{\frac{8}{27}-2\Lambda\tilde{T}^{\perp2}_{\mathrm{K}}}{2\Lambda}\left(\frac{\diff\Lambda}{\diff\bar{\mathrm{x}}}-\mathcal{S}\right),\\
                &\Lambda\tilde{T}^{\perp\perp2}=\Lambda\tilde{T}^{\perp2}_{\mathrm{K}}\left(\mathcal{S}^{2}+4\Lambda\right)-\frac{Q}{3},
            \end{aligned}\label{T^perp_4_sources}
        \end{equation}
        In the limit $T^{\perp}_{\mathrm{K}}\to0$, this branch likewise reduces to the corresponding solution of the preceding section.
    \end{itemize}
    \item $\underline{\mathcal{S}^{2}+4\Lambda=0}:$ Once again, we distinguish whether $\tilde{T}^{\perp\perp}$ vanishes.
    \begin{itemize}[label=$\star$,leftmargin=*]
        \item $\underline{\tilde{T}^{\perp\perp}\neq0}:$ We begin by examining Eq.~(\ref{TOR_2}), which can be recast in the form:
        \begin{widetext}
        \begin{equation}
            \left(\frac{1}{4}-\frac{\mathcal{Z}^{2}\left(\mathcal{Z}-1\right)+\Lambda\tilde{T}^{\perp2}_{\mathrm{K}}}{\tilde{T}^{\perp\perp2}}\right)\left[2\Lambda\tilde{T}^{\paral}_{\mathrm{K}}-\mathcal{S}\tilde{T}^{\perp\perp}\left(\frac{1}{4}-\frac{\mathcal{Z}^{2}\left(\mathcal{Z}-1\right)+\Lambda\tilde{T}^{\perp2}_{\mathrm{K}}}{\tilde{T}^{\perp\perp2}}\right)\right]\left(\tilde{T}^{\paral\paral}+\mathcal{S}\tilde{T}^{\paral}_{\mathrm{K}}\right)=0.\label{TOR_8}
        \end{equation}
        \end{widetext}
        Equation~\eqref{4c_dilaton} requires:
        \begin{equation}
            \tilde{T}^{\paral\paral}+\mathcal{S}\tilde{T}^{\paral}_{\mathrm{K}}=0,
        \end{equation}
        which, in combination with Eqs.~(\ref{TOR_1}) and (\ref{TOR_4}), yields the following expressions for the EMT and the auxiliary function $\mathcal{Z}$ in terms of the metric:
        \begin{equation}
            \tilde{T}^{\perp\perp}=\frac{D}{\sqrt{-\Lambda}},\hspace{5mm}\mathcal{Z}=\frac{\eta}{\sqrt{-\Lambda}}e^{\pm\mathrm{z}},
        \end{equation}
        where $\mathrm{z}$ is the coordinate introduced in Eq.~(\ref{z-koordinata}). The remaining constraint follows from Eq.~(\ref{TOR_3}) and reads:
        \begin{equation}
            \tilde{T}^{\paral}_{\mathrm{K}}=-\frac{\eta^{3}}{3D}\frac{\diff}{\diff\mathrm{z}}\left(\frac{e^{{\pm}3\mathrm{z}}}{\left(-\Lambda\right)^{\frac{3}{2}}}\right)-\frac{e^{\pm2\mathrm{z}}}{D{\Lambda}}\frac{\diff}{\mathrm{dz}}\left({\Lambda^{2}}\tilde{T}^{\perp2}_{\mathrm{K}}e^{\mp2\mathrm{z}}\right),
        \end{equation}
        so this branch of solutions is characterized by two parameters, $\eta$ and $D$. In the limit $T^{\perp}_{\mathrm{K}}\to0$ one recovers the corresponding solution from the previous section.
        \item $\underline{\tilde{T}^{\perp\perp}=0}:$ The fields take the form:
        \begin{equation}
            \begin{aligned}
                \phi^{\perp}&=\pm\frac{\mathrm{x}}{\sqrt{-\Lambda}},\hspace{2mm}\phi^{\paral}=\frac{\sqrt{-\Lambda}\tilde{T}^{\perp}_{\mathrm{K}}}{\eta}e^{\mp\mathrm{z}},\\
                \mathrm{K}^{\perp}&=0,\hspace{2mm}2l\Lambda\mathrm{K}^{\paral}=\frac{\diff\Lambda}{\diff\bar{\mathrm{x}}}\mp2\sqrt{-\Lambda},\\
                \mathrm{x}&=\frac{e^{\pm\mathrm{z}}}{\eta}\left[D+\int\mathrm{dz}\Lambda\tilde{T}^{\paral}_{\mathrm{K}}e^{\mp2\mathrm{z}}\right],\hspace{2mm}\theta=0,
            \end{aligned}\label{T^perp_6_fields}
        \end{equation}
        while the sources are constrained by:
        \begin{equation}
            \begin{aligned}
                &\tilde{T}^{\paral\paral}+\mathcal{S}\tilde{T}^{\paral}_{\mathrm{K}}=0,\hspace{2mm}\tilde{T}^{\perp\perp}=0,\\
                &\Lambda\tilde{T}^{\perp2}_{\mathrm{K}}+\mathcal{Z}^{2}\left(\mathcal{Z}-1\right)=0.
            \end{aligned}
        \end{equation}
        The auxiliary function $\mathcal{Z}$ is again:
        \begin{equation}
            \mathcal{Z}=\frac{\eta}{\sqrt{-\Lambda}}e^{\pm\mathrm{z}}.
        \end{equation}
        Here $D$ is an integration constant. The algebraic condition above and $\tilde{T}^{\perp}_{\mathrm{K}}\neq0$ require $\mathcal{Z}>1$, hence $\eta>0$.
    \end{itemize}
\item $\underline{\mathcal{S}=0}:$ Here $\mathcal{M}=1/2$ and $\mathcal{J}=0$ automatically. Eqs.~\eqref{Eq_1_theta=0}, \eqref{TOR_1}--\eqref{TOR_3}, and \eqref{4c_dilaton}, together with the definition of $\mathcal{Z}$, give
\begin{align}
    &{\tilde{T}^{\perp\perp}=2\mathcal{Z}\mathrm{x},\qquad
    \tilde{T}^{\paral\paral}=\frac{\mathcal{Z}^{2}}{\mathrm{x}},}\label{4c_S_zero_sources}\\
    &{\phi^{\perp2}=\frac{\mathcal{Z}-1-\mathrm{x}^{2}}{\Lambda}
    +\frac{\tilde{T}^{\perp2}_{\mathrm{K}}}{\mathcal{Z}^{2}},\qquad
    \frac{\diff\mathrm{x}}{\diff\bar{\mathrm{x}}}=\frac{\tilde{T}^{\paral}_{\mathrm{K}}}{\mathcal{Z}}-\phi^{\perp},}\label{4c_S_zero_fields}\\
    &{\frac{\diff\mathcal{Z}}{\diff\bar{\mathrm{x}}}
    =-\frac{\mathcal{Z}}{2\Lambda}\frac{\diff\Lambda}{\diff\bar{\mathrm{x}}}
    +\frac{\mathcal{Z}\phi^{\perp}}{\mathrm{x}},}\label{4c_S_zero_Z}\\
    &{\frac{\diff}{\diff\bar{\mathrm{x}}}\left(\Lambda\tilde{T}^{\perp2}_{\mathrm{K}}\right)
    =2\mathcal{Z}\mathrm{x}\tilde{T}^{\paral}_{\mathrm{K}}
    +\frac{\mathcal{Z}^{3}-2\Lambda\tilde{T}^{\perp2}_{\mathrm{K}}}{2\Lambda}\frac{\diff\Lambda}{\diff\bar{\mathrm{x}}}.}\label{4c_S_zero_current}
\end{align}
The remaining fields are
\begin{equation}
    \phi^{\paral}=\frac{\tilde{T}^{\perp}_{\mathrm{K}}}{\mathcal{Z}},\qquad l\mathrm{K}^{\paral}=\frac{1}{2\Lambda}\frac{\diff\Lambda}{\diff\bar{\mathrm{x}}},\qquad l\mathrm{K}^{\perp}=\frac{\tilde{T}^{\perp}_{\mathrm{K}}}{\mathrm{x}\mathcal{Z}}.\label{4c_S_zero_contorsion}
\end{equation}
The real solutions require $(\mathcal{Z}-1-\mathrm{x}^{2})/\Lambda+\tilde{T}^{\perp2}_{\mathrm{K}}/\mathcal{Z}^{2}>0$.
\end{itemize}

\subsection{Solutions when \texorpdfstring{$\mathcal{Z}\neq0$}{Z}, \texorpdfstring{$\theta=0$}{t} and \texorpdfstring{$\phi^{\perp}=0$}{p}}
The same way as in Sec.~\ref{Sec:theta_neq0_phi_perp=0} all fields can be expressed in terms of the sources, that is:
\begin{align}
    \mathrm{x}&=\frac{\tilde{T}^{\perp\perp}}{2\mathcal{Z}},\;\phi^{\paral}=\frac{\tilde{T}^{\perp}_{\mathrm{K}}}{\mathcal{Z}},\;\phi^{\perp}=0,\\
    2l\Lambda\mathrm{K}^{\paral}&=\frac{\tilde{T}^{\paral\perp}}{\tilde{T}^{\perp}_{\mathrm{K}}},\;2l\Lambda\mathrm{K}^{\perp}=\frac{\tilde{T}^{\paral\paral}+\tilde{T}^{\perp\perp}}{\tilde{T}^{\perp}_{\mathrm{K}}},\label{5_K}
\end{align}
while the solution for $\theta$ (\ref{sol_3e_Theta}) becomes a condition given by:
\begin{equation}
    \frac{1}{4}\tilde{T}^{\perp\perp2}=\Lambda\tilde{T}^{\perp2}_{\mathrm{K}}+\mathcal{Z}^{2}\left(\mathcal{Z}-1\right).\label{5_0}
\end{equation}
The remaining equations have the same form as in Sec.~\ref{Sec:theta_neq0_phi_perp=0}, given by:
\begin{align}
    &2\tilde{T}^{\paral}_{\mathrm{K}}=\frac{\diff\tilde{T}^{\perp\perp}}{\diff\bar{\mathrm{x}}}+\frac{\tilde{T}^{\perp\perp}}{2\Lambda}\left(\frac{\diff\Lambda}{\diff\bar{\mathrm{x}}}-\mathcal{S}\right)\label{5_1}\\
    &\mathcal{Z}^{3}\frac{\tilde{T}^{\paral\paral}+\tilde{T}^{\perp\perp}}{2\Lambda\tilde{T}^{\perp2}_{\mathrm{K}}}=\frac{1}{2}\mathcal{S}\tilde{T}^{\perp\perp}\frac{\diff}{\diff\bar{\mathrm{x}}}\ln{\left(\frac{
    \tilde{T}^{\perp\perp}
    }{\mathcal{Z}}\right)}+\tilde{T}^{\paral\paral},\label{5_2}\\
    &\mathcal{Z}\left(\frac{\diff\mathcal{S}}{\diff\bar{\mathrm{x}}}+2\right)=\frac{\tilde{T}^{\paral\paral}\tilde{T}^{\perp\perp}}{\mathcal{Z}^{2}}+\mathcal{S}\frac{\diff}{\diff\bar{\mathrm{x}}}\left(\frac{\Lambda\tilde{T}^{\perp2}_{\mathrm{K}}}{\mathcal{Z}^{2}}\right),\label{5_3}\\
    &2\tilde{T}^{\paral}_{\mathrm{K}}=\frac{\diff\tilde{T}^{\perp\perp}}{\diff\bar{\mathrm{x}}}-\frac{1}{6}\frac{\diff}{\diff\bar{\mathrm{x}}}\left(\frac{\tilde{T}^{\perp\perp}}{\mathcal{Z}}\right)^{3}+\frac{\tilde{T}^{\perp\perp}}{\mathcal{Z}}\frac{\diff}{\diff\bar{\mathrm{x}}}\left(\frac{\Lambda\tilde{T}^{\perp2}_{\mathrm{K}}}{\mathcal{Z}^{2}}\right).\label{5_4}
\end{align}
The contorsion formulas in Eq.~\eqref{5_K} and Eq.~\eqref{5_2} apply only when $\tilde{T}^{\perp}_{\mathrm{K}}\neq0$; the vanishing-current cases below use the undivided equations of motion. Equation~\eqref{5_3} retains the original dilaton equation~\eqref{phi_j_na_torsion}, including when $\mathcal{D}=0$. As in previous sections, we investigate three distinct scenarios, depending on which components of contorsion current vanish.
\begin{itemize}[leftmargin=*]
    \item $\underline{T^{\mu}_{\mathrm{K}}=0}:$ In this case, as always, we have $\phi^{\paral}=\mathrm{K}^{\perp}=T^{\paral\perp}=0$. From Eq.~(\ref{Eq_T_K_paral}) we get $\mathcal{D}=0$, which indicates $\mathrm{x}=\mathrm{const}.$ Since $\mathcal{Z}=\mathrm{x}^{2}+1$, from Eq.~(\ref{Eq_T_perp_perp}) we conclude that $\tilde{T}^{\perp\perp}$ is also constant:
    \begin{equation}
        \tilde{T}^{\perp\perp}=-\tilde{T}^{\paral\paral}=2\mathrm{x}\left(\mathrm{x}^{2}+1\right),
    \end{equation}
    where we have also used Eq.~(\ref{Eq_T_paral_paral}). The remaining equations are then solved by the following metric,
    \begin{equation}
        \Lambda=-\left[\frac{3\mathrm{x}^{2}+1}{\mathrm{x}^{2}+1}\bar{\mathrm{x}}^{2}-\mu\right],
    \end{equation}
    where $\mu$ is a constant. Finally, this metric implies a vanishing parallel component of the contorsion.
    \item $\underline{T^{\perp}_{\mathrm{K}}=0}:$ In this scenario, $\tilde{T}^{\paral}_{\mathrm{K}}$ is not equal to zero, but the condition of vanishing normal component of the contorsion current still implies $\phi^{\paral}=\mathrm{K}^{\perp}=T^{\paral\perp}=0$. It resembles the earlier case, with the sole difference being that the dilaton, and subsequently the EMT, is not required to remain constant. The dilaton is found as a solution of $2\mathrm{x}\left(\mathrm{x}^{2}+1\right)=\tilde{T}^{\perp\perp}$ as a function $\mathrm{x}=f(\tilde{T}^{\perp\perp})$. Then, all other fields can be expressed in terms of $f$, that is:
    \begin{align}
        l\mathrm{K}^{\paral}&=-\frac{2ff'}{1+f^{2}}\frac{\diff\tilde{T}^{\perp\perp}}{\diff\bar{\mathrm{x}}},\\
        \tilde{T}^{\paral}_{\mathrm{K}}&=\left(f^{2}+1\right)f'\frac{\diff\tilde{T}^{\perp\perp}}{\diff\bar{\mathrm{x}}},\\
        \frac{\diff\mathcal{S}}{\diff\bar{\mathrm{x}}}&=-2\frac{3f^{2}+1}{f^{2}+1},\\
        \tilde{T}^{\paral\paral}&=-\tilde{T}^{\perp\perp}.
    \end{align}
    Here $f'=\diff f/\diff\tilde{T}^{\perp\perp}$. The definition of $\mathcal{S}$ gives the metric through the following integral:
    \begin{equation}
        \Lambda=\frac{1}{(1+f^{2})^{2}}\int\diff\bar{\mathrm{x}}\,(1+f^{2})^{2}\mathcal{S}.\label{5_metric_quadrature}
    \end{equation}
    \item $\underline{T^{\perp}_{\mathrm{K}}\neq0}:$ This is the most general case. Equation~\eqref{5_0} eliminates the square of the normal contorsion current; its sign is retained when reconstructing the fields. Also, $\tilde{T}^{\paral\paral}$ is eliminated using Eq.~(\ref{5_3}). The remaining Eqs.~\eqref{5_1}, \eqref{5_2}, and \eqref{5_4}, together with the definition of $\mathcal{S}$, form an implicit system that also includes $\mathcal{S}=0$ and $\mathcal{D}=0$.
\end{itemize}
\subsection{Solutions when \texorpdfstring{$\mathcal{Z}=0$}{Z}}\label{Sec:Full_5DCS:Z=0_sol}
This is the final special scenario, corresponding to a vacuum solutions of type RCIIA (\ref{RCIIA}) and RCIIB. Eqs.~(\ref{Eq_T_paral_perp}-\ref{Eq_T_K_paral}) reduce to a following set of conditions:
\begin{align}
    &\tilde{T}^{\perp\perp}=\tilde{T}^{\paral\perp}=\tilde{T}^{\perp}_{\mathrm{K}}=\tilde{T}^{\paral\paral}-\frac{2}{\mathrm{x}}\Lambda\phi^{\perp}\tilde{T}^{\paral}_{\mathrm{K}}=0,\label{6_uslovi}\\
    &\tilde{T}^{\paral}_{\mathrm{K}}=-\mathrm{x}\frac{\diff\theta^{2}}{\diff\bar{\mathrm{x}}}.\label{6_T_paral}
\end{align}
These equations imply that $\theta^{2}\neq \mathrm{const}.$ since otherwise all sources vanish. Using the condition $\mathcal{Z}=0$, the remaining four Eqs.~(\ref{theta_j_na_torsion}-\ref{phi_j_na_torsion}) are rewritten in the following form:
\begin{align}
    &\frac{\diff}{\diff\bar{\mathrm{x}}}\left(\frac{\diff\Lambda}{\diff\bar{\mathrm{x}}}-2l\Lambda\mathrm{K}^{\paral}\right)+2+\frac{2}{\mathrm{x}}l\Lambda\left(\phi^{\perp}\mathrm{K}^{\paral}-\phi^{\paral}\mathrm{K}^{\perp}\right)=0,\label{6_1}\\
    &\phi^{\paral}\mathcal{A}=0,\label{6_2}\\
    &\phi^{\perp}\mathcal{A}=\frac{\diff\theta^{2}}{\diff\bar{\mathrm{x}}},\label{6_3}\\
    &2\mathrm{x}\mathcal{A}=\frac{\diff\theta^{2}}{\diff\bar{\mathrm{x}}}\left(\frac{\diff\Lambda}{\diff\bar{\mathrm{x}}}-2l\Lambda\mathrm{K}^{\paral}\right),\label{6_4}
\end{align}
where $\mathcal{A}$ is a function of the fields and their derivatives given by:
\begin{align}
    \mathcal{A}=&\left(\phi^{\perp}+\mathcal{D}\right)\left(\frac{\diff\Lambda}{\diff\bar{\mathrm{x}}}-2l\Lambda\mathrm{K}^{\paral}\right)+2\Lambda\frac{\diff\phi^{\perp}}{\diff\bar{\mathrm{x}}}+\phi^{\perp}\frac{\diff\Lambda}{\diff\bar{\mathrm{x}}}\nonumber\\
    &-2\mathrm{x}+2l\Lambda\phi^{\paral}\mathrm{K}^{\perp}.
\end{align}
Given that $\theta$ is not a constant, Eq.~(\ref{6_3}) indicates $\mathcal{A}\neq0$, consequently leading to $\phi^{\paral}=0$. The nullification of $\phi^{\paral}$ removes $\mathrm{K}^{\perp}$ from the equations entirely, thus making it an arbitrary function. By applying Eqs.~(\ref{6_4}) and (\ref{6_3}) and substituting the resultant form into Eq.~(\ref{6_1}), we derive an integrable equation, presented with the subsequent solution:
\begin{equation}
    \Lambda=-\left(\frac{\mathrm{x}^{2}}{\phi^{\perp2}}-\mu\right),\label{sol_6_Lambda}
\end{equation}
where $\mu$ is the integration constant. The parallel component of contorsion is then given by:
\begin{equation}
    2l\Lambda\mathrm{K}^{\paral}=\frac{\diff\Lambda}{\diff\bar{\mathrm{x}}}\mp2\sqrt{\mu-\Lambda}.\label{sol_6_K_paral}
\end{equation}
The last remaining equation of the four is automatically satisfied by the condition $\mathcal{Z}=0$. The solutions for $\mathrm{x}$ and $\theta$ are as follows:
\begin{align}
    \theta^{2}&=1+\mu\phi^{\perp2},\label{sol_6_theta}\\
    \mathrm{x}&=\pm\phi^{\perp}\sqrt{\mu-\Lambda}.\label{sol_6_x}
\end{align}
Finally, integrating Eq.~(\ref{6_T_paral}) results in the solution for $\phi^{\perp}$:
\begin{equation}
    \phi^{\perp3}=\eta\mp\frac{3}{2\mu}\int\frac{\diff\bar{\mathrm{x}}}{\sqrt{\mu-\Lambda}}\tilde{T}^{\paral}_{\mathrm{K}}.\label{sol_6_phi_perp}
\end{equation}

We conclude that this special case is dependent on two constants $\mu$ and $\eta$, and an arbitrary function $\mathrm{K}^{\perp}$ and can only manifest itself when $T_{\mathrm{K}}^{\paral}\neq0$ and $T^{\perp}_{\mathrm{K}}=0$. 

\section{Additional examples of the background metrics}\label{App:Dodatak_VI}

This section supplements Sec.~\ref{Sec:Full_DR5DCS_Gen_sol_non_vanish_mat} by examining how the fields behave on several background metrics. Our analysis uses the same approach as for the BTZ background in Sec.~\ref{Sec:BTZ_background}. The section is divided into four subsections. In the first two, we study the fields on AdS and dS backgrounds, respectively. The third introduces the Minkowski metric and discusses the corresponding field content. The final subsection considers the Schwarzschild solution. For this asymptotically flat spacetime, we show how to match the Type-I solution inside the horizon to any static solution outside it. The matching procedure is analogous to the one used in the BTZ case.

\subsection{Additional fields on an AdS background}\label{sec:AdS_fields}

We now examine the additional fields on the static AdS background, for which $\Lambda=-(1+\bar{\mathrm{x}}^2)$. As in the BTZ case, we consider the sourced sector with $D\neq0$, $T_{\mathrm K}^{\mu}=0$, $\theta\neq0$, and $\mathcal Z\neq0$, and require $\mathrm{x}>0$ and $\theta^2>0$ on the open intervals. Since $\Lambda<0$ throughout the spatial line, we ask which static solutions extend over the full range of $\bar{\mathrm{x}}$. Choosing $\mathrm{z}$ to increase with $\bar{\mathrm{x}}$, we obtain
\begin{equation}
    \frac{\diff\mathrm{z}}{\diff\bar{\mathrm{x}}}=\frac{1}{\sqrt{1+\bar{\mathrm{x}}^2}},
    \qquad \bar{\mathrm{x}}=\sinh\mathrm{z},\qquad
    \sqrt{-\Lambda}=\cosh\mathrm{z}.
    \label{eq:ads_coordinates}
\end{equation}
The additive constant in the coordinate integral fixes the origin of $\mathrm{z}$, which we choose to be $\mathrm{z}=0$ at $\bar{\mathrm{x}}=0$. With this orientation the argument of the fields in Eqs.~\eqref{EMT_theta_neq0_2_fields}--\eqref{EMT_theta_neq0_4_fields} is $-\mathrm{z}$, as follows from Eq.~\eqref{z-koordinata}. In all three cases $\phi^{\paral}=\mathrm K^\perp=0$, and the only nonzero component of the EMT in Eq.~\eqref{EMT_theta_neq0_sources} is $T^{\perp\perp}=-6k\pi^2D/[l^2(1+\bar{\mathrm{x}}^2)^{3/2}]$. The Riemannian scalar is $R[\Delta]=-2/l^2$ throughout AdS. For the full connection $\omega=\Delta+\mathrm K$, the Riemann--Cartan scalar is $R[\omega]=l^{-2}\diff\mathcal S/\diff\bar{\mathrm{x}}$, with $\mathcal S=-2\bar{\mathrm{x}}-2l\Lambda\mathrm K^{\paral}$.

\begin{figure*}[t]
    \centering
    \includegraphics[width=0.99\linewidth]{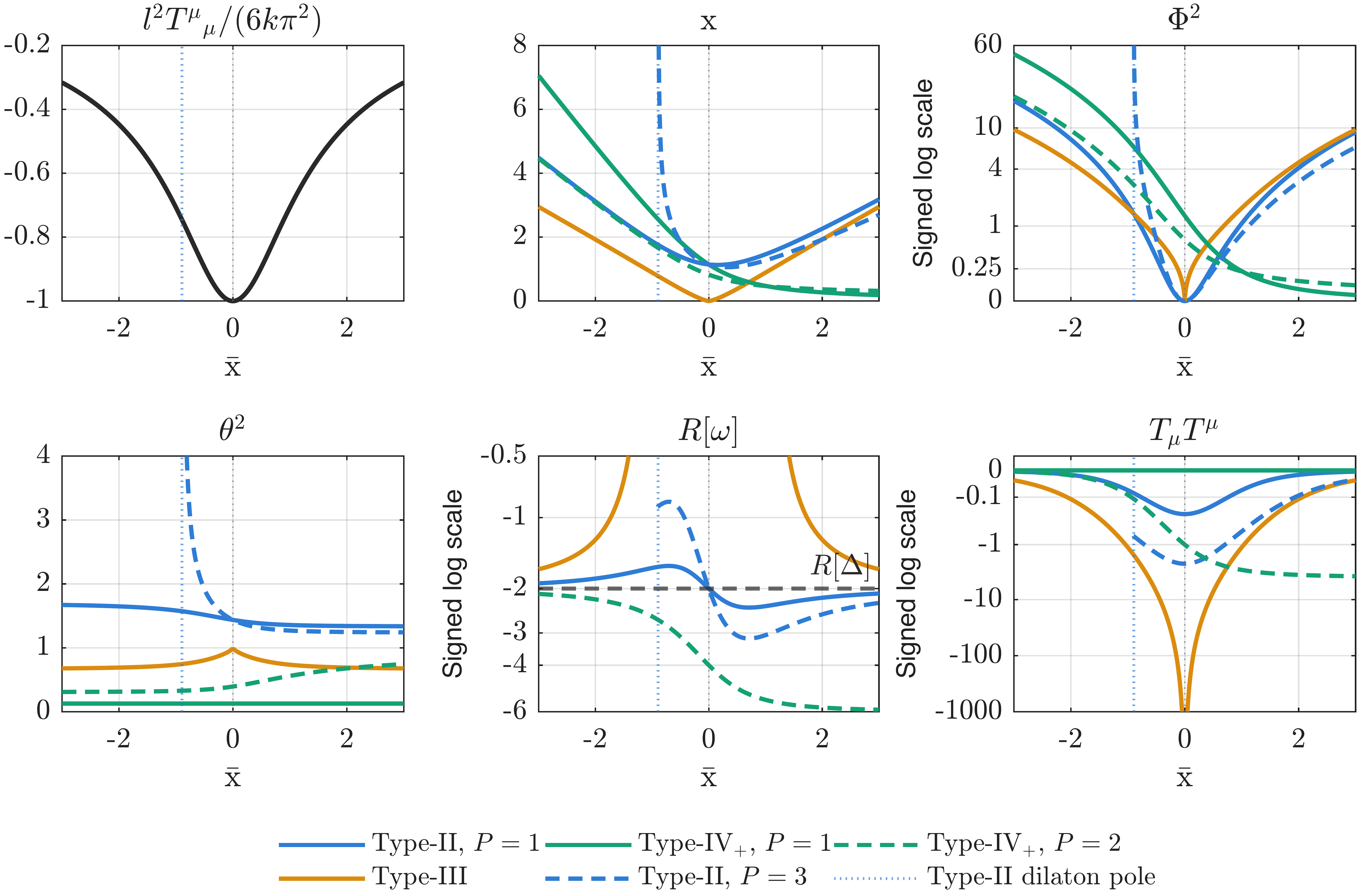}
    \caption{Field profiles on the static AdS background from Eqs.~\eqref{eq:ads_cosh_fields}, \eqref{eq:ads_sinh_fields}, and \eqref{eq:ads_exp_fields}, with $l=D=1$. Type-II uses $\eta=0$ with $P=1$ and $P=3$, and Type-III uses $\eta=0$ and $P=1$. The Type-$\mathrm{IV}_{+}$ profiles have $\tilde D=-3/2$ and $(\eta,P)=(-1,1)$ and $(-1/2,2)$. The dotted blue line marks the Type-II dilaton pole at $\bar{\mathrm{x}}=-2/\sqrt{5}$, and the dotted gray line marks the Type-III singularity at $\bar{\mathrm{x}}=0$. The dashed gray line in the curvature panel denotes $R[\Delta]$ and coincides with $R[\omega]$ for the tuned Type-$\mathrm{IV}_{+}$ solution.}
    \label{fig:AdS_profiles}
\end{figure*}

We begin by examining the Type-II solution, for which $\mathrm{x}^2-\Phi^2>0$. After applying the coordinate transformation to Eq.~\eqref{EMT_theta_neq0_2_fields}, the fields take the form
\begin{equation}
    \begin{aligned}
        \phi^\perp&=-\frac{\bar{\mathrm{x}}\,\mathrm{x}}{1+\bar{\mathrm{x}}^2},\\
        l\mathrm K^{\paral}&=\frac{P}{2(1+\bar{\mathrm{x}}^2)^{3/2}},\\
        \frac23\left(\frac{\mathrm{x}}{\sqrt{1+\bar{\mathrm{x}}^2}}\right)^3
        &=\eta+\frac{2D\sqrt{1+\bar{\mathrm{x}}^2}}{2\sqrt{1+\bar{\mathrm{x}}^2}+P\bar{\mathrm{x}}},\\
        \theta^2&=1+\frac{\mathrm{x}^2}{3(1+\bar{\mathrm{x}}^2)}
        +\frac{\eta\sqrt{1+\bar{\mathrm{x}}^2}}{\mathrm{x}} .
    \end{aligned}\label{eq:ads_cosh_fields}
\end{equation}
For $|P|>2$, the dilaton may diverge at $\bar{\mathrm{x}}=-2\,\mathrm{sgn}(P)/\sqrt{P^2-4}$. If an admissible interval reaches this pole, both $\mathrm{x}$ and $\theta^2$ diverge, while the AdS metric and $R[\omega]$ remain regular there (see the dashed blue profiles in Fig.~\ref{fig:AdS_profiles}). To determine the admissible intervals, we impose $\mathrm{x}>0$ and $\theta^2>0$, which give
\begin{equation}
    \frac{2D\sqrt{1+\bar{\mathrm{x}}^2}}{2\sqrt{1+\bar{\mathrm{x}}^2}+P\bar{\mathrm{x}}}>
    \begin{cases}
        -\eta, & \eta\ge0,\\
        4\sinh\!\bigl(\tfrac13\operatorname{arsinh}\tfrac{3\eta}{2}\bigr)-3\eta, & \eta<0 .
    \end{cases}\label{eq:ads_cosh_bound}
\end{equation}
For $\eta\ge0$, positivity of the dilaton suffices. For $\eta<0$, the bound follows from the positive root of the cubic obtained by multiplying $\theta^2$ by $\mathrm{x}/\sqrt{1+\bar{\mathrm{x}}^2}$. For $P\neq0$, the left-hand side of Eq.~\eqref{eq:ads_cosh_bound} is strictly monotone on each interval free of poles, so equality can give at most one additional finite endpoint on such an interval.

For $D>0$, the entire spatial line is admissible precisely when $|P|\le2$ and $D/(1+|P|/2)$ is at least the right-hand side of Eq.~\eqref{eq:ads_cosh_bound}. For $\eta\ge0$ the latter condition is automatic. For $D<0$ the full-line bounds are $|P|<2$ and $\eta\ge |D|/(1-|P|/2)$. Equality in either comparison with the limiting value is allowed at spatial infinity. At $P=0$ the comparison must be strict, since $\mathrm{x}/\sqrt{1+\bar{\mathrm{x}}^2}$ is constant.
In the upper right panel of Fig.~\ref{fig:ds_ads_parameter_space}, the hatched regions mark $|P|>2$, and the open circle excludes saturation at $P=0$.

We now move to the Type-III solution, for which $\mathrm{x}^2-\Phi^2<0$. Using $\sinh(-\mathrm{z})=-\bar{\mathrm{x}}$ in Eq.~\eqref{EMT_theta_neq0_3_fields}, we find
\begin{equation}
    \begin{aligned}
        \phi^\perp&=-\frac{\mathrm{x}}{\bar{\mathrm{x}}},\\
        l\mathrm K^{\paral}&=-\frac{1+P/2}{\bar{\mathrm{x}}(1+\bar{\mathrm{x}}^2)},\\
        \frac23\left(\frac{\mathrm{x}}{\bar{\mathrm{x}}}\right)^3
        &=\eta+\frac{2D\bar{\mathrm{x}}}{(2+P)\sqrt{1+\bar{\mathrm{x}}^2}},\\
        \theta^2&=1-\frac{\mathrm{x}^2}{3\bar{\mathrm{x}}^2}-\frac{\eta\bar{\mathrm{x}}}{\mathrm{x}} .
    \end{aligned}\label{eq:ads_sinh_fields}
\end{equation}
At $P=-2$, Eq.~\eqref{3a1} forces $D=0$, so this value is excluded. The field expressions require us to examine the two sides of $\bar{\mathrm{x}}=0$ separately. Taking the upper sign for $\bar{\mathrm{x}}>0$ and the lower sign for $\bar{\mathrm{x}}<0$, we obtain the conditions
\begin{equation}
    \begin{aligned}
        &\pm\eta+\frac{2D|\bar{\mathrm{x}}|}{(2+P)\sqrt{1+\bar{\mathrm{x}}^2}}>0,\\
        &12\left(\pm\eta+\frac{2D|\bar{\mathrm{x}}|}{(2+P)\sqrt{1+\bar{\mathrm{x}}^2}}\right)\\
        &\hspace{8mm}>\left(\pm3\eta+\frac{2D|\bar{\mathrm{x}}|}{(2+P)\sqrt{1+\bar{\mathrm{x}}^2}}\right)^3 .
    \end{aligned}\label{eq:ads_sinh_bounds}
\end{equation}
The first inequality ensures $\mathrm{x}>0$ and the second is equivalent to $\theta^2>0$. Finite cutoffs are obtained at equality for roots in $0<|\bar{\mathrm{x}}|/\sqrt{1+\bar{\mathrm{x}}^2}<1$. For $\pm\eta\ge2/3$ there is no admissible interval. For $0<\pm\eta<2/3$ an interval exists near the center for either sign of $2D/(2+P)$, whereas for $\pm\eta\le0$ an interval exists precisely when $2D/(2+P)>\mp\eta$. The bounds for the entire open half-line reduce to
\[
    \begin{gathered}
        0\le\pm\eta<\tfrac23,\qquad \pm\eta+\frac{2D}{2+P}>0,\\
        12\left(\pm\eta+\frac{2D}{2+P}\right)
        \ge\left(\pm3\eta+\frac{2D}{2+P}\right)^3 .
    \end{gathered}
\]
Here the last equality corresponds to $\theta^2\to0$ at infinity. Both open half-lines are therefore admitted for the same constants precisely when $\eta=0$ and $0<2D/(2+P)\le2\sqrt{3}$.
The two green regions in the lower left panel of Fig.~\ref{fig:ds_ads_parameter_space} show the bound for $\bar{\mathrm{x}}>0$ on either side of the exclusion $P=-2$.

Whenever an admissible interval approaches $\bar{\mathrm{x}}=0$, the dilaton vanishes there. Substituting Eq.~\eqref{eq:ads_sinh_fields} into the expression for the Riemann--Cartan scalar gives
\[
    R[\Delta+\mathrm K]=-\frac{2}{l^2}+\frac{2+P}{l^2\bar{\mathrm{x}}^2}.
\]
Since $P\neq-2$, the center is a Riemann--Cartan curvature singularity whenever an admissible interval reaches it. Even when both open half-lines are allowed, the fields have no regular continuation through the center. The stress trace $T^\mu{}_\mu=-6k\pi^2D/(l^2\sqrt{1+\bar{\mathrm{x}}^2})$ remains finite there. This behavior is shown by the Type-III profiles in Fig.~\ref{fig:AdS_profiles}.

In the final case, $\mathrm{x}^2-\Phi^2=0$, the signs label the two Type-$\mathrm{IV}_{\pm}$ solutions of Eq.~\eqref{EMT_theta_neq0_4_fields}. The factors $\sqrt{1+\bar{\mathrm{x}}^2}\pm\bar{\mathrm{x}}$ are strictly positive throughout the spatial line. In the $\bar{\mathrm{x}}$ coordinate the fields take the form
\begin{equation}
    \begin{aligned}
        &\phi^\perp=\pm\frac{\mathrm{x}}{\sqrt{1+\bar{\mathrm{x}}^2}},\qquad D=\mp\eta P,\\
        &l\mathrm K^{\paral}=\frac{(\pm1-P)(\sqrt{1+\bar{\mathrm{x}}^2}\pm\bar{\mathrm{x}})}{1+\bar{\mathrm{x}}^2},\\
        &\frac23\bigl[\mathrm{x}\bigl(\sqrt{1+\bar{\mathrm{x}}^2}\pm\bar{\mathrm{x}}\bigr)\bigr]^3\\[-2pt]
        &\quad=\frac{\eta}{P}\biggl[\tilde D\pm\frac12
        +\frac{\pm1-P}{2}\bigl(\sqrt{1+\bar{\mathrm{x}}^2}\pm\bar{\mathrm{x}}\bigr)^2\biggr],\\
        &\theta^2=1+\frac{\eta}{\mathrm{x}(\sqrt{1+\bar{\mathrm{x}}^2}\pm\bar{\mathrm{x}})} .
    \end{aligned}\label{eq:ads_exp_fields}
\end{equation}
Thus $\eta P\neq0$, and the joint positivity bound is
\begin{equation}
    \frac{\eta(\pm1-P)}{2P}\bigl(\sqrt{1+\bar{\mathrm{x}}^2}\pm\bar{\mathrm{x}}\bigr)^2
    >\frac23[\max(0,-\eta)]^3-\frac{\eta}{P}\bigl(\tilde D\pm\tfrac12\bigr).
    \label{eq:ads_exp_bound}
\end{equation}
The squared factor ranges from zero to infinity as $\pm\bar{\mathrm{x}}$ increases. Hence equality gives at most one finite cutoff. When it exists, the allowed side has larger $\pm\bar{\mathrm{x}}$ for $\eta(\pm1-P)/P>0$ and smaller $\pm\bar{\mathrm{x}}$ for $\eta(\pm1-P)/P<0$. The entire spatial line is admissible precisely when
\[
    \frac{\eta}{P}(\pm1-P)\ge0,\qquad
    \frac{\eta}{P}\bigl(\tilde D\pm\tfrac12\bigr)\ge\frac23[\max(0,-\eta)]^3,
\]
with at least one inequality strict. The Riemann--Cartan scalar remains bounded for both signs. For the special choices $P=1$ for Type-$\mathrm{IV}_{+}$ and $P=-1$ for Type-$\mathrm{IV}_{-}$, the contorsion vanishes and $R[\omega]=R[\Delta]$. The second inequality must then be strict, and the solution still has nonzero axial torsion and matter stress. For Type-$\mathrm{IV}_{+}$, the open circle at $P=1$ in the lower-right panel of Fig.~\ref{fig:ds_ads_parameter_space} rules out saturating both inequalities at once.

Thus, Type-II and Type-$\mathrm{IV}_{\pm}$ solutions can extend over the entire spatial line when their positivity bounds are satisfied. Fig.~\ref{fig:AdS_profiles} illustrates this for Type-II at $P=1$ and for two Type-$\mathrm{IV}_{+}$ solutions with the same matter source. At $P=1$ the Type-$\mathrm{IV}_{+}$ contorsion vanishes, while at $P=2$ it is nonzero and both the Riemann--Cartan curvature and the torsion invariant remain bounded. For Type-II at $P=3$, the full-line bound fails and the positive-dilaton patch ends at $\bar{\mathrm{x}}=-2/\sqrt{5}$. The dilaton, $\Phi^2$, and $\theta^2$ diverge there, while $R[\omega]$ and $T_\mu T^\mu$ remain finite. In the Type-III example, the dilaton and $\Phi^2$ vanish at $\bar{\mathrm{x}}=0$, and $\theta^2$ tends to one. Nevertheless, $R[\omega]$ and $T_\mu T^\mu$ diverge there, so the two admissible half-lines cannot be joined regularly. The AdS metric and the common matter stress trace are regular at both of these endpoints.

\subsection{Additional fields on a dS background}\label{sec:dS_fields}

We now examine the additional fields on the expanding de Sitter background, for which $\Lambda=e^{2H\tau}$ with $H>0$. We consider the same sourced sector as in Sec.~\ref{sec:AdS_fields}. Since $\Lambda>0$, the Killing coordinate $r$ is spacelike and the fields are given by the Type-I solution \eqref{EMT_theta_neq0_1_fields}. Taking $\mathrm{z}=\tau/l$ and $\bar{\mathrm{x}}=t/l$, the relation $\diff\bar{\mathrm{x}}/\diff\mathrm{z}=\sqrt{\Lambda}$ gives $\diff t/\diff\tau=e^{H\tau}$. We choose $t=0$ at the past boundary and obtain
\begin{equation}
    \begin{aligned}
        Ht&=e^{H\tau},\quad Hl\mathrm{z}(t)=\ln(Ht),\quad \Lambda=\left(Ht\right)^2,\\
        \diff s^2&=-\frac{\diff t^2}{\left(Ht\right)^2}+\left(Ht\right)^2\,\diff r^2,\quad
        t>0,\quad r\in\mathbb{R}.
    \end{aligned}\label{eq:ds_coordinates}
\end{equation}
After applying this transformation, the remaining fields, with $\phi^{\paral}=\mathrm K^\perp=0$, take the form
\begin{equation}
    \begin{aligned}
        \mathrm{x}^3&=\frac32\cos^3\mathrm{z}(t)
        \left[\eta+\frac{D\cos\mathrm{z}(t)}{Ht-\tfrac P2\sin\mathrm{z}(t)}\right],\\
        \phi^\perp&=\frac{\mathrm{x}}{Ht}\tan\mathrm{z}(t),\\
        lH^2t^2\mathrm K^{\paral}&=H^2lt+
        \frac{Ht\sin\mathrm{z}(t)-P/2}{\cos\mathrm{z}(t)},\\
        \theta^2&=1+\frac13\left(\frac{\mathrm{x}}{\cos\mathrm{z}(t)}\right)^2
        +\frac{\eta\cos\mathrm{z}(t)}{\mathrm{x}} .
    \end{aligned}\label{eq:ds_fields}
\end{equation}
In the $(t,r)$ coordinates, the two one-forms are $\phi=\phi^\perp\,\diff t$ and $\mathrm{K}=\left(Ht\right)^2\mathrm K^{\paral}\,\diff r$, respectively, so $\Phi^2=-\mathrm{x}^2\tan^2\mathrm{z}(t)$. Equation~\eqref{EMT_theta_neq0_sources} gives $T_{tt}=6k\pi^2D/[l^2(Ht)^3]$ as the sole nonzero component of the EMT. Its trace $T^\mu{}_\mu=-6k\pi^2D/(l^2Ht)$ is finite at every $t>0$ and diverges towards the past boundary.

Although the metric is regular for all finite proper times $\tau$, we must examine where the additional fields satisfy $\mathrm{x}>0$ and $\theta^2>0$. The zeros of $\cos\mathrm{z}(t)$ separate the epochs and occur at
\begin{equation}
    Ht_n=\exp\!\left[Hl\left(\tfrac\pi2+n\pi\right)\right],\qquad n\in\mathbb Z.
    \label{eq:ds_cos_zeros}
\end{equation}
Within an epoch we exclude the zeros of the denominator in Eq.~\eqref{eq:ds_fields}. Taking the upper sign for $\cos\mathrm{z}(t)>0$ and the lower sign for $\cos\mathrm{z}(t)<0$, the two positivity requirements give
\begin{equation}
    \frac{D|\cos\mathrm{z}(t)|}{Ht-\tfrac P2\sin\mathrm{z}(t)}>
    \begin{cases}
        \mp\eta,&\pm\eta\ge0,\\
        4\sinh\!\bigl(\tfrac13\operatorname{arsinh}\tfrac{\pm3\eta}{2}\bigr)\mp3\eta,
        &\pm\eta<0 .
    \end{cases}\label{eq:ds_time_bound}
\end{equation}
As in Eq.~\eqref{eq:ads_cosh_bound}, dilaton positivity suffices in the first case, whereas in the second case equality gives $\theta^2=0$ at positive $\mathrm{x}$. The left-hand side of Eq.~\eqref{eq:ds_time_bound} is stationary only where $Ht[\sin\mathrm{z}(t)+Hl\cos\mathrm{z}(t)]=P/2$. The derivative of $Ht[\sin\mathrm{z}(t)+Hl\cos\mathrm{z}(t)]$ has the sign of $\cos\mathrm{z}(t)$, so this equation has at most one root in each epoch. This point and the denominator zeros divide the epoch into monotone intervals on which Eq.~\eqref{eq:ds_time_bound} determines the admissible time domain.

We first examine when the dilaton can diverge. For $P=0$ its denominator is positive throughout. For $P\neq0$ its zeros satisfy $2Ht=P\sin\mathrm{z}(t)$. On $e^{n\pi Hl}<Ht<e^{(n+1)\pi Hl}$ a root requires $(-1)^nP>0$. On each such interval $2Ht/|\sin\mathrm{z}(t)|$ has a single minimum $e^{n\pi Hl}P_{\max}$, where
\[
    P_{\max}=2\sqrt{1+(Hl)^2}\exp\!\left[Hl\arctan\!\left(\frac{1}{Hl}\right)\right].
\]
For $|P|$ below this minimum, the denominator remains positive across the entire interval. At the threshold, it vanishes at a double zero but is positive on either side. Above the threshold, it crosses zero twice, with a sign change at each simple zero. If the cosine does not vanish where the denominator does, the dilaton diverges as that point is approached from the admissible side. In terms of the time separation from the zero, the divergence follows a power law with exponent $-1/3$ for a simple zero and $-2/3$ for a double zero. The thin dashed curves in Fig.~\ref{fig:Polja_RSF} display two simple poles. Fig.~\ref{fig:Polja_Skalarna_ED} illustrates the corresponding pair on a power-law background.

\begin{figure*}[t]
    \centering
    \begin{subfigure}[b]{0.495\linewidth}
        \centering
        \includegraphics[width=\linewidth]{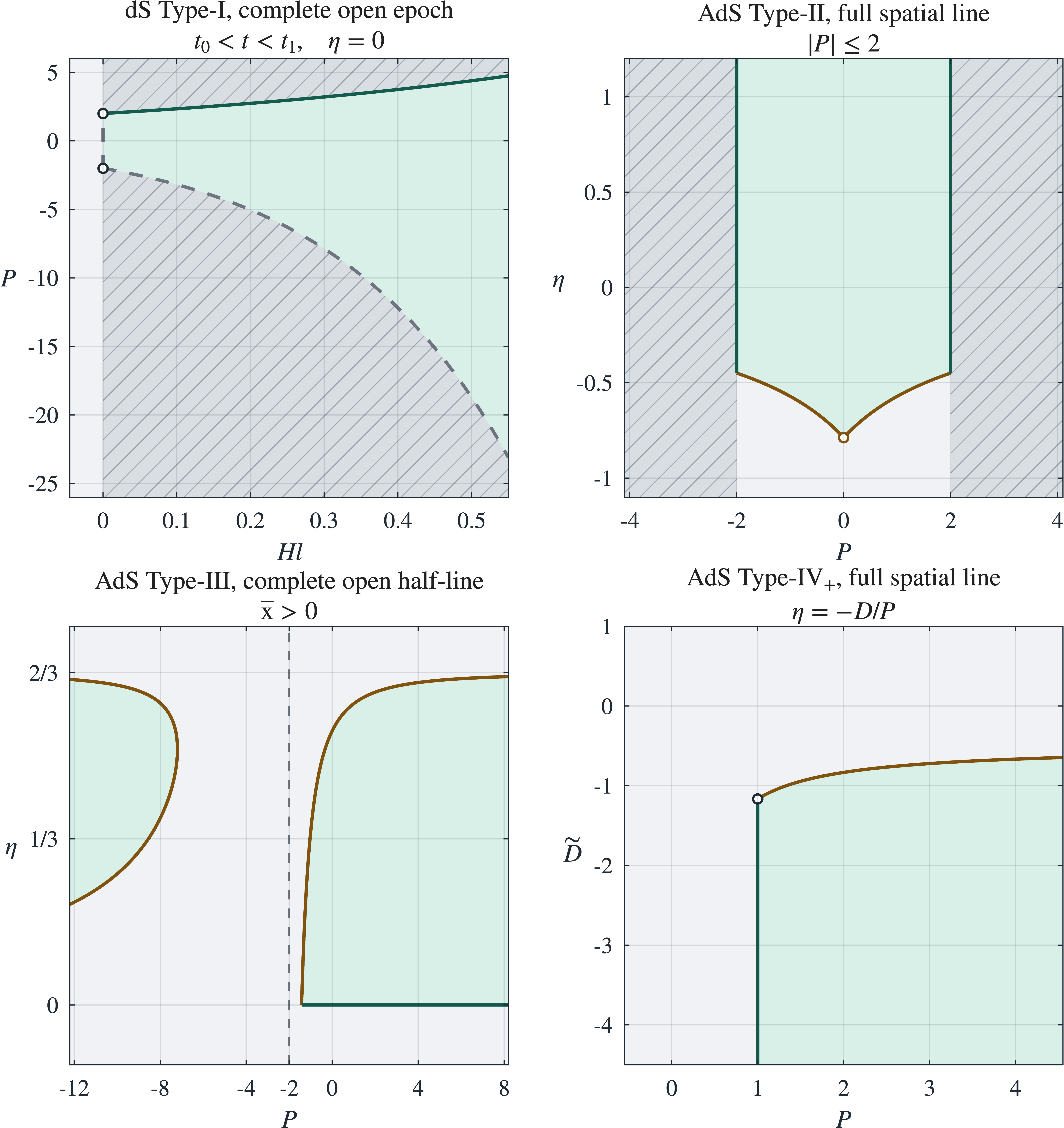}
        \caption{de Sitter and Anti de Sitter.}\label{fig:ds_ads_parameter_space}
    \end{subfigure}\hfill
    \begin{subfigure}[b]{0.495\linewidth}
        \centering
        \includegraphics[width=\linewidth]{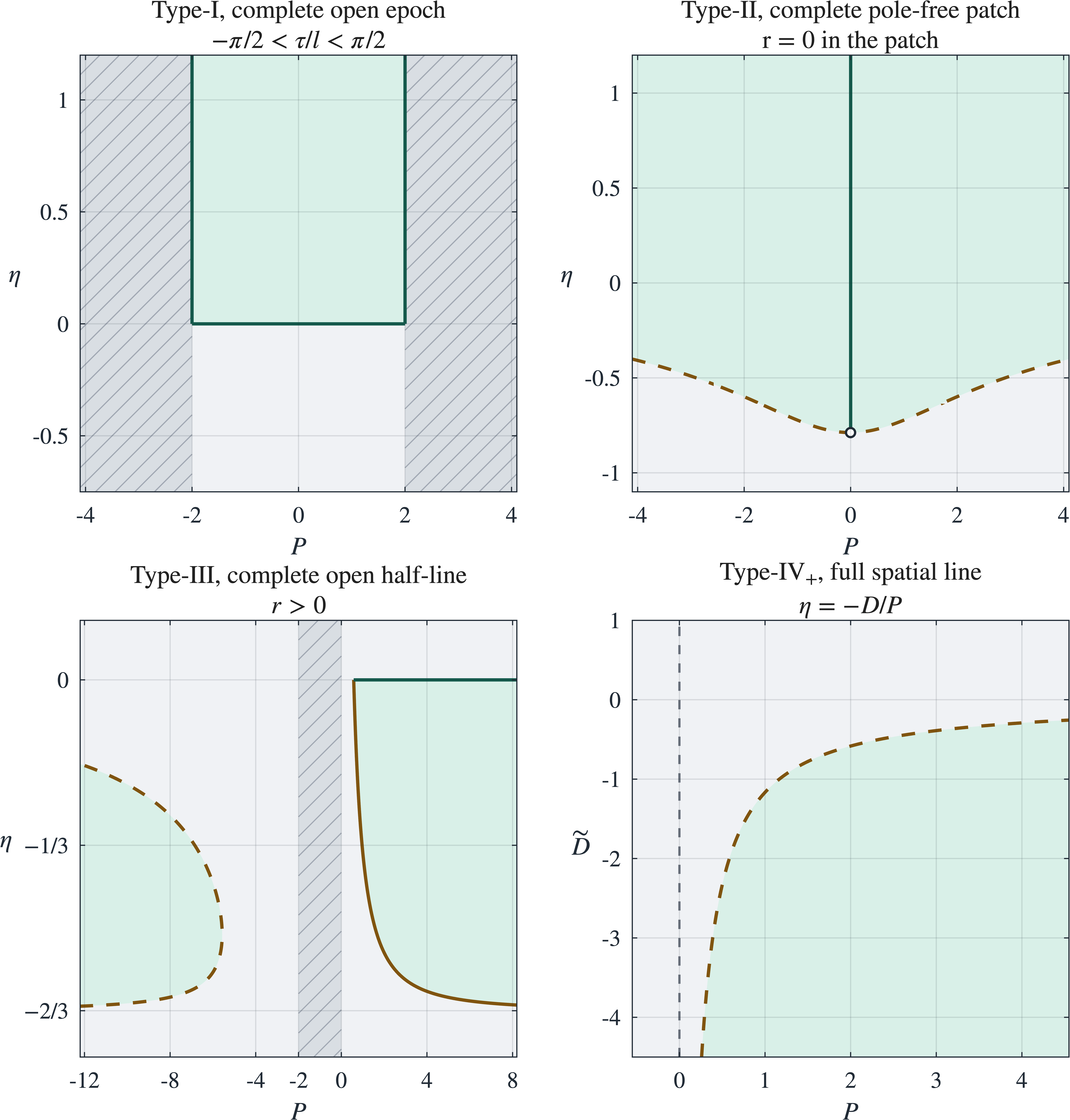}
        \caption{Minkowski.}\label{fig:minkowski_parameter_space}
    \end{subfigure}
    \caption{Parameter space of the solutions on the dS, AdS, and Minkowski backgrounds for $D=1$. In (a), the Type-I panel shows the dS epoch $t_0<t<t_1$ at $\eta=0$. The remaining panels show the full AdS spatial line for Type-II and Type-$\mathrm{IV}_{+}$ and the open half-line $\bar{\mathrm{x}}>0$ for Type-III. In (b), the Type-I panel shows the open epoch $-\pi/2<\tau/l<\pi/2$. The Type-II panel shows the complete pole-free patch containing $r=0$, which is the full spatial line along $P=0$. The Type-III and Type-$\mathrm{IV}_{+}$ panels show the open half-line $r>0$ and the full spatial line, respectively. The green regions admit the indicated domains, while the gray regions fail the corresponding bounds. The hatched regions mark parameters with a denominator zero in the domain. Solid bounds allow equality. Dashed bounds and open circles are excluded.}
    \label{fig:background_parameter_spaces}
\end{figure*}

We next ask when an entire open epoch $t_n<t<t_{n+1}$ is admissible. The dilaton denominator is strictly positive at least at one of its endpoints. Since a zero in the interior would cut the epoch short, the denominator must be positive throughout. If $\eta\cos\mathrm{z}(t)<0$, the portion near the endpoint with positive denominator is excluded. For $D<0$ we require $\eta\cos\mathrm{z}(t)>0$ and $Ht>\tfrac P2\sin\mathrm{z}(t)+|\cos\mathrm{z}(t)|\,|D|/|\eta|$ throughout the epoch. For $D>0$ and $\eta\cos\mathrm{z}(t)\ge0$, positivity of the denominator suffices. Applying the preceding root test to the two parts of the epoch on either side of the intervening sine zero, we obtain
\[
    -e^{(n+1)\pi Hl}P_{\max}<(-1)^n P\le2Ht_n .
\]
The lower equality gives a double root in the interior, which splits the epoch. The upper equality gives a zero at the initial boundary $t_n$ and is allowed on the open epoch.
The upper left panel of Fig.~\ref{fig:ds_ads_parameter_space} shows these two curves for $t_0<t<t_1$.

To admit every sufficiently late epoch, we must choose $\eta=0$ and $D>0$. Any $P\neq0$ then admits the portion beyond the largest denominator zero, with the cosine zeros separating the regular epochs. If the portion starting at $t=1/H$ ($\tau=0$) is to contain no denominator zero, the exact bounds are $-e^{\pi Hl}P_{\max}<P<P_{\max}$. For $H=2m$, this is the de Sitter example of Fig.~\ref{fig:Polja_RSF}, with the values of $P$ and $D$ used there divided by $2ml$ to account for the normalization of the Killing vector in Eq.~\eqref{eq:ds_coordinates}. Admitting all epochs for $t>0$ requires $P=0$, since for every nonzero $P$ the early denominator zeros accumulate at $t=0$.

Finally, the Riemannian scalar is $R[\Delta]=2H^2$. Using $R[\omega]=l^{-1}\diff\mathcal S/\diff t$ and Eq.~\eqref{eq:ds_fields}, the Riemann--Cartan scalar becomes
\begin{equation}
    R[\omega]=-\frac{2}{l^2}
    \frac{1+Hl\sin\mathrm{z}(t)\cos\mathrm{z}(t)-\tfrac{P}{2Ht}\sin\mathrm{z}(t)}
         {\cos^2\mathrm{z}(t)} .
    \label{eq:ds_rc_curvature}
\end{equation}
At a dilaton pole with nonzero cosine, both $R[\omega]$ and $T_\mu T^\mu$ remain finite. At a cosine zero with nonzero denominator, the internal radius $l\mathrm{x}$ vanishes whenever an admissible interval reaches $t_n$. Here $\mathrm K^{\paral}$ has a simple pole and $R[\omega]$ has a double pole. Figures~\ref{fig:Polja_RSF} and \ref{fig:Polja_Skalarna_ED} show this behavior at the dotted epoch boundaries.

The exceptional value $P=2(-1)^nHt_n$ makes the denominator and the cosine vanish together. The denominator has a simple zero, and the numerator of Eq.~\eqref{eq:ds_rc_curvature} vanishes to at least second order. We then find
\[
    \lim_{t\to t_n}\mathrm K^{\paral}=0,\qquad
    \lim_{t\to t_n}R[\omega]=H^2-\frac{1}{l^{2}}.
\]
For fixed $P$ this cancellation can occur at most once. To determine which side can reach $t_n$, we take the limit of the left-hand side of Eq.~\eqref{eq:ds_time_bound}. It is $D/(H^2lt_n)$ for $t>t_n$ and $-D/(H^2lt_n)$ for $t<t_n$. A strict inequality in this limit gives an admissible side. Equality is allowed only for $D<0$, since the first change in the ratio on moving away from $t_n$ has the sign of $-D$. The internal radius still vanishes on any admissible side. Under a strict limiting inequality, $\mathrm{x}$ vanishes linearly in $|t-t_n|$. At an admissible equality with $\eta\cos\mathrm{z}(t)<0$, $\theta^2$ tends to zero. At an admissible equality with $\eta\cos\mathrm{z}(t)>0$, $\mathrm{x}\propto|t-t_n|^{4/3}$ and $\theta^2$ diverges.

As in the real scalar field solution of Sec.~\ref{Sec:RSF}, the generic cosine zeros can be interpreted as sudden-like torsion singularities. They occur at finite proper time while the de Sitter scale factor, its derivatives, and the matter stress remain finite. The two-dimensional de Sitter metric extends smoothly through these instants, while collapse of the internal $\mathbb S^3$ makes them singular boundaries of the five-dimensional solution.

We conclude that the expanding de Sitter metric admits every sufficiently late Type-I epoch when $\eta=0$ and $D>0$. For $P\neq0$, the largest denominator zero sets the past cutoff of this sequence, where the internal radius generically diverges. At the generic epoch boundaries the internal sphere collapses and the contorsion and Riemann--Cartan curvature diverge on a regular two-dimensional metric. At the exceptional coincident zero, the curvature remains finite and the internal sphere still collapses.

\subsection{Additional fields on a Minkowski background}\label{sec:Minkowski_fields}

We now examine the additional fields on the Minkowski background $\diff s^2=-\diff\tau^2+\diff r^2$. The metric admits both a spacelike translation $\partial_r$ and a timelike translation $\partial_\tau$ Killing vectors. Choosing the former gives $\Lambda=1$ and fields depending on $\tau$, while the latter gives $\Lambda=-1$ and fields depending on $r$. The arguments of the corresponding solutions in Sec.~\ref{Sec:Full_DR5DCS_Gen_sol_non_vanish_mat} are $\tau/l$ and $r/l$, respectively, with $r$ oriented as in the static solutions. As in the AdS and dS cases, we ask which solutions can cover the full coordinate range. We take $D\neq0$ and $T_{\mathrm K}^{\mu}=0$, and impose $\mathrm{x}>0$ and $\theta^2>0$ on the regular intervals. In all four cases $\phi^{\paral}=\mathrm K^\perp=0$, and Eq.~\eqref{EMT_theta_neq0_sources} gives a constant stress trace $T^\mu{}_\mu=-6k\pi^2D/l^2$. Since the source in Eq.~\eqref{3a1} is nonzero, $\mathcal Z$ cannot vanish on a regular interval. The Riemannian scalar is $R[\Delta]=0$, and we compute $R[\omega]$ from Eq.~\eqref{3a5}.

\begin{figure*}[t]
    \centering
    \begin{subfigure}[b]{0.5\linewidth}
        \centering
        \includegraphics[width=\linewidth]{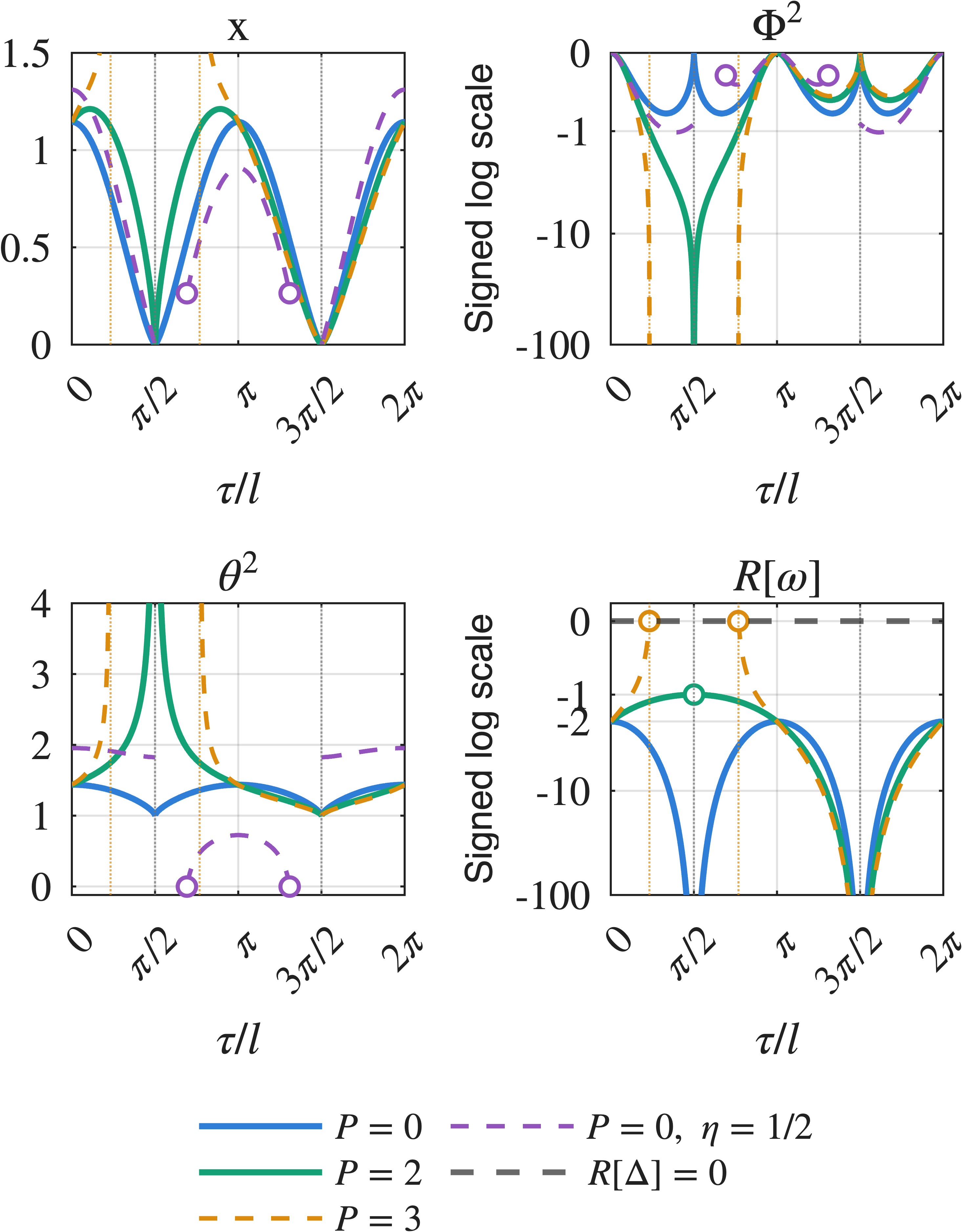}
        \caption{Cosmological Minkowski ($\Lambda=1$)}\label{fig:Minkowski_cosmological}
    \end{subfigure}\hfill
    \begin{subfigure}[b]{0.5\linewidth}
        \centering
        \includegraphics[width=\linewidth]{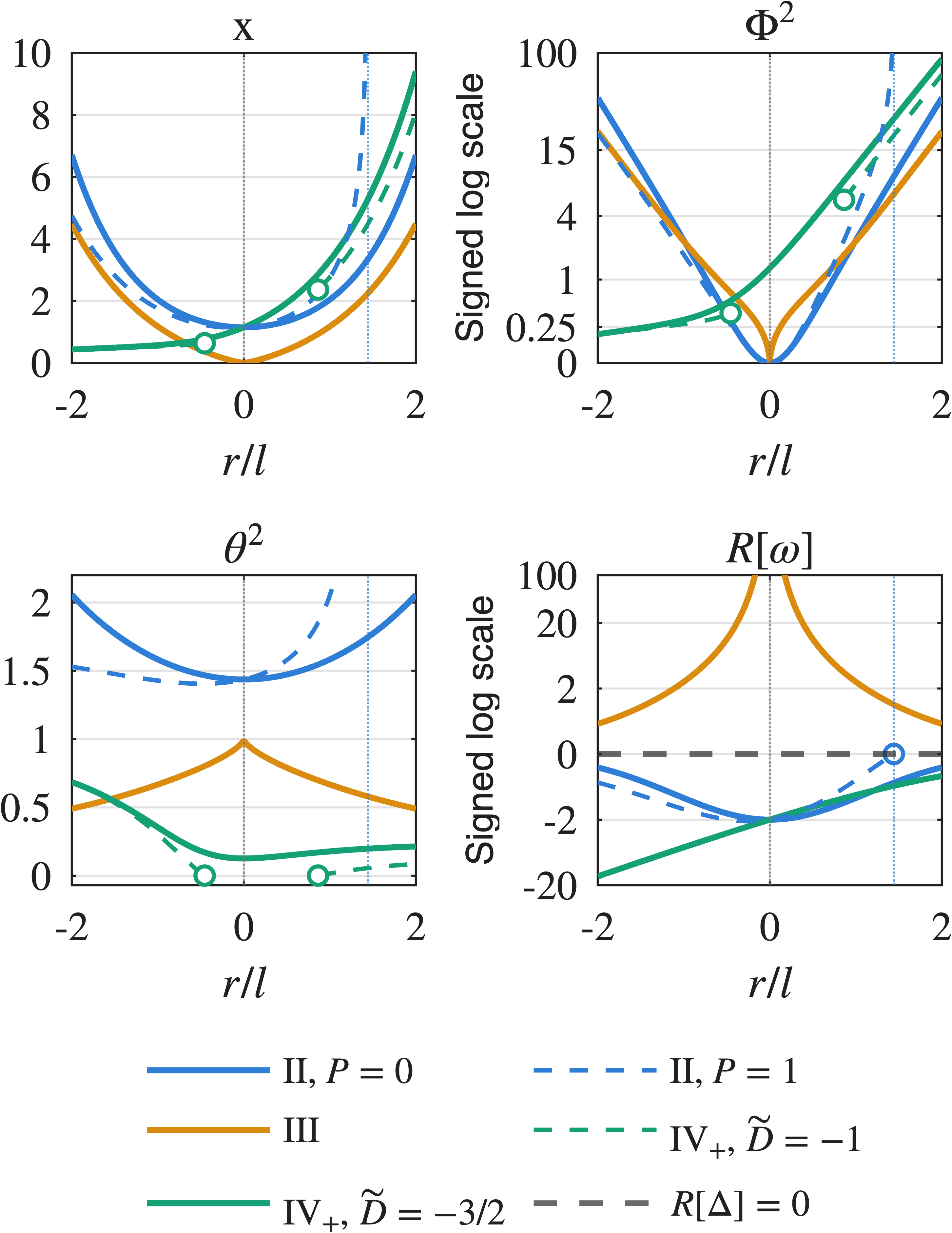}
        \caption{Static Minkowski ($\Lambda=-1$)}\label{fig:Minkowski_static}
    \end{subfigure}
    \caption{Field profiles on the Minkowski background for $D=l=1$. In (a), the green curve has finite $R[\omega]$ at the first collapse of the internal sphere. The dashed orange curves end at dilaton poles, and the dashed violet curve cuts the central epoch short at $\theta^2=0$. In (b), Type-II has bounded curvature on the full line (solid blue) or ends at a dilaton pole (dashed blue). Type-III has a curvature pole at the origin, and the dashed Type-$\mathrm{IV}_{+}$ profile ends at $\theta^2=0$. Thin colored dashes show the admissible portions of cases with additional cutoffs. Gray dotted lines mark the cosine zeros in (a) and the origin in (b). Colored dotted lines mark dilaton poles, and open circles indicate finite one-sided limits. The gray dashed line denotes $R[\Delta]=0$. Coincident curvature profiles are drawn once.}
    \label{fig:Minkowski_profiles}
\end{figure*}

We begin with $\Lambda=1$. The Killing coordinate $r$ is spacelike and the fields take the Type-I form of Eq.~\eqref{EMT_theta_neq0_1_fields}
\begin{equation}
    \begin{aligned}
        &\frac23\left(\frac{\mathrm{x}}{\cos(\tau/l)}\right)^3
        =\eta+\frac{D\cos(\tau/l)}{1-\tfrac P2\sin(\tau/l)},\\
        &\phi^\perp=\mathrm{x}\tan(\tau/l),\quad
        l\mathrm K^{\paral}=\frac{\sin(\tau/l)-P/2}{\cos(\tau/l)},\\
        &\theta^2=1+\frac13\left(\frac{\mathrm{x}}{\cos(\tau/l)}\right)^2
        +\frac{\eta\cos(\tau/l)}{\mathrm{x}} .
    \end{aligned}\label{eq:mink_cos_fields}
\end{equation}
The cosine zeros $\tau_n=(n+\tfrac12)\pi l$ divide the time axis into open epochs, as in Sec.~\ref{sec:dS_fields}. The factor $1-\tfrac P2\sin(\tau/l)$ has a simple zero inside each epoch for $|P|>2$ and a double zero at one of its ends for $|P|=2$. To determine the admissible intervals, we impose $\mathrm{x}>0$ and $\theta^2>0$. Taking the upper sign for $\cos(\tau/l)>0$ and the lower sign for $\cos(\tau/l)<0$, we obtain
\begin{equation}
    \frac{D|\cos(\tau/l)|}{1-\tfrac P2\sin(\tau/l)}>
    \begin{cases}
        \mp\eta,&\pm\eta\ge0,\\
        4\sinh\!\bigl(\tfrac13\operatorname{arsinh}\tfrac{\pm3\eta}{2}\bigr)\mp3\eta,
        &\pm\eta<0.
    \end{cases}\label{eq:mink_cos_bound}
\end{equation}
The first bound ensures $\mathrm{x}>0$, which suffices for $\pm\eta\ge0$. The second follows from the positive root of the cubic in $\mathrm{x}/|\cos(\tau/l)|$ obtained from $\theta^2=0$. Here and in the static cases below, a finite root of a saturated bound gives an endpoint only if it borders an admissible interval.

For $D>0$ and $|P|\le2$, the entire open epoch $\tau_n<\tau<\tau_{n+1}$ is admissible precisely when $\eta\cos(\tau/l)\ge0$. For $\eta\cos(\tau/l)<0$, the second bound fails near an endpoint where $1-\tfrac P2\sin(\tau/l)\neq0$. For $D<0$ and $|P|<2$, a complete epoch requires $\eta\cos(\tau/l)>0$ and $|\eta|>|D|/\sqrt{1-P^2/4}$. The latter bound is strict since the ratio $|\cos(\tau/l)|/[1-\tfrac P2\sin(\tau/l)]$ attains its maximum at $\sin(\tau/l)=P/2$. For $D<0$ at $|P|=2$, the ratio diverges at one endpoint and excludes a complete epoch. For $|P|>2$, the pole inside each epoch leaves only restricted intervals. Thus, the same constants admit every open epoch precisely when $\eta=0$, $D>0$ and $|P|\le2$. Fig.~\ref{fig:Minkowski_cosmological} illustrates both kinds of additional cutoff. Two dilaton poles occur in the $P=3$ solution, whereas in the $(P,\eta)=(0,1/2)$ solution, $\theta^2$ vanishes on either side of $\tau/l=\pi$.
The upper left panel of Fig.~\ref{fig:minkowski_parameter_space} shows the central epoch, for which $\eta\ge0$ and the boundaries $|P|=2$ are included.

For the full connection, the scalar curvature is
\begin{equation}
    R[\omega]=-\frac{2}{l^2}\frac{1-\tfrac P2\sin(\tau/l)}{\cos^2(\tau/l)}.
    \label{eq:mink_cos_curvature}
\end{equation}
If an admissible interval reaches a zero of $1-\tfrac P2\sin(\tau/l)$ at nonzero cosine, both $\mathrm{x}$ and $\theta^2$ diverge, while $R[\omega]$ tends to zero. At a generic cosine zero, the internal sphere collapses as $\mathrm{x}\to0$, $\mathrm K^{\paral}$ has a simple pole, and $R[\omega]$ has a double pole. These are sudden-like torsion singularities at finite proper time, as in Sec.~\ref{sec:dS_fields}. The Minkowski metric and the matter stress remain regular at the ends of these five-dimensional epochs. When $P=2(-1)^n$, the cosine zero at $\tau_n$ coincides with the double zero of $1-\tfrac P2\sin(\tau/l)$. An admissible side then requires $D>0$, and $\mathrm{x}^3\sim3D[(\tau-\tau_n)/l]^2$, $\mathrm K^{\paral}\to0$, and $R[\omega]\to-l^{-2}$. The internal radius still vanishes, while $\theta^2$ and $|\Phi^2|$ diverge. For fixed $P=\pm2$ this cancellation occurs at every other cosine zero. For $P=2$, the green open circle in the curvature panel of Fig.~\ref{fig:Minkowski_cosmological} marks this limit at $\tau/l=\pi/2$.

We now turn to the static case $\Lambda=-1$. We first examine the Type-II solution, for which $\mathrm{x}^2-\Phi^2>0$. From Eq.~\eqref{EMT_theta_neq0_2_fields}, the fields take the form
\begin{equation}
    \begin{aligned}
        &\frac23\left(\frac{\mathrm{x}}{\cosh(r/l)}\right)^3
        =\eta+\frac{D\cosh(r/l)}{1-\tfrac P2\sinh(r/l)},\\
        &\phi^\perp=\mathrm{x}\tanh(r/l),\hspace{1mm} l\mathrm K^{\paral}=\frac{\sinh(r/l)+P/2}{\cosh(r/l)},\\
        &\theta^2=1+\frac13\left(\frac{\mathrm{x}}{\cosh(r/l)}\right)^2
        +\frac{\eta\cosh(r/l)}{\mathrm{x}} .
    \end{aligned}\label{eq:mink_cosh_fields}
\end{equation}
For $P\neq0$, the pole at $r=l\operatorname{arsinh}(2/P)$ divides the spatial line into two open half-lines. If an admissible interval reaches the pole, both $\mathrm{x}$ and $\theta^2$ diverge. As in Sec.~\ref{sec:AdS_fields}, the admissible intervals are determined by the joint positivity bound
\begin{equation}
    \frac{D\cosh(r/l)}{1-\tfrac P2\sinh(r/l)}>
    \begin{cases}
        -\eta,&\eta\ge0,\\
        4\sinh\!\bigl(\tfrac13\operatorname{arsinh}\tfrac{3\eta}{2}\bigr)-3\eta,
        &\eta<0.
    \end{cases}\label{eq:mink_cosh_bound}
\end{equation}
For $P=0$, the minimum of the left-hand side for $D>0$ is $D$ at $r=0$. The entire spatial line is admissible precisely when $D>0$ and this minimum exceeds the right-hand side of Eq.~\eqref{eq:mink_cosh_bound}. For $P\neq0$, the half-line containing $r=0$ is admissible when $D>0$ and the minimum $2D/\sqrt{4+P^2}$, attained at $r=l\operatorname{arsinh}(-P/2)$, exceeds the same bound. On the other half-line the corresponding conditions are $D<0$ and $-2D/|P|$ greater than or equal to the bound. Equality is allowed because the left-hand side only approaches $-2D/|P|$ at spatial infinity. Any additional finite cutoffs follow from saturation of Eq.~\eqref{eq:mink_cosh_bound}. Substitution of Eq.~\eqref{eq:mink_cosh_fields} into Eq.~\eqref{3a5} gives
\[
    R[\omega]=-\frac{2}{l^2}\frac{1-\tfrac P2\sinh(r/l)}{\cosh^2(r/l)}.
\]
Thus the Riemann--Cartan curvature tends to zero at the dilaton pole and at spatial infinity. In particular, it is bounded on the full-line solution with $P=0$. The blue profiles in Fig.~\ref{fig:Minkowski_static} illustrate the full-line case and the pole at $r/l=\operatorname{arsinh}2$ for $P=1$.
In the upper right panel of Fig.~\ref{fig:minkowski_parameter_space}, the finite-radius minimum gives the dashed lower bound, and the vertical segment at $P=0$ gives the full-line solutions.

We next examine the Type-III solution, for which $\mathrm{x}^2-\Phi^2<0$. From Eq.~\eqref{EMT_theta_neq0_3_fields}, the fields take the form
\begin{equation}
    \begin{aligned}
        &\frac23\left(\frac{\mathrm{x}}{\sinh(r/l)}\right)^3
        =\frac{D\sinh(r/l)}{1+\tfrac P2\cosh(r/l)}-\eta,\\
        &\phi^\perp=\mathrm{x}\coth(r/l),\hspace{2mm}l\mathrm K^{\paral}=\frac{\cosh(r/l)+P/2}{\sinh(r/l)},\\
        &\theta^2=1-\frac13\left(\frac{\mathrm{x}}{\sinh(r/l)}\right)^2
        +\frac{\eta\sinh(r/l)}{\mathrm{x}} .
    \end{aligned}\label{eq:mink_sinh_fields}
\end{equation}
The signed $\sinh(r/l)$ requires us to examine the two sides of $r=0$ separately. Taking the upper sign for $r>0$ and the lower sign for $r<0$, we obtain
\begin{equation}
    \begin{aligned}
        &\frac{D|\sinh(r/l)|}{1+\tfrac P2\cosh(r/l)}\mp\eta>0,\\
        &12\left(\frac{D|\sinh(r/l)|}{1+\tfrac P2\cosh(r/l)}\mp\eta\right)>\left(\frac{D|\sinh(r/l)|}{1+\tfrac P2\cosh(r/l)}\mp3\eta\right)^3 .
    \end{aligned}\label{eq:mink_sinh_bound}
\end{equation}
The first inequality ensures $\mathrm{x}>0$ and the second follows by cubing the bound from $\theta^2>0$. The allowed values of $\mathrm{x}/|\sinh(r/l)|$ form a bounded interval, which is nonempty only for $\pm\eta>-2/3$. For $P\ge-2$, the fraction on the left-hand side of Eq.~\eqref{eq:mink_sinh_bound} is monotone in $|r|$ on each interval free of poles. For $P<-2$ each half-line has one stationary point at $|r|=l\operatorname{arcosh}(-P/2)$, where the fraction equals $-2D/\sqrt{P^2-4}$.

For $-2<P<0$, the factor $1+\tfrac P2\cosh(r/l)$ vanishes at $|r|=l\operatorname{arcosh}(-2/P)$. The bounds in Eq.~\eqref{eq:mink_sinh_bound} exclude a neighborhood of this point on both sides. The same reasoning excludes a neighborhood of the origin for $P=-2$ and the large-$|r|$ region for $P=0$. An entire open half-line $r>0$ or $r<0$ is therefore possible only for $P>0$ or $P<-2$. In either case, the fraction tends to zero at $r=0$, giving the central bound $-2/3<\pm\eta\le0$. For $P>0$ we impose the remaining conditions at spatial infinity
\[
    \frac{2D}{P}\mp\eta>0,\qquad
    12\left(\frac{2D}{P}\mp\eta\right)
    \ge\left(\frac{2D}{P}\mp3\eta\right)^3.
\]
The second inequality allows $\theta^2$ to tend to zero at infinity. For $P<-2$, the stationary value $-2D/\sqrt{P^2-4}$ replaces $2D/P$, and both inequalities must be strict because that value is reached at finite $r$. The limiting value at infinity lies between the central and stationary values. Both open half-lines are admissible for the same constants precisely when $\eta=0$ and $0<2D/P\le2\sqrt3$ for $P>0$, or $0<-2D/\sqrt{P^2-4}<2\sqrt3$ for $P<-2$.
This gives the dashed boundary for $P<-2$ and the solid boundary for $P>0$ in the lower left panel of Fig.~\ref{fig:minkowski_parameter_space}.

In this case the curvature is
\[
    R[\omega]=\frac{2}{l^2}\frac{1+\tfrac P2\cosh(r/l)}{\sinh^2(r/l)}.
\]
Whenever an admissible interval approaches $r=0$, the dilaton vanishes and $R[\omega]$ diverges, as shown by the Type-III profiles in Fig.~\ref{fig:Minkowski_static}. At $P=-2$, the curvature has the finite limit $-l^{-2}$ at the origin, which lies outside the admissible intervals. Even when both open half-lines are admissible, the fields have no regular continuation through the center.

In the final case, $\mathrm{x}^2-\Phi^2=0$, the signs label the two Type-$\mathrm{IV}_{\pm}$ solutions of Eq.~\eqref{EMT_theta_neq0_4_fields}. The fields are
\begin{equation}
    \begin{aligned}
        \frac23(\mathrm{x}e^{\mp r/l})^3
        &=\frac{\eta}{P}\left(\tilde D\pm e^{\mp r/l}-\frac P2 e^{\mp2r/l}\right),\\
        \phi^\perp&=\pm\mathrm{x},\qquad l\mathrm K^{\paral}=\pm1-Pe^{\mp r/l},\\
        \theta^2&=1+\frac{\eta}{\mathrm{x}e^{\mp r/l}},\qquad D=\mp\eta P\neq0 .
    \end{aligned}\label{eq:mink_exp_fields}
\end{equation}
The condition $\mathrm{x}e^{\mp r/l}>\max(0,-\eta)$ gives the exact radial bound
\begin{equation}
    \begin{aligned}
        -\frac{\eta}{2}\left(e^{\mp r/l}\mp\frac1P\right)^2
        +\frac{\eta}{P}\left(\tilde D+\frac{1}{2P}\right)
        >\frac23[\max(0,-\eta)]^3 .
    \end{aligned}\label{eq:mink_exp_bound}
\end{equation}
The exponential ranges over the positive real line. To find a finite cutoff, one takes a positive root of the saturated bound and retains the side on which Eq.~\eqref{eq:mink_exp_bound} holds. For $\eta>0$, such an endpoint has $\mathrm{x}\to0$ and $\theta^2\to+\infty$. A positive double root in this case gives a maximum at equality and leaves no admissible interval. For $\eta<0$, an endpoint has $\theta^2\to0$ at positive $\mathrm{x}$. A positive double root then gives a minimum at equality and is excluded, although both adjacent intervals are admissible.

The full spatial line requires $\eta<0$. For $\pm P>0$ the minimum is attained at $e^{\mp r/l}=\pm1/P$, and the full-line bound is
\[
    \frac{\eta}{P}\left(\tilde D+\frac{1}{2P}\right)>\frac23(-\eta)^3 .
\]
For $\pm P<0$, the infimum is approached as $e^{\mp r/l}\to0$, and the condition is $\eta\tilde D/P\ge2(-\eta)^3/3$. The curvature $R[\omega]=\mp2Pe^{\mp r/l}/l^2$ is finite at every finite $r$. On the full-line solution, it diverges at the spatial end where $e^{\mp r/l}\to\infty$, where the dilaton tends to zero and $\theta^2$ tends to one. Both Type-$\mathrm{IV}_{+}$ profiles shown in Fig.~\ref{fig:Minkowski_static} have this curvature throughout their shared domain, with two finite cutoffs at $\theta^2=0$ when $\tilde D=-1$.
The lower right panel of Fig.~\ref{fig:minkowski_parameter_space} shows the strict bound for Type-$\mathrm{IV}_{+}$ with $\eta=-D/P<0$.

We conclude that Type-II with $P=0$ is the only static family that can cover the entire spatial line with bounded $R[\omega]$. Type-$\mathrm{IV}_{\pm}$ can also cover the full line, with unbounded curvature at one spatial end, while the two Type-III half-lines cannot be joined regularly at the origin. Fig.~\ref{fig:Minkowski_static} shows how the constants restrict the spatial range at fixed matter stress. A nonzero $P$ can terminate the Type-II solution at a dilaton pole with finite curvature. In Type-$\mathrm{IV}_{+}$, varying $\tilde D$ can cut out an interval where the axial-torsion bound fails, while the curvature on the admissible intervals is unaffected. In the cosmological case, the same constants can admit every open Type-I epoch, with the internal sphere collapsing between successive epochs. Fig.~\ref{fig:Minkowski_cosmological} shows that this collapse persists even at the exceptional $P=2$ endpoint where $R[\omega]$ is finite. For parameters outside the full-epoch bounds, dilaton poles and zeros of $\theta^2$ can cut an epoch short. The flat metric and the constant matter stress persist even at the finite endpoints where the additional fields become singular.

\subsection{Additional fields on a Schwarzschild background}\label{sec:Schwarzschild_fields}

Lastly, we investigate the behavior of the additional gravitational fields on the radial and temporal components of the standard Schwarzschild metric, for which
\begin{equation}
    \Lambda=-1+\frac{\bar{\mathrm{x}}_{\mathrm H}}{\bar{\mathrm{x}}},
    \qquad \bar{\mathrm{x}}_{\mathrm H}>0 .
    \label{eq:schwarzschild_metric}
\end{equation}
As in the BTZ case of Sec.~\ref{Sec:BTZ_background}, we consider the sourced sector with $D\neq0$, $T_{\mathrm K}^{\mu}=0$, $\theta\neq0$, and $\mathcal Z\neq0$. We require $\mathrm{x}>0$ and $\theta^2>0$ on the open patches. Inside the horizon, $0<\bar{\mathrm{x}}<\bar{\mathrm{x}}_{\mathrm H}$ and the fields take the Type-I form of Eq.~\eqref{EMT_theta_neq0_1_fields}. Outside, $\Lambda<0$ and the sign of $\mathrm{x}^2+\Lambda\phi^{\perp2}$ selects one of the three static families. We next ask when the interior reaches the center, when the exterior extends to infinity, and which fields have common limits at the horizon.

We take the absolute value of the coordinate integral in Eq.~\eqref{z-koordinata} and fix the additive constant by requiring $\mathrm{z}=0$ at the horizon. Hence
\begin{equation}
\begin{aligned}
    \mathrm{z}(\bar{\mathrm{x}})&=\sqrt{\bar{\mathrm{x}}\left|\bar{\mathrm{x}}-\bar{\mathrm{x}}_{\mathrm H}\right|}+\bar{\mathrm{x}}_{\mathrm H}
    \begin{cases}
        \arccos\sqrt{\bar{\mathrm{x}}/\bar{\mathrm{x}}_{\mathrm H}},
            &\Lambda>0,\\
        \operatorname{arcosh}\sqrt{\bar{\mathrm{x}}/\bar{\mathrm{x}}_{\mathrm H}},
            &\Lambda<0 .
    \end{cases}
\end{aligned}
\label{eq:schwarzschild_z}
\end{equation}
The argument of the exterior fields is $-\mathrm{z}(\bar{\mathrm{x}})$, with $\mathrm{z}$ increasing from zero to infinity. In the interior, $\mathrm{z}$ increases toward the center and tends to $\pi\bar{\mathrm{x}}_{\mathrm H}/2$. We use the same interior horizon phases as for the BTZ solution. In both regions, Eq.~\eqref{eq:schwarzschild_z} gives
\[
    \begin{aligned}
    \frac{\diff\sqrt{|\Lambda|}}{\diff\mathrm{z}}
      &=\frac{\bar{\mathrm{x}}_{\mathrm H}}{2\bar{\mathrm{x}}^2},\\
    \mathrm{z}&=2\bar{\mathrm{x}}_{\mathrm H}\sqrt{|\Lambda|}
        \left[1-\frac23\Lambda+O(\Lambda^2)\right]
        \quad (\Lambda\to0^\pm).
    \end{aligned}
\]
In the following, $\mathrm{z}$ always denotes the function in Eq.~\eqref{eq:schwarzschild_z}. To write the fields in a common form in $\bar{\mathrm{x}}$, we use
\[
    \sqrt{\mathrm{sgn}\Lambda}\,\mathrm{z}(\bar{\mathrm{x}})
        =\bar{\mathrm{x}}\sqrt{\Lambda}
        +\bar{\mathrm{x}}_{\mathrm H}\arctan\sqrt{\Lambda}.
\]
The square roots are taken on the principal branch. Thus the argument on the left equals $\mathrm{z}$ in the interior and $i\mathrm{z}$ in the exterior. The resulting field expressions are real on both open patches.

In all cases $\phi^{\paral}=\mathrm K^\perp=0$ and $\Phi^2=-\Lambda\phi^{\perp2}$. The only nonzero source component is $T^{\perp\perp}$ in Eq.~\eqref{EMT_theta_neq0_sources}, with $D$ evaluated on the respective patch. The trace and the two curvatures are
\begin{equation}
\begin{aligned}
    T^\mu{}_\mu&=-\frac{6k\pi^2D}{l^2\sqrt{|\Lambda|}},\quad
    R[\Delta]=\frac{2\bar{\mathrm{x}}_{\mathrm H}}{l^2\bar{\mathrm{x}}^3},\\
    R[\omega]&=-\frac{2}{l^2}\left(1+l\Lambda\mathrm K^{\paral}
                   \frac{\phi^\perp}{\mathrm{x}}\right).
\end{aligned}
\label{eq:schwarzschild_invariants}
\end{equation}
The last relation follows from Eq.~\eqref{3a5}. The Schwarz-schild metric extends through the horizon in Eddington--Finkelstein coordinates, while the stress trace diverges on both sides. The center is a Riemannian curvature singularity. If the exterior extends to infinity, the two-dimensional metric becomes flat and the stress trace tends to $-6k\pi^2D/l^2\neq0$, as in the Minkowski case of preceding subsection. We use the one-sided field limits to compare the two open patches at the horizon.

\begin{figure*}[t]
    \centering
    \includegraphics[width=0.99\linewidth]{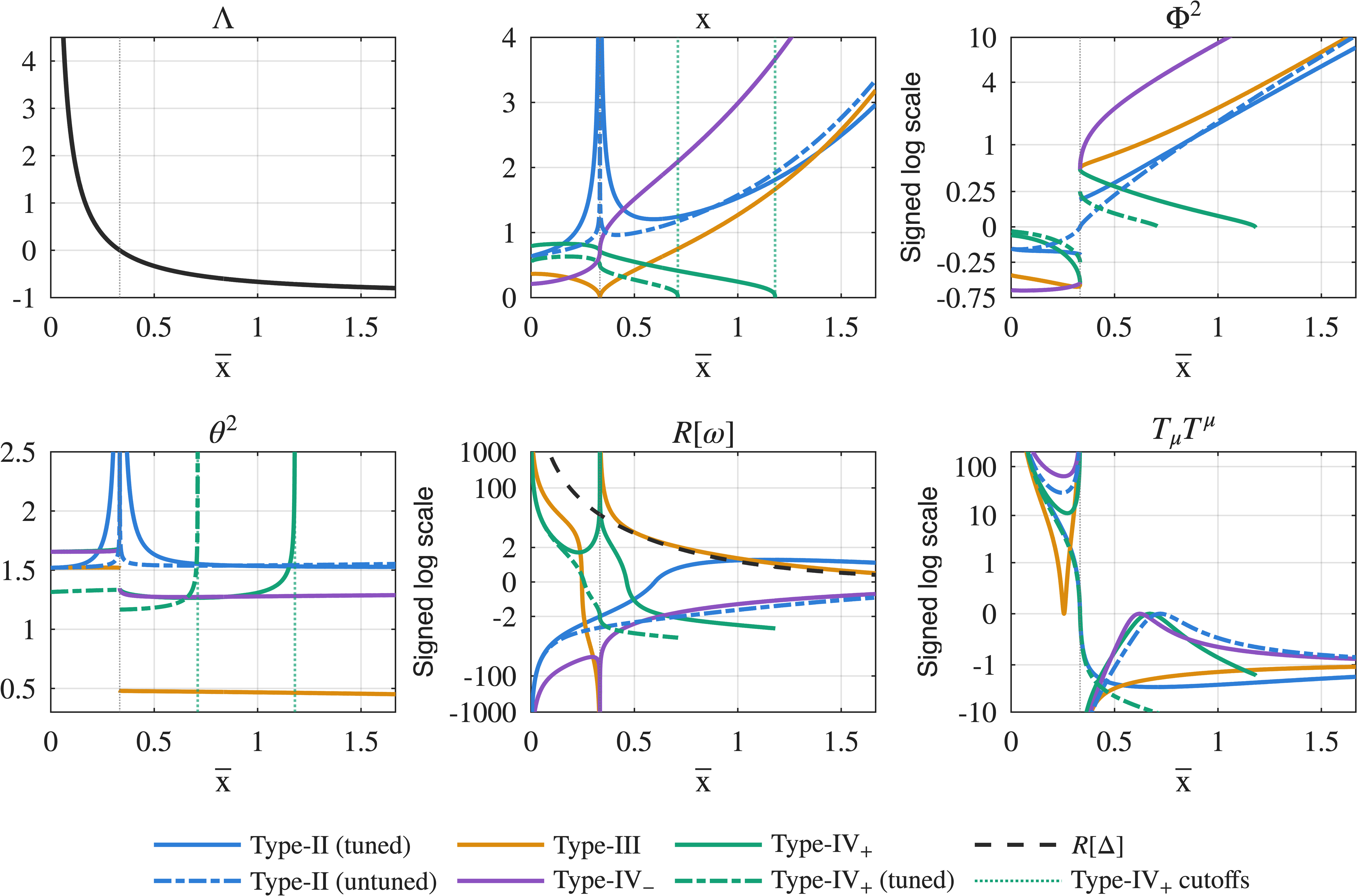}
    \caption{Field profiles on the Schwarzschild background with $l=1$, $\bar{\mathrm{x}}_{\mathrm H}=1/3$, and $|D|=1/8$. The fields follow from Eqs.~\eqref{eq:schwarzschild_12_in}--\eqref{eq:schwarzschild_12_out}, \eqref{eq:schwarzschild_13_in}--\eqref{eq:schwarzschild_13_out}, and \eqref{eq:schwarzschild_14_in_fields}--\eqref{eq:schwarzschild_14_dilaton}. The untuned Type-II, Type-III, and untuned Type-$\mathrm{IV}_{+}$ curves use exterior $P=1/2$. The tuned Type-II and Type-$\mathrm{IV}_{-}$ curves use $P=-3$ and $P=-1/2$, respectively. All have $\eta=1/4$. The tuned Type-$\mathrm{IV}_{+}$ curve uses $P=3/2$ and $\eta=1/12$. The Type-IV curves use $\tilde D=3P/2$. In the tuned Type-II and all Type-IV cases, $D$ is negative outside the horizon and positive inside. The other cases use $D>0$ on both sides. The blue and green dash--dot curves are the untuned Type-II and tuned Type-$\mathrm{IV}_{+}$ solutions, respectively. The gray dotted line marks the horizon, where $\mathrm{x}$ diverges for Type-II, vanishes for Type-III, and is finite and continuous for Type-IV. The green dotted lines in the $\mathrm{x}$ and $\theta^2$ panels mark the Type-$\mathrm{IV}_{+}$ cutoffs at $\bar{\mathrm{x}}\simeq0.71046$ (tuned) and $1.18034$ (untuned), where $\mathrm{x}\to0$ and $\theta^2$ diverges. The gray dashed curve is $R[\Delta]$ from Eq.~\eqref{eq:schwarzschild_invariants}.}
    \label{fig:Schwarzschild_matchings}
\end{figure*}

We begin by examining the Type-II exterior of Eq.~\eqref{EMT_theta_neq0_2_fields}. Taking $-\mathrm{z}(\bar{\mathrm{x}})$ as the argument in both regions and choosing the same $(\eta,D,P)$ on the two patches, we obtain the common dilaton expression
\begin{equation}
    \frac{2\mathrm{x}^3}{3\cos^3(\sqrt{\mathrm{sgn}\Lambda}\,\mathrm{z})}
    =\eta+\frac{2D\sqrt{\mathrm{sgn}\Lambda}\,\cos(\sqrt{\mathrm{sgn}\Lambda}\,\mathrm{z})}
                {2\sqrt{\Lambda}+P\sin(\sqrt{\mathrm{sgn}\Lambda}\,\mathrm{z})}.
\label{eq:schwarzschild_12_in}
\end{equation}
Whereas, the remaining fields are expressed as follows
\begin{equation}
\begin{aligned}
    \frac{\phi^\perp}{\mathrm{x}}&=-\frac{\tan(\sqrt{\mathrm{sgn}\Lambda}\,\mathrm{z})}{\sqrt{\Lambda}},\\
    l\Lambda\mathrm K^{\paral}
        &=-\frac{\bar{\mathrm{x}}_{\mathrm H}}{2\bar{\mathrm{x}}^2}
          +\Lambda\frac{\phi^\perp}{\mathrm{x}}
          -\frac{P}{2\cos(\sqrt{\mathrm{sgn}\Lambda}\,\mathrm{z})},\\
    \theta^2&=1+\frac{\mathrm{x}^2-\Phi^2}{3}
          +\frac{\eta\cos(\sqrt{\mathrm{sgn}\Lambda}\,\mathrm{z})}{\mathrm{x}} .
\end{aligned}
\label{eq:schwarzschild_12_out}
\end{equation}
To determine when both open patches are admissible in full, we impose $\mathrm{x}>0$ and $\theta^2>0$ in Eqs.~\eqref{eq:schwarzschild_12_in} and \eqref{eq:schwarzschild_12_out}. For a common $(\eta,D,P)$, the exact conditions are
\begin{equation}
    0<\bar{\mathrm{x}}_{\mathrm H}\leq1,\qquad
    P\geq0,\qquad D>0,\qquad \eta\geq0 .
    \label{eq:schwarzschild_12_bounds}
\end{equation}
The radius bound ensures $\cos\mathrm{z}>0$ throughout the interior, and the central limit requires $\eta\geq0$. Since $2\sqrt{-\Lambda}/\sinh\mathrm{z}$ decreases strictly from $1/\bar{\mathrm{x}}_{\mathrm H}$ to zero, the exterior denominator has one zero for $-1/\bar{\mathrm{x}}_{\mathrm H}<P<0$. For $P<-1/\bar{\mathrm{x}}_{\mathrm H}$, the interior denominator changes sign. The case $P=-1/\bar{\mathrm{x}}_{\mathrm H}$ is treated below. For $P\geq0$, both denominators are positive, and positivity near the horizon requires $D>0$. These bounds also ensure $\theta^2>0$ on both patches.

If $1+\bar{\mathrm{x}}_{\mathrm H}P\neq0$, the dilaton can be positive near the horizon only if $D/(1+\bar{\mathrm{x}}_{\mathrm H}P)>0$. Using Eq.~\eqref{eq:schwarzschild_z}, we obtain
\begin{equation}
\begin{aligned}
    \mathrm{x}^3&\sim\frac{3D}{2(1+\bar{\mathrm{x}}_{\mathrm H}P)\sqrt{|\Lambda|}},\hspace{2mm}\theta^2\sim\frac{\mathrm{x}^2}{3},\\
    \frac{\phi^\perp}{\mathrm{x}}&\to-2\bar{\mathrm{x}}_{\mathrm H},\hspace{2mm}\Phi^2=O(|\Lambda|^{2/3}),\\
    2l\Lambda\mathrm K^{\paral}&\to-P-\frac{1}{\bar{\mathrm{x}}_{\mathrm H}},\hspace{2mm}R[\omega]\to-\frac{2}{l^2}(2+\bar{\mathrm{x}}_{\mathrm H}P).
\end{aligned}
\label{eq:schwarzschild_12_horizon}
\end{equation}
As in the BTZ case, $\Phi^2$ tends to zero from both sides and its radial derivative diverges. The internal sphere grows without bound as $\mathrm{x}\propto|\Lambda|^{-1/6}$, and $\theta^2$ diverges even though $R[\omega]$ has the same finite limit on the two patches. The contorsion norm $\Lambda\mathrm K^{\paral2}$ diverges at the horizon.

The Schwarzschild solution also admits a special tuning at $P=-1/\bar{\mathrm{x}}_{\mathrm H}$. The first-order terms in the dilaton denominators then cancel and their leading terms are
\begin{equation}
\begin{aligned}
    \sqrt{\Lambda}-\frac{\sin\mathrm{z}}{2\bar{\mathrm{x}}_{\mathrm H}}
        &\sim \frac23(1+\bar{\mathrm{x}}_{\mathrm H}^2)\Lambda^{3/2},\\
    \sqrt{-\Lambda}-\frac{\sinh\mathrm{z}}{2\bar{\mathrm{x}}_{\mathrm H}}
        &\sim -\frac23(1+\bar{\mathrm{x}}_{\mathrm H}^2)(-\Lambda)^{3/2}.
\end{aligned}
\label{eq:schwarzschild_12_tuned}
\end{equation}
Since $\sqrt{\Lambda}>\mathrm{z}/(2\bar{\mathrm{x}}_{\mathrm H})$ inside and $\sqrt{-\Lambda}<\mathrm{z}/(2\bar{\mathrm{x}}_{\mathrm H})$ outside, the tuned denominators have opposite signs. They are positive throughout the open interior with $0<\bar{\mathrm{x}}_{\mathrm H}\leq1$ and negative throughout the exterior. The corresponding BTZ tuning in Eq.~\eqref{eq:12-all} forces $D=0$. In the Schwarzschild case the interior requires $D>0$ and the exterior $D<0$. Choosing $D=\mathrm{sgn}(\Lambda)|D|$ in Eqs.~\eqref{eq:schwarzschild_12_in} and \eqref{eq:schwarzschild_12_out} and a common $\eta\geq0$ gives two full open patches with
\begin{equation}
\begin{aligned}
    \sqrt{|\Lambda|}\,\mathrm{x}
        &\to \left[\frac{9|D|}{4(1+\bar{\mathrm{x}}_{\mathrm H}^2)}\right]^{1/3},\hspace{2mm}\theta^2\sim\frac{\mathrm{x}^2}{3},\\
    l\mathrm K^{\paral}
        &\to-\bar{\mathrm{x}}_{\mathrm H}
          -\frac1{\bar{\mathrm{x}}_{\mathrm H}},\hspace{2mm}R[\omega]\to-\frac2{l^2},
\end{aligned}
\label{eq:schwarzschild_12_tuned_limits}
\end{equation}
at the horizon. The coefficient of $T^{\perp\perp}$ multiplying $|\Lambda|^{-3/2}$ is common to the two patches. The stress trace changes sign. Moreover,
\begin{equation}
    \lim_{\Lambda\to0^\pm}\Phi^2
    =\mp4\bar{\mathrm{x}}_{\mathrm H}^2
       \left[\frac{9|D|}{4(1+\bar{\mathrm{x}}_{\mathrm H}^2)}\right]^{2/3},
    \label{eq:schwarzschild_12_tuned_jump}
\end{equation}
Thus the dilaton diverges more strongly, as $|\Lambda|^{-1/2}$, and $\Phi^2$ has a finite jump. The contorsion norm now tends to zero and $R[\omega]$ has a common finite limit. The two blue profiles in Fig.~\ref{fig:Schwarzschild_matchings} illustrate the change in the one-sided limits of $\Phi^2$ and $T_\mu T^\mu$.

\begin{figure}[htbp]
    \centering
    \includegraphics[width=\columnwidth]{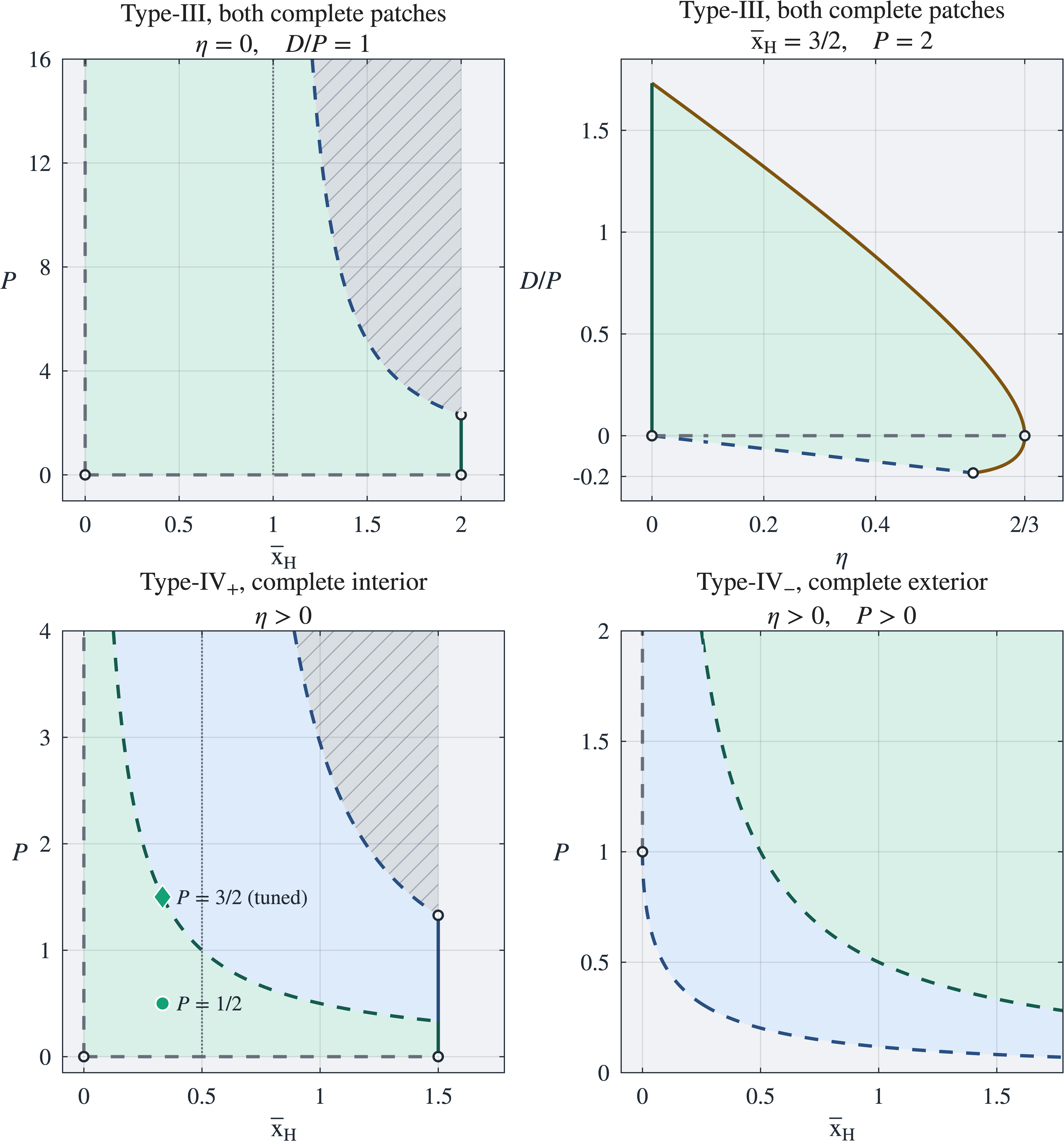}
    \caption{Parameter space of the Schwarzschild solutions. In the upper row, green admits both complete open patches for Type-III. The left panel fixes $\eta=0$ and $D/P=1$. The right panel fixes $\bar{\mathrm{x}}_{\mathrm H}=3/2$ and $P=2$. The dashed blue curve there comes from the interior dilaton bound in Eq.~\eqref{eq:schwarzschild_13_in_bound}, the solid gold curves give saturation of the exterior torsion bound in Eq.~\eqref{eq:schwarzschild_13_out_bound}, and the dashed gray horizontal line excludes $D=0$. The lower panels show the complete Type-$\mathrm{IV}_{+}$ interior and Type-$\mathrm{IV}_{-}$ exterior for $\eta>0$. The dashed green bounds require a positive dilaton on both sides near the horizon in the second convention. Green admits both matching conventions and blue admits the first convention only. The circle and diamond mark the $P=1/2$ and tuned $P=3/2$ profiles of Fig.~\ref{fig:Schwarzschild_matchings}. The dotted vertical guides mark the radii above which the interior phase enters the range that permits poles. The hatched regions mark parameters with an interior denominator zero. The gray regions fail the indicated bounds. Solid bounds allow equality. Dashed bounds and open circles are excluded.}
    \label{fig:schwarzschild_parameter_space}
\end{figure}

We next consider the Type-III exterior of Eq.~\eqref{EMT_theta_neq0_3_fields}. The interior phase is $\pi/2-\mathrm{z}(\bar{\mathrm{x}})$. Taking $(\eta,D,P)$ in the exterior, the corresponding interior parameters are $(\eta,D,-P)$. The common expression for the dilaton is
\begin{equation}
    \frac{2(\sqrt{\mathrm{sgn}\Lambda}\,\mathrm{x})^3}
         {3\sin^3(\sqrt{\mathrm{sgn}\Lambda}\,\mathrm{z})}
    =\eta+\frac{D\sin(\sqrt{\mathrm{sgn}\Lambda}\,\mathrm{z})/\sqrt{\mathrm{sgn}\Lambda}}
                {\sqrt{|\Lambda|}+\tfrac P2\cos(\sqrt{\mathrm{sgn}\Lambda}\,\mathrm{z})} .
\label{eq:schwarzschild_13_in}
\end{equation}
The remaining fields also take a common form
\begin{equation}
\begin{aligned}
    \frac{\phi^\perp}{\mathrm{x}}&=\frac{\cot(\sqrt{\mathrm{sgn}\Lambda}\,\mathrm{z})}{\sqrt{\Lambda}},\\
    l\Lambda\mathrm K^{\paral}
        &=-\frac{\bar{\mathrm{x}}_{\mathrm H}}{2\bar{\mathrm{x}}^2}
          +\Lambda\frac{\phi^\perp}{\mathrm{x}}
          +\frac{P\sqrt{\mathrm{sgn}\Lambda}}{2\sin(\sqrt{\mathrm{sgn}\Lambda}\,\mathrm{z})},\\
    \theta^2&=1+\frac{\mathrm{x}^2-\Phi^2}{3}
          +\frac{\eta\sqrt{\mathrm{sgn}\Lambda}\,\sin(\sqrt{\mathrm{sgn}\Lambda}\,\mathrm{z})}{\mathrm{x}} .
\end{aligned}
\label{eq:schwarzschild_13_out}
\end{equation}
The combination $\mathrm{x}^2+\Lambda\phi^{\perp2}$ changes sign across the horizon. The interior requires $\sin\mathrm{z}>0$ on the whole open patch, which gives $\bar{\mathrm{x}}_{\mathrm H}\leq 2$. For $P<0$, the interior denominator changes sign between the horizon and the center. For $P=0$, the exterior ratio $\sinh\mathrm{z}/\sqrt{-\Lambda}$ is unbounded at infinity. For $D<0$ the dilaton positivity fails there, while for $D>0$ the negative quadratic term in $\theta^2$ eventually dominates. The complete pair therefore requires
\begin{equation}
    0<\bar{\mathrm{x}}_{\mathrm H}\leq 2,\quad
    P>0,\quad 0\leq\eta<\frac23,\quad D\neq0 ,
    \label{eq:schwarzschild_13_bounds}
\end{equation}
together with the following two bounds. In the interior one must have
\begin{equation}
\begin{aligned}
    m=\min_{0<\bar{\mathrm{x}}<\bar{\mathrm{x}}_{\mathrm H}}
       \frac{\sqrt{\Lambda}+\tfrac P2\cos\mathrm{z}}{\sin\mathrm{z}} &>0,\quad
    D >-\eta m.
\end{aligned}
\label{eq:schwarzschild_13_in_bound}
\end{equation}
The ratio diverges positively at both ends of the interior, and $\eta\geq0$ ensures that positivity of the dilaton also gives $\theta^2>0$. Its minimum is attained at the unique root of
\begin{equation}
    \frac{\bar{\mathrm{x}}_{\mathrm H}}{2\bar{\mathrm{x}}^2}\sin\mathrm{z}
      -\sqrt{\Lambda}\cos\mathrm{z}=\frac P2 .
    \label{eq:schwarzschild_13_stationary}
\end{equation}
The left-hand side has a strictly positive derivative with respect to $\mathrm{z}$ everywhere. Consequently, the minimum in Eq.~\eqref{eq:schwarzschild_13_in_bound} occurs at a finite radius, and both inequalities are strict at that point. If $\bar{\mathrm{x}}_{\mathrm H}\leq1$, the first inequality is automatically satisfied. If $1<\bar{\mathrm{x}}_{\mathrm H}\leq2$, the region where $\cos\mathrm{z}<0$ matters. The exterior bounds are therefore
\begin{equation}
    \begin{aligned}
        \eta+\frac{2D}{P}&>0,\hspace{2mm}
        \left[\frac32\left(\eta+\frac{2D}{P}\right)\right]^{1/3}
            \geq\frac{3\eta}{2}+\frac DP .
    \end{aligned}
    \label{eq:schwarzschild_13_out_bound}
\end{equation}
The ratio $\sinh\mathrm{z}/(\sqrt{-\Lambda}+\tfrac P2\cosh\mathrm{z})$ increases strictly from zero to $2/P$ by concavity of $\sqrt{-\Lambda}$. The cubic bound from $\theta^2>0$ requires $\eta<2/3$, and $\eta=0$ requires $D>0$ near the horizon. A zero limiting dilaton ratio at infinity violates the second inequality in Eq.~\eqref{eq:schwarzschild_13_out_bound} for $\eta>0$ and forces $D=0$ for $\eta=0$. Thus the first inequality is strict, while the second can be saturated at infinity.
In the upper left panel of Fig.~\ref{fig:schwarzschild_parameter_space}, the hatched region begins where $m$, defined in Eq.~\eqref{eq:schwarzschild_13_in_bound}, vanishes. The upper right panel compares the strict interior bound on $D$ with the exterior bounds set at infinity.

For $P\ne0$ and $0<\eta<2/3$, the dilaton vanishes as $\mathrm{x}\propto\sqrt{|\Lambda|}$ on both sides. The remaining horizon limits are
\begin{equation}
    \lim_{\Lambda\to0^\pm}\Phi^2=\mp(3\eta/2)^{\frac23},\hspace{1mm}\lim_{\Lambda\to0^\pm}\theta^2=1\pm(3\eta/2)^{\frac23}.
\label{eq:schwarzschild_13_horizon}
\end{equation}
For $\eta=0$, a positive pair adjoining the horizon requires $D/P>0$, and the full open patches impose $D/P\leq\sqrt3$ and the interior conditions in Eq.~\eqref{eq:schwarzschild_13_in_bound}. In this case $\mathrm{x}\propto|\Lambda|^{2/3}$, $\Phi^2\to0$, and $\theta^2\to1$ from both sides. More generally, for $P\ne0$ the magnitude of the torsion invariant $T_{\mu}T^{\mu}$ diverges as $|\Lambda|^{-2}$ and
\begin{equation}
    R[\omega]\sim\mp\frac{P}{4l^2\bar{\mathrm{x}}_{\mathrm H}^2|\Lambda|^{3/2}}
        \qquad(\Lambda\to0^\pm).
    \label{eq:schwarzschild_13_curvature}
\end{equation}
The orange curvature profile in Fig.~\ref{fig:Schwarzschild_matchings} shows the two divergences with opposite signs. For $P=0$, two admissible neighborhoods can still adjoin the horizon. They require $\eta+2\bar{\mathrm{x}}_{\mathrm H}D>0$, and the ratios $\mathrm{x}/\sin\mathrm{z}$ and $\mathrm{x}/\sinh\mathrm{z}$ tend to $[3(\eta+2\bar{\mathrm{x}}_{\mathrm H}D)/2]^{1/3}$. The dilaton vanishes on both sides, and the two limits of $\Phi^2$ are opposite and nonzero. The strict condition for $\theta^2>0$ on the two open neighborhoods reduces to
\begin{equation}
    \left|
    \frac13\left[\frac32(\eta+2\bar{\mathrm{x}}_{\mathrm H}D)\right]^{2/3}
    +\frac{\eta}{\left[\frac32(\eta+2\bar{\mathrm{x}}_{\mathrm H}D)\right]^{1/3}}
    \right|<1 .
    \label{eq:schwarzschild_13_pzero_bound}
\end{equation}
The ratios approach their common limit from opposite directions because $\sin\mathrm{z}/\sqrt{\Lambda}$ and $\sinh\mathrm{z}/\sqrt{-\Lambda}$ give opposite corrections of order $|\Lambda|$. At equality in Eq.~\eqref{eq:schwarzschild_13_pzero_bound}, the correction to the vanishing $\theta^2$ limit is negative on the corresponding side and proportional to $D^2$. At $\eta+2\bar{\mathrm{x}}_{\mathrm H}D=0$ the first nonzero terms in the two dilaton brackets have opposite signs. The two $\theta^2$ limits coincide when $\eta=-2\bar{\mathrm{x}}_{\mathrm H}D/3$ and $D>0$. The contorsion and curvature limits for $P=0$ are
\begin{equation}
    l\mathrm K^{\paral}\to-\frac23
        \left(\bar{\mathrm{x}}_{\mathrm H}+\frac1{\bar{\mathrm{x}}_{\mathrm H}}\right),\hspace{0.5mm}
    R[\omega]\to\frac{2}{3l^2}
        \left(\frac1{\bar{\mathrm{x}}_{\mathrm H}^2}-2\right).
\label{eq:schwarzschild_13_pzero}
\end{equation}

In the final case, the exterior is described by the Type-$\mathrm{IV}_{\pm}$ solution in Eq.~\eqref{EMT_theta_neq0_4_fields}. As for the BTZ background, the two signs select different interior phases
\begin{equation}
    \begin{cases}
        \pi/4-\mathrm{z}(\bar{\mathrm{x}}), & \text{Type-$\mathrm{IV}_{+}$ exterior},\\
        -\pi/4-\mathrm{z}(\bar{\mathrm{x}}), & \text{Type-$\mathrm{IV}_{-}$ exterior}.
    \end{cases}
    \label{eq:schwarzschild_14_phases}
\end{equation}
As in the BTZ case, the interior parameters for $\eta$ and $P$ are $\sqrt2\,\eta$ and $-\sqrt2\,P$, where $\eta$ and $P$ denote the exterior values. On both patches, the vector field, the contorsion and the axial torsion are given by
\begin{equation}
\begin{aligned}
    \frac{\phi^\perp}{\mathrm{x}}
        &=\pm\frac{\operatorname{Re}[(1+i)e^{\pm i\sqrt{\mathrm{sgn}\Lambda}\,\mathrm{z}}]}
                  {\sqrt{|\Lambda|}\,\operatorname{Re}[(1-i)e^{\pm i\sqrt{\mathrm{sgn}\Lambda}\,\mathrm{z}}]},\\
    l\Lambda\mathrm K^{\paral}
        &=-\frac{\bar{\mathrm{x}}_{\mathrm H}}{2\bar{\mathrm{x}}^2}
          +\Lambda\frac{\phi^\perp}{\mathrm{x}}
          +\frac{P}{\operatorname{Re}[(1-i)e^{\pm i\sqrt{\mathrm{sgn}\Lambda}\,\mathrm{z}}]},\\
          \theta^2&=1+\frac{\mathrm{x}^2-\Phi^2}{3}
        +\frac{\eta}{\mathrm{x}}\operatorname{Re}[(1-i)e^{\pm i\sqrt{\mathrm{sgn}\Lambda}\,\mathrm{z}}].
\end{aligned}
\label{eq:schwarzschild_14_in_fields}
\end{equation}

The exterior source has $D=\mp\eta P$ and $\eta P\neq0$. Matching the coefficient of $|\Lambda|^{-3/2}$ in $T^{\perp\perp}$ gives $D=\pm\eta P$ in the interior, so the stress trace changes sign across the horizon. Continuity of $\mathrm{x}$ then fixes $\tilde D=3P/2$, and we obtain
\begin{align}
    &\frac23\left(\frac{\mathrm{x}}{\cos\mathrm{z}\pm\sin\mathrm{z}}\right)^3
        =\eta\frac{\sqrt{\Lambda}\pm P\cos\mathrm{z}}
               {2\sqrt{\Lambda}+P(\pm\cos\mathrm{z}-\sin\mathrm{z})},\nonumber\\
    &\frac23\left(\mathrm{x}e^{\pm\mathrm{z}}\right)^3
        =\eta\left[\frac32\pm\frac{\sqrt{-\Lambda}}{P}e^{\pm\mathrm{z}}
                         -\frac12e^{\pm2\mathrm{z}}\right].\label{eq:schwarzschild_14_dilaton}
\end{align}
The first line applies to $\Lambda>0$ and the second to $\Lambda<0$. Both sides have the same dilaton limit,
\begin{equation}
    \lim_{\bar{\mathrm{x}}\to\bar{\mathrm{x}}_{\mathrm H}^{\pm}}\mathrm{x}^3
        =\frac32\eta.
    \label{eq:schwarzschild_14_dilaton_limit}
\end{equation}
Therefore, $\eta>0$ is necessary for a positive solution bordering the horizon.. The remaining scalar limits give
\begin{equation}
\begin{aligned}
    \lim_{\Lambda\to0^\pm}\Phi^2&=\mp(3\eta/2)^{2/3},\\
    \lim_{\Lambda\to0^+}\theta^2-\lim_{\Lambda\to0^-}\theta^2
        &=\frac23(3\eta/2)^{2/3}.
\end{aligned}
\label{eq:schwarzschild_14_jumps}
\end{equation}
The dilaton therefore remains continuous, whereas $\Phi^2$ and $\theta^2$ exhibit finite jumps for either sign, just as in the BTZ solution.

One may also use the same signed $D=\mp\eta P$ on both patches in Eq.~\eqref{EMT_theta_neq0_sources}, as in the alternative BTZ matching. Equality of the one-sided dilaton limits then fixes $\tilde D=P/2$, giving
\begin{equation}
\begin{gathered}
    \frac23\left(\frac{\mathrm{x}}{\cos\mathrm{z}\pm\sin\mathrm{z}}\right)^3
        =\eta\frac{\sqrt{\Lambda}-P\sin\mathrm{z}}
               {2\sqrt{\Lambda}+P(\pm\cos\mathrm{z}-\sin\mathrm{z})},
        \\[3pt]
    \frac23\left(\mathrm{x}e^{\pm\mathrm{z}}\right)^3
        =\eta\left[\frac12\pm\frac{\sqrt{-\Lambda}}{P}e^{\pm\mathrm{z}}
                         -\frac12e^{\pm2\mathrm{z}}\right].
\end{gathered}
\label{eq:schwarzschild_14_alt}
\end{equation}
The first line again applies to $\Lambda>0$ and the second to $\Lambda<0$. On a positive pair adjoining the horizon, $\mathrm{x}\to0$. Positivity of the exterior $\theta^2$ then requires $\eta>0$. For $P\neq1/(2\bar{\mathrm{x}}_{\mathrm H})$ the leading term is
\begin{equation}
    \mathrm{x}^3\sim\frac{3\eta}2
        \left[\pm\left(\frac{1}{2\bar{\mathrm{x}}_{\mathrm H}P}-1\right)\right]
        \mathrm{z}.
    \label{eq:schwarzschild_14_alt_scaling}
\end{equation}
Its coefficient must be positive. For the upper sign this requires $0<P<1/(2\bar{\mathrm{x}}_{\mathrm H})$, while for the lower sign it requires either $P<0$ or $P>1/(2\bar{\mathrm{x}}_{\mathrm H})$. On either positive pair, $\Phi^2\to0$ and $\theta^2\to+\infty$ from both sides. We treat the exceptional vanishing coefficient below.

We first examine the upper sign. The term $-e^{2\mathrm{z}}/2$ makes the exterior finite in both matching conventions. Under Eq.~\eqref{eq:schwarzschild_14_dilaton}, the exterior region near the horizon ends at the sole positive root of
\begin{equation}
    \frac{e^{\mathrm{z}}-3e^{-\mathrm{z}}}{2}
        =\frac{\sqrt{-\Lambda}}{P}.
    \label{eq:schwarzschild_14_upper_cutoff}
\end{equation}
For $P>0$, the ratio of the left-hand side to $\sqrt{-\Lambda}$ increases strictly beyond $\mathrm{z}=\tfrac12\ln 3$. For $P<0$, the two sides have opposite monotonicities and meet before this point. Under Eq.~\eqref{eq:schwarzschild_14_alt}, the range $0<P<1/(2\bar{\mathrm{x}}_{\mathrm H})$ gives a unique cutoff at $\sqrt{-\Lambda}=P\sinh\mathrm{z}$. At either cutoff $\mathrm{x}\to0$ and $\theta^2\to+\infty$, while the contorsion and $R[\omega]$ remain finite. For the first matching convention, the two green dotted lines in Fig.~\ref{fig:Schwarzschild_matchings} show how the cutoff moves closer to the horizon in the tuned case.

The cosine of the upper-sign interior phase first vanishes at $\mathrm{z}=3\pi/4$. A complete interior therefore requires $0<\bar{\mathrm{x}}_{\mathrm H}\leq3/2$ and $P>0$. Under Eq.~\eqref{eq:schwarzschild_14_dilaton}, positivity of the denominator also requires
\[
    P<\min_{\pi/4<\mathrm{z}<\pi\bar{\mathrm{x}}_{\mathrm H}/2}
       \frac{2\sqrt{\Lambda}}{\sin\mathrm{z}-\cos\mathrm{z}}
    \qquad
    \left(\tfrac12<\bar{\mathrm{x}}_{\mathrm H}\leq\tfrac32\right).
\]
The ratio diverges at both ends, so its minimum is attained in the interior and the bound is strict. For $\bar{\mathrm{x}}_{\mathrm H}\leq1/2$ there is no upper bound on $P$ from the interior. Under Eq.~\eqref{eq:schwarzschild_14_alt}, the exterior range $0<P<1/(2\bar{\mathrm{x}}_{\mathrm H})$ already ensures positivity of the interior numerator and denominator.
In the lower left panel of Fig.~\ref{fig:schwarzschild_parameter_space}, the dashed blue curve gives the first bound, and the dashed green curve gives the additional horizon condition for the second convention.

For the lower sign, the cosine of the interior phase first vanishes at $\mathrm{z}=\pi/4$. Both open patches are admissible in full under either matching convention precisely when
\begin{equation}
    0<\bar{\mathrm{x}}_{\mathrm H}\leq\frac12,\qquad
    \eta>0,\qquad P<0 .
    \label{eq:schwarzschild_14_lower_bounds}
\end{equation}
For $P<0$ the dilaton brackets are positive on both patches. For $P>0$ the interior denominator changes sign on a candidate complete interior. In the first convention this zero gives a dilaton pole in Eq.~\eqref{eq:schwarzschild_14_dilaton}. The exterior can still extend to infinity.
Under Eq.~\eqref{eq:schwarzschild_14_dilaton}, its positivity condition is
\[
    P>\frac{2\sqrt{-\Lambda}}{3e^{\mathrm{z}}-e^{-\mathrm{z}}}.
\]
The right-hand side vanishes at both ends and has a unique interior maximum. The entire exterior requires $P$ strictly above this maximum. At equality the horizon patch ends at a double root, and below it at the first simple root. Under Eq.~\eqref{eq:schwarzschild_14_alt}, the full exterior admits an adjoining interior interval with $\mathrm{x}>0$ for $P>1/(2\bar{\mathrm{x}}_{\mathrm H})$. For $0<\bar{\mathrm{x}}_{\mathrm H}\leq1/2$, the corresponding interior ends at $\sqrt{\Lambda}=P\sin\mathrm{z}$ before the denominator vanishes. At this cutoff $\mathrm{x}\to0$, $\theta^2\to+\infty$, and $R[\omega]$ stays finite.
The lower right panel of Fig.~\ref{fig:schwarzschild_parameter_space} shows the two exterior thresholds for $P>0$.

For either sign and either matching convention,
\begin{equation}
    l\Lambda\mathrm K^{\paral}\longrightarrow
        P-\frac{1}{2\bar{\mathrm{x}}_{\mathrm H}}.
    \label{eq:schwarzschild_14_kh}
\end{equation}
Generically the magnitude of the contorsion norm diverges as $|\Lambda|^{-1}$, and $R[\omega]$ has the same leading divergence of order $|\Lambda|^{-1/2}$ on both sides. At $P=1/(2\bar{\mathrm{x}}_{\mathrm H})$, the common limits are
\begin{equation}
    l\mathrm K^{\paral}\longrightarrow
        -\bar{\mathrm{x}}_{\mathrm H}-\frac{1}{\bar{\mathrm{x}}_{\mathrm H}},
    \qquad R[\omega]\longrightarrow-\frac{2}{l^2}.
    \label{eq:schwarzschild_14_tuned}
\end{equation}
In Eq.~\eqref{eq:schwarzschild_14_dilaton}, this tuning admits the complete upper-sign interior for $\bar{\mathrm{x}}_{\mathrm H}\leq3/2$ and the complete lower-sign exterior. The contorsion norm tends to zero at the horizon, while the scalar jumps in Eq.~\eqref{eq:schwarzschild_14_jumps} persist (see the green dash--dot profile in Fig.~\ref{fig:Schwarzschild_matchings}). Under the alternative matching in Eq.~\eqref{eq:schwarzschild_14_alt}, the leading dilaton brackets have opposite signs at the tuning, so no positive pair adjoins the horizon. The upper-sign interior and lower-sign exterior each still have positive dilaton near the horizon.

We conclude that the Schwarzschild solutions give the same three dilaton limits as the BTZ solutions when Type-$\mathrm{IV}_{\pm}$ is matched using the first source convention. The internal sphere grows without bound for Type-II, collapses for Type-III, and has a common finite radius for either Type-IV sign. The special Type-II tuning strengthens the dilaton divergence and gives a finite jump in $\Phi^2$ with finite curvature. The tuned Type-$\mathrm{IV}_{\pm}$ curvature likewise remains finite at the horizon with scalar jumps. Fig.~\ref{fig:Schwarzschild_matchings} shows that the torsion invariant vanishes at the horizon for both tuned profiles, even though their dilaton limits differ. The range of the fields is different from that on the BTZ background. The upper-sign Type-IV exterior terminates at a finite radius for both plotted values of $P$, whereas the lower sign can cover both complete open patches. In the complete exteriors, $R[\omega]\to0$ and $\Lambda\mathrm K^{\paral2}\to-l^{-2}$ at infinity, while the matter trace stays nonzero. Even when the one-sided curvature limits agree at the horizon, the matter stress there is singular.


\section{Details regarding the matching analyses for quantum corrected spacetime}\label{App:For_Sec_VIII}

In this section, we give the detailed derivation of the bounds on the constants that determine the field content of the quantum-corrected solution described in Sec.~\ref{Sec:Q_CORRS}. We begin by determining the bounds for the Type-II, Type-III, and Type-$\mathrm{IV}_{\pm}$ static solutions before turning to the Type-I cosmological case. Finally, we investigate whether requiring the dilaton and the other fields to remain continuous across both singular horizons places additional constraints on the constants.

At a horizon where the dilaton is finite and positive, however, not all fields can be matched continuously. This is true for any choice of the static patches. The scalar invariant $\Phi^{2}=-\Lambda\phi^{\perp2}$ illustrates this obstruction clearly. In the static patch, $\Phi^{2}\geqslant0$, whereas in the patch between the horizons, $\Phi^2\mathrel{=}-\mathrm{x}^2\tan^2\mathrm{z}\leqslant0$. For the two limiting values of $\Phi^{2}$ to agree, they must both vanish. A zero on the Type-I side would require $\mathrm{z}_{\mathrm H}=n\pi$ at the horizon. At such a horizon the denominator of the dilaton fraction in Eq.~\eqref{EMT_theta_neq0_1_fields} vanishes, while its numerator is nonzero. The dilaton thus diverges on the side where it is positive. Consequently, $\Phi^{2}$ cannot be matched continuously across the singular horizons at finite positive dilaton. The metric and dilaton can nevertheless be joined as in Sec.~\ref{Sec:Q_CORRS}. Extending the field equations across the singular boundaries would require a prescription for handling the divergent EMT.

We next demonstrate that continuity is likewise impossible for the torsion scalar invariant $T_{\mu}T^{\mu}=\Lambda\mathrm{K}^{\paral2}$. We demonstrate that the divergence of the torsion invariant can be eliminated at no more than one horizon. Even when the divergence is removed, the invariant has opposite signs on either side of that horizon and therefore cannot be made continuous across it. On either side of a horizon $\mathrm{z}_{\mathrm H}$, Eq.~\eqref{Full_DR5DCS_q_corr_Lambda_sol} gives $\sqrt{|\Lambda|}\sim\kappa l|\mathrm{z}-\mathrm{z}_{\mathrm H}|$. A finite, positive dilaton requires $\cos\mathrm{z}_{\mathrm H}\neq0$. To see why, note that as the cosine approaches zero, the fraction in Eq.~\eqref{EMT_theta_neq0_1_fields} vanishes if $P\neq0$ and remains finite if $P=0$, so in either case $\mathrm{x}\to0$. In the Type-I solution, finiteness of the torsion invariant at the horizon requires
\begin{equation}
    \left.\frac{\diff\sqrt{\Lambda}}{\diff\mathrm{z}}\right|_{\mathrm{z}_{\mathrm H}}
    =\frac{P}{2\cos\mathrm{z}_{\mathrm H}}.
    \label{eq:quantum_torsion_cancellation}
\end{equation}
Evaluating the derivative at $\mathrm{z}_{-}$ and $\mathrm{z}_{+}$ yields $+\kappa l$ and $-\kappa l$, respectively. Because the cosine retains the same sign throughout the regular middle patch and does not vanish at either horizon, no single value of $P$ can fulfill Eq.~\eqref{eq:quantum_torsion_cancellation} at both boundaries. Even if the condition is enforced at one horizon, differentiation of Eq.~\eqref{EMT_theta_neq0_1_fields} gives
\[
    \left.\frac{\diff(l\Lambda\mathrm{K}^{\paral})}{\diff\mathrm{z}}\right|_{\mathrm{z}_{\mathrm H}}
    =-\frac{D}{\varepsilon}
    +\tan\mathrm{z}_{\mathrm H}
       \left(\left.\frac{\diff\sqrt{\Lambda}}{\diff\mathrm{z}}\right|_{\mathrm{z}_{\mathrm H}}
       -\frac{P}{2\cos\mathrm{z}_{\mathrm H}}\right).
\]
Equation~\eqref{eq:quantum_torsion_cancellation} reduces this derivative to $-D/\varepsilon$, giving a finite Type-I limit of $D^{2}/(\varepsilon^{2}\kappa^{2}l^{4})>0$ for the invariant. In contrast, the invariant is nonpositive on every static patch because $\Lambda<0$. Hence the finite limits cannot agree across either horizon, regardless of the static branch.

\subsection{Type-II solution bounds}

\begin{figure}[hptb]
    \centering
    \includegraphics[width=\columnwidth]{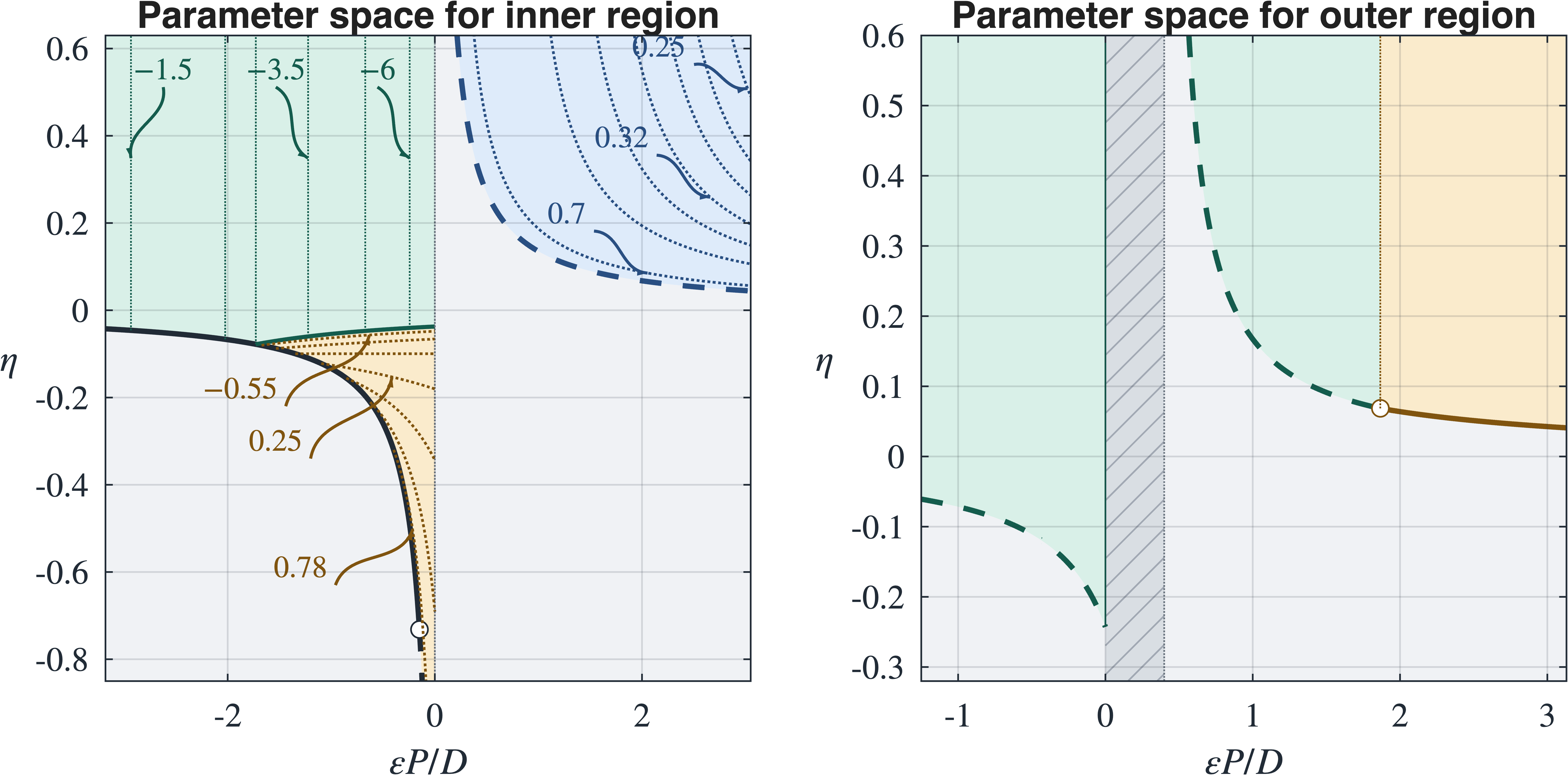}
    \caption{Parameter space of the Type-II solution in the inner (left) and outer (right) static regions is depicted in this figure. In this and the following parameter diagrams, $D=1$, $\varepsilon=0.05$, $\kappa l=1$, and $\mathrm{z}_0=1$. The green, yellow, and blue regions in the left panel end at a dilaton pole, at $\theta^2=0$, and at $\mathrm{x}=0$, respectively. Along $P=0$, the inner patch can extend to $\mathrm{z}\to-\infty$, as for $\eta=0$. The dotted contours with values indicated by the arrows give $\mathrm{z}_{\mathrm S}=\mathrm{const.}$ The solid green curve between the green and yellow regions corresponds to a double zero of $\theta^2$. In the right panel the infimum of $J_{\mathrm{II}}$ is attained inside the interval in the green region and is approached at $\mathrm{z}_+$ in the yellow region. The hatched strip marks exterior poles, and the gray regions admit no patch. Solid admissibility bounds allow equality in  Eq.~\eqref{Eq:App:VIII:constraints_type_II}. Dashed bounds and open circles are excluded.}
    \label{fig:quantum_type_ii_bounds}
\end{figure}

Consider first the Type-II static patches, for which $\mathrm{x}^{2}+\Lambda\phi^{\perp2}>0$. The corresponding fields are given in Eq.~\eqref{EMT_theta_neq0_2_fields}. Although the curvature diverges, the metric remains continuous across both singular horizons. We begin by investigating the behavior of the dilaton field. It is given in Eq.~\eqref{EMT_theta_neq0_2_fields}:
\begin{equation}
    \frac{2}{3}\left(\frac{\mathrm{x}}{\cosh\mathrm{z}}\right)^{3}=\frac{2\varepsilon\cosh\mathrm{z}}{(\mathrm{z}-\mathrm{z}_{+})(\mathrm{z}-\mathrm{z}_{-})-\frac{\varepsilon P}{D}\sinh\mathrm{z}}+\eta.\label{HTE1}
\end{equation}
The regularity of $\mathrm{x}$ implies that the fraction in Eq.~\eqref{HTE1} must remain finite on the open intervals. We denote the fraction $u\equiv\frac{\mathrm{x}}{\cosh\mathrm{z}}$. In addition, we define the following quantity 
\begin{equation}
    J_{\mathrm{II}}\equiv\frac{D\cosh\mathrm{z}}{\sqrt{-\Lambda}-\frac P2\sinh\mathrm{z}}.\label{J_II_def}
\end{equation}
The identity $u\mathcal{Z}=J_{\mathrm{II}}$ ensures $\mathcal{Z}\neq0$ on the pole-free open patch. Using Eq.~\eqref{EMT_theta_neq0_2_fields}, we can express both $u$ and $\theta^{2}$ only in terms of $J_{\mathrm{II}}$ at fixed $\eta$ in the following way
\begin{equation}
    \frac23u^3=J_{\mathrm{II}}+\eta,\qquad
    u\theta^2=u+u^3-J_{\mathrm{II}},\label{J_II_1}
\end{equation}
The constraints $\mathrm{x}>0$ (or equivalently $u>0$) and $\theta^{2}>0$, through Eq.~\eqref{J_II_1} give a strict lower bound on $\eta$. For $J_{\mathrm{II}}\leqslant0$, $\eta>-J_{\mathrm{II}}$ ensures both $u>0$ and $\theta^2>0$. For $J_{\mathrm{II}}>0$, $u+u^3$ is increasing, and $\theta^2>0$ requires $u>u_0$, where $u_0+u_0^3=J_{\mathrm{II}}$. This gives $\eta>-u_0-u_0^3/3$. Both lower bounds decrease strictly with $J_{\mathrm{II}}$ and coincide at zero. Thus, on the open interval where Eq.~\eqref{HTE1} is pole-free, the exact bound is given  by
\begin{equation}
    \eta\geqslant
    \begin{dcases}
        -J_{\mathrm{II},\min}, & J_{\mathrm{II},\min}\leq0,\\
        -u_0-\dfrac13u_0^3, & J_{\mathrm{II},\min}>0,
    \end{dcases}
    \label{Eq:App:VIII:constraints_type_II}
\end{equation}
where $J_{\mathrm{II},\min}$ denotes the infimum over this open interval of $J_{\mathrm{II}}$, defined in Eq.~\eqref{J_II_def}. The quantity $u_{0}$, in turn, is given by
\begin{equation}
    u_0=\frac{2}{\sqrt{3}}\sinh\!\left[
    \frac13\operatorname{arsinh}\!\left(\frac{3\sqrt{3}}{2}J_{\mathrm{II},\min}\right)\right].\label{Type_II_u_0}
\end{equation}
Thus, the analysis boils down to determining the infimum of $J_{\mathrm{II}}$. We begin by finding its range, comparing the endpoint limits with the values at every point where the derivative of its inverse vanishes, namely the solutions of
\begin{equation}
    \frac{\mathrm d\sqrt{-\Lambda}}{\mathrm d\mathrm z}\cosh\mathrm{z}-\sqrt{-\Lambda}\sinh\mathrm{z}=\frac P2.
\end{equation}
On any static interval, the equation admits at most two solutions because the derivative of the left-hand side, $(D/\varepsilon-\sqrt{-\Lambda})\cosh\mathrm{z}$, changes sign no more than once on that interval. The inequality in Eq.~\eqref{Eq:App:VIII:constraints_type_II} is strict when the infimum is attained at an interior point of the interval, and an infimum of $-\infty$ excludes any finite $\eta$. In the outer region $\mathrm{z}\in\left(\mathrm{z}_{+},+\infty\right)$, the phase in which the infimum lies inside the interval and the phase in which it lies at the boundary $\mathrm{z}_{+}$ are separated by a transition at a finite value of $P$. The parameter diagram in Fig.~\ref{fig:quantum_type_ii_bounds} clearly shows this transition. At the transition the horizon limit and an interior minimum coincide, so the inequality remains strict, as indicated by the open circle.

Next, we discuss the location of the dilaton pole in Eq.~\eqref{HTE1}. It is determined by solving 
\begin{equation}
    \mathcal{F}_{\mathrm{II}}\equiv(\mathrm{z}-\mathrm{z}_{+})(\mathrm{z}-\mathrm{z}_{-})-\frac{\varepsilon P}{D}\sinh\mathrm{z}=0.\label{dilaton_pole_equation_ii}
\end{equation}
When $P\neq0$, each static interval contains at most three poles because the third derivative of $\mathcal{F}_{\mathrm{II}}$ does not change sign. 

Parameter values that lead to poles in the outer region are excluded from the allowed parameter space. For $P<0$, Eq.~\eqref{dilaton_pole_equation_ii} does not admit any solutions in the right static interval if and only if $\mathrm{z}_{+}\geqslant0$. At $P=0$, $\mathcal{F}_{\mathrm{II}}$ is positive throughout the open interval, whereas for $P>0$, it must stay negative to match its asymptotic sign. For $P>0$, a regular right exterior requires $\mathrm{z}_{+}>0$ and introduces a cutoff $P>P_{0}$. For $0<P<P_{0}$, there are two poles, which merge into a double pole at $P=P_{0}$. The right panel of Fig.~\ref{fig:quantum_type_ii_bounds} illustrates this behavior. If $\mathrm{z}_{+}=0$ and $\mathcal{F}_{\mathrm{II}}$ approaches zero from below there, then $J_{\mathrm{II},\min}=-\infty$.

In contrast, in the left static region, the largest pole represents the candidate for the singularity $\mathrm{z}_{\mathrm{S}}$. A singularity can also arise when either the dilaton or $\theta^{2}$ vanishes. The dilaton vanishes when the bound in Eq.~\eqref{Eq:App:VIII:constraints_type_II} is saturated at a finite $J_{\mathrm{II}}<0$, whereas $\theta^{2}$ vanishes at a positive value of the dilaton for $J_{\mathrm{II}}>0$. Starting at $\mathrm{z}_-$ and following the admissible patch, the first of the three conditions to be met determines $\mathrm{z}_{\mathrm S}$. If no condition is met at any finite $\mathrm{z}$, the patch extends to $-\infty$, as it does when $P=\eta=0$. The left panel of Fig.~\ref{fig:quantum_type_ii_bounds} shows the boundaries in parameter space between the three cases.

When the dilaton is positive and $\theta_-^2=0$, the reciprocal $1/J_{\mathrm{II}}$ must decrease as one moves from $\mathrm{z}_-$ into the inner patch. Thus, saturation is allowed for $P<-2\kappa l\cosh\mathrm{z}_-$ (solid black curve) and excluded along the dashed black curve, including the open circle. The same reasoning excludes saturation at $\mathrm{x}_-=0$ for $P>0$ (dashed blue curve).

\subsection{Type-III solution bounds}

We now turn to Type-III, for which $\Lambda\phi^{\perp2}+\mathrm{x}^{2}<0$. The counterpart of Eq.~\eqref{HTE1} reads:
\begin{equation}
    \frac{2}{3}\left(\frac{\mathrm{x}}{\sinh\mathrm{z}}\right)^{3}=\frac{2\varepsilon\sinh\mathrm{z}}{(\mathrm{z}-\mathrm{z}_{+})(\mathrm{z}-\mathrm{z}_{-})+\frac{\varepsilon P}{D}\cosh\mathrm{z}}-\eta. \label{HTE2}
\end{equation}
We write $u\equiv\frac{\mathrm{x}}{|\sinh\mathrm{z}|}$ and define the counterpart of Eq.~\eqref{J_II_def},
\begin{equation}
    J_{\mathrm{III}}\equiv
    \frac{D|\sinh\mathrm{z}|}{\sqrt{-\Lambda}+\frac P2\cosh\mathrm{z}} .
\end{equation}
Here $u\mathcal{Z}=-J_{\mathrm{III}}\neq0$ on the open patch. A regular static interval lies on one side of $\mathrm{z}=0$. If $\mathcal{F}_{\mathrm{III}}$ in Eq.~\eqref{dilaton_pole_equation_iii} vanishes at the origin, its zero is simple, and the fraction in Eq.~\eqref{HTE2} has a finite limit. The dilaton therefore vanishes at the origin in either case. As in Eq.~\eqref{J_II_1}, at fixed $\eta$ the two field inequalities follow from
\begin{equation}
    \frac23u^3=J_{\mathrm{III}}-\eta\,\operatorname{sgn}(\mathrm{z}),
    \qquad u\theta^2=u-u^3+J_{\mathrm{III}}.
\end{equation}
The larger and smaller positive roots of the equation $u^3-u=J$, written as $u_+(J)$ and $u_-(J)$, respectively, are given by:
\[
\begin{aligned}
    u_+(J)&=\frac{2}{\sqrt3}
    \begin{cases}
        \cos\!\left[\frac13\arccos\!\left(\frac{3\sqrt3}{2}J\right)\right],
            & |J|\leq\frac{2}{3\sqrt3},\\[4pt]
        \cosh\!\left[\frac13\operatorname{arcosh}\!\left(\frac{3\sqrt3}{2}J\right)\right],
            & J>\frac{2}{3\sqrt3},
    \end{cases}\\[2pt]
    u_-(J)&=\frac{2}{\sqrt3}
        \cos\!\left[\frac13\arccos\!\left(\frac{3\sqrt3}{2}J\right)-\frac{2\pi}{3}\right],
\end{aligned}
\]
where $u_{-}(J)$ is defined when $-\frac{2}{3\sqrt3}\leqslant J<0$. For $J_{\mathrm{III}}>0$, the inequalities $\mathrm{x}>0$ and $\theta^2>0$ require $0<u<u_+(J_{\mathrm{III}})$. The pointwise lower bound on $\eta\,\operatorname{sgn}(\mathrm{z})$ is $u_+^3/3-u_+$, which increases with $J_{\mathrm{III}}$ since $u_+>1$. The upper bound is $J_{\mathrm{III}}$. With $J_{\mathrm{III},\min}$ and $J_{\mathrm{III},\max}$ denoting the infimum and supremum on the open patch, respectively, the exact bounds are
\begin{equation}
    J_{\mathrm{III},\max}
    -\frac23u_+(J_{\mathrm{III},\max})^3
    \leqslant \eta\,\operatorname{sgn}(\mathrm{z})\leqslant J_{\mathrm{III},\min}.
    \label{eq:quantum_type_iii_interval}
\end{equation}
If $J_{\mathrm{III}}<0$, positivity requires $J_{\mathrm{III}}>-\frac{2}{3\sqrt3}$ in the open patch and $u_-(J_{\mathrm{III}})<u<u_+(J_{\mathrm{III}})$. The roots separate as $J_{\mathrm{III}}$ increases toward zero. Since $u^3/3-u$ decreases for $0<u<1$, the allowed interval for $\eta\,\operatorname{sgn}(\mathrm{z})$ widens, so the infimum determines both bounds,
\begin{multline}
    J_{\mathrm{III},\min}-\frac23u_+(J_{\mathrm{III},\min})^3
    \leqslant \eta\,\operatorname{sgn}(\mathrm{z})\\
    \leqslant J_{\mathrm{III},\min}-\frac23u_-(J_{\mathrm{III},\min})^3 .
    \label{eq:quantum_type_iii_negative}
\end{multline}
As in Eq.~\eqref{Eq:App:VIII:constraints_type_II}, an inequality is strict if the controlling extremum is attained in the open interval. An unbounded supremum excludes finite $\eta$. If the negative infimum is $J_{\mathrm{III,min}}=-\frac{2}{3\sqrt3}$ and is approached only at an endpoint, the two roots coincide and fix $\eta\,\operatorname{sgn}(\mathrm{z})=-\frac{8}{9\sqrt3}$. A smaller infimum excludes the patch.

As in the Type-II case, we compare the endpoint limits with the values at the stationary points of the reciprocal. These are the roots of
\begin{equation}
    \frac{\mathrm d\sqrt{-\Lambda}}{\mathrm d\mathrm z}\sinh\mathrm{z}
    -\sqrt{-\Lambda}\cosh\mathrm{z}=\frac P2 .
\end{equation}
The derivative of the left-hand side is $(D/\varepsilon-\sqrt{-\Lambda})\sinh\mathrm{z}$. On a static interval of fixed sign of $\mathrm{z}$, this gives at most two stationary points to compare with the endpoints.

Away from $\mathrm{z}=0$, the poles of the Type-III solution are determined, analogously to Eq.~\eqref{dilaton_pole_equation_ii}. We first define
\begin{equation}
    \mathcal{F}_{\mathrm{III}}\equiv
    (\mathrm{z}-\mathrm{z}_{+})(\mathrm{z}-\mathrm{z}_{-})
    +\frac{\varepsilon P}{D}\cosh\mathrm{z}=0.
    \label{dilaton_pole_equation_iii}
\end{equation}
For $P\neq0$, the third derivative of $\mathcal{F}_{\mathrm{III}}$ has a fixed nonzero sign on each static interval of fixed sign of $\mathrm{z}$. Thus there are at most three poles on such an interval.

\begin{figure}[hptb]
    \centering
    \includegraphics[width=\linewidth]{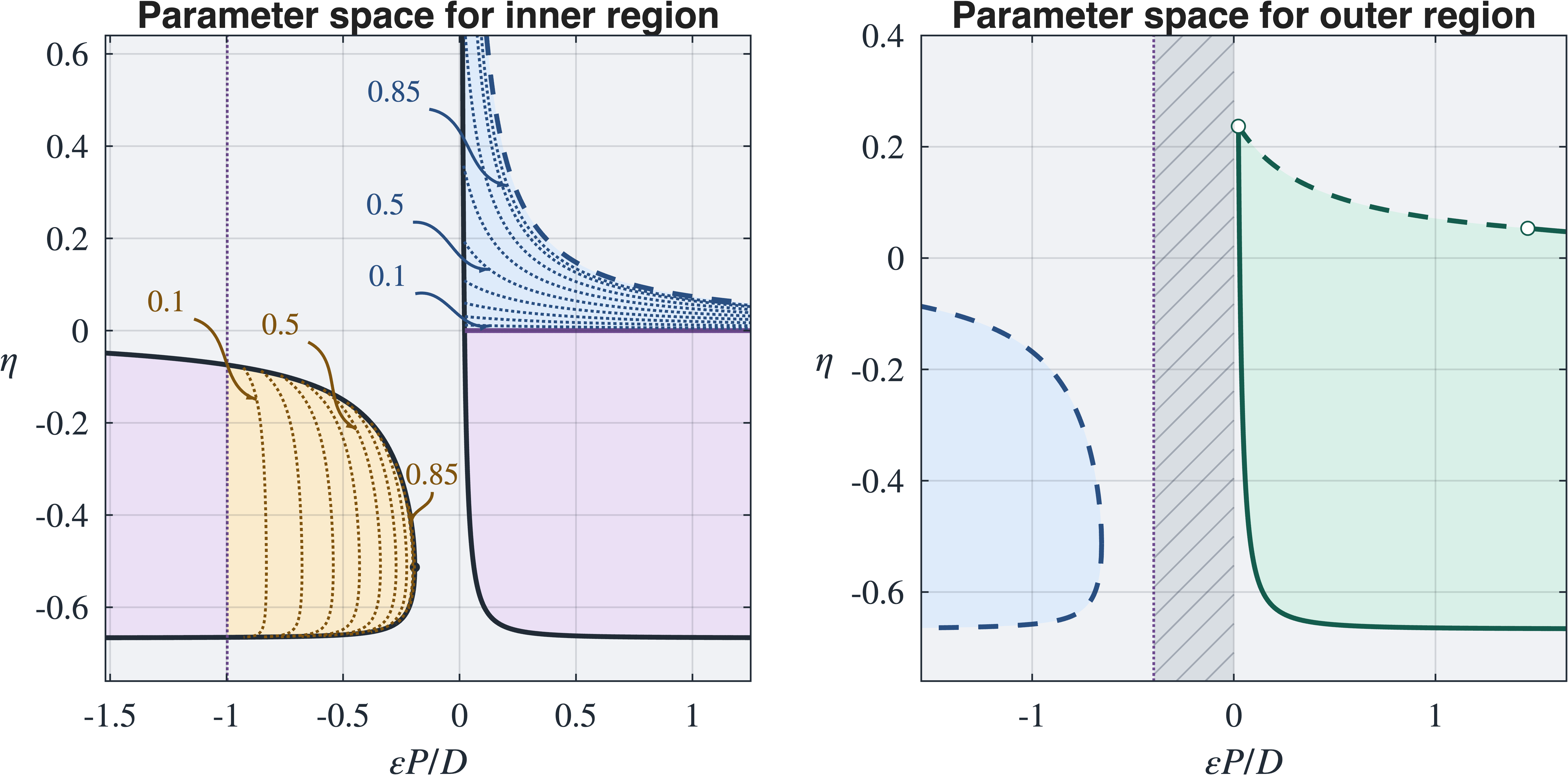}
    \caption{Parameter space of the Type-III solution in the inner (left) and outer (right) static regions is depicted in this figure. In the left panel the dilaton vanishes at $\mathrm{z}_{\mathrm S}=0$ in the violet region and at $\mathrm{z}_{\mathrm S}>0$ in the blue region. In the yellow region the patch ends at $\theta^2=0$. The blue and yellow dotted curves are contours of $\mathrm{z}_{\mathrm S}=\mathrm{const.}$ The vertical violet guide marks $\mathcal{F}_{\mathrm{III}}(0)=0$. In the right panel, the blue and green regions have $J_{\mathrm{III}}<0$ and $J_{\mathrm{III}}>0$, respectively. The hatched strip marks exterior poles, and the gray regions admit no patch. The solid admissibility bounds allow equality. The dashed bounds and open circles are excluded.}
    \label{fig:quantum_type_iii_bounds}
\end{figure}

For the right exterior to be regular throughout $(\mathrm{z}_{+},+\infty)$, we require $\mathrm{z}_{+}\geqslant0$ and $P\neq0$. At $P=0$, $J_{\mathrm{III}}$ grows without bound as $\mathrm{z}\to+\infty$. For $P<0$, $\mathcal{F}_{\mathrm{III}}$ must stay negative throughout the exterior. The two poles merge at the left edge of the hatched strip in Fig.~\ref{fig:quantum_type_iii_bounds}. Farther to the left, the two dashed blue bounds meet where the interior minimum reaches $-\frac{2}{3\sqrt3}$ and the positive roots coincide.

For $P>0$, $J_{\mathrm{III}}$ approaches its supremum at $+\infty$. This gives the solid lower bound in the right panel of Fig.~\ref{fig:quantum_type_iii_bounds}. The left open circle marks the closure of the admissible interval in $\eta$. At the right open circle, the upper bound switches from an interior minimum to the horizon limit, with equality excluded at the transition, as in Type-II. Therefore, it changes from a dashed to the solid green line in  Fig.~\ref{fig:quantum_type_iii_bounds}.

In the inner region, an admissible patch cannot reach a pole at $\mathrm{z}\neq0$. As the pole is approached from the $\mathrm{x}>0$ side, $\theta^2\to-\infty$. One possible endpoint occurs at $\mathrm{x}=0$, with the fraction in Eq.~\eqref{HTE2} still finite. If this point is not the origin, it requires $\eta\,\operatorname{sgn}(\mathrm{z})>0$, and $\theta^2$ diverges there. At the alternative endpoint, the dilaton remains positive and $\theta^2$ vanishes. As in the Type-II case, $\mathrm{z}_{\mathrm S}$ is determined by whichever condition is encountered first from $\mathrm{z}_-$. If the endpoint is the zero-radius singularity at $\mathrm{z}_{\mathrm S}=0$, it lies behind the inner horizon when $\mathrm{z}_0>\varepsilon\kappa l/D$.

In the left panel of Fig.~\ref{fig:quantum_type_iii_bounds}, the violet and yellow patches are divided by $\mathcal{F}_{\mathrm{III}}(0)=0$ for $P<0$. In this regime, saturating the bound $\theta_-^2=0$ requires $1/J_{\mathrm{III}}$ to decrease when moving from $\mathrm{z}_-$ into the inner patch. This yields the condition $P<-2\kappa l\sinh\mathrm{z}_-$, which holds along both solid black curves shown. The roots $u_-$ and $u_+$ give rise to the two branches of each $\mathrm{z}_{\mathrm{S}}=\textbf{const}$. yellow contour. When $P>0$, $J_{\mathrm{III}}$ decreases toward the interior of the patch, so the lower bound $\theta_-^2=0$ is drawn as a solid line and the upper bound $\mathrm{x}_-=0$ as a dashed line. 

\subsection{\texorpdfstring{Type-$\mathrm{IV}_{\pm}$ solution bounds}{Type-IV+/- solution bounds}}

We now consider Type-$\mathrm{IV}_{\pm}$, for which $\Lambda\phi^{\perp2}+\mathrm{x}^{2}=0$. The fields are given in Eq.~\eqref{EMT_theta_neq0_4_fields}, with $D=\mp\eta P>0$. The equation for the dilaton reads
\begin{equation}
    \frac23\left(\mathrm{x}e^{\mp\mathrm{z}}\right)^3
    =\frac{\eta}{P}\left[
        \left(\pm\sqrt{-\Lambda}-\frac P2e^{\mp\mathrm{z}}\right)
        e^{\mp\mathrm{z}}+\tilde D
    \right].
\end{equation}
We write $u\equiv\mathrm{x}e^{\mp\mathrm{z}}$. As in Eq.~\eqref{J_II_1}, the dilaton equation is supplemented by an expression for $u\theta^2$. In this case we have
\begin{equation}
    u\theta^2=u+\eta,\qquad u\mathcal{Z}=-\eta .
\end{equation}
The constraints $\mathrm{x}>0$ and $\theta^2>0$ together require $u>\max(0,-\eta)$. Cubing this inequality and using $\eta/P=\mp\eta^2/D$ gives the exact bounds on the chosen static interval,
\begin{align}
    \tilde D+\frac23 P\max(0,-\eta)^2
    &\leq\inf\!\left[-\sqrt{-\Lambda}\,e^{-\mathrm{z}}
           +\frac P2e^{-2\mathrm{z}}\right],\nonumber\\
    \tilde D+\frac23 P\max(0,-\eta)^2
    &\geq\sup\!\left[\sqrt{-\Lambda}\,e^{\mathrm{z}}
           +\frac P2e^{2\mathrm{z}}\right].
    \label{eq:quantum_type_iv_exact}
\end{align}
The first line applies to Type-$\mathrm{IV}_{+}$ and the second to Type-$\mathrm{IV}_{-}$. As in Eq.~\eqref{Eq:App:VIII:constraints_type_II}, the bound is strict if the controlling extremum is attained inside the interval. The shift is zero for $\eta>0$, and $\mathcal{Z}\neq0$ because $D=\mp\eta P>0$.

\begin{figure}[hptb]
    \centering
    \includegraphics[width=\columnwidth]{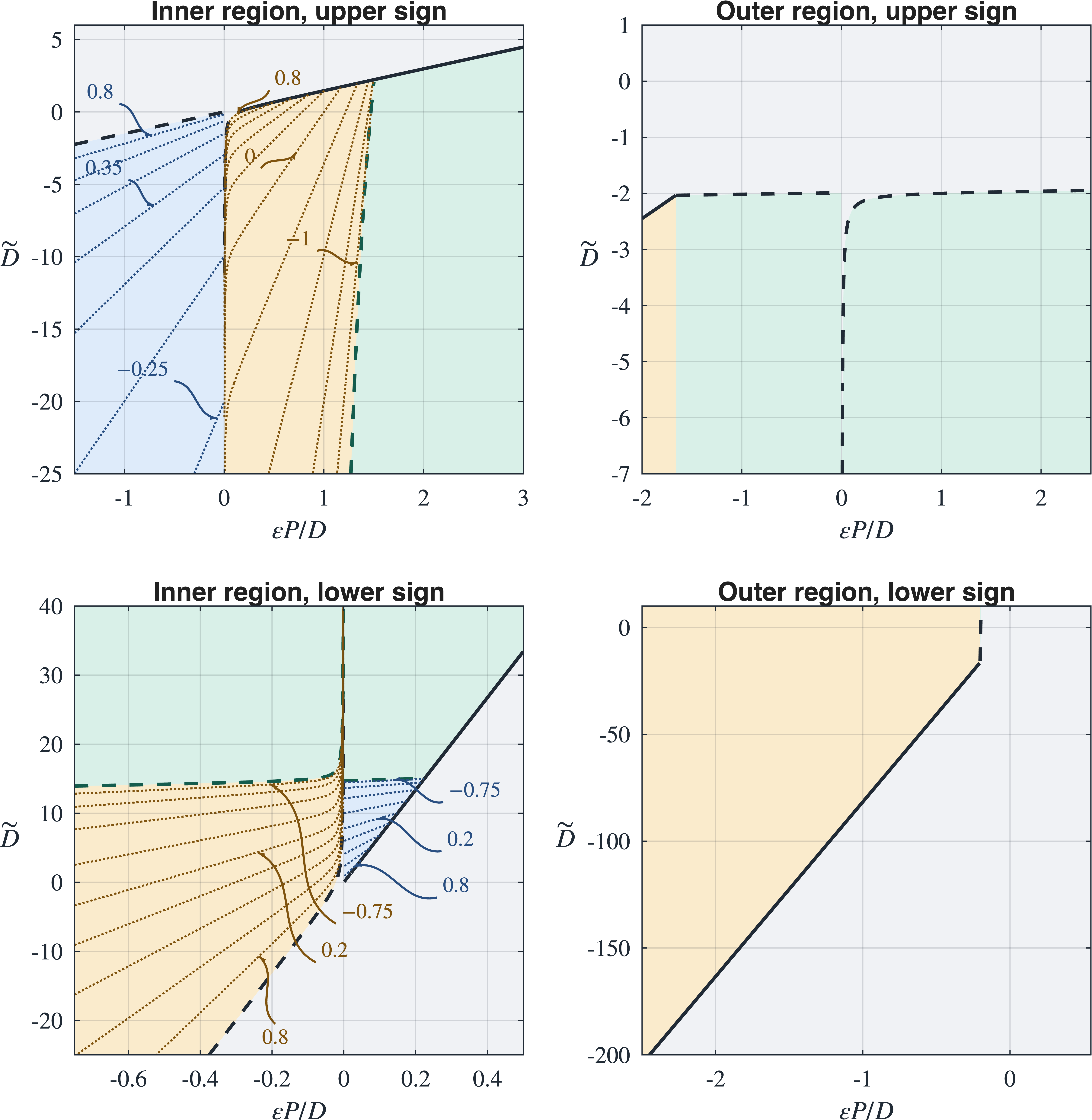}
    \caption{Parameter space of the Type-$\mathrm{IV}_{\pm}$ solutions. The upper and lower rows correspond to Type-$\mathrm{IV}_{+}$ and Type-$\mathrm{IV}_{-}$, respectively, in Eq.~\eqref{eq:quantum_type_iv_exact}. In the inner region (left), the green patches extend to $\mathrm{z}\to-\infty$. The blue and yellow patches end at $\mathrm{x}=0$ and $\theta^2=0$, respectively. The dotted lines give $\mathrm{z}_{\mathrm S}=\mathrm{const.}$ On the dashed green curve the inner patch terminates at a finite $\mathrm{z}_{\mathrm S}$. In the outer region (right), the bound is approached at $\mathrm{z}_+$ in the yellow region and is attained inside the interval in the green region. The gray regions admit no patch. Equality is allowed on the solid bounds and is excluded on the dashed bounds for the open interval to which each bound applies.}
    \label{fig:quantum_type_iv_bounds}
\end{figure}

To find the infimum or supremum, we compare the endpoint limits with the values at the stationary points, given by
\begin{equation}
    \left(\sqrt{-\Lambda}\mp\frac{\mathrm d\sqrt{-\Lambda}}{\mathrm d\mathrm z}\right)
    e^{\pm\mathrm{z}}=\pm P .
\end{equation}
The derivative of the left-hand side is $\pm(\sqrt{-\Lambda}-D/\varepsilon)e^{\pm\mathrm{z}}$. It changes sign at most once on a static interval, so there are at most two stationary points. Only a stationary point with $\sqrt{-\Lambda}>D/\varepsilon$ can give an interior minimum for Type-$\mathrm{IV}_{+}$ or an interior maximum for Type-$\mathrm{IV}_{-}$. The right panels of Fig.~\ref{fig:quantum_type_iv_bounds} clearly show the transition between the regime in which the extremum occurs at an interior stationary point and the regime in which it is attained at the boundary $\mathrm{z}=\mathrm{z}_{+}$.

The dilaton has no poles at finite $\mathrm{z}$ on a static interval in this case. In the right exterior the upper-sign expression in Eq.~\eqref{eq:quantum_type_iv_exact} tends to zero from below. For the lower sign, the $e^{2\mathrm{z}}$ term dominates, and the supremum is finite only for $P<0$, which also fixes $\eta<0$. At the right asymptotic end of the Type-$\mathrm{IV}_{-}$ solution the torsion invariant $T_\mu T^\mu=\Lambda(\mathrm K^\parallel)^2$ diverges since $l\Lambda\mathrm K^\parallel\sim P e^{\mathrm{z}}$.

For either sign and given $P$, the relation $D=\mp\eta P$ fixes $\eta$, and Fig.~\ref{fig:quantum_type_iv_bounds} uses $\tilde D$ on the vertical axis. In the right panels the yellow regions are bounded by the horizon limit, where equality is allowed if the extremum is approached only at the horizon. The green regions are bounded by an interior extremum, giving the dashed curve.

In the inner region, Eq.~\eqref{Full_DR5DCS_q_corr_Lambda_sol} shows that $\sqrt{-\Lambda}$ grows quadratically as $\mathrm{z}\to-\infty$. In the upper-sign bound of Eq.~\eqref{eq:quantum_type_iv_exact}, the term $Pe^{-2\mathrm{z}}/2$ therefore dominates. The expression tends to $+\infty$ for $P>0$ and to $-\infty$ for $P<0$. If the upper-sign inner patch extends to $\mathrm{z}\to-\infty$, the torsion invariant diverges there since $l\Lambda\mathrm K^\parallel\sim P e^{-\mathrm{z}}$. In the lower-sign bound, $\sqrt{-\Lambda}\,e^{\mathrm{z}}$ dominates and the expression tends to zero from above. If the bound is first saturated at a finite $\mathrm{z}_{\mathrm S}$, Eq.~\eqref{EMT_theta_neq0_4_fields} gives $\mathrm{x}\to0$ and $\theta^2\to+\infty$ for $\eta>0$. For $\eta<0$, saturation gives $\mathrm{x}e^{\mp\mathrm{z}_{\mathrm S}}=-\eta>0$ and hence $\theta^2=0$ at positive dilaton. The first point of saturation reached from $\mathrm{z}_-$ fixes the inner endpoint.

The left panels of Fig.~\ref{fig:quantum_type_iv_bounds} show where the bounds in Eq.~\eqref{eq:quantum_type_iv_exact} are first saturated. The green patches extend to $-\infty$. The blue patches end at $\mathrm{x}=0$ for $\eta>0$, and the yellow patches end at $\theta^2=0$ with positive dilaton for $\eta<0$. Along the dashed green curve, the controlling extremum is attained at a finite $\mathrm{z}_{\mathrm S}$, which sets the endpoint of the patch.

If the bound is saturated at $\mathrm{z}_-$, the expression inside the infimum in Eq.~\eqref{eq:quantum_type_iv_exact} must increase as one moves into the inner patch for the upper sign. For the lower sign, the expression inside the supremum must decrease. This implies $P>\kappa l\,e^{\pm\mathrm{z}_-}$. Thus, the solid black segments allow saturation at $\mathrm{z}_-$, and the dashed black segments exclude it.

\subsection{Type-I solution bounds}

Finally, consider the region bounded by the two horizons, in which $\Lambda>0$. The fields take the Type-I form given in Eq.~\eqref{EMT_theta_neq0_1_fields}, and the corresponding version of Eq.~\eqref{HTE1} is
\begin{equation}
    \frac23\left(\frac{\mathrm{x}}{\cos\mathrm{z}}\right)^3
    =\frac{2\varepsilon\cos\mathrm{z}}
    {(\mathrm{z}_{+}-\mathrm{z})(\mathrm{z}-\mathrm{z}_{-})
     -\frac{\varepsilon P}{D}\sin\mathrm{z}}+\eta .
    \label{eq:quantum_type_i_dilaton}
\end{equation}
For the dilaton field to remain regular, the entire interval $(\mathrm{z}_{-},\mathrm{z}_{+})$ must be contained between consecutive zeros of $\cos\mathrm{z}$, with coincidence at a horizon allowed. If a cosine zero occurred in the interior, a positive dilaton would cause $\theta^2$ to diverge, whereas a vanishing dilaton would contradict $\mathrm{x}>0$. Consequently, there is an integer $n$ such that
\[
    \left(n-\tfrac12\right)\pi+\frac{\varepsilon\kappa l}{D}\leqslant\mathrm{z}_{0}
    \leqslant\left(n+\tfrac12\right)\pi-\frac{\varepsilon\kappa l}{D}.
\]
The interval therefore has width at most $\pi$, and $\operatorname{sgn}(\cos\mathrm{z})=(-1)^n$ throughout it. Setting $u\equiv\mathrm{x}/|\cos\mathrm{z}|$, we define the analogue of Eq.~\eqref{J_II_def} by
\begin{equation}
    J_{\mathrm I}\equiv\frac{D|\cos\mathrm{z}|}{\sqrt{\Lambda}-\frac P2\sin\mathrm{z}} .
\end{equation}
Since $u\mathcal{Z}=J_{\mathrm I}$, $\mathcal{Z}$ does not vanish on the pole-free open patch. The two field inequalities are obtained, as in Eq.~\eqref{J_II_1}, from the relations
\begin{equation}
    \frac23u^3=J_{\mathrm I}+(-1)^n\eta,\qquad
    u\theta^2=u+u^3-J_{\mathrm I}.
    \label{eq:quantum_type_i_fields_positive}
\end{equation}
As in the derivation of Eq.~\eqref{Eq:App:VIII:constraints_type_II}, the lower bound on $(-1)^n\eta$ at each point is a decreasing function of $J_{\mathrm I}$. Hence, on a pole-free open interval,
\begin{equation}
    (-1)^n\eta\geq
    \begin{dcases}
        -J_{\mathrm I,\min}, & J_{\mathrm I,\min}\leq0,\\
        -u_0-\dfrac13u_0^3, & J_{\mathrm I,\min}>0.
    \end{dcases}
    \label{Eq:App:VIII:constraints_type_I}
\end{equation}
Here $J_{\mathrm I,\min}$ denotes the infimum over the interval. In the second case, $u_0+u_0^3=J_{\mathrm I,\min}$, and $u_0$ is given by the same positive-root formula (\ref{Type_II_u_0}) used for Type-II. The inequality is strict if the infimum is attained within the patch. If the infimum is $-\infty$, no finite $\eta$ is admissible.

\begin{figure}[hptb]
    \centering
    \includegraphics[width=0.8\columnwidth]{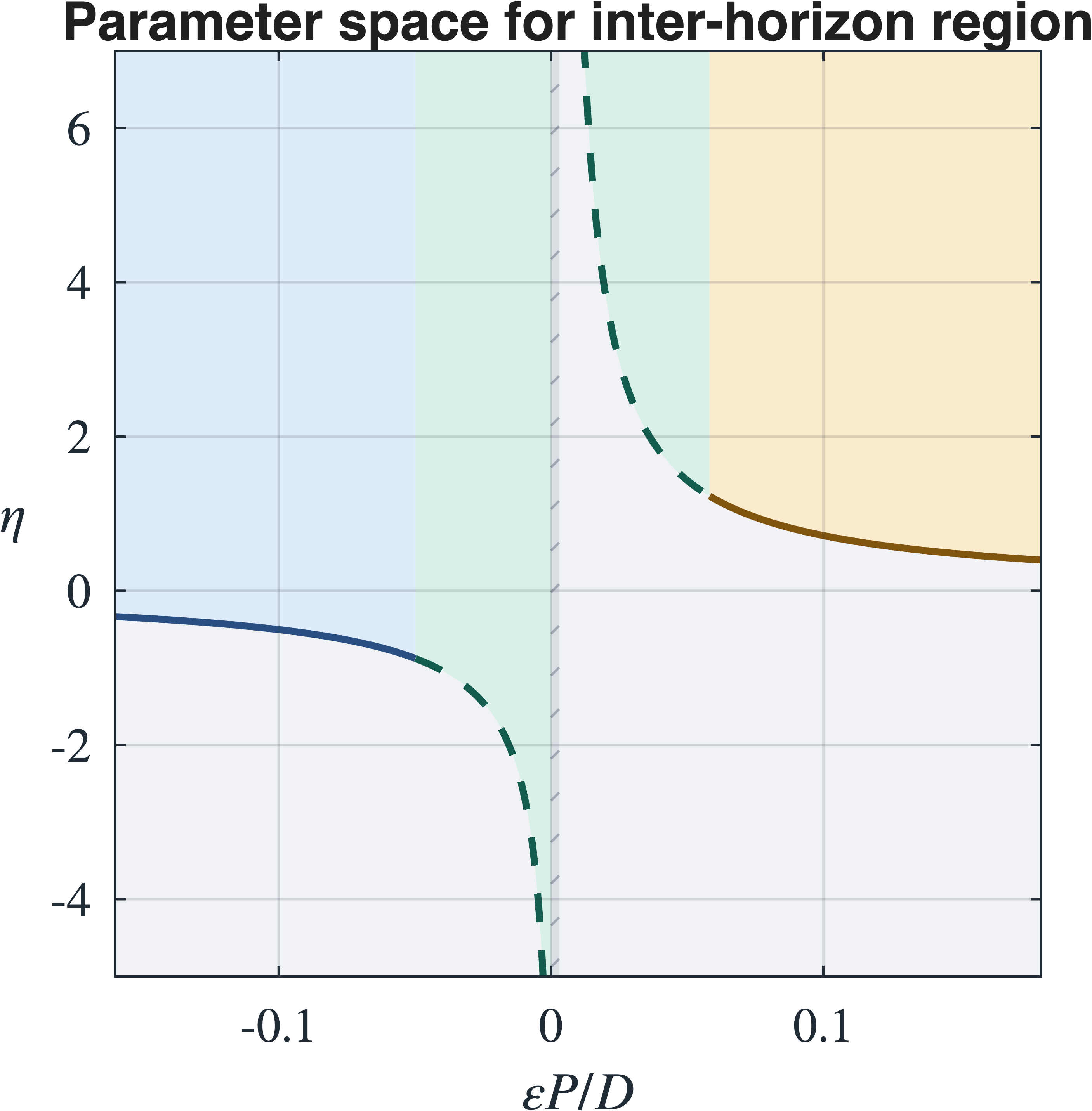}
    \caption{Parameter space of the Type-I solution on $(\mathrm{z}_{-},\mathrm{z}_{+})$ is shown in this figure. The infimum of $J_{\mathrm I}$ is approached at $\mathrm{z}_{+}$ in the blue region and at $\mathrm{z}_{-}$ in the yellow region. The infimum is attained inside the interval in the green region. Equality is allowed on the solid horizon bounds, while the dashed interior bound is excluded. The hatched strip indicates a zero of $\mathcal{F}_{\mathrm I}$ inside the interval, and the gray region admits no Type-I patch.}
    \label{fig:quantum_type_i_bounds}
\end{figure}

We find the infimum by comparing the limiting values of the reciprocal $1/J_{\mathrm{I}}$ at the horizons with its values at interior stationary points, whose locations satisfy
\begin{equation}
    \frac{\diff\sqrt{\Lambda}}{\diff\mathrm{z}}\cos\mathrm{z}
    +\sqrt{\Lambda}\sin\mathrm{z}=\frac P2 .
    \label{eq:quantum_type_i_stationary}
\end{equation}
The derivative of $D\cos^2\mathrm{z}$ times the derivative of the reciprocal, taken as a product, is $(\sqrt{\Lambda}-D/\varepsilon)|\cos\mathrm{z}|$. Since this expression changes sign at most twice, Eq.~\eqref{eq:quantum_type_i_stationary} has no more than three roots. When $\varepsilon\kappa l/D\leq\sqrt{2}$, the expression is negative except possibly at the midpoint. Thus, if an interior stationary point exists, it is unique and is a maximum of the reciprocal. The parameter diagram in Fig.~\ref{fig:quantum_type_i_bounds} clearly distinguishes three regimes according to whether the infimum is attained at $\mathrm{z}_{-}$, at $\mathrm{z}_{+}$, or at an interior point.

Next, we discuss the location of the dilaton poles in Eq.~\eqref{eq:quantum_type_i_dilaton}. As in Eq.~\eqref{dilaton_pole_equation_ii}, they are determined by solving
\begin{equation}
    \mathcal{F}_{\mathrm I}\equiv
    (\mathrm{z}_{+}-\mathrm{z})(\mathrm{z}-\mathrm{z}_{-})
    -\frac{\varepsilon P}{D}\sin\mathrm{z}=0 .
\end{equation}
For $P\neq0$, a sine zero in the open interval gives opposite signs of $\mathcal{F}_{\mathrm I}$ at the two horizons and hence a pole. In particular, width $\pi$ requires $P=0$. If $P\sin\mathrm{z}\leq0$ throughout the open interval, $\mathcal{F}_{\mathrm I}$ is positive there. If $P\sin\mathrm{z}>0$, a regular patch requires $\mathcal{F}_{\mathrm I}$ to remain negative and the sine to be nonzero at both horizons. With a sine zero at either horizon $J_{\mathrm I}$ would otherwise tend to $-\infty$ on this branch. When the sine is nonzero at both horizons, there are two poles for $0<|P|<P_0$. They merge into a double pole at $|P|=P_0$, so the pole-free condition is determined by the cutoff relation $|P|>P_0$. If the sine vanishes at one horizon, there is one interior pole for $0<|P|<2\kappa l$. For $|P|\geqslant2\kappa l$, the horizon limit $J_{\mathrm I}\to-\infty$ excludes the pole-free patch. In the plotted quadrant $\sin\mathrm{z}>0$, and the hatched strip in Fig.~\ref{fig:quantum_type_i_bounds} corresponds to $0<P\leq P_0$.

At a cosine zero on a horizon, the dilaton tends to zero. In that limit $J_{\mathrm I}\to0$ for $P\neq0$ and $J_{\mathrm I}\to D/(\kappa l)$ for $P=0$, since $|\cos\mathrm{z}|$ and $\sqrt{\Lambda}$ then vanish linearly. At a horizon with nonzero cosine, $P=0$ or a sine zero gives a divergent dilaton on the admissible side. A finite positive dilaton at both horizons therefore requires $P\neq0$ and both horizons to lie in the same open quadrant,
\begin{equation}
    \frac{n\pi}{2}<\mathrm{z}_{-}<\mathrm{z}_{+}<\frac{(n+1)\pi}{2}
    \qquad\text{for some } n\in\mathbb Z.
    \label{eq:quantum_type_i_matching_quadrant}
\end{equation}
In particular, $\varepsilon\kappa l/D<\pi/4$, and then at most one stationary point needs to be compared with the horizon limits.

When Eq.~\eqref{Eq:App:VIII:constraints_type_I} is saturated at a horizon with nonzero cosine and finite $J_{\mathrm I}$, the reciprocal $1/J_{\mathrm I}$ must decrease into the patch. The linear coefficient has the sign of $\kappa l-P/(2\cos\mathrm{z}_-)$ at $\mathrm{z}_-$ and of $\kappa l+P/(2\cos\mathrm{z}_+)$ at $\mathrm{z}_+$. The relevant coefficient must be nonpositive. If it vanishes, the negative quadratic term still gives a decrease.

For the plotted quadrant in Fig.~\ref{fig:quantum_type_i_bounds}, the coefficient at $\mathrm{z}_+$ is nonpositive for $P\leq-2\kappa l\cos\mathrm{z}_+$. This gives the solid blue bound, where saturation gives $\theta^2\to0$ at positive dilaton. The coefficient at $\mathrm{z}_-$ is nonpositive for $P\geq2\kappa l\cos\mathrm{z}_-$. This gives the solid yellow bound, where saturation gives $\mathrm{x}\to0$ and divergent $\theta^2$. In the green region the infimum is attained in the open interval, so the corresponding bound is dashed.

\subsection{\texorpdfstring{The continuity of the dilaton and the $\theta$ field}{Continuity of the dilaton and the theta field}}
\label{sec:quantum_horizon_matching}

So far, we have not addressed the continuity of the dilaton $\mathrm{x}$ or of the squared 5D axial torsion $\theta^{2}$ for all branch combinations. The obstructions to matching $\Phi^{2}$ and $T_{\mu}T^{\mu}$ discussed at the beginning of this appendix still apply. At a minimum, however, $\mathrm{x}$ must be continuous to ensure that the internal radius $l\mathrm{x}$ in the 5D line element has the same finite positive limit on the two sides of each horizon.

The matching procedure is as follows. We hold $D$, $\varepsilon$, $\kappa$ and $\mathrm{z}_{0}$ fixed throughout. We begin with $(\eta,P)=(\eta_{+},P_{+})$ in the outer region for Type-II and Type-III, or with $(\tilde D,P_{+})$ for Type-$\mathrm{IV}_{\pm}$, where $D=\mp\eta_{+}P_{+}$. We require $\mathrm{x}$ and $\theta^{2}$ to be continuous across $\mathrm{z}=\mathrm{z}_{+}$. This matching determines a specific pair $(\eta_{\mathrm{I}},P_{\mathrm{I}})$ for the inter-horizon region. Matching again across the inner horizon $\mathrm{z}=\mathrm{z}_{-}$ yields the inner constants $(\eta_{-},P_{-})$ for Type-II and Type-III, or the corresponding $\tilde D_{-}$ and $P_{-}$ for Type-$\mathrm{IV}_{\pm}$. We then require the initial values of these exterior constants to satisfy the outer-region bounds for the chosen type of outer solution, as specified in the preceding subsections. The resulting constants in the inter-horizon and inner regions must likewise satisfy their respective bounds. The inner bounds determine the endpoint $\mathrm{z}_{\mathrm S}$ of the connected interval adjacent to $\mathrm{z}_{-}$. In principle, these conditions can further restrict the parameter diagram for the outer constants. This procedure is explicitly realized in the case of the III--I--II construction in Sec.~\ref{Sec:Q_corrs_Filed_constraints} of the main text.

If continuity is imposed only on the dilaton, the matching fixes the $\eta$ values in the inter-horizon and inner regions (with $\tilde D_{-}$ fixed in place of $\eta_{-}$ for an inner Type-$\mathrm{IV}_{\pm}$ solution) but leaves the corresponding $P$ values arbitrary, only subject to the patch bounds. In the common quadrant required by Eq.~\eqref{eq:quantum_type_i_matching_quadrant}, we can choose $P_{\mathrm I}\sin\mathrm{z}<0$ and make $|P_{\mathrm I}|$ sufficiently large that $J_{\mathrm I}$ is uniformly small between the horizons. Eq.~\eqref{eq:quantum_type_i_fields_positive} then gives $\mathrm{x}>0$ and $\theta^2>0$ throughout that interval. The freedom in $P_{-}$ permits a regular interval next to the inner horizon for each branch. As a result, no additional constraints arise once the finite positive exterior horizon limit and the common-quadrant condition are imposed. Thus, the parameter diagram remains identical to that obtained for the outer parameters in the preceding subsections.

Requiring continuity of the axial torsion as well as the dilaton, by contrast, fixes both constants in each of the two regions. Enforcing the corresponding bounds then places further restrictions on the allowed parameter domain. The inter-horizon bounds substantially narrow this domain, whereas the inner matching excludes specific additional lines from the diagrams.

For the quadrant used in the diagrams, a middle solution that reaches the inner horizon with positive dilaton has $\theta_-^2>0$. Indeed, $\theta_-^2=0$ would require $J_{\mathrm I}>0$ there and hence $P_{\mathrm I}<0$, which fails the one-sided horizon condition given below Eq.~\eqref{eq:quantum_type_i_matching_quadrant}. Thus, whenever the inner constants are finite, the matched limits give a regular interval next to $\mathrm{z}_{-}$. For a given exterior the four inner choices therefore share the same colored area, apart from curves where the inner matching has no finite solution.

\begin{figure*}[p]
    \centering
    \begin{subfigure}[b]{0.5\linewidth}
        \centering
        \includegraphics[width=\linewidth,height=0.98\linewidth,keepaspectratio]{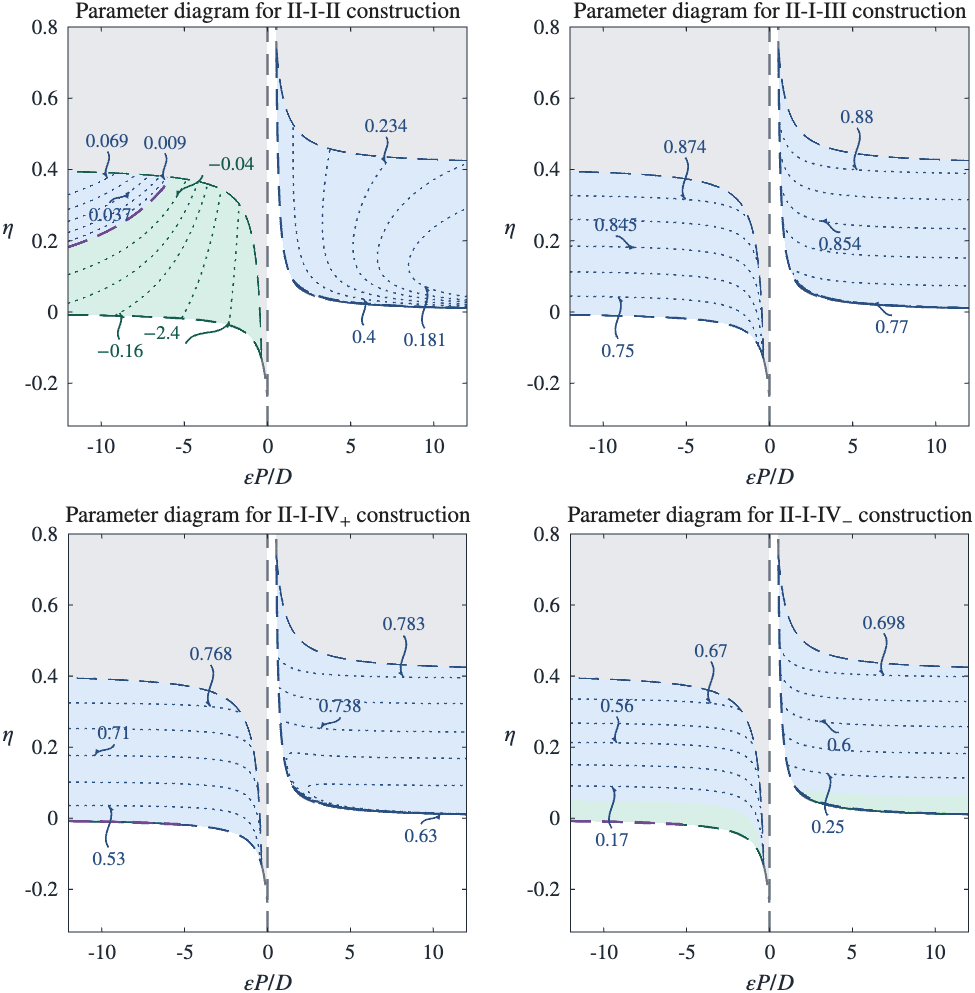}
        \caption{Type-II exterior.}\label{fig:quantum_matching_ii}
    \end{subfigure}\hfill
    \begin{subfigure}[b]{0.5\linewidth}
        \centering
        \includegraphics[width=\linewidth,height=0.98\linewidth,keepaspectratio]{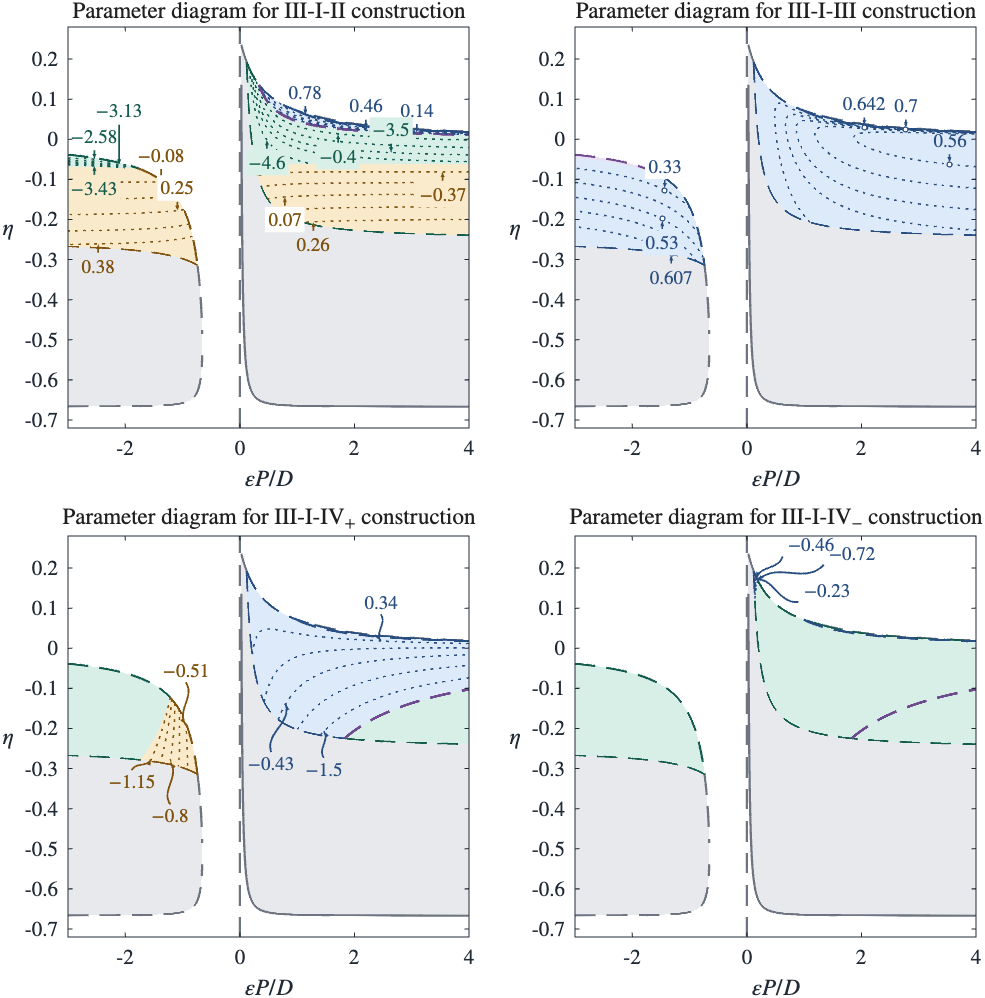}
        \caption{Type-III exterior.}\label{fig:quantum_matching_iii}
    \end{subfigure}
    \par\medskip
    \begin{subfigure}[b]{0.5\linewidth}
        \centering
        \includegraphics[width=\linewidth,height=0.98\linewidth,keepaspectratio]{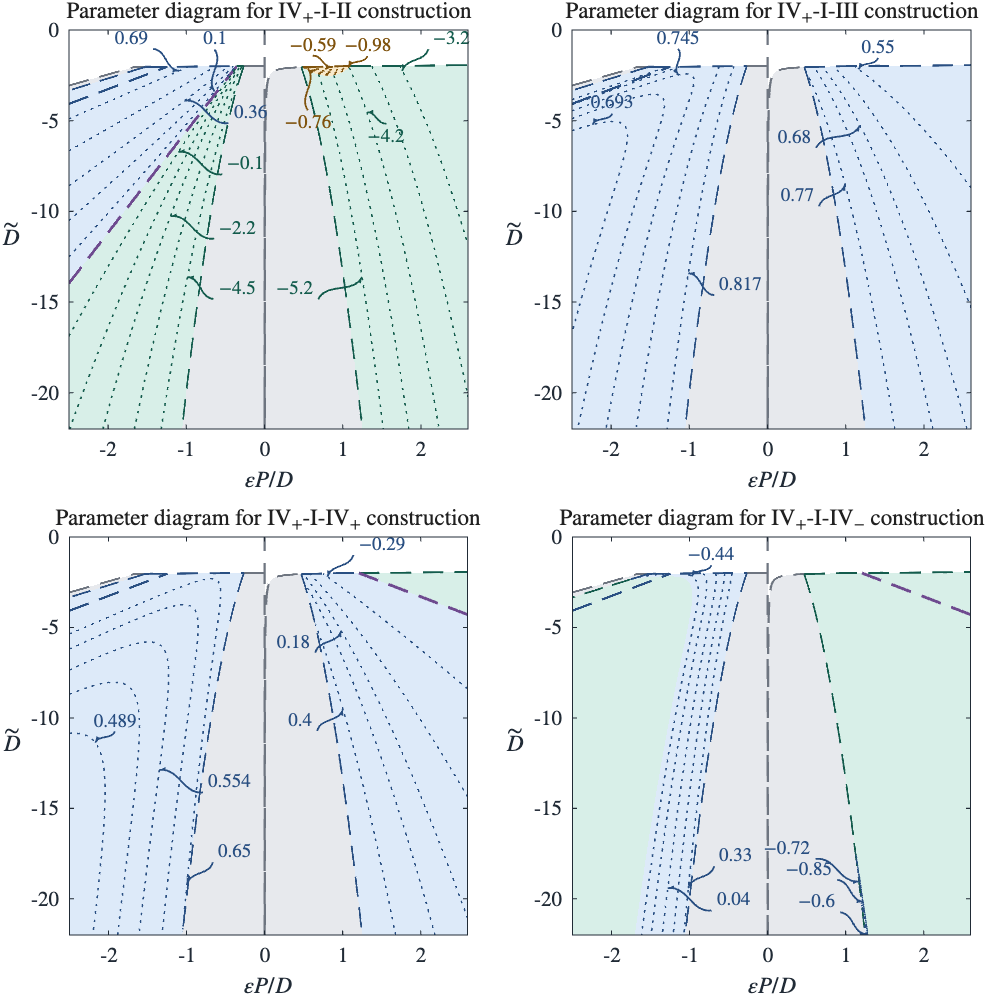}
        \caption{Type-$\mathrm{IV}_{+}$ exterior.}\label{fig:quantum_matching_iv_plus}
    \end{subfigure}\hfill
    \begin{subfigure}[b]{0.5\linewidth}
        \centering
        \includegraphics[width=\linewidth,height=0.98\linewidth,keepaspectratio]{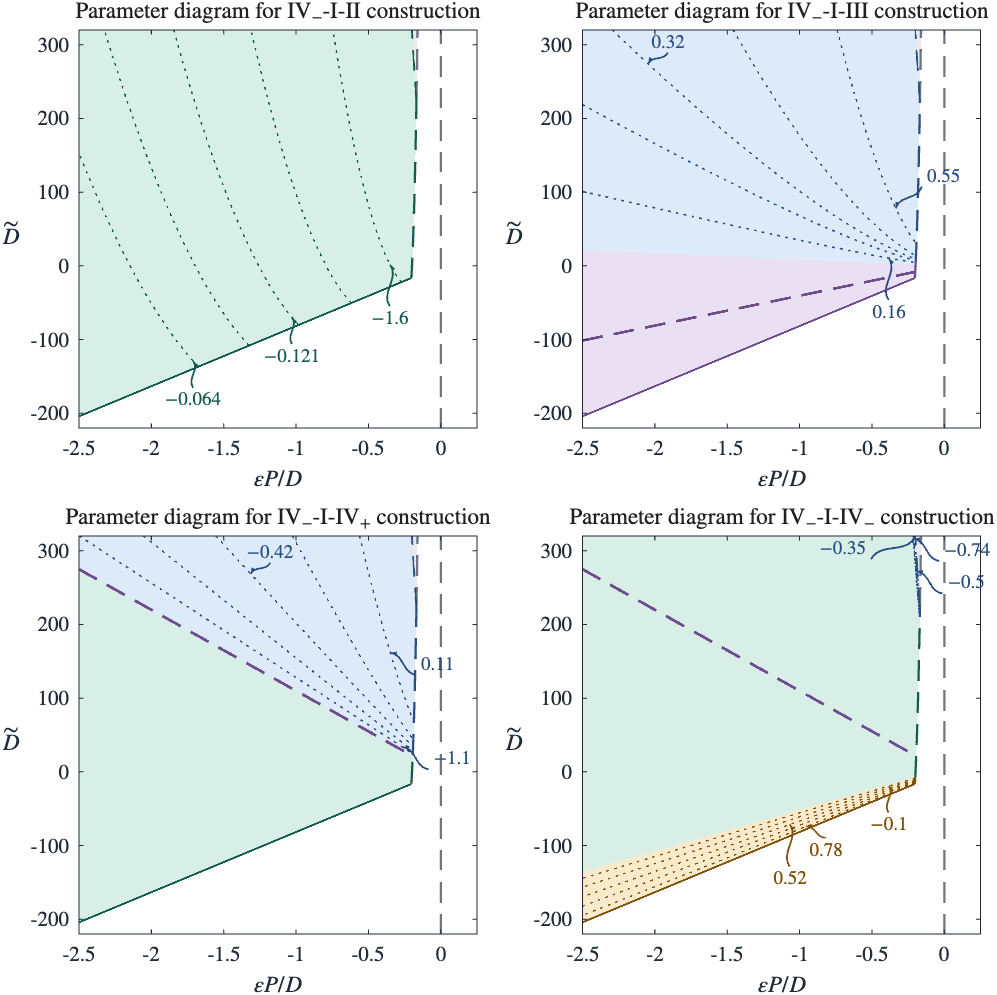}
        \caption{Type-$\mathrm{IV}_{-}$ exterior.}\label{fig:quantum_matching_iv_minus}
    \end{subfigure}
    \caption{Matching diagrams for $D=1$, $\varepsilon=0.05$, $\kappa l=1$, and $\mathrm{z}_{0}=1$. Each subfigure shows the Type-II, Type-III, Type-$\mathrm{IV}_{+}$, and Type-$\mathrm{IV}_{-}$ inner solutions in reading order. The horizontal axis is $\varepsilon P/D$. The ordinate is $\eta$ for Type-II and Type-III exteriors and $\tilde D$ for Type-$\mathrm{IV}_{\pm}$. The pale gray regions admit dilaton matching, and the colored regions also admit matching of $\theta^2$. The white regions fail the exterior requirements. Blue and yellow shading indicate endpoints at $\mathrm{x}=0$ and $\theta^2=0$, respectively. Violet shading indicates $\mathrm{z}_{\mathrm S}=0$ for an inner Type-III solution. Green denotes a dilaton pole for inner Type-II or extension to $\mathrm{z}\to-\infty$ for inner Type-$\mathrm{IV}_{\pm}$. The dotted curves give $\mathrm{z}_{\mathrm S}=\mathrm{const.}$ Isolated dashed blue and violet curves exclude divergent $P_{\mathrm I}$ and $P_{-}$, respectively. Solid bounds allow saturation and dashed bounds exclude it.}
    \label{fig:quantum_horizon_matching}
\end{figure*}

To obtain Fig.~\ref{fig:quantum_horizon_matching}, we evaluate the outer horizon limits in Eqs.~\eqref{EMT_theta_neq0_2_fields}--\eqref{EMT_theta_neq0_4_fields} with $\sqrt{-\Lambda}\to0$. The first lines of Eqs.~\eqref{eq:quantum_theta_matching} and \eqref{eq:quantum_theta_matching_p} then determine $\eta_{\mathrm I}$ and $P_{\mathrm I}$ for every exterior type. We test the pole condition and the bound on $J_{\mathrm I}$ before evaluating the Type-I limits at $\mathrm{z}_{-}$. A vanishing $J_{\mathrm I}(\mathrm{z}_{+})$ gives the common dashed blue exclusion. It lies at positive $P$ for the Type-II and Type-III exteriors and at negative $P$ for the Type-$\mathrm{IV}_{+}$ exterior. For Type-$\mathrm{IV}_{-}$, it cannot occur, since $\eta_{+}<0$ implies $\theta_+^2<1$ and hence $J_{\mathrm I}(\mathrm{z}_{+})>0$. At the inner horizon, the corresponding exclusions are $J_{\mathrm{II}}(\mathrm{z}_{-})=0$ for Type-II, $J_{\mathrm{III}}(\mathrm{z}_{-})=0$ for Type-III, and $\theta_-^2=1$ for Type-$\mathrm{IV}_{\pm}$. In the last case, $\eta_{-}=0$ and $D=\mp\eta_{-}P_{-}$ cannot be satisfied with finite $P_{-}$. These inner exclusions are drawn with violet dashes. They have $\eta P=\mathrm{const.}$ for a Type-II or Type-III exterior and $\tilde D/P=\mathrm{const.}$ for Type-$\mathrm{IV}_{\pm}$.

The right static panels of Figs.~\ref{fig:quantum_type_ii_bounds}, \ref{fig:quantum_type_iii_bounds}, and \ref{fig:quantum_type_iv_bounds} give the exterior bounds that separate the white regions from the gray and colored regions in Fig.~\ref{fig:quantum_horizon_matching}. The solid exterior lower bound for positive $P$ in Type-III still allows saturation at infinity. An exterior bound giving $\mathrm{x}_{+}=0$ is excluded wherever it occurs, including the horizon-controlled bound for the Type-$\mathrm{IV}_{+}$ exterior. The pale gray area between the exterior bounds and the colored regions is determined by the Type-I bounds in Fig.~\ref{fig:quantum_type_i_bounds}, evaluated at the matched constants $(\eta_{\mathrm I},P_{\mathrm I})$. For each surviving match, we move inward from $\mathrm{z}_{-}$ and use the first pole or field zero allowed by the inner bounds to determine $\mathrm{z}_{\mathrm S}$. The colors and dotted contours of the earlier inner panels are thereby expressed in terms of the outer constants. For example, a pole contour at fixed $P_{-}$ in the left panel of Fig.~\ref{fig:quantum_type_ii_bounds} can bend in the matching diagrams because $P_{-}$ depends on both exterior constants.

For the Type-II exterior in Fig.~\ref{fig:quantum_matching_ii}, the upper boundary of the colored patches occurs when $\theta^2$ first reaches zero inside the Type-I interval. At positive $P$, a thin gray strip also separates the lower exterior bound from the colored patch. Its upper edge is where $\mathrm{x}_{-}$ reaches zero in the Type-I solution. In the II--I--II panel, the negative-$P$ pole region is separated from the dilaton zero region by the violet exclusion, while the positive-$P$ patch ends at a dilaton zero. The II--I--III panel ends at a dilaton zero at positive $\mathrm{z}_{\mathrm S}$ and has no inner exclusion in the range shown. For the Type-$\mathrm{IV}_{\pm}$ interiors, the blue patches also end at a dilaton zero. The green bands next to the lower bounds, most visible for Type-$\mathrm{IV}_{-}$, extend to $\mathrm{z}\to-\infty$. The two signs share the violet exclusion near the negative-$P$ lower boundary.

For the Type-III exterior in Fig.~\ref{fig:quantum_matching_iii}, it is the lower part of each exterior domain that is cut off by a zero of $\theta^2$ in the Type-I interval. At positive $P$, there is also a narrow strip next to the upper exterior bound where the middle dilaton fails to reach $\mathrm{z}_{-}$ with a positive value. The III--I--II panel shows a yellow region ending at $\theta^2=0$ and a green region ending at a dilaton pole on either side of $P=0$. A blue region ending at $\mathrm{x}=0$ also appears along the upper edge for positive $P$, next to the violet exclusion. The III--I--III panel includes a small violet region at the right tip of the negative-$P$ domain. There, the matched solution reaches the fixed endpoint $\mathrm{z}_{\mathrm S}=0$ seen in the left panel of Fig.~\ref{fig:quantum_type_iii_bounds}. For the Type-$\mathrm{IV}_{+}$ interior, the negative-$P$ patch includes a yellow region, while the positive-$P$ patch is divided between a blue region and a green region by the violet exclusion. For the Type-$\mathrm{IV}_{-}$ interior, most of the patches extend to arbitrarily negative $\mathrm{z}$, with a small blue region near the onset of positive-$P$ matching. The same violet exclusion passes through the positive-$P$ green region in this panel.

For the Type-$\mathrm{IV}_{+}$ exterior in Fig.~\ref{fig:quantum_matching_iv_plus}, the gray strip at small $|P|$ and sufficiently negative $\tilde D$ follows from the Type-I axial-torsion bound. On the far negative-$P$ side, a second narrow gray strip occurs next to the exterior upper bound, where $\mathrm{x}_{-}$ fails to remain positive. In the inner Type-II panel, the blue and green regions on the negative-$P$ side meet along the violet exclusion. On the positive-$P$ side, the green pole region is accompanied by a small yellow region close to the onset of matching. The Type-III interior ends at positive $\mathrm{z}_{\mathrm S}$ with $\mathrm{x}=0$. For the Type-$\mathrm{IV}_{+}$ interior, the blue regions fill most of the displayed domain, with a green region above the positive-$P$ violet exclusion. For the Type-$\mathrm{IV}_{-}$ interior, the green regions occupy most of the domain, and the blue strips lie next to the gray cuts. The positive-$P$ violet exclusion passes through the green region for this sign.

Finally, the Type-$\mathrm{IV}_{-}$ exterior in Fig.~\ref{fig:quantum_matching_iv_minus} exists only for $P<0$, as in the lower right panel of Fig.~\ref{fig:quantum_type_iv_bounds}. On the solid part of its lower boundary, the exterior reaches $\theta_+^2=0$ with positive dilaton. The displayed domain retains most of this exterior region, with a Type-I restriction from an interior zero of $\theta^2$ visible near its right edge. The inner Type-II patches end at poles. The Type-III inner patches reach $\mathrm{z}_{\mathrm S}=0$ in the violet region below the blue patches, which end at $\mathrm{x}=0$ at a positive $\mathrm{z}_{\mathrm S}$. The violet dashed exclusion passes through the violet region and removes only the curve itself. For the Type-$\mathrm{IV}_{+}$ interior, the region below the violet exclusion extends to $-\infty$, and the blue region above it ends at a dilaton zero. For the Type-$\mathrm{IV}_{-}$ interior, a yellow band ends at $\theta^2=0$ along the lower bound, and a narrow blue band ends at $\mathrm{x}=0$ near the right edge. The remaining admissible patches extend to $-\infty$ on both sides of the violet exclusion.

\end{document}